\documentclass{article}
\usepackage{amsmath,amssymb,amsthm}

\usepackage{url}
\usepackage{xcolor}
\usepackage{longtable}
\usepackage[numbers]{natbib}
\usepackage[margin=2cm]{geometry}
\usepackage{microtype}
\usepackage{graphicx}
\usepackage[hidelinks]{hyperref}
\hypersetup{pdftitle={Bend Minimization for Orthogonally Convex Drawings of Biconnected Planar Graphs},pdfauthor={Giacomo Ortali}}

\usepackage{tikz}
\usepackage{flafter}
\usetikzlibrary{arrows.meta}
\tikzset{
  fig rule/.style={draw=figink!42,line width=.4pt},
  fig heading/.style={text=figink,font=\small\bfseries,inner sep=0pt},
  fig state/.style={draw=figblue!56!figink!65,fill=figpale!13,
    rounded corners=2pt,line width=.55pt},
  fig band/.style={fill=figink!4,rounded corners=2pt},
  cmap/.style={font=\footnotesize,text=figink,>={Stealth[length=1.65mm,width=1.35mm]}},
  cmap result/.style={draw=figink!72,fill=figink!2,align=center,
    text width=36mm,inner sep=2.5pt,minimum height=8.5mm,line width=.5pt},
  cmap object/.style={cmap result,draw=figblue,fill=figpale!36,rounded corners=2.5pt,line width=.8pt},
  cmap theorem/.style={cmap result,draw=figgreen!58!figink,fill=figpalegreen!44,line width=1pt},
  cmap dep/.style={->,draw=figink!88,line width=.65pt,shorten <=.3pt,shorten >=.45pt}
}

\newtheorem{theorem}{Theorem}[section]
\newtheorem{lemma}[theorem]{Lemma}
\theoremstyle{definition}
\newtheorem{definition}[theorem]{Definition}
\theoremstyle{plain}
\newtheorem{corollary}[theorem]{Corollary}
\newcommand{\rot}{\mathrm{rot}}
\newcommand{\nodesupply}{\mathrm{sup}}
\newcommand{\angnode}{\mathrm{ang}}
\newcommand{\collector}{\mathrm{col}}
\newcommand{\exactcost}{\mathrm{exact}}
\newcommand{\domcost}{\mathrm{dom}}
\newcommand{\querynet}{N_\mu(e_0,q,\chi)}
\newtheorem{observation}[theorem]{Observation}

\usepackage[nameinlink,noabbrev,capitalize]{cleveref}
\crefname{observation}{Observation}{Observations}
\crefname{lemma}{Lemma}{Lemmas}
\crefname{theorem}{Theorem}{Theorems}
\crefname{definition}{Definition}{Definitions}
\crefname{corollary}{Corollary}{Corollaries}
\crefname{section}{Section}{Sections}
\makeatletter
\renewcommand\paragraph{\@startsection{paragraph}{4}{\z@}%
  {2.5ex \@plus 1ex \@minus .2ex}{-1em}{\normalfont\normalsize\bfseries}}
\makeatother
\newcommand{\cost}{\operatorname{cost}}

\title{Bend Minimization for Orthogonally Convex Drawings of Biconnected Planar Graphs}
\author{Giacomo Ortali\\{\small Universit\`a Telematica Internazionale Uninettuno, Rome, Italy}\\{\small \texttt{giacomo.ortali@uninettunouniversity.net}}}
\date{}

\newenvironment{strategy}{}{}

\newenvironment{remark}{%
  \par\smallskip\noindent\textit{Remark.}\ \ignorespaces
}{\par\smallskip}

\newenvironment{example}{%
  \par\smallskip\noindent\textit{Example.}\ \ignorespaces
}{\par\smallskip}

\newcommand{\um}[1]{#1}
\newcommand{\umlong}[1]{#1}

\definecolor{figblue}{HTML}{356FA2}\definecolor{figorange}{HTML}{B36B2D}
\definecolor{figgreen}{HTML}{3C8D5A}\definecolor{figred}{HTML}{A33333}
\definecolor{figink}{HTML}{253541}\definecolor{figpale}{HTML}{C4DBEF}
\definecolor{figpaleorange}{HTML}{F3D6B8}\definecolor{figpalegreen}{HTML}{CFE6D6}

\newcommand{\cornerflowdiagram}[2]{%
  \begingroup
  \def\facetype{#1}\def\insideface{internal}%
  \definecolor{radialgreen}{HTML}{187F72}
  \resizebox{\linewidth}{!}{%
\begin{tikzpicture}[x=1mm,y=1mm,color=figink,line join=round,line cap=round,
    every node/.style={font=\footnotesize,inner sep=.5pt},
    corner/.style={circle,draw=figink,minimum size=8.6mm,line width=.65pt,inner sep=0pt},
    flow/.style={-{Stealth[length=1.65mm,width=1.35mm]},line width=.8pt}]
    \node[corner] (prev) at (-20.5,0) {$\rho_{i-1}$};
    \node[corner,fill=figpale!35] (here) at (0,0) {$\rho_i$};
    \node[corner] (next) at (20.5,0) {$\rho_{i+1}$};
    \node[draw=radialgreen,fill=radialgreen!6,rounded corners=1.5pt,
      minimum width=20mm,minimum height=5.5mm,line width=.65pt]
      (face) at (0,12.9) {collector};
    \ifx\facetype\insideface
      \draw[flow,figblue] (prev) -- node[midway,above=1.5pt] {$p_{i-1}/1$} (here);
      \draw[flow,figblue] (here) -- node[midway,above=1.5pt] {$p_i/1$} (next);
      \draw[flow,radialgreen] (here) -- node[midway,right=2pt] {$z_i/#2$} (face);
    \else
      \draw[flow,figblue] (next) -- node[midway,above=1.5pt] {$p_i/1$} (here);
      \draw[flow,figblue] (here) -- node[midway,above=1.5pt] {$p_{i-1}/1$} (prev);
      \draw[flow,radialgreen] (face) -- node[midway,right=2pt] {$z_i/#2$} (here);
    \fi
    \node[text=figink!80,font=\footnotesize\itshape] at (0,-7.15)
      {boundary order \(\longrightarrow\)};
  \end{tikzpicture}%
}%
  \endgroup
}
\newcommand{\outercornerdiagram}[1]{%
  \begin{minipage}[c]{.33\linewidth}
    \centering\cornerflowdiagram{outer}{#1}%
  \end{minipage}%
}

\begin{document}
\maketitle
\begin{abstract}
In an orthogonal drawing, every edge is a chain of horizontal and vertical segments. A bend is a change of direction along an edge. A polygon is orthogonally convex if its intersection with every horizontal or vertical line is empty or connected.

We minimize the total number of bends in orthogonal drawings of biconnected planar graphs of maximum degree four. We require every internal face and the polygon enclosed by the outer boundary to be orthogonally convex. For a fixed embedding, a single minimum-cost flow in a planar network of linear size yields a bend-minimum representation or detects infeasibility. For $n$ vertices this takes deterministic time $n^{1+o(1)}$ or randomized expected time $\widetilde O(n)$. When the embedding can be chosen, we obtain an $O(n)$-time algorithm for series-parallel graphs and a deterministic $n^{5+o(1)}$-time algorithm for simple planar graphs.
\end{abstract}

\section{Introduction}\label[section]{sec:1}

In a planar orthogonal drawing, vertices are points and edges are chains of horizontal and vertical segments. Distinct edges meet only at common endpoints. A \emph{bend} is a change of direction along an edge. The four available directions limit the vertex degree to four. An orthogonal representation records the embedding, the vertex angles, and the turns along each edge. A drawing can be constructed in time linear in the size of the representation~\cite{ref1,ref2}. A \emph{plane graph} has a fixed embedding, including the choice of the outer face.

Tamassia~\cite{ref2} reduced bend minimization for plane graphs to a minimum-cost flow problem. Cornelsen and Karrenbauer~\cite{ref3} gave an $O(n^{3/2})$-time algorithm. When the embedding can vary, bend minimization is NP-hard~\cite{ref4} even for biconnected graphs in which every vertex has degree three or four~\cite[Theorem~3]{ddlmobends}. For planar graphs of maximum degree three, Didimo et al.~\cite{ref10,ref11} compute an optimum over all embeddings in linear time.

For ordinary bend minimization on series-parallel graphs, Zhou and Nishizeki~\cite{zhou} allow variable embeddings and degree at most three, while Didimo et al.~\cite{ref8} allow degree four and fix the embedding. Both algorithms run in linear time. For graphs of treewidth two, ordinary bend minimization takes $O(n^3\log^2 n)$ time~\cite{tw}. None of these algorithms prescribes the shapes of the faces.

A polygon is \emph{orthogonally convex} if its intersection with every horizontal or vertical line is empty or connected. We regard a polygon as the closed region bounded by its contour. In a simple orthogonal polygon a corner is \emph{inflex} if its interior angle is $90^\circ$ and \emph{reflex} if it is $270^\circ$. Such a polygon is orthogonally convex exactly when no two consecutive corners are reflex. This criterion follows from Sack's characterization of rectilinear polygons~\cite[Remark~3.1, Corollary~3.3 and Theorem~3.2]{sack}; Chang and Yen use it for face boundaries~\cite{ref5,ref15}. Straight angles do not interrupt a pair of consecutive corners.

We call an orthogonal drawing \emph{internally convex} if every internal face is orthogonally convex. We call it \emph{convex} if, in addition, the polygon enclosed by its outer boundary is orthogonally convex. We use the same terminology for orthogonal representations.

\begin{figure}[tbp]
\centering
\resizebox{\linewidth}{!}{%
\begin{tikzpicture}[
  x=1bp,y=1bp,text=figink,line join=round,
  cmp vertex/.style={circle,draw=figink,fill=white,line width=.6bp,
    minimum size=10.6bp,inner sep=0pt,font=\sffamily\small,
    text height=5bp,text depth=1.25bp},
  cmp bend/.style={rectangle,draw=figink,fill=white,line width=.6bp,
    inner sep=0pt,minimum size=3.45bp},
  cmp edge/.style={draw=figink,line width=.94bp},
  cmp section/.style={line width=3.8bp,line cap=butt},
  cmp face/.style={font=\large,inner sep=0pt},
  cmp panel/.style={fig band,minimum width=204bp,minimum height=17bp,font=\normalsize}
]
\def\placepoints{%
  \foreach \id/\px/\py in \vertices {\coordinate (\id) at (\px,\py);}
  \foreach \id/\px/\py in \bends    {\coordinate (\id) at (\px,\py);}
}
\def\markpoints{%
  \foreach \id/\px/\py in \bends    {\node[cmp bend] at (\id) {};}
  \foreach \id/\px/\py in \vertices {\node[cmp vertex] at (\id) {\id};}
}
\draw[figink!66,dash pattern=on 2.8bp off 2.2bp,line width=.7bp]
  (-14,122) node[left,text=figink] {$\ell$} -- (454,122)
  node[right,text=figink] {$\ell$};
\begin{scope}
  \def\vertices{a/174/54,b/112/90,c/112/36,d/92/36,e/159/90,f/132/90,
    g/112/136,h/132/72,i/72/108,j/189/72,k/204/90,l/159/72,m/92/136,
    n/132/36,o/174/72,p/92/90,q/204/72,r/92/108,s/112/18,t/174/36,u/92/72}
  \def\bends{aj/189/54,ds/92/18,ei1/159/158,ei2/45/158,ei3/45/108,
    fg/132/136,im/72/136,ip/72/90,ks1/204/180,ks2/0/180,ks3/0/0,
    ks4/112/0,ns/132/18,qt/204/36}
  \placepoints
  \fill[figpaleorange] (d)--(u)--(p)--(ip)--(i)--(ei3)--(ei2)--(ei1)--(e)
    --(k)--(ks1)--(ks2)--(ks3)--(ks4)--(s)--(ds)--cycle;
  \fill[figpale] (e)--(ei1)--(ei2)--(ei3)--(i)--(im)--(m)--(g)--(fg)--(f)--cycle;
  \draw[cmp section,figorange] (0,122)--(45,122) (159,122)--(204,122);
  \draw[cmp section,figblue] (45,122)--(72,122) (132,122)--(159,122);
  \draw[cmp edge]
    (k)--(ks1)--(ks2)--(ks3)--(ks4)--(s)--(ns)--(n)--(t)--(qt)--(q)--cycle
    (k)--(e)--(ei1)--(ei2)--(ei3)--(i)--(ip)--(p)--(u)--(d)--(ds)--(s)
    (e)--(f)--(fg)--(g)--(m)--(im)--(i)--(r)--(m)
    (r)--(p)--(b)--(g) (b)--(f)--(h)--(u)
    (d)--(c)--(n)--(h)--(l)--(e) (c)--(s)
    (l)--(o)--(j)--(q) (o)--(a)--(aj)--(j) (a)--(t);
  \markpoints
  \node[cmp face,text=figorange!78!black] at (181.5,147) {$F_1$};
  \node[cmp face,text=figblue!83!black] at (102,147) {$F_2$};
  \node[cmp panel] at (102,-16) {(a) Ordinary optimum\quad\textbf{14 bends}};
\end{scope}
\begin{scope}[xshift=236bp]
  \def\vertices{a/189/30,b/72/76,c/36/15,d/36/92,e/144/158,f/117/60,
    g/117/76,h/117/45,i/90/108,j/189/45,k/144/180,l/159/45,m/117/92,
    n/117/15,o/174/45,p/72/92,q/204/45,r/90/92,s/18/15,t/204/30,u/54/92}
  \def\bends{ao/174/30,bf/72/60,ds/18/92,ef/144/60,ei/90/158,el/159/158,
    hu/54/45,im/117/108,ip/72/108,kq/204/180,ks1/0/180,ks2/0/15,
    ns1/117/0,ns2/18/0,nt/204/15}
  \placepoints
  \fill[figpaleorange] (d)--(u)--(p)--(ip)--(i)--(ei)--(e)--(k)--(ks1)
    --(ks2)--(s)--(ds)--cycle;
  \fill[figpale] (e)--(ei)--(i)--(im)--(m)--(g)--(f)--(ef)--cycle;
  \draw[cmp section,figorange] (0,122)--(90,122);
  \draw[cmp section,figblue] (90,122)--(144,122);
  \draw[cmp edge]
    (k)--(ks1)--(ks2)--(s)--(ns2)--(ns1)--(n)--(nt)--(t)--(q)--(kq)--cycle
    (k)--(e)--(ei)--(i)--(ip)--(p)--(u)--(d)--(ds)--(s)
    (e)--(ef)--(f)--(g)--(m)--(im)--(i)--(r)--(m)
    (r)--(p)--(b)--(g) (b)--(bf)--(f)--(h)--(hu)--(u)
    (d)--(c)--(n)--(h)--(l)--(el)--(e) (c)--(s)
    (l)--(o)--(j)--(q) (o)--(ao)--(a)--(j) (a)--(t);
  \markpoints
  \node[cmp face,text=figorange!78!black] at (45,147) {$F_1$};
  \node[cmp face,text=figblue!83!black] at (117,147) {$F_2$};
  \node[cmp panel] at (102,-16) {(b) Convex optimum\quad\textbf{15 bends}};
\end{scope}
\end{tikzpicture}%
}
\caption{Ordinary and convex optima for a triconnected graph with 21 vertices and 35 edges. The line $\ell$ meets each highlighted face in two disjoint intervals in (a) and one in (b). Circles mark vertices and squares mark bends.}
\label{fig:minbend-convex-comparison}
\end{figure}
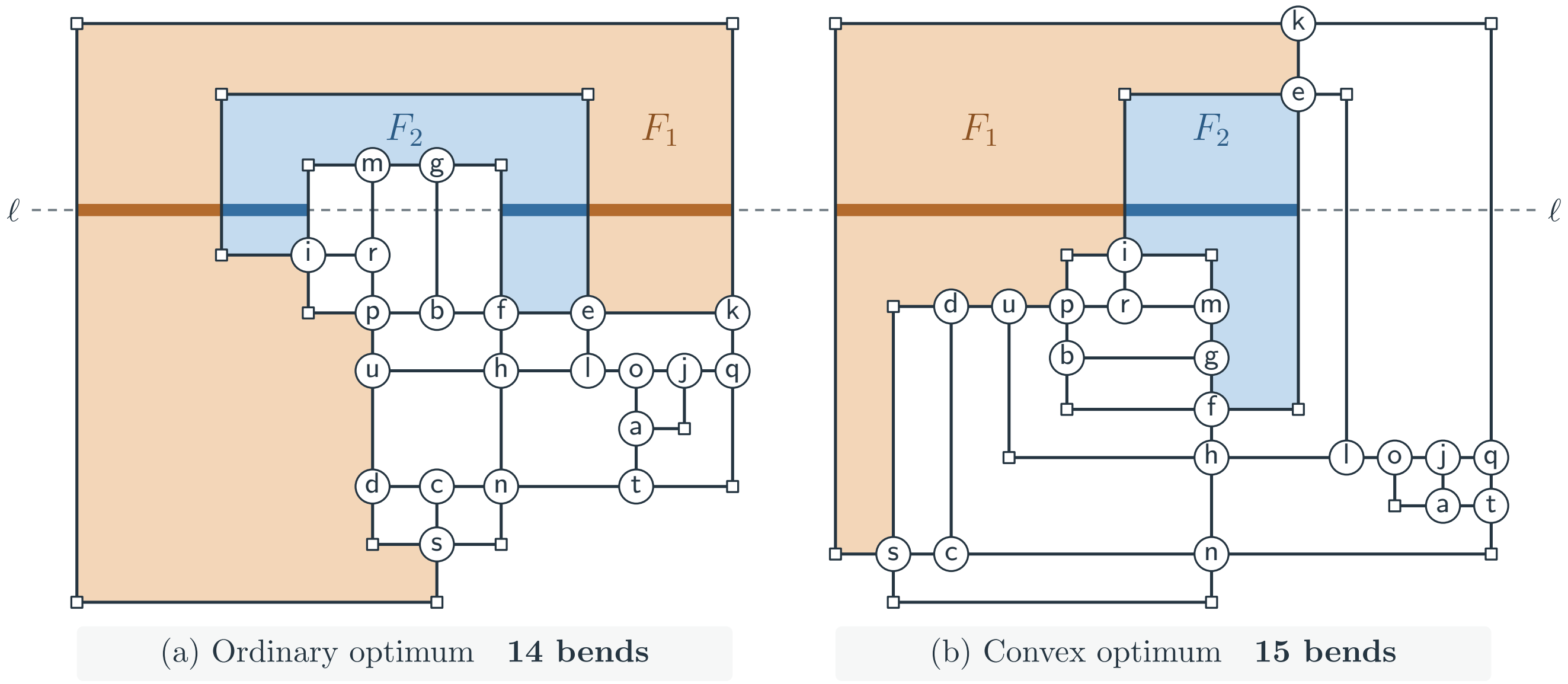

In \cref{fig:minbend-convex-comparison}(a), the ordinary minimum is 14 bends. The three bends of $\mathsf{ei}$ are consecutive reflex corners of $F_1$. The two reflex corners of $F_2$ are also consecutive, since the intervening angles at $\mathsf{g}$ and $\mathsf{m}$ are straight. For the same embedding, the convex minimum in (b) is 15 bends, even though $\mathsf{ei}$ now has only one bend. We computed the two minima using Tamassia's flow network~\cite{ref2} and the network of \cref{sec:3}, respectively.

\paragraph{Convexity of the Outer Boundary.}
Chang and Yen~\cite{ref5} use \emph{orthogonally convex} for what we call \emph{internally convex}. Our terminology follows the distinction between internally convex and convex straight-line drawings~\cite{internallyConvex}. Similarly, an \emph{inner-rectangular} drawing requires only the internal faces to be rectangles, whereas a \emph{rectangular} drawing also requires a rectangular outer boundary~\cite{innerRectangular}.

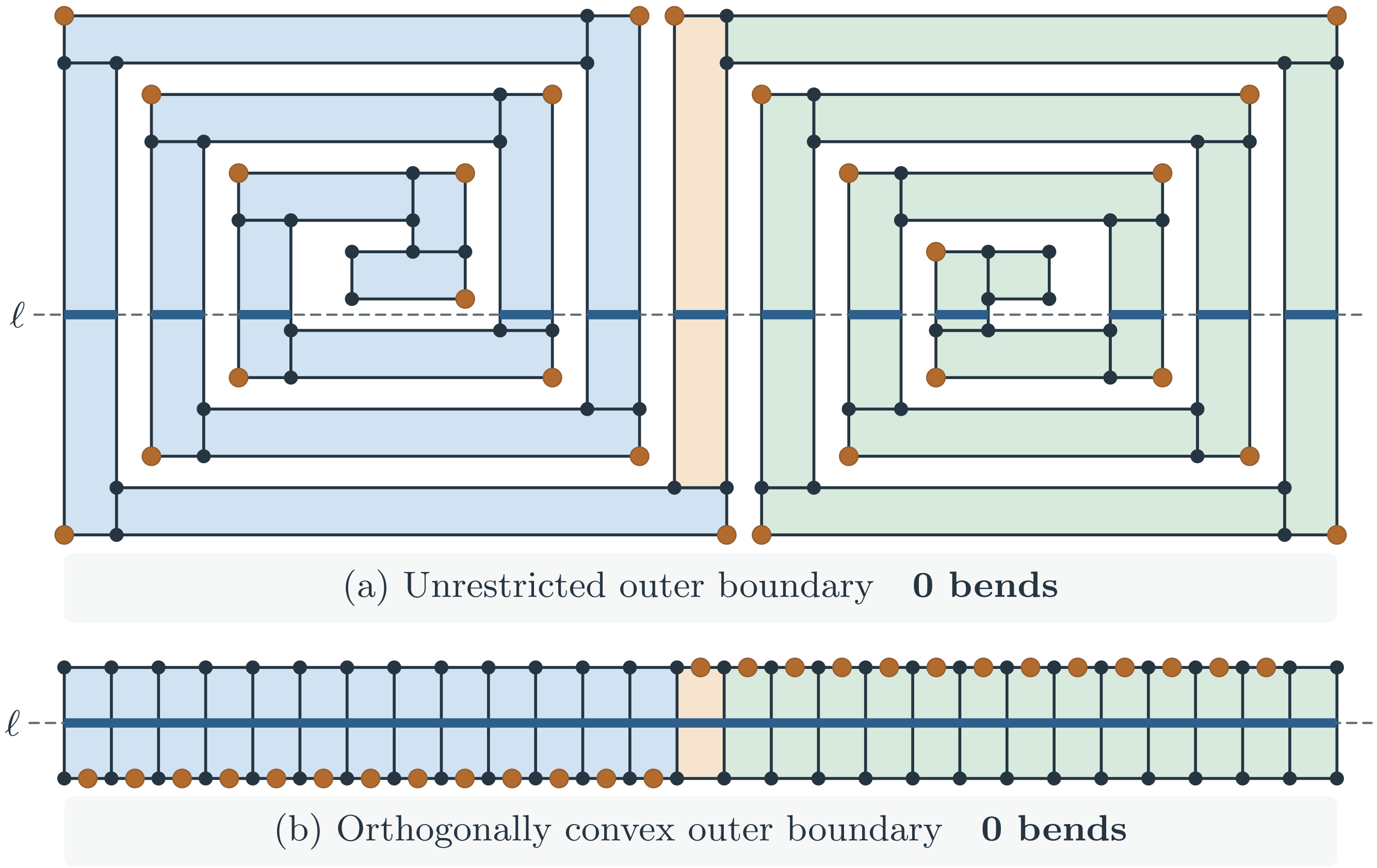
\begin{figure}[!htbp]
\centering
\resizebox{\linewidth}{!}{%
\begin{tikzpicture}[color=figink,line join=round,line cap=round,
  vertex/.style={circle,fill=figink,inner sep=0pt,minimum size=3.45pt},
  turn vertex/.style={circle,fill=figorange,draw=figorange!78!figink,
    line width=.35pt,inner sep=0pt,minimum size=4.5pt},
  edge/.style={draw=figink,line width=0.72pt},
  test line/.style={draw=figink!72,dash pattern=on 2.3pt off 1.7pt,line width=.55pt},
  inside/.style={draw=figblue!86!black,line width=2.3pt,line cap=butt},
  every node/.style={font=\small,inner sep=1pt}]
\begin{scope}[x=0.753425mm,y=0.68mm]
  \foreach \l/\b/\r/\t in {
      30/27/43/33,37/33/43/43,17/37/37/43,17/17/23/37,23/17/53/23,
      47/23/53/53,7/47/47/53,7/7/13/47,13/7/63/13,57/13/63/63,
      -3/57/57/63,-3/-3/3/57,3/-3/73/3}
    \draw[edge,fill=figpale!78] (\l,\b) rectangle (\r,\t);
  \foreach \l/\b/\r/\t in {
      67/3/73/63}
    \draw[edge,fill=figpaleorange!67] (\l,\b) rectangle (\r,\t);
  \foreach \l/\b/\r/\t in {
      73/57/143/63,137/-3/143/57,77/-3/137/3,77/3/83/53,83/47/133/53,
      127/7/133/47,87/7/127/13,87/13/93/43,93/37/123/43,117/17/123/37,
      97/17/117/23,97/23/103/33,103/27/110/33}
    \draw[edge,fill=figpalegreen!82] (\l,\b) rectangle (\r,\t);
  \foreach \p in {
      (30,33),(37,33),(37,37),(23,37),(23,23),(47,23),(47,47),(13,47),
      (13,13),(57,13),(57,57),(3,57),(3,3),(67,3),(73,63),(143,57),
      (137,-3),(77,3),(83,53),(133,47),(127,7),(87,13),(93,43),(123,37),
      (117,17),(97,23),(103,33),(110,33),(30,27),(43,33),(37,43),(17,37),
      (23,17),(53,23),(47,53),(7,47),(13,7),(63,13),(57,63),(-3,57),
      (3,-3),(73,3),(73,57),(137,57),(137,3),(83,3),(83,47),(127,47),
      (127,13),(93,13),(93,37),(117,37),(117,23),(103,23),(103,27),(110,27)}
    \node[vertex] at \p {};
  \foreach \p in {
      (43,27),(43,43),(17,43),(17,17),(53,17),(53,53),(7,53),(7,7),
      (63,7),(63,63),(-3,63),(-3,-3),(73,-3),(67,63),(143,63),(143,-3),
      (77,-3),(77,53),(133,53),(133,7),(87,7),(87,43),(123,43),(123,17),
      (97,17),(97,33)}
    \node[turn vertex] at \p {};
  \draw[test line] (-6.422,25) node[left=1pt] {$\ell$} -- (146.422,25);
  \foreach \x in {-3,7,17,47,57,67,77,87,97,117,127,137}
    \draw[inside] (\x,25) -- ++(6,0);
  \node[fig band,below=1.5mm,minimum width=110mm,minimum height=6mm] at (70,-3) {(a) Unrestricted outer boundary\quad\textbf{0 bends}};
\end{scope}
\begin{scope}[shift={(-2.2603mm,-23.1mm)},x=4.074074mm,y=9.6mm]
  \fill[figpale!78] (0,0) rectangle (13,1);
  \fill[figpaleorange!67] (13,0) rectangle (14,1);
  \fill[figpalegreen!82] (14,0) rectangle (27,1);
  \draw[edge] (0,0) -- (27,0) (0,1) -- (27,1);
  \foreach \x in {0,...,27}{
    \draw[edge] (\x,0) -- (\x,1);
    \node[vertex] at (\x,0) {};
    \node[vertex] at (\x,1) {};
  }
  \foreach \x in {0,...,12}
    \node[turn vertex] at (\x+.5,0) {};
  \foreach \x in {13,...,25}
    \node[turn vertex] at (\x+.5,1) {};
  \draw[test line] ([xshift=-3mm]0,0.5) node[left=1pt] {$\ell$} -- ([xshift=3mm]27,0.5);
  \draw[inside] (0,0.5) -- (27,0.5);
  \node[fig band,below=1.5mm,minimum width=110mm,minimum height=6mm] at (13.5,0) {(b) Orthogonally convex outer boundary\quad\textbf{0 bends}};
\end{scope}
\end{tikzpicture}%
}
\caption{Two drawings of the same plane graph. The colors identify corresponding groups of faces. At each orange vertex the boundary turns in (a) and goes straight in (b). The dark blue segments show the intersection with $\ell$.}
\label{fig:outer-spirals}
\end{figure}

We require a convex outer boundary whether the outer face is prescribed or chosen by the algorithm. In each of the following examples we keep the graph and its embedding fixed. The graph in \cref{fig:outer-spirals} has maximum degree three. Both drawings are bend-free and have rectangular internal faces. Yet in (a) the line $\ell$ meets the enclosed region in twelve disjoint intervals. Extending the spirals gives arbitrarily many. In (b) the enclosing polygon is a rectangle at no extra cost.

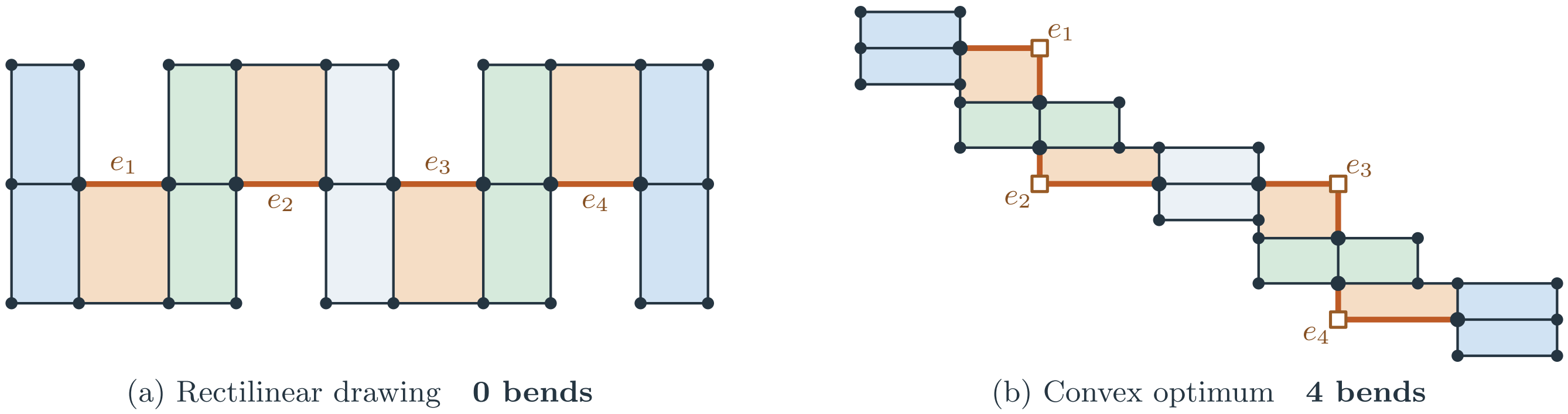
\begin{figure}[!htbp]
\centering
\resizebox{\linewidth}{!}{%
\begin{tikzpicture}[x=1mm,y=1mm,color=figink,line join=round,line cap=round,
  every node/.style={font=\small,inner sep=1pt},
  outline/.style={line width=.75pt},
  point/.style={circle,fill=figink,inner sep=0pt,minimum size=3.6pt},
  endpoint/.style={point,minimum size=4.5pt},
  marked/.style={draw=figorange!85!red,line width=1.7pt},
  elabel/.style={text=figorange!75!black,font=\small},
  bend mark/.style={rectangle,draw=figorange!85!black,fill=white,inner sep=0pt,
    minimum size=4.6pt,line width=.9pt}]
\def\outergrid#1#2#3#4#5#6#7{%
  \fill[#1] (#4,#6) rectangle (#5,#7);
  \foreach \x in {#2} \draw[outline] (\x,#6) -- (\x,#7);
  \foreach \y in {#3} \draw[outline] (#4,\y) -- (#5,\y);
  \foreach \x in {#2} \foreach \y in {#3} \node[point] at (\x,\y) {};
}
  \begin{scope}[shift={(0,5.5)}]
  \begin{scope}[x=2.35484mm,y=3.12mm,shift={(0,0)}]
    \fill[figpaleorange!82] (3,0) rectangle (7,4);
    \fill[figpaleorange!82] (10,4) rectangle (14,8);
    \fill[figpaleorange!82] (17,0) rectangle (21,4);
    \fill[figpaleorange!82] (24,4) rectangle (28,8);
    \outergrid{figpale!78}{0,3}{0,4,8}{0}{3}{0}{8}
    \outergrid{figpalegreen!85}{7,10}{0,4,8}{7}{10}{0}{8}
    \outergrid{figblue!10}{14,17}{0,4,8}{14}{17}{0}{8}
    \outergrid{figpalegreen!85}{21,24}{0,4,8}{21}{24}{0}{8}
    \outergrid{figpale!78}{28,31}{0,4,8}{28}{31}{0}{8}
    \draw[outline] (7,0) -- (3,0);
    \draw[outline] (14,8) -- (10,8);
    \draw[outline] (21,0) -- (17,0);
    \draw[outline] (28,8) -- (24,8);
    \draw[marked] (3,4) -- (7,4);
    \node[elabel,above=2pt] at (5.0,4.0) {$e_1$};
    \draw[marked] (14,4) -- (10,4);
    \node[elabel,below=2pt] at (12.0,4.0) {$e_2$};
    \draw[marked] (17,4) -- (21,4);
    \node[elabel,above=2pt] at (19.0,4.0) {$e_3$};
    \draw[marked] (28,4) -- (24,4);
    \node[elabel,below=2pt] at (26.0,4.0) {$e_4$};
    \foreach \p in {(3,4),(7,4)} \node[endpoint] at \p {};
    \foreach \p in {(14,4),(10,4)} \node[endpoint] at \p {};
    \foreach \p in {(17,4),(21,4)} \node[endpoint] at \p {};
    \foreach \p in {(28,4),(24,4)} \node[endpoint] at \p {};
  \end{scope}
  \end{scope}
  \node[below=2mm] at (36.5,0) {(a) Rectilinear drawing\quad\textbf{0 bends}};
\begin{scope}[shift={(89,0)}]
  \begin{scope}[x=2.08571mm,y=.94737mm,shift={(0,30)}]
    \fill[figpaleorange!82] (5,-2) rectangle (9,4);
    \fill[figpaleorange!82] (9,-11) rectangle (15,-7);
    \fill[figpaleorange!82] (20,-17) rectangle (24,-11);
    \fill[figpaleorange!82] (24,-26) rectangle (30,-22);
    \outergrid{figpale!78}{0,5}{0,4,8}{0}{5}{0}{8}
    \outergrid{figpalegreen!85}{5,9,13}{-7,-2}{5}{13}{-7}{-2}
    \outergrid{figblue!10}{15,20}{-15,-11,-7}{15}{20}{-15}{-7}
    \outergrid{figpalegreen!85}{20,24,28}{-22,-17}{20}{28}{-22}{-17}
    \outergrid{figpale!78}{30,35}{-30,-26,-22}{30}{35}{-30}{-22}
    \draw[outline] (5,-2) -- (5,0);
    \draw[outline] (15,-7) -- (13,-7);
    \draw[outline] (20,-17) -- (20,-15);
    \draw[outline] (30,-22) -- (28,-22);
    \draw[marked] (5,4) -- (9,4) -- (9,-2);
    \node[elabel,above right=1pt] at (9,4) {$e_1$};
    \draw[marked] (15,-11) -- (9,-11) -- (9,-7);
    \node[elabel,below left=1pt] at (9,-11) {$e_2$};
    \draw[marked] (20,-11) -- (24,-11) -- (24,-17);
    \node[elabel,above right=1pt] at (24,-11) {$e_3$};
    \draw[marked] (30,-26) -- (24,-26) -- (24,-22);
    \node[elabel,below left=1pt] at (24,-26) {$e_4$};
    \foreach \p in {(5,4),(9,-2)} \node[endpoint] at \p {};
    \foreach \p in {(15,-11),(9,-7)} \node[endpoint] at \p {};
    \foreach \p in {(20,-11),(24,-17)} \node[endpoint] at \p {};
    \foreach \p in {(30,-26),(24,-22)} \node[endpoint] at \p {};
    \foreach \p in {(9,4),(9,-11),(24,-11),(24,-26)} \node[bend mark] at \p {};
  \end{scope}
  \node[below=2mm] at (36.5,0) {(b) Convex optimum\quad\textbf{4 bends}};
\end{scope}
\end{tikzpicture}%
}
\caption{All internal faces are rectangles in both drawings. The squares in (b) mark the bends on the four orange edges $e_1,\ldots,e_4$.}
\label{fig:outer-cost}
\end{figure}

Can we always obtain a convex drawing at no extra cost? Consider the plane graph of maximum degree four in \cref{fig:outer-cost}. The drawing in (a) is \emph{rectilinear} (bend-free) and all internal faces are rectangles. Each orange edge joins two vertices of degree four. At both endpoints the outer face has angle $90^\circ$, so the enclosing polygon has angle $270^\circ$. If the edge is straight, these reflex corners are consecutive. Thus every convex drawing with this embedding needs at least one bend on each orange edge. The four bends in (b) suffice. With $k$ pairs of indentations, the construction has $2k+1$ grids of six vertices each. The same argument forces a bend on each of the $2k$ orange edges, and repeating the steps in (b) attains this bound. Thus the gap is $2k$ for $n=12k+6$.

In \cref{fig:outer-spirals} we can obtain a convex drawing by breaking ties among the bend-minimum internally convex drawings. In \cref{fig:outer-cost} every such drawing has a nonconvex outer boundary. We therefore require convexity of the enclosing polygon even when it costs extra bends.

\begin{figure}[!htbp]
\centering
\resizebox{\linewidth}{!}{%
\begin{tikzpicture}[x=1mm,y=1mm,color=figink,line join=round,line cap=round,
  every node/.style={font=\small,inner sep=0pt},
  straight/.style={line width=.58pt},
  marked/.style={draw=figorange!85!red,line width=.95pt},
  bend mark/.style={rectangle,draw=figorange!85!black,fill=white,
    minimum size=2.65pt,line width=.68pt},
  edge name/.style={text=figorange!70!black,font=\small}]
\def\straightedges{%
    0/1,0/6,1/2,1/7,2/3,2/8,3/4,3/9,4/5,4/10,5/11,6/7,6/12,7/8,7/13,8/14,9/10,9/15,10/11,
    10/16,11/17,12/13,12/30,13/14,15/16,15/48,16/17,16/49,17/50,18/19,18/23,19/20,19/24,
    20/21,20/25,21/22,21/26,22/27,23/24,23/28,24/29,25/26,26/27,27/35,28/29,30/31,30/36,
    31/32,31/37,32/38,33/34,33/39,34/35,34/40,35/41,36/37,36/42,37/38,37/43,38/44,39/40,
    39/45,40/41,40/46,41/47,42/43,43/44,44/45,45/46,46/47,48/49,48/54,49/50,49/55,50/56,
    51/52,51/106,52/53,53/59,54/55,54/60,55/56,55/61,56/57,56/62,57/58,57/63,58/59,58/64,
    59/65,60/61,61/62,62/63,63/64,64/65,64/82,65/83,66/67,66/70,67/68,67/71,68/69,68/72,
    69/73,70/71,70/74,71/75,72/73,72/76,73/77,74/75,74/78,75/79,76/77,78/79,78/84,79/80,
    81/87,82/83,82/88,83/89,84/85,84/90,85/86,85/91,86/87,86/92,87/93,88/89,88/94,89/95,
    90/91,91/92,92/93,93/94,94/95,96/97,96/101,97/98,97/102,98/99,98/103,99/100,99/104,
    100/105,101/106,102/103,102/107,103/104,104/105,105/110,108/109,109/110,109/123,110/124,
    111/112,111/115,112/113,112/116,113/114,113/117,114/118,115/116,116/117,116/119,117/120,
    118/121,119/120,119/125,120/126,122/128,123/124,123/129,124/130,125/126,125/131,126/127,
    126/132,127/128,127/133,128/134,129/130,129/135,130/136,131/132,132/133,133/134,134/135,
    135/136}
\def\markededges{%
    8/9,13/31,14/15,14/32,24/25,25/33,26/34,32/33,38/39,50/51,51/57,52/107,52/58,63/81,71/72,
    75/76,76/80,79/85,80/81,80/86,81/82,87/88,101/102,103/108,104/109,106/107,107/108,
    108/122,117/118,120/121,121/122,121/127,122/123,128/129}
\def\drawgrid{%
  \foreach \va/\vb in \straightedges \draw[straight] (v\va)--(v\vb);
}
\def\drawvertices{%
  \foreach \k in {0,...,136} \fill[figink] (v\k) circle[radius=.46mm];
}
\begin{scope}[shift={(11.2375,66.9375)},x=1.1625mm,y=-1.6875mm]
  \foreach \px/\py [count=\k from 0] in {
    0/0,2.5/0,5/0,18/0,22/0,26/0,0/2,2.5/2,5/2,18/2,22/2,26/2,0/4,2.5/4,5/4,18/4,22/4,26/4,
    7/6,9/6,11/6,13/6,15/6,7/8,9/8,11/8,13/8,15/8,7/15,9/15,0/27,2.5/27,5/27,11/27,13/27,
    15/27,0/30.5,2.5/30.5,5/30.5,11/30.5,13/30.5,15/30.5,0/34,2.5/34,5/34,11/34,13/34,15/34,
    18/15.5,22/15.5,26/15.5,37/15.5,40/15.5,43/15.5,18/18.5,22/18.5,26/18.5,37/18.5,40/18.5,
    43/18.5,18/21.5,22/21.5,26/21.5,37/21.5,40/21.5,43/21.5,18/24.5,20/24.5,22/24.5,32/24.5,
    18/26,20/26,22/26,32/26,18/27.5,20/27.5,22/27.5,32/27.5,18/30,20/30,22/30,37/30,40/30,
    43/30,18/32,20/32,22/32,37/32,40/32,43/32,18/34,20/34,22/34,37/34,40/34,43/34,37/0,40/0,
    53/0,55.5/0,58/0,37/2.5,40/2.5,53/2.5,55.5/2.5,58/2.5,37/5,40/5,53/5,55.5/5,58/5,45/12.5,
    47/12.5,49/12.5,51/12.5,45/15,47/15,49/15,51/15,47/28,49/28,51/28,53/28,55.5/28,58/28,
    47/31,49/31,51/31,53/31,55.5/31,58/31,47/34,49/34,51/34,53/34,55.5/34,58/34} \coordinate (v\k) at (\px,\py);
  \fill[figpale!78]
    (0,0)--(26,0)--(26,15.5)--(18,15.5)--(18,4)--(5,4)--(5,27)--(11,27)--(11,8)--(9,8)--
    (9,15)--(7,15)--(7,6)--(15,6)--(15,34)--(0,34)--cycle;
  \fill[figpalegreen!83]
    (37,15.5)--(37,0)--(58,0)--(58,34)--(47,34)--(47,15)--(45,15)--(45,12.5)--(51,12.5)--
    (51,28)--(53,28)--(53,5)--(40,5)--(40,15.5)--cycle;
  \fill[figpaleorange!72]
    (37,21.5)--(43,21.5)--(43,34)--(18,34)--(18,24.5)--(32,24.5)--(32,27.5)--(22,27.5)--
    (22,30)--(37,30)--cycle;
  \fill[figink!7]
    (18,15.5)--(43,15.5)--(43,21.5)--(18,21.5)--cycle;
  \drawgrid
  \foreach \va/\vb in \markededges \draw[marked] (v\va)--(v\vb);
  \drawvertices
  \node[edge name] at (9.35,21) {$e$};
  \node[edge name] at (31.5,14.2) {$f$};
  \node[edge name] at (46.5,6.1) {$g$};
  \node[edge name] at (29.5,28.75) {$h$};
\end{scope}
\begin{scope}[shift={(96.2,76.5)},x=1.85mm,y=-1.82mm]
  \foreach \px/\py [count=\k from 0] in {
    8/30,9/30,10/30,11/30,11/29,11/28,8/31,9/31,10/31,12/30,12/29,12/28,8/32,9/32,10/32,
    13/30,13/29,13/28,0/40,1/40,1/39,1/38,1/37,0/41,1/41,2/39,2/38,2/37,0/42,1/42,8/33,8/34,
    8/35,5/37,4/37,3/37,7/33,7/34,7/35,5/36,4/36,3/36,6/33,6/34,6/35,5/35,4/35,3/35,14/30,
    14/29,14/28,15/18,26/18,27/18,27/30,27/29,27/28,27/27,27/20,27/19,28/30,28/29,28/28,
    28/27,28/20,28/19,39/21,39/22,40/22,41/22,38/21,38/22,40/23,41/23,37/21,37/22,40/24,
    41/24,36/21,36/22,36/25,32/26,29/20,29/19,35/21,34/21,33/21,32/21,30/20,30/19,35/20,
    34/20,33/20,32/20,31/20,31/19,15/15,15/14,15/13,15/12,15/11,15/16,16/14,16/13,16/12,
    16/11,15/17,25/14,24/10,17/10,16/10,21/0,21/1,21/2,22/2,20/0,20/1,20/2,22/3,19/1,19/2,
    22/4,23/6,17/9,16/9,18/1,18/2,18/5,18/6,17/8,16/8,17/1,17/2,17/5,17/6,17/7,16/7} \coordinate (v\k) at (\px,\py);
  \fill[figpale!78]
    (8,30)--(11,30)--(11,28)--(14,28)--(14,30)--(13,30)--(13,32)--(10,32)--(10,35)--(8,35)--
    (8,37)--(5,37)--(5,39)--(2,39)--(2,41)--(1,41)--(1,42)--(0,42)--(0,40)--(1,40)--(1,37)--
    (3,37)--(3,35)--(6,35)--(6,33)--(8,33)--cycle;
  \fill[figpalegreen!83]
    (15,18)--(15,11)--(16,11)--(16,7)--(17,7)--(17,1)--(20,1)--(20,0)--(21,0)--(21,2)--
    (22,2)--(22,4)--(23,4)--(23,6)--(24,6)--(24,10)--(25,10)--(25,14)--(26,14)--(26,18)--cycle;
  \fill[figpaleorange!72]
    (28,27)--(28,19)--(31,19)--(31,20)--(35,20)--(35,21)--(39,21)--(39,22)--(41,22)--(41,24)--
    (40,24)--(40,25)--(36,25)--(36,26)--(32,26)--(32,27)--cycle;
  \fill[figink!7]
    (14,30)--(14,18)--(27,18)--(27,19)--(28,19)--(28,30)--cycle;
  \drawgrid
  \foreach \px/\py [count=\k] in {
    12/31,9/34,13/32,10/35,2/41,5/39,4/38,8/37,7/36,14/18,15/27,26/14,26/20,32/27,38/23,
    37/24,40/25,34/22,36/26,33/25,29/26,30/21,16/16,24/13,17/12,25/17,25/10,24/6,20/3,19/4,
    23/4,22/5,23/9,18/8} \coordinate (b\k) at (\px,\py);
  \foreach \va/\vb [count=\k] in \markededges \draw[marked] (v\va)--(b\k)--(v\vb);
  \foreach \k in {1,...,34} \node[bend mark] at (b\k) {};
  \drawvertices
  \node[edge name] at (3.8,40.5) {$e$};
  \node[edge name] at (12.4,23) {$f$};
  \node[edge name] at (26.5,12) {$g$};
  \node[edge name] at (34,27.5) {$h$};
\end{scope}
\node[fig band,minimum width=90mm,minimum height=6mm] at (44.95,-5.7)
  {(a) Rectilinear drawing\quad\textbf{0 bends}};
\node[fig band,minimum width=76mm,minimum height=6mm] at (134.125,-5.7)
  {(b) Convex optimum\quad\textbf{34 bends}};
\end{tikzpicture}%
}
\caption{The same plane graph in both drawings. Shading matches corresponding groups of faces. Each of the 34 orange edges, including $e,f,g,h$, is straight in (a) and bends once in (b). Squares mark bends.}
\label{fig:spirals-with-bends}
\end{figure}
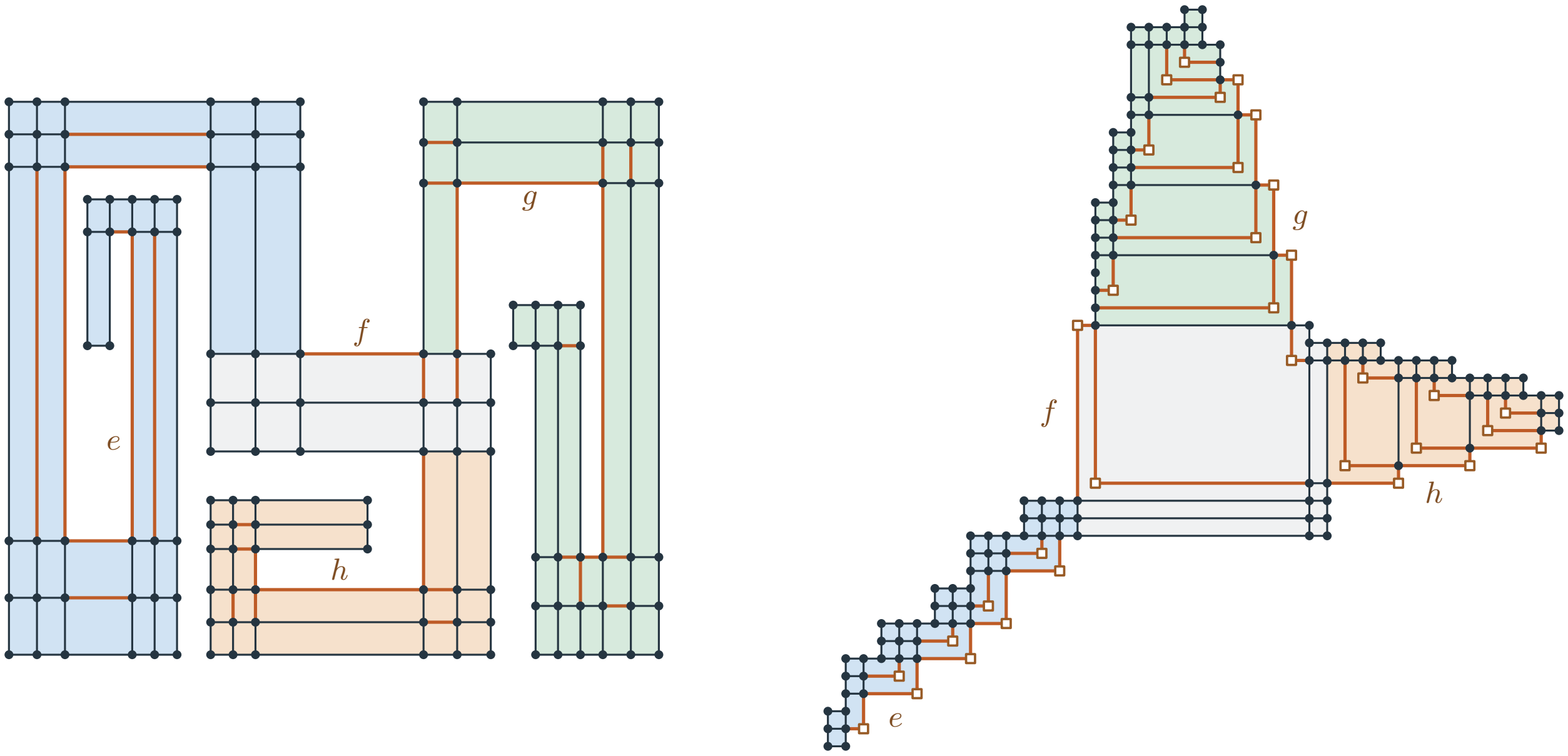

\Cref{fig:spirals-with-bends} combines the spirals of \cref{fig:outer-spirals} with the extra cost of convexity in \cref{fig:outer-cost}. The three colored strips of rectangular faces in (a) unfold into staircases in (b). For this embedding, the network of \cref{sec:3} gives a minimum of 34 bends, attained in (b). The extra bends can make the outline easier to follow. A horizontal line can meet the enclosed region in seven disjoint intervals in (a) and in at most one in (b).

\paragraph{Previous Results.}
For biconnected plane graphs of maximum degree three, Chang and Yen~\cite{ref5} characterize those admitting a bend-free internally convex drawing and give a linear-time algorithm to test their conditions and construct such a drawing. Their flow algorithm minimizes bends in $O(n^{3/2}\log^3 n)$ time~\cite[Theorem~3.7]{ref15}. For variable embeddings, Hasan and Rahman~\cite{ref6} outline a linear-time test and construction for bend-free internally convex drawings. Hasan, Mondal, and Rahman~\cite[Theorems~3.5 and~3.6]{hmr} prove that a subdivision of a triconnected cubic planar graph admits a rectilinear drawing if and only if it admits an internally convex one without bends. They also give a linear-time construction.

Deciding whether a graph admits a bend-free orthogonal drawing without face constraints is the \emph{rectilinear planarity} problem. It is NP-complete in general~\cite{ref4}. For series-parallel graphs, Didimo et al.~\cite{planeSPtest} give a linear-time test for a fixed embedding. With variable embeddings, they obtain a quadratic-time test for partial $2$-trees~\cite{ref9} and a linear-time test when no two parallel components in the same biconnected component share a terminal~\cite{independentSP,ref9}. For series-parallel graphs with $k$ vertices of degree four, Ortali~\cite{ortaliFPT} gives a $2^{O(k)}n$-time test.

In an \emph{orthogonal upward drawing} of a digraph, each edge is nondecreasing in $y$ from tail to head~\cite{fkup,ref11}. For the bend-free case, Didimo et al.~\cite{rectUpward} prove NP-completeness even for biconnected digraphs and give a linear-time test for a fixed upward planar embedding. In a convex drawing of an undirected graph, at most two edges can fail to be $y$-monotone. Indeed, when an edge reverses vertical direction, the intervening horizontal segment joins two consecutive reflex corners of one incident face. That face must be the outer face. The segment therefore forms the top or bottom side of the enclosing polygon (see the \hyperref[rem:outer-caps]{remark on the four caps} on page~\pageref{rem:outer-caps}). Both exceptions occur in a rectangle representing a $4$-cycle with two vertices in the relative interior of each vertical side. Conversely, directing each edge of \cref{fig:outer-spirals}(a) upwards or to the right gives an orthogonal upward drawing whose enclosing polygon is not orthogonally convex. For other orthogonal drawing conventions, see the work on vertex placement and representation~\cite{generalPosition,kandinsky}, bend restrictions~\cite{inflexibleEdges,unbentCollections}, and unit-length drawings with crossings~\cite{unitRectangular}.

Other algorithms impose different restrictions on face shape. He and He~\cite{hehe} construct bend-free drawings with star-shaped internal faces and a rectangular boundary with designated corners under their subcubic plane-graph hypotheses. Alam, Kobourov, and Mondal~\cite{ref17} bound the number of reflex corners per face in bend-free drawings. Bekos et al.~\cite[Theorem~5]{ref16} test for a bend-free turn-regular representation in $O(n^{3/2})$ time when every face of the biconnected plane graph has degree at most eight. Turn-regularity excludes pairs of reflex corners at a specified relative rotation. Orthogonal convexity allows arbitrarily many reflex corners on a face provided consecutive corners never form a reflex pair.

Convex face boundaries also occur in straight-line drawings~\cite{ref19,ref20,ref23} and rectangular grid drawings~\cite{ref21}. Inner-convex straight-line drawings allow a nonconvex prescribed boundary~\cite{ref22}. Chang and Yen~\cite{ref5} study floorplans with orthogonally convex modules and a prescribed outer shape. In that model modules represent the vertices of a contact graph. In our drawings the polygons are the faces of the given graph.

\paragraph{Contributions.} We minimize bends in the two embedding settings of Chang's Questions~8.1 and~8.2~\cite{ref15} for biconnected graphs, requiring the enclosing polygon to be orthogonally convex as well. For variable embeddings, we assume simplicity except in the series-parallel case. For a fixed embedding, we also minimize bends with internal convexity alone (\cref{th:internal-faces-fixed}). We leave open whether we can do so in polynomial time over all embeddings.

\umlong{Throughout the paper, $G$ is a biconnected planar graph with $n$ vertices and maximum degree at most four}. We exclude loops and require minimum degree at least two. We allow parallel edges unless stated otherwise. The first theorem fixes the embedding. The other two allow us to choose it. We write $\widetilde O$ to suppress factors polylogarithmic in the input size.

\begin{theorem}\label[theorem]{th:1}
\um{If} $G$ is an $n$-vertex biconnected plane graph with maximum degree at most four, \um{then} a bend-minimum convex orthogonal representation of $G$ can be computed, or its nonexistence reported, in deterministic time $n^{1+o(1)}$ or randomized expected time $\widetilde O(n)$.
\end{theorem}

The algorithm of \cref{th:1} solves one minimum-cost flow problem with near-linear solvers~\cite{vdbrand,dong}. The combinatorial algorithm of Cornelsen and Karrenbauer~\cite[Theorem~3]{ref3} gives a deterministic bound of $O(n^{3/2}\log n)$.

\begin{theorem}\label[theorem]{th:28}
\um{If} $G$ is an $n$-vertex biconnected series-parallel planar graph with maximum degree at most four, \um{then} a bend-minimum convex orthogonal representation of $G$ over all planar embeddings can be computed, or its nonexistence reported, in $O(n)$ time.
\end{theorem}

\begin{theorem}\label[theorem]{th:general-variable-embedding}
\um{If} $G$ is an $n$-vertex simple biconnected planar graph with maximum degree at most four, \um{then} a bend-minimum convex orthogonal representation of $G$ over all planar embeddings can be computed, or its nonexistence reported, in deterministic time $n^{5+o(1)}$.
\end{theorem}

Our algorithms rest on three ingredients. First, for a fixed embedding, we test convexity locally along each face: a one-bit memory, carried by the flow along the boundary of the face, records whether a reflex corner is allowed, even across a sequence of straight angles (\cref{le:9}). Since bends are corners as well, we reserve a constant number of positions for the bends of every edge (\cref{le:10}). Together with Tamassia's constraints on the angles at the vertices and on the rotations of the faces, this gives a minimum-cost flow network of linear size.

For variable embeddings, we use the SPQR-tree~\cite{ref13} to decompose the graph at pairs of vertices called poles. Di Battista, Liotta, and Vargiu introduced spirality to summarize the turning between poles~\cite{dlv93,ref7}. At a join, the total turning of a path does not tell us whether its last corner forms a forbidden pair with the next corner. For each boundary path we record its total turning, its first and last turns, if any, and whether it will lie on an internal face or the outer face. Together with the cyclic orders and angles at the poles, these data give $O(1)$ states per component (\cref{le:20,le:21}). For series-parallel graphs we combine the tables of minimum costs for these states directly.

At an R-node, choices for the children affect several faces of the same triconnected skeleton. Bl\"asius, Rutter, and Wagner~\cite{brw} also combine component cost functions by flow on a skeleton, for an edge-cost model with convex costs and a free first bend. Here every bend costs one, and a child's boundary must fit the cyclic order of turns in both incident faces. To bound the number of children whose states we fix in advance, we use the fact that the enclosing polygon has exactly four sides with inflex corners at both ends. For each drawing, rooting the SPQR-tree at an edge along one such side leaves at most three such sides on the outer path of any descendant (\cref{le:three-cap-root}). We fix the states of the children incident to at least one pole. Among the remaining children we need to fix only those that are not paths and contain one of these sides between two turns of their own boundary word. Each accounts for a distinct side, so there are at most three. A constant-size gadget for each remaining child lets the flow choose the angles and bends jointly.

For each table entry, there are $O(n^3)$ ways to choose the at most three additional children. Once they are chosen, only a constant number of children have their states fixed, each in $O(1)$ ways. Over all R-nodes there are $O(n)$ entries. Each of the resulting $O(n^4)$ flow problems has linear size. Solving them independently in deterministic time $n^{1+o(1)}$ each~\cite{vdbrand} gives the $n^{5+o(1)}$ bound of \cref{th:general-variable-embedding} (\cref{sec:5.oracle,sec:5.direct}).

\Cref{sec:2} gives the boundary and decomposition rules. \Cref{sec:3,sec:4,sec:5} prove \cref{th:1,th:28,th:general-variable-embedding}, respectively. \Cref{sec:conclusion} discusses internal convexity and the extension to connected graphs.

A Lean~4 formalization is available at \href{https://github.com/GiacomOrtali/convexorthogonal}{\small\texttt{github.com/GiacomOrtali/convexorthogonal}} (\href{https://github.com/GiacomOrtali/convexorthogonal/releases/tag/v1.0-arxiv}{\small\texttt{v1.0-arxiv}}, \href{https://github.com/GiacomOrtali/convexorthogonal/blob/v1.0-arxiv/LABELS.md}{theorem index}).

\section{Preliminaries}\label[section]{sec:2}

\begin{strategy}
At a vertex, the sector sizes determine the angle sum. Along a face, the order of the turns determines convexity. We encode these turns by a word. When we split the graph at two vertices, we also need the sectors where the boundary paths of the two pieces meet. These data will allow us to check whether the two pieces can be joined without constructing their drawings. The \hyperref[tab:notation-guide]{notation guide} on page~\pageref{tab:notation-guide} groups the main symbols by section.
\end{strategy}

\paragraph{Orthogonal Representations.} We assume familiarity with graph drawing and planarity; see, e.g., \cite{ref1}. We use the word-RAM model with $\Theta(\log n)$-bit words and quote the running times of the flow solvers in their respective computational models.

A \emph{dart} is an incidence between an edge and one of its endpoints. The \emph{rotation system} of a planar embedding is the cyclic order of the darts around every vertex. A \emph{block} consists of consecutive darts in this cyclic order. For a rotation system that admits a planar drawing, choosing the outer face fixes the planar embedding. Around a vertex $v$, a \emph{sector} is the angle between two consecutive darts of $v$; it lies in one of the faces incident to $v$. We measure sectors in multiples of $90^\circ$, so every sector has size $1$, $2$, $3$, or $4$.

\begin{definition}[{orthogonal representation and cost}]\label[definition]{de:2}
An \emph{orthogonal representation} of $G$ consists of a planar embedding of $G$, a size for every sector, and, for every edge traversed in a given direction, the sequence of its bends, each recorded as a left or right turn, such that some planar orthogonal drawing of $G$ has exactly these sectors and bends. Traversing an edge in the opposite direction reverses its sequence and exchanges left and right turns. The \emph{cost} of an orthogonal representation is its number of bends. The representation is \emph{internally convex} if every internal face is orthogonally convex. It is \emph{convex} if, in addition, the enclosing polygon is orthogonally convex.
\end{definition}

\paragraph{Boundary Words.} By the polygon characterization recalled in the introduction, the convexity of a face depends only on the cyclic order of its inflex and reflex corners. Boundary words record this order.

We keep the face on our right, traversing internal faces clockwise and the outer face counterclockwise. A sector of size $a$ has \emph{rotation} $2-a$. A sector of size $1$, $2$, or $3$ is \emph{inflex}, \emph{flat}, or \emph{reflex}, and has rotation $+1$, $0$, or $-1$, respectively. Since $G$ is biconnected, its sectors have size at most three. A bend is an inflex corner on one side of its edge and a reflex corner on the other side; its rotation is $+1$ on the first side and $-1$ on the second. At a point on the outer boundary, the angles of the enclosing polygon and the outer face sum to $360^\circ$, so their rotations have opposite signs.

\begin{definition}[{boundary words}]\label[definition]{de:3}
Let $P$ be a walk along the boundary of a face, traversed with the face on the right. The \emph{boundary word} of $P$ records each non-flat sector and bend in traversal order, with $T$ for rotation $+1$ and $F$ for rotation $-1$; if $P$ is a path, the sectors at its two endpoints are not included. The word is \emph{linear} if $P$ is a path and \emph{cyclic} if $P$ is the whole boundary of the face; in a cyclic word, the last letter is followed by the first. We denote by $\#T$ and $\#F$ the numbers of letters $T$ and $F$ of a word $W$; the \emph{rotation} of $W$ is $\rot(W)=\#T-\#F$. The word $W$ is \emph{noFF} if no two consecutive letters are $F$, and \emph{noTT} if no two consecutive letters are $T$. The \emph{summary} of a linear word $W$ consists of $\rot(W)$, its first letter $\operatorname{first}(W)$, and its last letter $\operatorname{last}(W)$; the two letters are absent exactly when $W$ is the empty word $\epsilon$. Finally, $\operatorname{rev}(W)$ is $W$ in reverse order, and $\overline W$ is obtained from $\operatorname{rev}(W)$ by exchanging $T$ and $F$.
\end{definition}

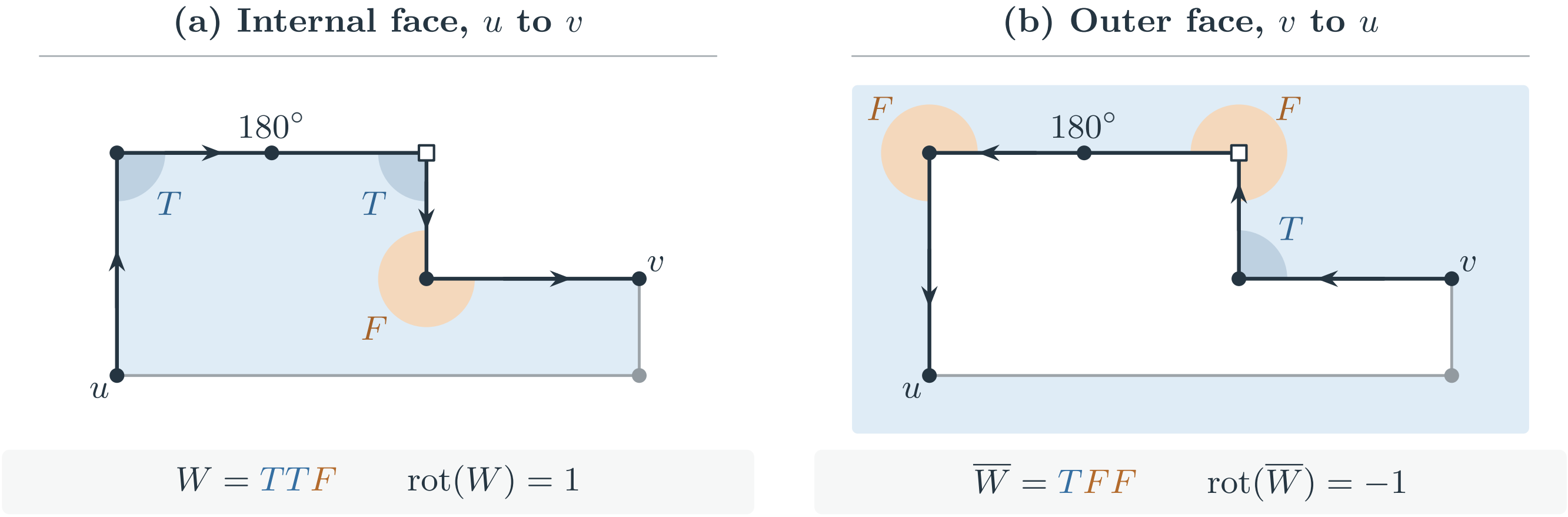
\begin{figure}[!htbp]
\centering
\resizebox{\linewidth}{!}{%
\begin{tikzpicture}[yscale=0.9,x=.90mm,y=1mm,color=figink,line join=round,line cap=round,
 every node/.style={inner sep=.8pt,font=\small},
 vert/.style={circle,fill=figink,minimum size=3.9pt,inner sep=0pt},
 tip/.style={-{Stealth[length=2mm,width=1.5mm]},line width=1.0pt},
 positive letter/.style={text=figblue!90!black}, negative letter/.style={text=figorange!92!black}]
\foreach \offset/\inside in {0/1,84/0}{
 \begin{scope}[shift={(\offset,0)}]
   \draw[fig rule] (-8,33) -- (62,33);
\def\outline{(0,0) -- (0,23) -- (32,23) -- (32,10) -- (54,10) -- (54,0) -- cycle}
 \ifnum\inside=1
   \node[font=\small\bfseries] at (27,36.4) {(a) Internal face, $u$ to $v$};
   \fill[figpale!54] \outline;
   \fill[figblue!32] (0,23) -- (5,23) arc(0:-90:5) -- cycle;
   \fill[figblue!32] (32,23) -- (27,23) arc(180:270:5) -- cycle;
   \fill[figpaleorange!94] (32,10) -- (32,15) arc(90:360:5) -- cycle;
 \else
   \node[font=\small\bfseries] at (27,36.4) {(b) Outer face, $v$ to $u$};
   \fill[figpale!54,rounded corners=1.5pt] (-8,-6) rectangle (62,30);
   \fill[white] \outline;
   \fill[figpaleorange!94] (0,23) -- (5,23) arc(0:270:5) -- cycle;
   \fill[figpaleorange!94] (32,23) -- (32,18) arc(-90:180:5) -- cycle;
   \fill[figblue!32] (32,10) -- (32,15) arc(90:0:5) -- cycle;
 \fi
 \draw[figink!45,line width=.75pt] (0,0) -- (54,0) -- (54,10);
 \draw[line width=1pt] (0,0) -- (0,23) -- (32,23) -- (32,10) -- (54,10);
 \foreach \p in {(0,0),(0,23),(16,23),(32,10),(54,10)} \node[vert] at \p {};
 \node[vert,fill=figink!50] at (54,0) {};
 \draw[fill=white,line width=.65pt] (31.22,22.22) rectangle (32.78,23.78);
 \node[below left=1pt] at (0,0) {$u$};
 \node[above right=1pt] at (54,10) {$v$};
 \node[above=3pt] at (16,23) {$180^\circ$};
 \ifnum\inside=1
   \draw[tip] (0,7) -- (0,13);
   \draw[tip] (5,23) -- (11,23);
   \draw[tip] (32,20) -- (32,15);
   \draw[tip] (40,10) -- (47,10);
   \node[positive letter] at (5.4,17.8) {$T$};
   \node[positive letter] at (26.6,17.8) {$T$};
   \node[negative letter] at (26.6,4.9) {$F$};
   \node[fig band,minimum width=70mm,minimum height=6mm] at (27,-11) {$W={\color{figblue}TT}{\color{figorange}F}\qquad \rot(W)=1$};
 \else
   \draw[tip] (0,13) -- (0,7);
   \draw[tip] (11,23) -- (5,23);
   \draw[tip] (32,15) -- (32,20);
   \draw[tip] (47,10) -- (40,10);
   \node[negative letter] at (-5.1,27.6) {$F$};
   \node[negative letter] at (37.1,27.6) {$F$};
   \node[positive letter] at (37.4,15.2) {$T$};
   \node[fig band,minimum width=70mm,minimum height=6mm] at (27,-11) {$\overline W={\color{figblue}T}{\color{figorange}FF}\qquad \rot(\overline W)=-1$};
 \fi
 \end{scope}
}
\end{tikzpicture}%
}
\caption{The shaded face stays on the right. The square marks a bend. The endpoints and the flat vertex contribute no letters.}
\label{fig:boundary-words}
\end{figure}

Let $W$ be the word of a path whose internal vertices have degree two. Reading the path from the other side gives $\overline W$, since we reverse the traversal and change the sign of each rotation. In \cref{fig:boundary-words}, the word $TTF$ from $u$ to $v$ becomes $TFF$ from $v$ to $u$.

\begin{example}
A rectangle has the cyclic word $TTTT$, of rotation $4$, in the inner face, and $FFFF$, of rotation $-4$, in the outer face. The empty word $\epsilon$ and $TF$ both have rotation zero. To see why their summaries differ, place each word between $T$ and $F$. The first choice gives $TF$, the second $TTFF$, which contains both a pair $TT$ and a pair $FF$.
\end{example}

\phantomsection\label{guide:word-counts}For letters $X,Y\in\{T,F\}$, we denote by $\#XY_{\rm lin}(W)$ and $\#XY_{\rm cyc}(W)$ the numbers of pairs of consecutive letters $XY$ in $W$, read as a linear and as a cyclic word, respectively; we omit the subscript when the kind of word is clear. In the cyclic count every letter has exactly one successor, which is the letter itself in a one-letter word; the empty word has no pairs. A \emph{cap} is a pair of consecutive letters $FF$; we write $\operatorname{cap}_{\rm lin}(W)=\#FF_{\rm lin}(W)$ and $\operatorname{cap}_{\rm cyc}(W)=\#FF_{\rm cyc}(W)$. For example, $W=FTF$ has rotation $-1$ and no linear cap, but one cyclic cap, formed by its last and first letters. An inflex corner of the enclosing polygon is a reflex corner of the outer face and is written $F$. Hence a cap of the outer face is a side of the enclosing polygon whose two endpoints are both inflex corners of the polygon, such as its topmost side. Finally, for a condition $\Phi$, $[\Phi]$ is $1$ if $\Phi$ holds and $0$ otherwise.

The word counts below also apply to paths along part of a face boundary. A \emph{subword} of a word is a contiguous piece of it. If $W=W_1\cdots W_k$, the words $W_1,\ldots,W_k$ are the \emph{factors} of this concatenation. Typically, $W$ is the word of a face or of a path, and its factors are the words of the boundary paths that it contains and the letters of the vertices where they meet.

\begin{figure}[tbp]
	\centering
	\resizebox{.95\linewidth}{!}{%
		\begingroup%
		\definecolor{wcink}{HTML}{253541}%
		\definecolor{wcF}{HTML}{B36B2D}%
		\definecolor{wcT}{HTML}{356FA2}%
		\definecolor{wcpale}{HTML}{F1F4F7}%
		\definecolor{wclight}{HTML}{BCC5CD}%
		\definecolor{wcwhite}{HTML}{FFFFFF}%
		\begin{tikzpicture}[yscale=0.915,x=1cm,y=1cm,line cap=round,line join=round,
			font=\fontsize{8}{9}\selectfont,
			every node/.style={inner sep=0pt,outer sep=0pt},
			>={Stealth[length=1.7mm,width=1.3mm]}]
			\path[use as bounding box] (0,-.115) rectangle (13,8.69);
			\begin{scope}[shift={(0,4.49)}]
				\fill[wcpale] (0.4,1.032) -- (2.8,1.032) -- (2.8,2.752) -- (2,2.752) -- (2,1.72) -- (1.2,1.72) -- (1.2,2.752) -- (0.4,2.752) -- cycle;
				\fill[wcpale] (3.8,1.032) -- (5.8,1.032) -- (5.8,1.892) -- (4.8,1.892) -- (4.8,2.752) -- (3.8,2.752) -- cycle;
				\draw[wcF,line width=1.3pt]
				(0.4,1.032) -- (2.8,1.032) (2.8,1.032) -- (2.8,2.752) (2.8,2.752) -- (2,2.752) (1.2,2.752) -- (0.4,2.752) (0.4,2.752) -- (0.4,1.032) (3.8,1.032) -- (5.8,1.032) (5.8,1.032) -- (5.8,1.892) (4.8,2.752) -- (3.8,2.752) (3.8,2.752) -- (3.8,1.032);
				\draw[wcF,line width=.92pt,->]
				(1.47,1.032) -- (1.73,1.032);
				\draw[wcF,line width=.92pt,->]
				(4.67,1.032) -- (4.93,1.032);
				\draw[wcink,line width=0.7pt]
				(2,2.752) -- (2,1.72) (1.2,1.72) -- (1.2,2.752) (5.8,1.892) -- (4.8,1.892) (4.8,1.892) -- (4.8,2.752);
				\draw[wcT,line width=1.3pt,dash pattern=on 2pt off 1.5pt]
				(2,1.72) -- (1.2,1.72);
				\foreach \x/\y in {0.4/1.032,2.8/1.032,2.8/2.752,2/2.752,1.2/2.752,0.4/2.752,3.8/1.032,5.8/1.032,5.8/1.892,4.8/2.752,3.8/2.752}
				\draw[draw=wcF,fill=wcF,line width=0.5pt] (\x,\y) circle[radius=0.027cm];
				\foreach \x/\y in {2/1.72,1.2/1.72,4.8/1.892}
				\draw[draw=wcT,fill=wcT,line width=0.5pt] (\x,\y) circle[radius=0.027cm];
				  \draw[fig rule] (.1,3.755) -- (6.25,3.755);
\foreach \x/\y/\lab in {3.175/3.999/{\textbf{(a) Cyclic words}}}
				\node[text=wcink,font=\fontsize{9}{10}\selectfont] at (\x,\y) {\lab};
				\foreach \x/\y/\lab in {0.24/0.86/{$F$},2.96/0.86/{$F$},2.96/2.924/{$F$},1.88/2.924/{$F$},1.32/2.924/{$F$},0.24/2.924/{$F$},3.64/0.86/{$F$},5.96/0.86/{$F$},5.96/2.064/{$F$},4.96/2.924/{$F$},3.64/2.924/{$F$}}
				\node[text=wcF] at (\x,\y) {\lab};
				\foreach \x/\y/\lab in {2.16/1.531/{$T$},1.04/1.531/{$T$},4.97/2.064/{$T$}}
				\node[text=wcT] at (\x,\y) {\lab};
				\foreach \x/\y/\lab in {1.6/3.466/{$\#TT=1,\quad\mathrm{cap}=5$},4.8/3.466/{$\#TT=0,\quad\mathrm{cap}=4$},1.6/0.482/{$1-5=-4$},4.8/0.482/{$0-4=-4$},3.175/0.112/{$\#TT_{\rm cyc}-\mathrm{cap}_{\rm cyc}=\rot(W)$}}
				\node[text=wcink] at (\x,\y) {\lab};
			\end{scope}
			\begin{scope}[shift={(6.65,4.49)}]
				\draw[wcink,line width=0.7pt]
				(0.51,0.989) -- (1.5,0.989) (1.5,0.989) -- (1.5,1.548) (1.5,1.548) -- (2.49,1.548) (2.49,1.548) -- (2.49,2.107) (2.49,2.107) -- (3.48,2.107) (3.48,2.107) -- (3.48,2.666) (3.48,2.666) -- (4.47,2.666) (4.47,2.666) -- (4.47,3.225);
				\draw[wcink,line width=.92pt,->]
				(0.875,0.989) -- (1.135,0.989);
				\foreach \x/\y in {1.5/0.989,2.49/1.548,3.48/2.107,4.47/2.666}
				\draw[draw=wcF,fill=wcF,line width=0.5pt] (\x,\y) circle[radius=0.027cm];
				\foreach \x/\y in {1.5/1.548,2.49/2.107,3.48/2.666}
				\draw[draw=wcT,fill=wcT,line width=0.5pt] (\x,\y) circle[radius=0.027cm];
				\foreach \x/\y in {0.51/0.989,4.47/3.225}
				\draw[draw=wcink,fill=wcwhite,line width=0.5pt] (\x,\y) circle[radius=0.045cm];
				  \draw[fig rule] (.1,3.755) -- (6.25,3.755);
\foreach \x/\y/\lab in {3.175/3.999/{\textbf{(b) Linear noFF words}}}
				\node[text=wcink,font=\fontsize{9}{10}\selectfont] at (\x,\y) {\lab};
				\foreach \x/\y/\lab in {1.67/0.817/{$F$},2.66/1.376/{$F$},3.65/1.935/{$F$},4.64/2.494/{$F$}}
				\node[text=wcF] at (\x,\y) {\lab};
				\foreach \x/\y/\lab in {1.33/1.72/{$T$},2.32/2.279/{$T$},3.31/2.838/{$T$}}
				\node[text=wcT] at (\x,\y) {\lab};
				\foreach \x/\y/\lab in {3.175/0.473/{$W=F(TF)^3,\quad \rot(W)=-1$},3.175/0.112/{$j=0:\ W=F;\qquad W=TF:\ \rot(W)=0$}}
				\node[text=wcink] at (\x,\y) {\lab};
			\end{scope}
			\begin{scope}[shift={(0,0)}]
				\draw[wcF,line width=1.4pt]
				(1.12,2.967) -- (1.64,2.967) (2.68,2.967) -- (3.2,2.967) (1.12,2.288) -- (1.64,2.288) (2.68,2.288) -- (3.2,2.288) (1.12,1.608) -- (1.64,1.608) (2.68,1.608) -- (3.2,1.608) (1.12,0.929) -- (1.64,0.929) (2.68,0.929) -- (3.2,0.929);
				\draw[wclight,line width=0.7pt]
				(1.64,2.967) -- (2.16,2.967) (2.16,2.967) -- (2.68,2.967) (1.64,2.288) -- (2.16,2.288) (2.16,2.288) -- (2.68,2.288) (3.2,2.288) -- (3.72,2.288) (0.6,1.608) -- (1.12,1.608) (1.64,1.608) -- (2.16,1.608) (2.16,1.608) -- (2.68,1.608) (0.6,0.929) -- (1.12,0.929) (1.64,0.929) -- (2.16,0.929) (2.16,0.929) -- (2.68,0.929) (3.2,0.929) -- (3.72,0.929);
				\foreach \x/\y in {1.12/2.967,1.64/2.967,2.68/2.967,3.2/2.967,1.12/2.288,1.64/2.288,2.68/2.288,3.2/2.288,1.12/1.608,1.64/1.608,2.68/1.608,3.2/1.608,1.12/0.929,1.64/0.929,2.68/0.929,3.2/0.929}
				\draw[draw=wcF,fill=wcwhite,line width=0.5pt] (\x,\y) circle[radius=0.15cm];
				\foreach \x/\y in {2.16/2.967,2.16/2.288,3.72/2.288,0.6/1.608,2.16/1.608,0.6/0.929,2.16/0.929,3.72/0.929}
				\draw[draw=wcT,fill=wcwhite,line width=0.5pt] (\x,\y) circle[radius=0.15cm];
				  \draw[fig rule] (.1,3.755) -- (6.25,3.755);
\foreach \x/\y/\lab in {3.175/3.999/{\textbf{(c) Linear noTT: endpoint cases}}}
				\node[text=wcink,font=\fontsize{9}{10}\selectfont] at (\x,\y) {\lab};
				\foreach \x/\y/\lab in {2.17/3.474/{$W$},4.75/3.474/{$\rot(W)$},5.75/3.474/{$\mathrm{cap}_{\rm lin}$},4.75/2.967/{$-3$},4.75/2.288/{$-2$},4.75/1.608/{$-2$},4.75/0.929/{$-1$},3.175/0.413/{$e=[\mathrm{first}=T]+[\mathrm{last}=T]$},3.175/0.069/{$\mathrm{cap}_{\rm lin}=e-1-\rot(W)$}}
				\node[text=wcink] at (\x,\y) {\lab};
				\foreach \x/\y/\lab in {1.12/2.967/{$F$},1.64/2.967/{$F$},2.68/2.967/{$F$},3.2/2.967/{$F$},5.75/2.967/{$2$},1.12/2.288/{$F$},1.64/2.288/{$F$},2.68/2.288/{$F$},3.2/2.288/{$F$},5.75/2.288/{$2$},1.12/1.608/{$F$},1.64/1.608/{$F$},2.68/1.608/{$F$},3.2/1.608/{$F$},5.75/1.608/{$2$},1.12/0.929/{$F$},1.64/0.929/{$F$},2.68/0.929/{$F$},3.2/0.929/{$F$},5.75/0.929/{$2$}}
				\node[text=wcF] at (\x,\y) {\lab};
				\foreach \x/\y/\lab in {2.16/2.967/{$T$},2.16/2.288/{$T$},3.72/2.288/{$T$},0.6/1.608/{$T$},2.16/1.608/{$T$},0.6/0.929/{$T$},2.16/0.929/{$T$},3.72/0.929/{$T$}}
				\node[text=wcT] at (\x,\y) {\lab};
			\end{scope}
			\begin{scope}[shift={(6.65,0)}]
				\draw[wcink,line width=0.7pt]
				(0.3,1.161) -- (2.46,1.161) (1.92,1.625) -- (1.92,2.554) (3.7,2.692) -- (4.28,2.692) (4.28,2.692) -- (4.28,2.193) (4.28,2.193) -- (5.44,2.193) (5.44,2.193) -- (5.44,1.694);
				\draw[wcink,line width=.92pt,->]
				(1.25,1.161) -- (1.51,1.161);
				\draw[wcink,line width=.92pt,->]
				(3.86,2.692) -- (4.12,2.692);
				\draw[wcF,line width=1.3pt]
				(2.46,1.161) -- (2.46,3.019) (2.46,3.019) -- (0.84,3.019) (0.84,3.019) -- (0.84,1.625) (0.84,1.625) -- (1.92,1.625);
				\foreach \x/\y in {2.46/1.161,2.46/3.019,0.84/3.019,0.84/1.625,1.92/1.625,4.28/2.193}
				\draw[draw=wcF,fill=wcF,line width=0.5pt] (\x,\y) circle[radius=0.027cm];
				\foreach \x/\y in {0.3/1.161,1.92/2.554,3.7/2.692,5.44/1.694}
				\draw[draw=wcink,fill=wcwhite,line width=0.5pt] (\x,\y) circle[radius=0.045cm];
				\foreach \x/\y in {4.28/2.692,5.44/2.193}
				\draw[draw=wcT,fill=wcT,line width=0.5pt] (\x,\y) circle[radius=0.027cm];
				  \draw[fig rule] (.1,3.755) -- (6.25,3.755);
\foreach \x/\y/\lab in {3.175/3.999/{\textbf{(d) Sharp rotation bounds}}}
				\node[text=wcink,font=\fontsize{9}{10}\selectfont] at (\x,\y) {\lab};
				\foreach \x/\y/\lab in {2.63/0.98/{$F$},2.63/3.191/{$F$},0.67/3.191/{$F$},0.67/1.453/{$F$},2.09/1.453/{$F$},4.11/2.021/{$F$}}
				\node[text=wcF] at (\x,\y) {\lab};
				\foreach \x/\y/\lab in {4.45/2.864/{$T$},5.61/2.365/{$T$}}
				\node[text=wcT] at (\x,\y) {\lab};
				\foreach \x/\y/\lab in {1.5/3.466/{$\mathrm{cap}_{\rm lin}=4$},4.85/3.466/{$\mathrm{cap}_{\rm lin}=0$},1.5/0.671/{$\rot(FFFFF)=-5$},4.85/0.671/{$\rot(TFT)=1$},3.175/0.155/{$W=\epsilon:\quad \mathrm{cap}_{\rm lin}=0,\quad \rot(W)=0$}}
				\node[text=wcink] at (\x,\y) {\lab};
			\end{scope}
		\end{tikzpicture}%
		\endgroup%
	}
	\caption{Word counts in \cref{le:4}(a)--(d). Arrows give the traversal direction. Orange segments mark caps ($FF$) and blue dashed segments mark pairs $TT$.}
	\label{fig:word-counts}
\end{figure}
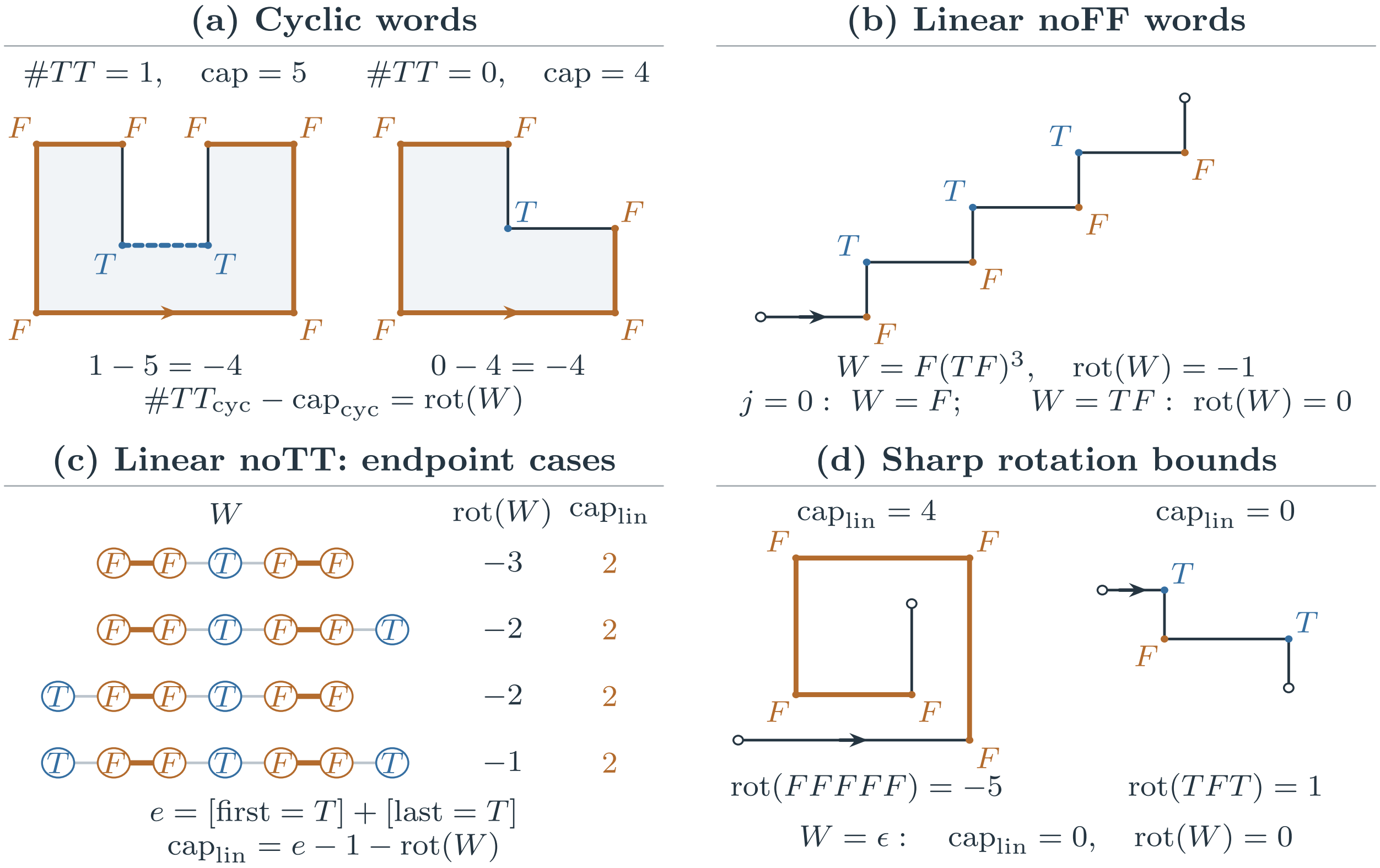

\begin{lemma}\label[lemma]{le:4}
\leavevmode
\begin{enumerate}
\renewcommand{\theenumi}{(\alph{enumi})}
\renewcommand{\labelenumi}{\theenumi}
\item \um{If} $W$ is cyclic, \um{then} $\#TT_{\rm cyc}(W)-\operatorname{cap}_{\rm cyc}(W)=\rot(W)$. In particular, a cyclic noTT word $W$ has exactly $-\rot(W)$ caps, hence four if $\rot(W)=-4$ (\cref{fig:word-counts}(a)).
\item \um{If} $W$ is linear and noFF, \um{then} $\rot(W)\geq-1$, with equality exactly when $W=F(TF)^j$ for some $j\geq0$ (\cref{fig:word-counts}(b)).
\item \um{If} $W$ is linear, nonempty, and noTT, \um{then} $\operatorname{cap}_{\rm lin}(W)=[\operatorname{first}(W)=T]+[\operatorname{last}(W)=T]-1-\rot(W)$ (\cref{fig:word-counts}(c)).
\item \um{If} $W$ is linear and noTT with at most four caps, \um{then} $\rot(W)\in[-5,1]$ (\cref{fig:word-counts}(d)).
\end{enumerate}
\end{lemma}
\begin{proof}
(a) We count every letter together with its successor: $\#T=\#TT+\#TF$ and $\#F=\#FF+\#FT$. In a cyclic word $\#TF=\#FT$, so subtracting gives the identity; this includes words with a single kind of letter, and both sides are zero for the empty word. A noTT word has $\#TT=0$, hence $-\rot(W)$ caps. In \cref{fig:word-counts}(a), the two cyclic examples have $(\#TT,\operatorname{cap},r)=(1,5,-4)$ and $(0,4,-4)$, respectively.

(b)--(d) For a nonempty linear word $W$, let $e=[\operatorname{first}(W)=T]+[\operatorname{last}(W)=T]$. Reading $W$ cyclically adds the pair formed by its last and first letters. Its contribution to $\#TT-\#FF$ is $1$ if both end letters are $T$, $-1$ if both are $F$, and $0$ otherwise. Thus the contribution is $e-1$, even for a one-letter word. By (a),
\[
\rot(W)=\#TT_{\rm lin}(W)-\operatorname{cap}_{\rm lin}(W)+e-1.
\]
If $W$ is noFF, then $\rot(W)\geq-1$, with equality exactly when $e=0$ and there is no pair $TT$. These are precisely the alternating words $F(TF)^j$ with $j\geq0$, giving (b). If $W$ is noTT, the identity gives (c). Since $0\leq e\leq2$, at most four caps then give $-5\leq \rot(W)\leq1$, as in (d). The empty word satisfies (b) and (d) since its rotation is zero.
\end{proof}

\begin{strategy}
To vary the embedding, we split $G$ into pieces that meet the rest of the graph at just two vertices. The SPQR-tree describes all these pieces at once, and in the following sections each piece is summarized by what the rest of $G$ can see of it: the angles at its two end vertices and the words of the two paths along its boundary.
\end{strategy}

\paragraph{SPQR-Trees and Expansions.} To handle all planar embeddings of $G$ we use its SPQR-tree $\mathcal T$~\cite{ref13}, in the canonical form with one Q-node for each edge of $G$; we call the edges of $G$ \emph{real}. A Q-node represents a single real edge. For a graph consisting of two parallel edges, the tree consists of two adjacent Q-nodes. Every other node $\mu$ of $\mathcal T$ has a \emph{skeleton}: a cycle if $\mu$ is an S-node, a bundle of at least three parallel edges between two vertices if $\mu$ is a P-node, and a simple triconnected graph if $\mu$ is an R-node. The edges of the skeleton of $\mu$ correspond to the edges of $\mathcal T$ incident to $\mu$. For each neighbor $\nu$ of $\mu$, the skeleton edge corresponding to $\mu\nu$ stands for the part of $G$ on the side of $\nu$.

\begin{definition}[{expansions and poles}]\label[definition]{de:5}
Let $\mu\nu$ be an edge of $\mathcal T$, oriented from $\mu$ to $\nu$. The \emph{expansion}\footnote{When $\mathcal T$ is rooted so that $\nu$ is the
parent of $\mu$, $H$ is the \emph{pertinent graph} of $\mu$,
under the convention that the reference edge is excluded.
We use the term expansion to describe both sides of
every tree edge independently of the choice of a root.} $H$ of $\mu\nu$ is the subgraph of $G$ formed by the real edges whose Q-nodes lie in the component of $\mathcal T-\mu\nu$ that contains $\mu$. Its \emph{poles} $u,v$ are the endpoints of the real edge of $\mu$ if $\mu$ is a Q-node, and the endpoints of the skeleton edge of $\mu$ corresponding to $\mu\nu$ otherwise. The \emph{reference edge} of $H$ is a new edge $e_0=uv$, which stands for the rest of $G$. An embedding of $H$ is \emph{regular} if it extends to an embedding of $H+e_0$ in which $e_0$ is incident to the outer face.
\end{definition}

\begin{figure}[tbp]
\centering
\resizebox{.88\linewidth}{!}{%
\begingroup%
\definecolor{flink}{HTML}{253541}%
\definecolor{flblue}{HTML}{356FA2}%
\definecolor{florange}{HTML}{B36B2D}%
\definecolor{flmuted}{HTML}{637381}%
\definecolor{flpaleblue}{HTML}{C4DBEF}%
\definecolor{flpaleorange}{HTML}{F3D6B8}%
\begin{tikzpicture}[yscale=0.93,x=1cm,y=1cm,line cap=round,line join=round,
  >={Stealth[length=1.9mm,width=1.4mm]},
  hb/.style={flblue,line width=1.1pt},
  ho/.style={florange,line width=1.1pt},
  vert/.style={circle,fill=flink,inner sep=0pt,minimum size=4pt},
  tn/.style={circle,draw=flink,fill=white,line width=.6pt,inner sep=0pt,minimum size=4.6mm,font=\fontsize{7.3}{8}\selectfont},
  tq/.style={circle,draw=flink,fill=white,line width=.5pt,inner sep=0pt,minimum size=3.5mm,font=\fontsize{7.3}{8}\selectfont},
  te/.style={flink,line width=.6pt},
  stub/.style={flmuted,line width=.6pt,dash pattern=on 2pt off 1.3pt},
  lab/.style={text=flink,font=\fontsize{8}{9}\selectfont,inner sep=0pt}]
\begin{scope}
\fill[flpaleblue!75,rounded corners=6pt] (0.55,-1.75) rectangle (2.85,4.25);
\fill[flpaleorange!75,rounded corners=6pt] (3.15,-1.75) rectangle (6.65,4.25);
\node[tn] (mu) at (2.2,1.6) {R};
\node[tn] (nu) at (3.8,1.6) {P};
\foreach \a [count=\i] in {100,122,144,166,188,210,232,254}
    \node[tq] (q\i) at ([shift={(\a:1.35)}]2.2,1.6) {Q};
\foreach \i in {1,...,8} \draw[te] (mu)--(q\i);
\node[tn] (s1) at (5.0,2.9) {S};
\node[tq] (r1) at (5.9,3.75) {Q};
\node[tq] (r2) at (6.2,2.9) {Q};
\node[tq] (r3) at (5.9,2.05) {Q};
\node[tn] (s2) at (5.0,0.6) {S};
\node[tq] (r4) at (4.3,-0.3) {Q};
\node[tn] (p2) at (5.2,-0.45) {P};
\node[tq] (r5) at (6.1,0.25) {Q};
\node[tn] (s3) at (4.75,-1.3) {S};
\node[tn] (s4) at (5.65,-1.3) {S};
\draw[te] (nu)--(s1) (s1)--(r1) (s1)--(r2) (s1)--(r3);
\draw[te] (nu)--(s2) (s2)--(r4) (s2)--(p2) (s2)--(r5) (p2)--(s3) (p2)--(s4);
\draw[stub] (s3)--++(-0.3,-0.35) (s3)--++(0,-0.42) (s3)--++(0.3,-0.35) (s4)--++(-0.15,-0.4) (s4)--++(0.3,-0.35);
\draw[flmuted,line width=.7pt,dash pattern=on 2pt off 1.3pt] (mu)--(nu);
\draw[->,flblue,line width=.9pt] (2.65,2.1)--(3.35,2.1);
\draw[->,florange,line width=.9pt] (3.35,1.1)--(2.65,1.1);
\node[lab,text=flblue!85!figink] at (3,2.4) {$\mu\nu$};
\node[lab,text=florange!80!figink] at (3,0.8) {$\nu\mu$};
\node[lab,anchor=south] at (2.42,1.86) {$\mu$};
\node[lab,anchor=south] at (3.67,1.88) {$\nu$};
\node[fig heading] at (3.6,-2.16) {(a) Oriented tree edge};
\end{scope}
\begin{scope}[xshift=7.53cm,yshift=-.24cm,x=.68cm,y=.68cm]
\fill[flpaleblue!75,rounded corners=3pt] (4,0) -- (3.5,-0.5) -- (0.4,-0.5) -- (0.4,4.5) -- (3.5,4.5) -- (4,4) -- (4.5,3.5) -- (4.5,0.5) -- cycle;
\fill[flpaleorange!75,rounded corners=3pt] (3.5,5.5) -- (9.55,5.5) -- (9.55,-1.5) -- (3.5,-1.5) -- (3.5,-0.5) -- (4,0) -- (4.5,0.5) -- (4.5,3.5) -- (4,4) -- (3.5,4.5) -- cycle;
\coordinate (u) at (4,4); \coordinate (v) at (4,0);
\coordinate (a) at (1,3); \coordinate (b) at (1,1);
\coordinate (c) at (4,3); \coordinate (d) at (4,1);
\coordinate (e) at (6,4); \coordinate (f) at (6,0);
\coordinate (g) at (7,5); \coordinate (h) at (7,-1);
\coordinate (i) at (9,5); \coordinate (k) at (9,-1); \coordinate (j) at (7,2);
\draw[hb] (u)--(1,4)--(a) (a)--(c) (c)--(u) (a)--(b) (b)--(d) (c)--(d) (d)--(v) (b)--(1,0)--(v);
\draw[ho] (u)--(e) (e)--(f) (f)--(v);
\draw[ho] (u)--(4,5)--(g) (g)--(i) (i)--(k) (k)--(h) (g)--(j) (j)--(h) (v)--(4,-1)--(h);
\foreach \p in {u,v,a,b,c,d,e,f,g,h,i,j,k} \node[vert] at (\p) {};
\node[lab,anchor=south west] at (4.12,4.12) {$u$};
\node[lab,anchor=north west] at (4.12,-0.12) {$v$};
\node[lab,text=flblue!85!figink] at (2.5,2) {$H$};
\node[lab,text=florange!80!figink] at (8,2) {$H'$};
\node[fig heading] at (5,-2.824) {(b) Expansions $H$ and $H^\prime$};
\end{scope}
\end{tikzpicture}%
\endgroup%
}
\caption{(a) The two orientations of the edge $\mu\nu$ between an R-node and a P-node of $\mathcal T$. (b) The corresponding expansions $H$ (blue) and $H^\prime$ (orange), with common poles $u,v$.}
\label{fig:expansions}
\end{figure}
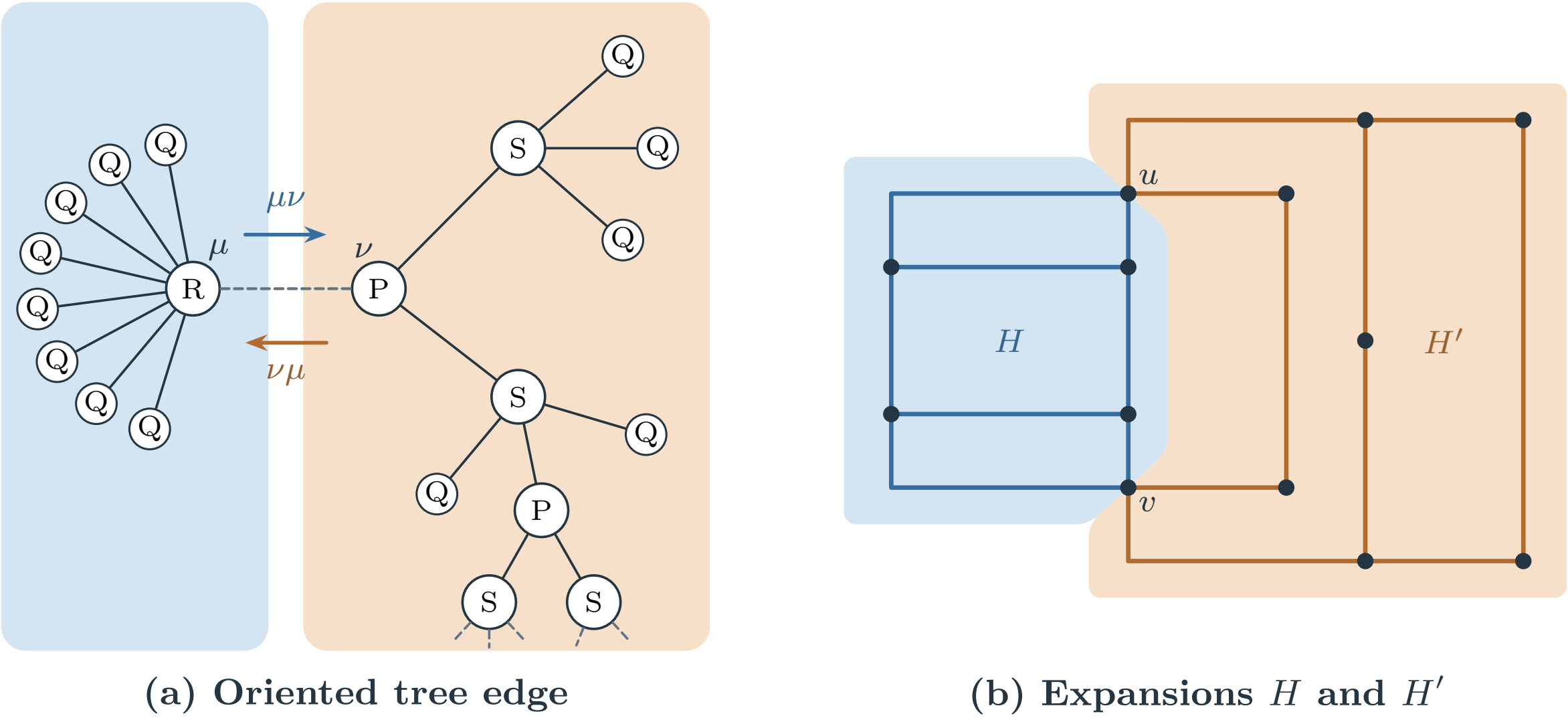

Every edge of $\mathcal T$ thus defines two expansions, one for each orientation, whose only common vertices are their poles; see \cref{fig:expansions}.

\smallskip 
If $\mu$ is not a Q-node, the expansion $H$ of $\mu\nu$ is the union of the expansions of the edges $\mu'\mu$, oriented from $\mu'$ to $\mu$, for the neighbors $\mu'\neq\nu$ of $\mu$; we call these expansions the \emph{children} of $\mu$ with respect to $\nu$. Every child of a P-node, and the rest of $G$, has at least one dart at each pole, and $G$ has maximum degree four; hence a P-node skeleton has three or four edges, and a P-node has two or three children. We call it a \emph{P2-node} or a \emph{P3-node}, respectively. The \emph{internal degree} of a pole is its number of darts in $H$.

\phantomsection\label{guide:paths}Fix a regular embedding of $H$ and insert $e_0$ in its outer face. The graph $H+e_0$ has no cut vertex, since any such vertex would also separate $G$. Each of the two faces incident to $e_0$ therefore has a simple boundary. Deleting $e_0$ from each boundary leaves a path between the poles. On the counterclockwise outer walk of $H$, we denote the path from $u$ to $v$ by $R_H$ and the path from $v$ to $u$ by $L_H$. A bridge of $H$ occurs on both paths, in opposite directions. We write $L,R$ when $H$ is clear and use the same symbols for their boundary words, which omit the sectors at the poles.

The outer walk visits each pole $x$ once. We denote the size of the sector at this visit by $\alpha_x$, or by $\alpha_H(x)$ when $H$ must be specified. When the rest of $G$ lies in the outer face of $H$, its darts at $x$ divide this sector into sectors of $G$ whose sizes sum to $\alpha_x$. If $x$ has internal degree one, then $\alpha_x=4$, and the edge of $H$ at $x$ is a bridge of $H$; hence expansions need not be biconnected. If $x$ has internal degree two, the sector of $H$ between its two darts and $\alpha_x$ sum to four.

Finally, let $\mu$ be an S-node. Every neighbor $\mu'$ of $\mu$ in $\mathcal T$ corresponds to an edge of the skeleton cycle of $\mu$, and the tree edge $\mu'\mu$, oriented from $\mu'$ to $\mu$, defines an expansion. An \emph{S-interval} of $\mu$ is the union of the expansions of the tree edges $\mu'\mu$ whose skeleton edges are consecutive along the cycle; it is \emph{proper} if it does not use all edges of the cycle. A proper S-interval has two poles, the ends of its path in the skeleton, and all notions above apply to it.

To combine the children two at a time, we refine each S-node whose skeleton is a cycle of $k>3$ edges. We triangulate the cycle from one vertex and replace the S-node by a path of $k-2$ S-nodes, one for each triangle. The refinement takes $O(k)$ time per such node. The new tree has $O(n)$ nodes, and the expansions of the new edges are proper S-intervals. The tree is no longer canonical. Every S-node now has exactly three neighbors. From now on, $\mathcal T$ denotes this refined tree.

\begin{strategy}
In \cref{sec:3,sec:5}, we use minimum-cost flows to choose angles and bends subject to the constraints at vertices and along face boundaries.
\end{strategy}

\begin{figure}[!htbp]
\centering
\setlength{\abovecaptionskip}{5pt}
\begingroup
\resizebox{\linewidth}{!}{%
\begin{tikzpicture}[yscale=0.96,x=1mm,y=1mm,color=figink,line cap=round,line join=round,
  every node/.style={inner sep=0pt,outer sep=0pt,font=\small},
  vertex/.style={circle,draw=figink,fill=white,minimum size=5.6mm,
    line width=.75pt,font=\normalsize},
  arc/.style={-{Stealth[length=2.15mm,width=1.6mm]},line width=.75pt,
    shorten >=.28mm,shorten <=.1mm},
  full/.style={arc,line width=1.35pt},
  data/.style={font=\footnotesize,text=figink!80}]
\foreach \panelshift/\paneltitle/\sideflow/\crossflow/\outflow/\total in
  {0/{(a) Infeasible pseudoflow}/0/1/1/3,90/{(b) Feasible flow}/1/0/2/7}{
  \begin{scope}[shift={(\panelshift,0)}]
    \node[font=\normalsize\bfseries] at (0,24) {\paneltitle};
    \node[data] at (0,19.55) {flow/capacity, cost};
    \draw[figink!40,line width=.4pt] (-41,16.65) -- (41,16.65);
    \node[vertex] (s) at (-29.9,0) {$s$};
    \node[vertex] (u) at (0,10.6) {$u$};
    \node[vertex] (v) at (0,-10.6) {$v$};
    \node[vertex] (t) at (29.9,0) {$t$};
    \node[data] at (-32,-6.5) {$\nodesupply(s)=2$};
    \node[data] at (32,-6.5) {$\nodesupply(t)=-2$};
    \draw[arc] (s) -- (u);
    \draw[full] (v) -- (t);
    \ifnum\crossflow=1
      \draw[full] (u) -- (v);
      \draw[arc] (s) -- (v);
      \draw[arc] (u) -- (t);
    \else
      \draw[arc] (u) -- (v);
      \draw[full,figblue] (s) -- (v);
      \draw[full,figblue] (u) -- (t);
    \fi
    \node at (-17,10) {$1/2,\,1$};
    \node at (-17,-10) {$\sideflow/1,\,2$};
    \node at (17,10) {$\sideflow/1,\,3$};
    \node at (17,-10) {$1/1,\,1$};
    \node[anchor=west] at (2.4,0) {$\crossflow/1,\,1$};
    \fill[figink!4,rounded corners=1.1mm] (-41.8,-15.9) rectangle (41.8,-22.3);
    \node at (0,-19.1) {$\operatorname{div}_{\varphi}(s)=\outflow\qquad \cost=\total$};
  \end{scope}
}
\end{tikzpicture}%
}
\endgroup
\caption{Two integral pseudoflows on the same network. The balances at $u$ and $v$ are zero. Thick arcs are saturated. The two blue arcs carry flow only in (b).}
\label{fig:flow-balances}
\end{figure}
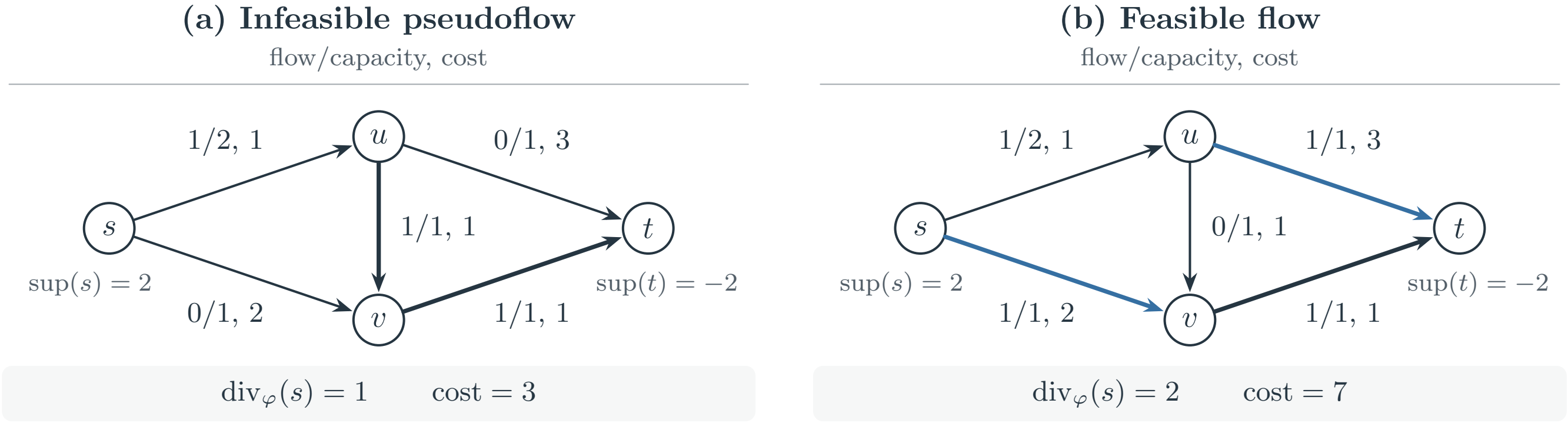

\paragraph{Flows.}\label{par:flow-notation}
A \emph{flow network} is a directed graph with a nonnegative
capacity $u_e$ and a cost $c_e$ on every arc $e$, and a supply
$\nodesupply(x)$ at every node $x$, with $\sum_x \nodesupply(x)=0$.
We also call $\nodesupply(x)$ the \emph{balance} of $x$. A negative balance is a demand of $-\nodesupply(x)$.
A \emph{pseudoflow} $\varphi$ assigns an amount
$0\leq\varphi(e)\leq u_e$ to each arc $e$. An arc is \emph{saturated} if $\varphi(e)=u_e$. For each node $x$, let $\operatorname{out}_\varphi(x)$ and $\operatorname{in}_\varphi(x)$ denote the total amounts on the arcs leaving and entering $x$, respectively. The \emph{divergence} of $\varphi$ at $x$ is
\[
\operatorname{div}_\varphi(x)
=\underbrace{\operatorname{out}_\varphi(x)}_{\text{outgoing flow}}-\underbrace{\operatorname{in}_\varphi(x)}_{\text{incoming flow}}.
\]
The pseudoflow $\varphi$ is a \emph{feasible flow} if
$\operatorname{div}_\varphi(x)=\nodesupply(x)$ at every node, and it is
\emph{integral} if every arc amount is an integer.
The \emph{minimum-cost flow problem} asks for a feasible flow
minimizing $\sum_e c_e\varphi(e)$, or a report that none exists.
In \cref{fig:flow-balances}, the supply at $s$ is two. The pseudoflow in (a) sends only one unit to $t$, whereas the flow in (b) sends both units.
Throughout the paper, we leave the input graph $G$ implicit in the notation for networks.

\begin{table}[p]
\centering
\resizebox{\linewidth}{!}{%
\begin{minipage}{500pt}
\pdfbookmark[2]{Notation Guide}{guide.notation}%
\phantomsection\label{tab:notation-guide}%
{\large\bfseries Notation Guide}\hfill{\small\itshape The symbols link to the corresponding definitions and results.}\par
\vspace{1pt}
\small
\renewcommand{\arraystretch}{1.08}%
\newcommand{\notationgroup}[1]{%
  \par\noindent{\normalsize\bfseries\strut #1}\par
  \vspace{2pt}\hrule\vspace{2pt}\noindent\ignorespaces}%
\newcommand{\notationentry}[3]{\hyperref[#1]{$#2$} & #3\\}%
\noindent
\begin{minipage}[t]{.482\linewidth}
\raggedright
\notationgroup{Global notation}
\begin{tabular}{@{}l@{\hspace{8pt}}l@{}}
\notationentry{sec:1}{G,\ n}{Input graph and number of vertices}
\notationentry{de:2}{\mathcal R,\ \cost(\mathcal R)}{Representation and bend count}
\notationentry{de:3}{a,\ 2-a}{Sector size in $90^\circ$ units and rotation}
\notationentry{de:3}{W,\ \epsilon}{Boundary word and empty word}
\notationentry{de:3}{T,\ F}{Turns of rotation $+1$ and $-1$}
\notationentry{de:3}{\rot(W)}{Rotation of $W$, equal to $\#T-\#F$}
\notationentry{de:3}{\operatorname{first}(W),\ \operatorname{last}(W)}{First and last letters of $W$}
\notationentry{de:3}{\mathrm{noFF},\ \mathrm{noTT}}{No adjacent $F$'s or no adjacent $T$'s}
\notationentry{de:3}{\operatorname{rev}(W),\ \overline W}{Reversal, swapping $T,F$ only in $\overline W$}
\notationentry{guide:word-counts}{\#XY,\ \operatorname{cap}(W)}{Counts of $XY$ pairs and caps ($FF$)}
\notationentry{guide:word-counts}{\mathrm{lin},\ \mathrm{cyc},\ [\Phi]}{Linear and cyclic counts, indicator of $\Phi$}
\notationentry{de:5}{\mathcal T,\ \mu\nu}{SPQR-tree and directed edge $\mu\to\nu$}
\notationentry{de:5}{H,\ u,v,\ e_0}{Expansion, poles and reference edge}
\notationentry{guide:paths}{L_H,\ R_H}{Paths $v\to u$ and $u\to v$, or their words}
\notationentry{guide:paths}{\alpha_x,\ \alpha_H(x)}{Outer sector size at pole $x$ of $H$}
\notationentry{par:flow-notation}{u_e,\ c_e,\ \varphi(e)}{Capacity, cost and flow on arc $e$}
\notationentry{par:flow-notation}{\nodesupply(x),\ \operatorname{div}_\varphi(x)}{Supply and net outflow at $x$}
\end{tabular}\par
\smallskip
\notationgroup{\Cref{sec:3}\quad Plane graphs}
\begin{tabular}{@{}l@{\hspace{8pt}}l@{}}
\notationentry{sec:3.1}{\rho_i}{Rotation at corner $i$ in boundary order}
\notationentry{sec:3.2}{p_i}{Memory flow between corners $i$ and $i+1$}
\notationentry{sec:3.2}{z_i}{Radial flow at corner $i$}
\notationentry{de:11}{G^*,\ N}{Subdivided graph and convexity-network}
\notationentry{de:11}{\angnode_v,\ x_i}{Angular node of $v$ and corner node $i$}
\notationentry{de:11}{\collector_f,\ \collector_{\mathrm{out}}}{Internal and outer face collectors}
\notationentry{sec:3.4}{B,\ \Gamma}{Artificial arc capacity and original cost bound}
\end{tabular}\par
\end{minipage}\hfill
\begin{minipage}[t]{.482\linewidth}
\raggedright
\notationgroup{\Cref{sec:4}\quad Series-parallel graphs}
\begin{tabular}{@{}l@{\hspace{8pt}}l@{}}
\notationentry{de:19}{I,\ O}{Path types for internal and outer faces}
\notationentry{de:19}{II,\ IO,\ OI}{Types of $L$ and $R$, in this order}
\notationentry{de:state}{\mathcal H,\ q}{Regular partial representation and state of $H$}
\notationentry{de:state}{\exactcost_H(q)}{Minimum cost of realizing $q$ exactly}
\notationentry{le:23}{n_0}{Number of internal vertices of a chain}
\notationentry{guide:series}{\theta,\ \tau(\theta)}{Sector size at a join and its word ($T,\epsilon,F$)}
\notationentry{guide:series}{\mathcal A\cdot\mathcal B}{Series composition}
\notationentry{sec:4.3}{\mathcal A\parallel\mathcal B}{Parallel composition of two children}
\notationentry{sec:4.3}{\mathcal X\parallel\mathcal Y\parallel\mathcal Z}{Parallel composition of three children}
\notationentry{sec:4.3}{W_{12},\ W_{23}}{Words of faces between consecutive children}
\notationentry{sec:4.5}{W_{\rm in},\ W_{\rm out}}{Internal and outer face words at closure}
\end{tabular}\par
\smallskip
\notationgroup{\Cref{sec:5}\quad General biconnected graphs}
\begin{tabular}{@{}l@{\hspace{8pt}}l@{}}
\notationentry{guide:dominance-cost}{\domcost_H(q)}{Least cost over states dominating $q$}
\notationentry{sec:5.lenses}{d_u,\ d_v}{Internal degrees of $H$ at its poles}
\notationentry{guide:lens-cost}{c_H}{Common minimum cost of the lens pairs}
\notationentry{sec:5.oracle}{\mu}{R-node with a fixed rotation system}
\notationentry{guide:R-size}{m}{Number of edges in the skeleton of $\mu$}
\notationentry{sec:5.oracle}{e_0,\ q}{Reference edge and query}
\notationentry{sec:oracle-children}{K,\ s_K}{Child of $H$ and its requested state if frozen}
\notationentry{sec:oracle-children}{\mathcal P}{Children incident to a pole of $H$}
\notationentry{sec:oracle-children}{\mathcal C}{Up to three non-chains with caps outside $\mathcal P$}
\notationentry{sec:oracle-children}{\chi}{Set $\mathcal C$ and states of the frozen children}
\notationentry{sec:oracle-network}{\querynet}{Query-network for one choice}
\notationentry{sec:oracle-boundary}{h,\ r}{Path corner count and prescribed rotation}
\notationentry{sec:oracle-boundary}{p_0,\ p_h}{Balance adjustments at the two ends}
\end{tabular}\par
\end{minipage}\par
\smallskip\hrule
\end{minipage}}%
\end{table}

\begin{table}[p]
\centering
\resizebox{\linewidth}{!}{%
\begin{minipage}{500pt}
\small
\newcommand{\notationkey}[2]{\textcolor{#1}{\rule[.25pt]{5pt}{5pt}}\,#2}%
\noindent{\normalsize\bfseries Main dependencies}\quad
$A\to B$ means $B$ is defined using $A$. Dots mark junctions.\hfill
\notationkey{figink!63}{Global}\quad
\notationkey{figblue}{\S\ref{sec:3}}\quad
\notationkey{figgreen!85!figink}{\S\ref{sec:4}}\quad
\notationkey{figorange}{\S\ref{sec:5}}\par
\smallskip
\centering
\begin{tikzpicture}[x=.975mm,y=-1.1mm,line cap=round,line join=round,
  sym/.style={draw,rounded corners=1.1pt,line width=.45pt,minimum width=6.5mm,
    minimum height=4.95mm,inner xsep=1.6pt,inner ysep=1pt,outer sep=.3pt,
    font=\footnotesize,text=figink},
  g0/.style={sym,draw=figink!68,fill=figink!3},
  g1/.style={sym,draw=figblue,fill=figpale!44},
  g2/.style={sym,draw=figgreen!85!figink,fill=figpalegreen!47},
  g3/.style={sym,draw=figorange,fill=figpaleorange!48},
  bus/.style={draw=figink!84,line width=.52pt},
  use/.style={draw=figink!84,line width=.52pt,-{Stealth[length=1.35mm,width=1.15mm]},
   shorten >=.15mm,shorten <=.1mm}]
\newcommand{\dotsat}[1]{\foreach \pt in {#1} \fill[figink] \pt circle[radius=.39mm];}
\node[g0] (v0) at (5,56) {\hyperref[sec:1]{$G$}};
\node[g0] (v1) at (5,47.5) {\hyperref[sec:1]{$n$}};
\node[g0] (v2) at (18,65) {\hyperref[de:2]{$\mathcal R$}};
\node[g0] (v3) at (34,65) {\hyperref[de:2]{$\cost(\mathcal R)$}};
\node[g0] (v4) at (4,4) {\hyperref[de:3]{$a$}};
\node[g0] (v5) at (16,4) {\hyperref[de:3]{$2-a$}};
\node[g0] (v6) at (44,12) {\hyperref[de:3]{$W$}};
\node[g0] (v7) at (44,22) {\hyperref[de:3]{$\epsilon$}};
\node[g0] (v8) at (30,4) {\hyperref[de:3]{$T$}};
\node[g0] (v9) at (30,12) {\hyperref[de:3]{$F$}};
\node[g0] (v10) at (89,22) {\hyperref[de:3]{$\rot(W)$}};
\node[g0] (v11) at (57,22) {\hyperref[de:3]{$\operatorname{first}(W)$}};
\node[g0] (v12) at (72,22) {\hyperref[de:3]{$\operatorname{last}(W)$}};
\node[g0] (v13) at (16,22) {\hyperref[de:3]{$\mathrm{noFF}$}};
\node[g0] (v14) at (30,22) {\hyperref[de:3]{$\mathrm{noTT}$}};
\node[g0] (v15) at (57,4) {\hyperref[de:3]{$\operatorname{rev}(W)$}};
\node[g0] (v16) at (69,4) {\hyperref[de:3]{$\overline W$}};
\node[g0] (v17) at (81.4,12) {\hyperref[guide:word-counts]{$\#XY$}};
\node[g0] (v18) at (95.6,12) {\hyperref[guide:word-counts]{$\operatorname{cap}(W)$}};
\node[g0] (v19) at (77,4) {\hyperref[guide:word-counts]{$\mathrm{lin}$}};
\node[g0] (v20) at (87,4) {\hyperref[guide:word-counts]{$\mathrm{cyc}$}};
\node[g0] (v21) at (4,21) {\hyperref[guide:word-counts]{$[\Phi]$}};
\node[g0] (v22) at (17,56) {\hyperref[de:5]{$\mathcal T$}};
\node[g0] (v23) at (29,56) {\hyperref[de:5]{$\mu\nu$}};
\node[g0] (v24) at (42,56) {\hyperref[de:5]{$H$}};
\node[g0] (v25) at (56,52) {\hyperref[de:5]{$u$}};
\node[g0] (v26) at (56,61) {\hyperref[de:5]{$v$}};
\node[g0] (v27) at (69,56.5) {\hyperref[de:5]{$e_0$}};
\node[g0] (v28) at (84,52) {\hyperref[guide:paths]{$L_H$}};
\node[g0] (v29) at (84,61) {\hyperref[guide:paths]{$R_H$}};
\node[g0] (v30) at (51,35) {\hyperref[guide:paths]{$\alpha_x$}};
\node[g0] (v31) at (51,28) {\hyperref[guide:paths]{$\alpha_H(x)$}};
\node[g0] (v32) at (110,80) {\hyperref[par:flow-notation]{$u_e$}};
\node[g0] (v33) at (106,91) {\hyperref[par:flow-notation]{$c_e$}};
\node[g0] (v34) at (126,74) {\hyperref[par:flow-notation]{$\varphi(e)$}};
\node[g0] (v35) at (143,86) {\hyperref[par:flow-notation]{$\nodesupply(x)$}};
\node[g0] (v36) at (143,74) {\hyperref[par:flow-notation]{$\operatorname{div}_\varphi(x)$}};
\node[g1] (v39) at (16,12) {\hyperref[sec:3.1]{$\rho_i$}};
\node[g1] (v40) at (43,72.5) {\hyperref[sec:3.2]{$p_i$}};
\node[g1] (v41) at (52,79) {\hyperref[sec:3.2]{$z_i$}};
\node[g1] (v42) at (5,82) {\hyperref[de:11]{$G^*$}};
\node[g1] (v43) at (44,86) {\hyperref[de:11]{$N$}};
\node[g1] (v44) at (23,80) {\hyperref[de:11]{$\angnode_v$}};
\node[g1] (v45) at (23,72.5) {\hyperref[de:11]{$x_i$}};
\node[g1] (v46) at (23,86.5) {\hyperref[de:11]{$\collector_f$}};
\node[g1] (v47) at (23,93) {\hyperref[de:11]{$\collector_{\mathrm{out}}$}};
\node[g1] (v48) at (164,86) {\hyperref[sec:3.4]{$B$}};
\node[g1] (v49) at (80,80) {\hyperref[sec:3.4]{$\Gamma$}};
\node[g2] (v50) at (4,30.5) {\hyperref[de:19]{$I$}};
\node[g2] (v51) at (4,41) {\hyperref[de:19]{$O$}};
\node[g2] (v52) at (18,30.5) {\hyperref[de:19]{$II$}};
\node[g2] (v53) at (18,37) {\hyperref[de:19]{$IO$}};
\node[g2] (v54) at (18,45.5) {\hyperref[de:19]{$OI$}};
\node[g2] (v55) at (34,36.5) {\hyperref[de:state]{$\mathcal H$}};
\node[g2] (v56) at (72,35) {\hyperref[de:state]{$q$}};
\node[g2] (v57) at (62,43.5) {\hyperref[de:state]{$\exactcost_H(q)$}};
\node[g2] (v58) at (33,47) {\hyperref[le:23]{$n_0$}};
\node[g2] (v59) at (113,4) {\hyperref[guide:series]{$\theta$}};
\node[g2] (v60) at (139,4) {\hyperref[guide:series]{$\tau(\theta)$}};
\node[g2] (v61) at (163,4) {\hyperref[guide:series]{$\mathcal A\cdot\mathcal B$}};
\node[g2] (v62) at (139,24) {\hyperref[sec:4.3]{$\mathcal A\parallel\mathcal B$}};
\node[g2] (v63) at (123,14) {\hyperref[sec:4.3]{$W_{12}$}};
\node[g2] (v64) at (106,14) {\hyperref[sec:4.3]{$W_{23}$}};
\node[g2] (v65) at (139,14) {\hyperref[sec:4.5]{$W_{\rm in}$}};
\node[g2] (v66) at (155,14) {\hyperref[sec:4.5]{$W_{\rm out}$}};
\node[g3] (v67) at (84,43.5) {\hyperref[guide:dominance-cost]{$\domcost_H(q)$}};
\node[g3] (v68) at (104,47) {\hyperref[sec:5.lenses]{$d_u$}};
\node[g3] (v69) at (104,55.8) {\hyperref[sec:5.lenses]{$d_v$}};
\node[g3] (v70) at (116,51.4) {\hyperref[guide:lens-cost]{$c_H$}};
\node[g3] (v71) at (56,68.3) {\hyperref[sec:oracle-children]{$K$}};
\node[g3] (v72) at (114,68.3) {\hyperref[sec:oracle-children]{$s_K$}};
\node[g3] (v73) at (72,68.3) {\hyperref[sec:oracle-children]{$\mathcal P$}};
\node[g3] (v74) at (100,64.7) {\hyperref[sec:oracle-children]{$\mathcal C$}};
\node[g3] (v75) at (112,41.5) {\hyperref[sec:oracle-boundary]{$h$}};
\node[g3] (v76) at (98,27.5) {\hyperref[sec:oracle-boundary]{$p_0$}};
\node[g3] (targetrot) at (98,35) {\hyperref[sec:oracle-boundary]{$r$}};
\node[g3] (v77) at (98,41.5) {\hyperref[sec:oracle-boundary]{$p_h$}};
\node[g3] (v78) at (130,38) {\hyperref[guide:R-size]{$m$}};
\node[g2] (v89) at (112,24) {\hyperref[sec:4.3]{$\mathcal X\parallel\mathcal Y\parallel\mathcal Z$}};
\node[g3] (v90) at (130,48) {\hyperref[sec:5.oracle]{$\mu$}};
\node[g3] (restinputs) at (155,38) {\hyperref[sec:oracle-children]{$e_0,q,\chi$}};
\node[g3] (indiv) at (155,48) {\hyperref[sec:oracle-network]{$\querynet$}};
\draw[use] (v4) -- (v5);
\draw[use] (v5) -- (v39);
\draw[use] (v9) -- (v6);
\draw[use] (v6) -- (v17);
\draw[use] (v15) -- (v16);
\draw[use] (v17) -- (v18);
\draw[use] (v50) -- (v52);
\draw[use] (v30) -- (v56);
\draw[use] (v12) -- (v56);
\draw[use] (v57) -- (v67);
\draw[use] (v75) -- (v77);
\draw[use] (v59) -- (v60);
\draw[use] (v60) -- (v61);
\draw[use] (v0) -- (v1); \draw[use] (v0) -- (v22); \draw[use] (v0) -- (v42);
\draw[use] (v2) -- (v3);
\draw[use] (v22) -- (v23);
\draw[use] (v23) -- (v24);
\draw[use] (v71) -- (v73);
\draw[use] (v73) -- (v72);
\draw[use] (v90) -- (v78);
\draw[use] (v32) -- (v49);
\draw[use] (v34) -- (v36);
\draw[bus] (v5) -- (23,4);
\draw[use] (23,4) -- (v8);
\draw[use] (23,4) |- (v9);
\draw[use] (v8) -| (v6);
\draw[use] (57,12) -- (v15);
\draw[use] (v19) -- (77,8) -| ([xshift=-1.85mm]v17.north);
\draw[use] (v20) -- (87,8) -| ([xshift=1.85mm]v17.north);
\draw[bus] (v6) -- (44,17) (16,17) -- (89,17);
\foreach \x/\k in {16/13,30/14,44/7,57/11,72/12,89/10}
  \draw[use] (\x,17) -- (v\k);
\dotsat{(23,4),(57,12),(30,17),(44,17),(57,17),(72,17)}
\draw[bus] (9.5,30.5) -- (9.5,44.5);
\draw[use] (9.5,36) -- ([yshift=1mm]v53.west);
\draw[use] (9.5,44.5) -- ([yshift=1mm]v54.west);
\draw[bus] (v51) -- (8.85,41) (10.15,41) -- (12,41);
\draw[use] (12,41) |- ([yshift=-1mm]v53.west);
\draw[use] (12,41) |- ([yshift=-1mm]v54.west);
\dotsat{(9.5,30.5),(9.5,36),(12,41)}
\draw[use] (v13) -- (16,26.5) -- (27,26.5) |- ([yshift=1.5mm]v55.west);
\draw[use] (v14) -- (30,29) -| (v55);
\draw[bus] (v52) -- (24,30.5) -- (24,45.5) -- (v54);
\draw[use] (v53) -- (24,37) |- ([yshift=-.5mm]v55.west);
\dotsat{(24,37)}
\draw[bus] (v55) -- (34,43.5) -- (41.35,43.5);
\draw[use] (42.65,43.5) -- (v57);
\node[font=\scriptsize,text=figink,inner sep=0pt] at (51,31.5) {$=$};
\draw[use] (v11) -- (57,28.5) -| ([xshift=-2mm]v56.north);
\draw[use] (v10) -- (89,28.5) -| ([xshift=2mm]v56.north);
\draw[bus] (v56) -- (90,35);
\draw[use] (90,35) |- (v76);
\draw[use] (90,35) |- (v77);
\draw[use] (90,35) -- (targetrot);
\draw[bus] (v56) -- (72,39.3);
\draw[use] (72,39.3) -| (v57);
\draw[use] (72,39.3) -| (v67);
\dotsat{(90,35),(72,39.3)}
\draw[bus] (v60) -- (139,9);
\draw[bus] (v62) -- (139,19);
\foreach \x/\k in {123/63,139/65,155/66}{
  \draw[use] (139,9) -| (v\k);
  \draw[use] (139,19) -| (v\k);
}
\draw[use] (v89.north -| v64) -- (v64);
\draw[use] (v89.east) -| ([xshift=-1.85mm]v63.south);
\dotsat{(139,9),(139,19)}
\draw[use] (5,65) -- (v2);
\draw[bus] (v24) -- (42,36.5);
\draw[use] (42,47) -- (v58);
\draw[use] (42,36.5) -- (v55);
\draw[use] (42,36.5) -- ([yshift=-1.5mm]v30.west);
\draw[bus] (v24) -- (49,56);
\draw[use] (49,56) |- (v25);
\draw[use] (49,56) |- (v26);
\draw[use] (v25) -| (v27);
\draw[use] (v26) -| (v27);
\draw[bus] (v27) -- (77,56.5);
\draw[use] (77,56.5) |- (v28);
\draw[use] (77,56.5) |- (v29);
\draw[use] (v25) -- (56,47) -- (v68);
\draw[use] (v26) -- (56,64.7) -- (92,64.7) |- (v69);
\draw[use] (v68) -| (v70);
\draw[use] (v69) -| (v70);
\draw[use] (v24) |- (v71);
\draw[use] (93.5,68.3) |- (v74);
\draw[use] (v74) -| (v72);
\dotsat{(5,65),(42,47),(42,36.5),(49,56),(77,56.5),(93.5,68.3)}
\draw[bus] (v42) -- (14,82);
\draw[bus] (14,72.5) -- (14,93);
\foreach \y/\k in {72.5/45,80/44,86.5/46,93/47}
 \draw[use] (14,\y) -- (v\k);
\draw[use] (v45) -- (v40);
\draw[use] (34,72.5) |- (v41);
\draw[use] (34,79) |- ([yshift=1.5mm]v43.west);
\draw[use] (v44) -- (30,80) |- ([yshift=0mm]v43.west);
\draw[use] (v46) -- (29,86.5) |- ([yshift=-1.5mm]v43.west);
\draw[use] (v47) -| (v43);
\dotsat{(14,80),(14,82),(14,86.5),(34,72.5),(34,79)}
\draw[use] (v32) |- (v34);
\draw[use] (v33) -- (106,85) -| (v49);
\draw[use] (v35) -- (v48);
\draw[use] (v90) -- (indiv);
\draw[use] (restinputs) -- (indiv);
\end{tikzpicture}
\end{minipage}}%
\end{table}

\paragraph{Known Results.} The \emph{rotation} of a face is the sum of the rotations of its sectors and bends, taken on its side. Tamassia's characterization tells which sector sizes and bend sequences form an orthogonal representation.

\begin{lemma}[\cite{ref2}]\label[lemma]{le:tamassia}
\um{If} $H$ is a connected plane graph with at least one edge, \um{then} an assignment of sector sizes and bend sequences on $H$ is realizable by an orthogonal drawing if and only if the sector sizes sum to four at every vertex and each internal facial walk has rotation four. Under these conditions, the outer walk has rotation $-4$. Rotations count every visit to a vertex and both traversals of each bridge.
\end{lemma}

In particular, at a pole of internal degree one in an expansion (\cref{de:5}), the single sector has size four and rotation $-2$.

To see why the outer rotation follows, let $V$, $E$, and $\mathcal F$ be the vertex, edge, and face sets, and suppose that the sector sizes sum to four at every vertex. The sectors at a vertex $v$ contribute $2\deg(v)-4$ to the sum of the face rotations, counting each visit to $v$ separately. The two contributions of each bend cancel, even on a bridge. Each edge contributes twice to the degree sum. The total rotation therefore equals the prescribed sum
\[
\sum_{v\in V}(\underbrace{2\deg(v)-4}_{\text{vertex contribution}})=\underbrace{4|E|}_{\text{twice degree sum}}-\underbrace{4|V|}_{\text{vertex correction}}
\overset{\text{Euler}}{=}
\underbrace{4(|\mathcal F|-1)}_{\text{internal faces}}\,
\underbrace{-4}_{\text{outer face}}.
\]
If every internal face has rotation four, the outer walk therefore has rotation $-4$.

Biconnectivity ensures that each facial boundary is a simple closed curve, so the polygon criterion applies to the internal faces and to the enclosing polygon. In terms of boundary words, it reads as follows.

\begin{lemma}[\cite{sack,ref5}]\label[lemma]{le:convex}
\um{If} $f$ is an internal face, \um{then} $f$ is convex if and only if its cyclic word is noFF. \um{If} $f$ is the outer face, \um{then} the enclosing polygon is convex if and only if the cyclic word of $f$ is noTT.
\end{lemma}
\begin{proof}
If we ignore flat angles along the boundary, each side of a simple orthogonal polygon joins consecutive corners. Sack's characterization~\cite[Remark~3.1, Corollary~3.3 and Theorem~3.2]{sack} says that the polygon is orthogonally convex exactly when no side joins two reflex corners. This is also the criterion used by Chang and Yen~\cite{ref5} and stated in~\cite[Fact~2.2]{ref15}. On the clockwise walk of an internal face, its reflex corners are the letters $F$, so the condition is cyclic noFF. On the walk of the outer face each corner is seen from the complementary sector. A reflex corner of the enclosed polygon therefore contributes $T$, giving cyclic noTT.
\end{proof}

\begin{remark}
\phantomsection\label{rem:outer-caps}If the enclosing polygon is convex, the cyclic word of the outer face has exactly four caps (\cref{le:convex} and \cref{le:4}(a)). The topmost, bottommost, leftmost and rightmost sides of the enclosing polygon are four distinct caps, since both endpoints of each are inflex corners of the polygon; hence they are all the caps~\cite[Corollary~3.2 and Theorem~3.3]{sack}.
\end{remark}

The SPQR-tree $\mathcal T$ describes the rotation systems of $G$ that admit a planar drawing. The outer face is chosen separately.

\begin{lemma}[\cite{ref12,ref13,planeSPtest}]\label[lemma]{le:spqr}
\um{If} $G$ is an $n$-vertex biconnected planar graph with maximum degree at most four, \um{then} its SPQR-tree $\mathcal T$ can be constructed in $O(n)$ time and its skeletons have total size $O(n)$. Each R-skeleton has exactly two planar rotation systems, related by reflection. The planar rotation systems of $G$ correspond to choosing a cyclic order of the edges of each P-skeleton and a planar rotation system of each R-skeleton. \um{If} $G$ is series-parallel, \um{then} $\mathcal T$ has no R-nodes. \um{If} $H$ is an expansion or a proper S-interval, \um{then} in every planar embedding of $G$ the rest of $G$ lies in a single face of $H$ with both poles on its boundary.
\end{lemma}

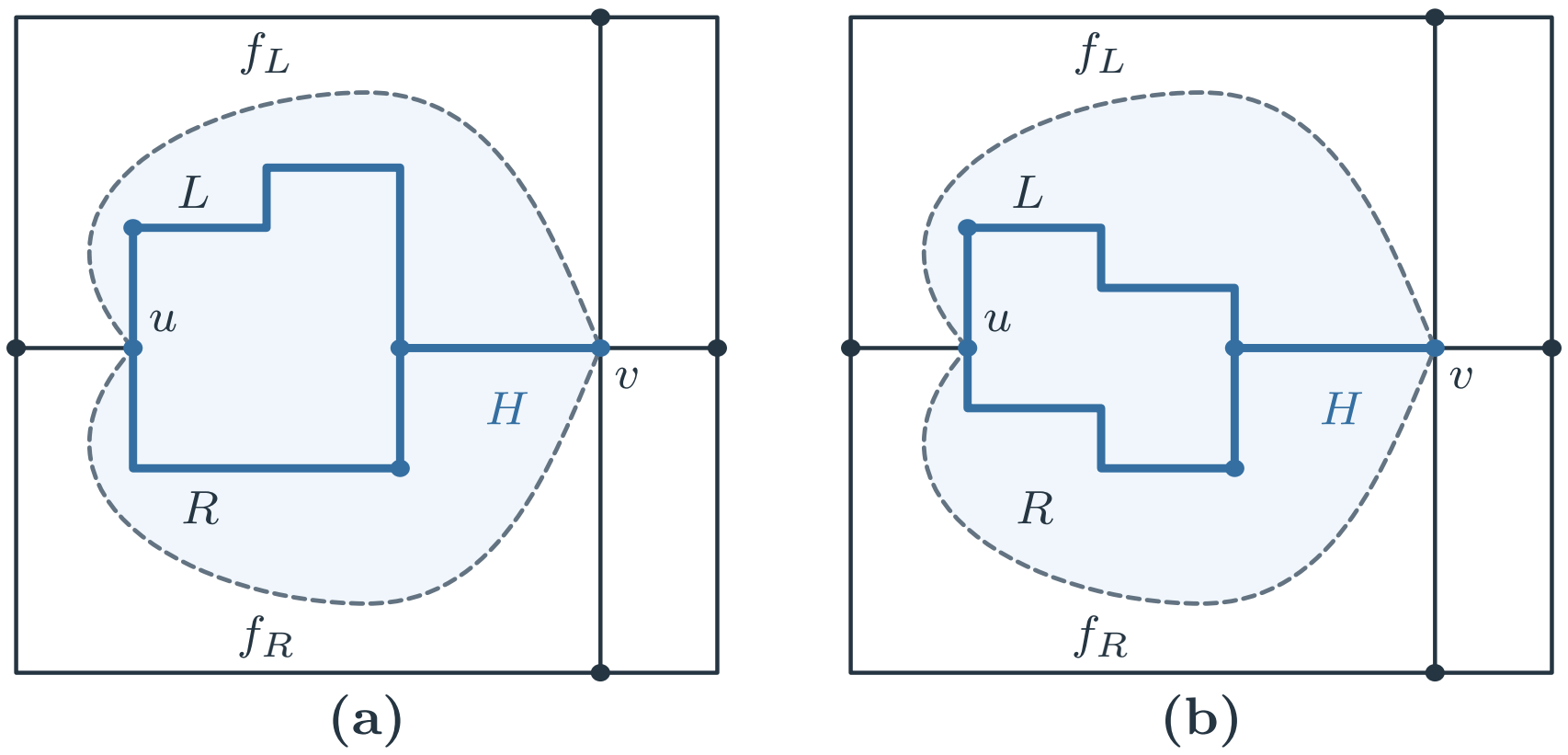
\begin{figure}[tbp]
	\centering
	\resizebox{.64\linewidth}{!}{%
		\begingroup%
		\definecolor{flink}{HTML}{253541}%
		\definecolor{flblue}{HTML}{356FA2}%
		\definecolor{flmuted}{HTML}{637381}%
		\def\common{%
			\draw[g] (-35,-68) rectangle (175,150) (0,40)--(-35,40) (140,-68)--(140,150) (140,40)--(175,40);
			\draw[draw=flmuted,fill=figpale!25,line width=.75pt,dash pattern=on 2pt off 1.3pt] (0,40) .. controls (-40,90) and (20,125) .. (70,125) .. controls (110,125) and (125,80) .. (140,40) .. controls (125,0) and (110,-45) .. (70,-45) .. controls (20,-45) and (-40,-10) .. cycle;
			\draw[h] (80,40)--(140,40);
			\foreach \p in {(-35,40),(140,150),(175,40),(140,-68)} \fill[flink] \p circle (1.65pt);
			\foreach \p in {(0,40),(0,80),(80,40),(80,0),(140,40)} \fill[flblue] \p circle (1.65pt);
			\foreach \p/\lb in {(9,49)/u,(148,30)/v,(20,-13)/R,(18,92)/L,(40,-56)/f_R,(40,138)/f_L} \node[lab] at \p {$\lb$};
			\node[lab,text=flblue] at (112,20) {$H$};}%
		\begin{tikzpicture}[yscale=0.9,x=.02cm,y=.02cm,line cap=round,line join=round,
			g/.style={flink,line width=.7pt},h/.style={flblue,line width=1.4pt},
			lab/.style={text=flink,font=\fontsize{8}{9}\selectfont,inner sep=0pt}]
			\begin{scope}
				\common
				\draw[h] (0,40)--(0,80)--(40,80)--(40,100)--(80,100)--(80,0)--(0,0)--cycle;
				\node[fig heading] at (70,-84) {(a)};
			\end{scope}
			\begin{scope}[xshift=5cm]
				\common
				\draw[h] (0,40)--(0,80)--(40,80)--(40,60)--(80,60)--(80,0)--(40,0)--(40,20)--(0,20)--cycle;
				\node[fig heading] at (70,-84) {(b)};
			\end{scope}
		\end{tikzpicture}%
		\endgroup}
	\caption{Two orthogonal representations of $G$ that differ only inside the disk (dashed) of an expansion $H$ (blue). The orders and sectors at the poles and the summaries of $L$ and $R$ agree; only the internal faces of $H$ and the faces $f_L,f_R$ change.}
	\label{fig:substitution}
\end{figure}

\paragraph{Substitution and Port Records.} Suppose that the rest of $G$ lies in the outer face of an expansion $H$. By \cref{le:spqr}, there is a disk containing $H$ that meets the rest of $G$ only at the poles. At each pole the darts of $H$ are consecutive. The only faces that use edges both inside and outside the disk are those containing $L$ and $R$ (see \cref{fig:substitution}). To complete their words we need the sectors where the paths meet the rest of $G$.

At a pole $x$, an orthogonal representation of $H$ fixes the order of its own darts and the sectors inside $H$, but only the sum $\alpha_x$ of the outside sectors.

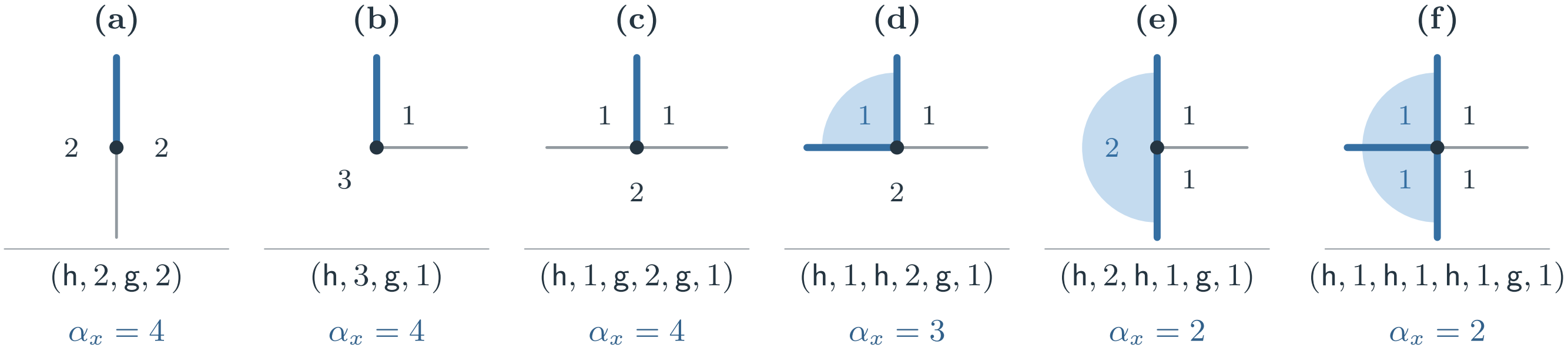
\begin{figure}[tbp]
	\centering
	\resizebox{\linewidth}{!}{%
		\begingroup%
		\definecolor{flink}{HTML}{253541}%
		\definecolor{flblue}{HTML}{356FA2}%
		\definecolor{flpale}{HTML}{C4DBEF}%
		\begin{tikzpicture}[x=1cm,y=1cm,line cap=round,line join=round,
			dh/.style={flblue,line width=2pt},
			dg/.style={figink!50,line width=.8pt},
			vert/.style={circle,fill=flink,inner sep=0pt,minimum size=4pt},
			lab/.style={text=flink,font=\fontsize{9}{10}\selectfont,inner sep=0pt},
			sec/.style={text=flink,font=\fontsize{8}{9}\selectfont,inner sep=0pt},
			sin/.style={text=flblue,font=\fontsize{8}{9}\selectfont,inner sep=0pt}]
			\begin{scope}[shift={(0,0)}]
				\draw[dh] (0,0) -- (0,0.9); \draw[dg] (0,0) -- (0,-0.9);
				\node[vert] at (0,0) {};
				\node[sec] at (-0.45,0) {$2$}; \node[sec] at (0.45,0) {$2$};
				\draw[fig rule] (-1.12,-1.015) -- (1.12,-1.015);
\node[lab] at (0,-1.3) {$(\mathsf h,2,\mathsf g,2)$};
				\node[lab,text=figblue!75!figink] at (0,-1.85) {$\alpha_x=4$}; \node[fig heading] at (0,1.27) {(a)};
			\end{scope}
			\begin{scope}[shift={(2.6,0)}]
				\draw[dh] (0,0) -- (0,0.9); \draw[dg] (0,0) -- (0.9,0);
				\node[vert] at (0,0) {};
				\node[sec] at (0.32,0.32) {$1$}; \node[sec] at (-0.32,-0.32) {$3$};
				\draw[fig rule] (-1.12,-1.015) -- (1.12,-1.015);
\node[lab] at (0,-1.3) {$(\mathsf h,3,\mathsf g,1)$};
				\node[lab,text=figblue!75!figink] at (0,-1.85) {$\alpha_x=4$}; \node[fig heading] at (0,1.27) {(b)};
			\end{scope}
			\begin{scope}[shift={(5.2,0)}]
				\draw[dh] (0,0) -- (0,0.9); \draw[dg] (0,0) -- (0.9,0) (0,0) -- (-0.9,0);
				\node[vert] at (0,0) {};
				\node[sec] at (0.32,0.32) {$1$}; \node[sec] at (-0.32,0.32) {$1$}; \node[sec] at (0,-0.45) {$2$};
				\draw[fig rule] (-1.12,-1.015) -- (1.12,-1.015);
\node[lab] at (0,-1.3) {$(\mathsf h,1,\mathsf g,2,\mathsf g,1)$};
				\node[lab,text=figblue!75!figink] at (0,-1.85) {$\alpha_x=4$}; \node[fig heading] at (0,1.27) {(c)};
			\end{scope}
			\begin{scope}[shift={(7.8,0)}]
				\fill[flpale] (0,0) -- (0,0.75) arc[start angle=90,end angle=180,radius=0.75] -- cycle;
				\draw[dh] (0,0) -- (0,0.9) (0,0) -- (-0.9,0); \draw[dg] (0,0) -- (0.9,0);
				\node[vert] at (0,0) {};
				\node[sin] at (-0.32,0.32) {$1$}; \node[sec] at (0.32,0.32) {$1$}; \node[sec] at (0,-0.45) {$2$};
				\draw[fig rule] (-1.12,-1.015) -- (1.12,-1.015);
\node[lab] at (0,-1.3) {$(\mathsf h,1,\mathsf h,2,\mathsf g,1)$};
				\node[lab,text=figblue!75!figink] at (0,-1.85) {$\alpha_x=3$}; \node[fig heading] at (0,1.27) {(d)};
			\end{scope}
			\begin{scope}[shift={(10.4,0)}]
				\fill[flpale] (0,0) -- (0,0.75) arc[start angle=90,end angle=270,radius=0.75] -- cycle;
				\draw[dh] (0,0) -- (0,0.9) (0,0) -- (0,-0.9); \draw[dg] (0,0) -- (0.9,0);
				\node[vert] at (0,0) {};
				\node[sin] at (-0.45,0) {$2$}; \node[sec] at (0.32,0.32) {$1$}; \node[sec] at (0.32,-0.32) {$1$};
				\draw[fig rule] (-1.12,-1.015) -- (1.12,-1.015);
\node[lab] at (0,-1.3) {$(\mathsf h,2,\mathsf h,1,\mathsf g,1)$};
				\node[lab,text=figblue!75!figink] at (0,-1.85) {$\alpha_x=2$}; \node[fig heading] at (0,1.27) {(e)};
			\end{scope}
			\begin{scope}[shift={(13.2,0)}]
				\fill[flpale] (0,0) -- (0,0.75) arc[start angle=90,end angle=270,radius=0.75] -- cycle;
				\draw[dh] (0,0) -- (0,0.9) (0,0) -- (-0.9,0) (0,0) -- (0,-0.9); \draw[dg] (0,0) -- (0.9,0);
				\node[vert] at (0,0) {};
				\node[sin] at (-0.32,0.32) {$1$}; \node[sin] at (-0.32,-0.32) {$1$};
				\node[sec] at (0.32,0.32) {$1$}; \node[sec] at (0.32,-0.32) {$1$};
				\draw[fig rule] (-1.12,-1.015) -- (1.12,-1.015);
\node[lab] at (0,-1.3) {$(\mathsf h,1,\mathsf h,1,\mathsf h,1,\mathsf g,1)$};
				\node[lab,text=figblue!75!figink] at (0,-1.85) {$\alpha_x=2$}; \node[fig heading] at (0,1.27) {(f)};
			\end{scope}
		\end{tikzpicture}%
		\endgroup%
	}
	\caption{Port records at $x$, read counterclockwise starting with the first dart of $H$ after the block of outside darts. Thick blue darts ($\mathsf h$) belong to $H$ and thin gray darts ($\mathsf g$) to the rest of $G$. Each number gives the size of the sector following the dart. Shading marks sectors inside $H$. In (a)--(c) the records differ although $\alpha_x=4$ throughout.}
	\label{fig:port-record}
\end{figure}

\begin{example}
For a single straight edge, both boundary words are empty and $\alpha_u=\alpha_v=4$. Even so, the letters at a pole $x$ depend on how the outside sectors divide this sum. In \cref{fig:port-record}(a) both sectors are flat and contribute no letters. In (b) the sectors of sizes three and one contribute $F$ and $T$, respectively.
\end{example}

The \emph{port record} of $H$ at $x$ lists the darts of $G$ at $x$ in counterclockwise cyclic order. Each dart is marked according to whether it belongs to $H$ and is followed by the size of the sector up to the next dart. Port records of two edge-disjoint expansions that share a pole are \emph{compatible} if they give the same cyclic order of darts and the same sector sizes at that pole. Membership marks refer to the individual expansions and are ignored in this comparison. The same conventions apply to proper S-intervals. 

\section{Plane Graphs}\label[section]{sec:3}

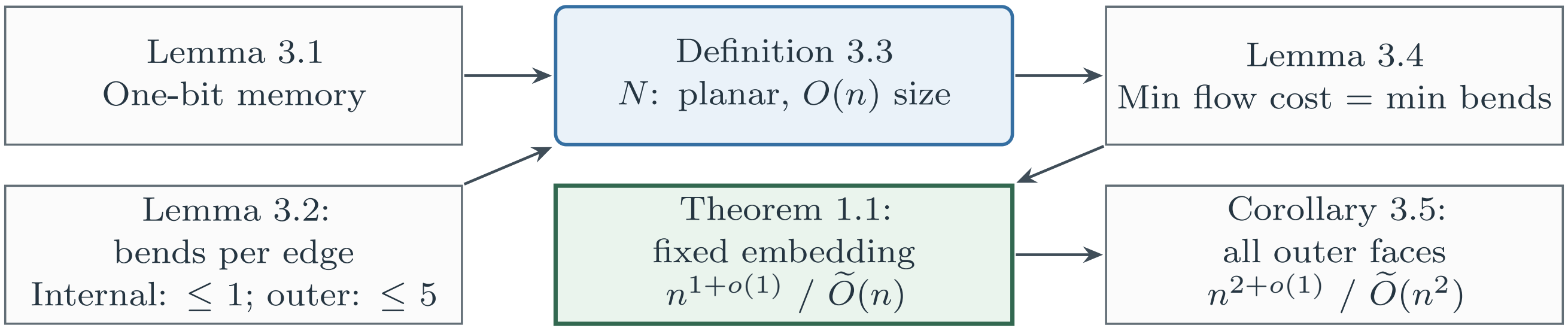
\begin{figure}[tbp]
\centering
\resizebox{.98\linewidth}{!}{%
\begin{tikzpicture}[cmap,cmap result/.append style={minimum height=11.4mm}]
\node[cmap result] (memory) at (0,0)
  {\Cref{le:9}\\One-bit memory};
\node[cmap object] (network) at (4.55,0)
  {\Cref{de:11}\\$N$: planar, $O(n)$ size};
\node[cmap result] (encoding) at (9.1,0)
  {\Cref{le:12}\\Min flow cost $=$ min bends};
\node[cmap result] (bends) at (0,-1.48)
  {\Cref{le:10}: bends per edge\\Internal: $\leq1$; outer: $\leq5$};
\node[cmap theorem] (fixed) at (4.55,-1.48)
  {\Cref{th:1}: fixed embedding\\$n^{1+o(1)}$ / $\widetilde O(n)$};
\node[cmap result] (outer) at (9.1,-1.48)
  {\Cref{co:14}: all outer faces\\$n^{2+o(1)}$ / $\widetilde O(n^2)$};
\draw[cmap dep] (memory) -- (network);
\draw[cmap dep] (bends.north east) -- (network.south west);
\draw[cmap dep] (network) -- (encoding);
\draw[cmap dep] (encoding.south west) -- (fixed.north east);
\draw[cmap dep] (fixed) -- (outer);
\end{tikzpicture}}
\caption{Main dependencies in \cref{sec:3}: arrows mean ``is used by'', rounded
boxes denote constructions, and thick boxes denote theorems. Time bounds are
deterministic / randomized expected.}
\label{fig:map-plane}
\end{figure}

\begin{strategy}
In this section the planar embedding of $G$ is fixed. Tamassia's minimum-cost flow formulation~\cite{ref2} enforces, by flow conservation, that the sectors at every vertex sum to four and that every face has the rotation required by \cref{le:tamassia}. By \cref{le:convex}, convexity adds a condition on the order of the letters of every face: no two consecutive letters $F$ on an internal face, and no two consecutive letters $T$ on the outer face. In \cref{sec:3.1} we express this condition by flow conservation as well, through a one-bit memory that travels along each face (\cref{le:9}). Since bends are letters too, we bound the number of bends per edge, so that every potential bend can be represented in the network (\cref{le:10}). We use these two ingredients to construct the network in \cref{sec:3.2} and prove its correctness in \cref{sec:3.3}. In \cref{sec:3.4} we minimize the flow cost and prove \cref{th:1}. \Cref{fig:map-plane} summarizes the main dependencies of this section.
\end{strategy}

Traverse a face $f$ of an orthogonal representation of $G$ with $f$ on the right. Its \emph{face sequence} lists the rotation of every sector and bend in this order, including a zero for each flat sector. Replacing $+1$ by $T$ and $-1$ by $F$ and deleting the zeros gives the cyclic word of $f$. By \cref{le:tamassia}, the entries sum to four on an internal face and to $-4$ on the outer face.

\subsection{Two Ingredients}\label[section]{sec:3.1}

\begin{strategy}
The word of a face omits flat angles. A flow network must nevertheless include their positions, since we do not yet know which angles will be flat. The same issue arises for bends. The next two lemmas let us keep zero entries in the sequence and reserve a bounded number of places for bends.
\end{strategy}

\paragraph{One-Bit Memory Along a Face.}

\looseness=-1 First consider an internal face $f$ with face sequence $\rho_1,\ldots,\rho_k$. The condition noFF is not local in the entries, since two letters $F$ may be separated by any number of zeros. We introduce a bit $p_i$ passed from entry $i$ to its successor and a nonnegative integer $z_i$ sent to the face. The equation at entry $i$ relates only $p_{i-1}$, $p_i$, $z_i$, and $\rho_i$. 

\begin{strategy}
In \cref{le:9}, each $+1$ supplies a unit and each $-1$ consumes one. Each entry passes at most one unit to its successor and sends any excess to the face. After a $-1$ there is nothing to pass on. Even across a string of zeros, only a $+1$ can supply the unit needed by the next $-1$.

For a cyclic noFF word of rotation four we can pass a unit on whenever possible, as in \cref{fig:bits}(a). With this choice, $p_i=1$ exactly when the most recent nonzero entry up to and including position $i$ is $+1$. The face receives a unit at the second $T$ of each pair $TT$, hence four units in all by \cref{le:4}(a).
\end{strategy}

\begin{figure}[!htbp]
\centering
\begingroup
\definecolor{sumgreen}{HTML}{187F72}
\definecolor{summuted}{HTML}{637381}
\resizebox{\linewidth}{!}{%
\begin{tikzpicture}[yscale=0.92,x=1mm,y=1mm,color=figink,line join=round,line cap=round,
  every node/.style={font=\small,inner sep=.6pt},
  head/.style={font=\small\bfseries},
  one/.style={draw=figblue,line width=1.25pt},
  zero/.style={draw=summuted,line width=.7pt,dash pattern=on 2pt off 1.3pt},
  bit/.style={font=\footnotesize,text=figblue},
  idx/.style={font=\footnotesize\bfseries}]
\node[head] at (37,4) {(a) Internal face, read clockwise};
\draw[fig rule] (0,0)--(74,0);
\fill[figpale!28] (14,-10)--(60,-10)--(60,-29)--(44,-29)--(44,-48)--(14,-48)--cycle;
\draw[one] (44,-48)--(14,-48)--(14,-10)--(60,-10)--(60,-29)--(44,-29);
\draw[zero] (44,-29)--(44,-48);
\foreach \i/\x/\y/\dx/\dy in
    {1/14/-10/2.6/-2.6,2/37/-10/0/-2.6,3/60/-10/-2.6/-2.6,
     4/60/-29/-2.6/2.6,5/44/-29/-2.6/2.6,6/44/-48/-2.6/2.6,7/14/-48/2.6/2.6}{
  \fill (\x,\y) circle[radius=1.65pt];
  \node[idx] at (\x+\dx,\y+\dy) {\i};
}
\node[bit] at (25.5,-6.5) {$p_1=1$};
\node[bit] at (48.5,-6.5) {$p_2=1$};
\node[bit] at (66.8,-19.5) {$p_3=1$};
\node[bit] at (52,-32.5) {$p_4=1$};
\node[bit,text=summuted] at (50.8,-38.5) {$p_5=0$};
\node[bit] at (29,-51.5) {$p_6=1$};
\node[bit] at (7.2,-29) {$p_7=1$};
\draw[-{Stealth[length=2mm]},summuted,line width=.85pt]
  (29,-29) ++(215:5.6) arc[start angle=215,end angle=-30,radius=5.6];
\begin{scope}[shift={(80,0)}]
  \node[head] at (46,4) {(b) Adding the corner equations};
  \draw[fig rule] (0,0)--(92,0);
  \node at (3,-4) {$i$};
  \node at (11,-4) {Turn};
  \node at (20,-4) {$\rho_i$};
  \node at (25,-4) {$-$};
  \node[text=sumgreen] at (30,-4) {$z_i$};
  \node at (35,-4) {$=$};
  \node at (65,-4) {$p_i-p_{i-1}$};
  \draw[figink!30,line width=.4pt] (0,-7)--(92,-7);
  \foreach \i in {1,...,6}{
    \fill[figpale!48,rounded corners=1.2pt]
      ({40+8*(\i-1)-3.55},{-8.1-5.2*(\i-1)}) rectangle ++(7.1,-9.6);
  }
  \draw[figblue!48,line width=.55pt] (88,-12.5)--(88,-39.3);
  \foreach \y in {-10.3,-41.5}
    \fill[figpale!48,rounded corners=1.2pt] (84.45,{\y+2.2}) rectangle ++(7.1,-4.4);
  \foreach \i/\turn/\turnvalue/\rad in
      {1/T/+1/1,2/{\text{flat}}/0/0,3/T/+1/1,4/T/+1/1,5/F/-1/0,6/T/+1/0,7/T/+1/1}{
    \begin{scope}[shift={(0,{-10.3-5.2*(\i-1)})}]
      \node[idx] at (3,0) {\i};
      \node[font=\footnotesize] at (11,0) {$\turn$};
      \node at (20,0) {$\turnvalue$};
      \node at (25,0) {$-$};
      \node[text=sumgreen] at (30,0) {$\rad$};
      \node at (35,0) {$=$};
      \ifnum\i=1
        \node[bit] at (40,0) {$p_1$};
        \node[bit] at (88,0) {$-p_7$};
      \else
        \pgfmathtruncatemacro{\prevbit}{\i-1}
        \node[bit] at ({40+8*(\i-2)},0) {$-p_{\prevbit}$};
        \node[bit] at ({40+8*(\i-1)},0) {$+p_{\i}$};
      \fi
    \end{scope}
  }
  \draw[fig rule] (0,-44.7)--(92,-44.7);
  \node[font=\footnotesize\bfseries] at (7,-48.3) {Sum};
  \node at (20,-48.3) {$4$};
  \node at (25,-48.3) {$-$};
  \node[text=sumgreen] at (30,-48.3) {$4$};
  \node at (35,-48.3) {$=$};
  \node at (40,-48.3) {$0$};
  \fill[fig band] (0,-52) rectangle (92,-59.6);
  \node[font=\footnotesize\bfseries] at (8,-55.8) {Rotation};
  \node[anchor=west] at (16,-55.8)
    {$\sum_i\rho_i={\color{sumgreen}\sum_i z_i}
      ={\color{sumgreen}1+0+1+1+0+0+1}=\mathbf{4}$};
\end{scope}
\end{tikzpicture}%
}
\endgroup
\caption{The seven corners of an internal face and their equations in \cref{le:9}. Thick segments mark $p_i=1$. Each blue pair cancels, including the two occurrences of $p_7$ at the first and last corners.}
\label{fig:bits}
\end{figure}

\begin{lemma}\label[lemma]{le:9}
\um{If} $\rho_1,\ldots,\rho_k\in\{-1,0,1\}$ sum to four, with indices modulo $k$, \um{then} the cyclic word obtained by deleting the zeros is noFF if and only if there exist $p_i,z_i\in\{0,1\}$ such that
\[
 \rho_i+p_{i-1}=p_i+z_i\qquad\text{for every }i.
\]
\end{lemma}
\begin{proof}
Suppose that the word is noFF. Starting at $i$, scan backwards cyclically to the first nonzero entry, which exists because the sum is four. Set $p_i=1$ if this entry is $+1$ and $p_i=0$ otherwise. Put $z_i=\rho_i+p_{i-1}-p_i$. We check that $z_i\in\{0,1\}$. At a zero entry, $p_i=p_{i-1}$, so $z_i=0$. At a $-1$ entry, the previous nonzero entry is $+1$ by noFF, so $p_{i-1}=1$, $p_i=0$ and $z_i=0$. At a $+1$ entry, $p_i=1$ and $z_i=p_{i-1}\in\{0,1\}$.

Conversely, suppose that such values exist. Since $z_i\geq0$ and $p_i\in\{0,1\}$, an entry $-1$ forces $p_{i-1}=1$ and $p_i=0$, and an entry $0$ gives $p_i\leq p_{i-1}$. Hence, after an entry $-1$, the values $p_i$ stay zero until an entry $+1$ occurs. Since the next entry $-1$ requires $p_{i-1}=1$, an entry $+1$ occurs before it. Therefore every two entries $-1$ are separated by an entry $+1$, also from the last entry back to the first, and the word is noFF. This implication remains valid for arbitrary $z_i\geq 0$.
\end{proof}

\begin{remark}
Applying \cref{le:9} to $-\rho_1,\ldots,-\rho_k$ characterizes the cyclic noTT words of rotation $-4$. By \cref{le:convex}, these are exactly the words of the outer face when the enclosing polygon is convex.
\end{remark}

\paragraph{Bend Normalization.} In a bend-minimum orthogonal representation, the bends of every edge turn in the same direction~\cite{ref2}. Indeed, two consecutive bends in opposite directions can be deleted without changing any sector or face rotation, so that \cref{le:tamassia} still applies. With convexity this is less clear, since the deletion joins the letters around the deleted pair and might create a forbidden pair $FF$ in an internal face or $TT$ in the outer face. The next lemma shows that this never happens, so the property still holds. It also bounds the number of bends of every edge, which allows us to represent all potential bends in the network of \cref{sec:3.2}.

\begin{lemma}\label[lemma]{le:10}
\um{If} $G$ has a convex orthogonal representation, \um{then} it has a bend-minimum one in which the bends of every edge turn in the same direction, every edge shared by two internal faces has at most one bend, and every edge of the outer face has at most five bends.
\end{lemma}
\begin{proof}
Let $\mathcal R$ be a bend-minimum convex orthogonal representation of $G$. Suppose that two consecutive bends of an edge turn in opposite directions; on either side of the edge they read $TF$ or $FT$. Deleting them preserves all sectors and the rotations of both faces. It also creates no pair $FF$ on an internal face: if the deleted pair is $TF$, the letter following it, if any, was preceded by $F$ and is therefore $T$; if the deleted pair is $FT$, the letter preceding it, if any, was followed by $F$ and is therefore $T$. Exchanging $T$ and $F$ gives the same argument for the pairs $TT$ on the outer face. By \cref{le:tamassia,le:convex}, the result is a convex orthogonal representation with two fewer bends, contradicting the fact that $\mathcal R$ is bend-minimum. Hence the bends of every edge of $\mathcal R$ turn in the same direction.

\smallskip
\noindent\begin{minipage}[c]{.715\linewidth}
On an edge shared by two internal faces, the $b$ bends read $T^b$ on one side and $F^b$ on the other. The second face is noFF, so $b\leq1$. On an edge of the outer face, read the bends from the incident internal face $A$. If they read $F^b$, then again $b\leq1$. If they read $T^b$, the rest of the cyclic word of $A$ is a linear noFF word of rotation at least $-1$ by \cref{le:4}. Since $A$ has rotation four, $b\leq5$.
\end{minipage}\hfill
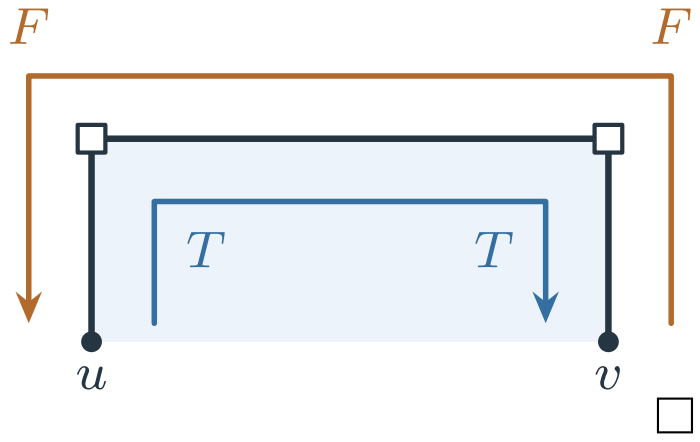
\begin{minipage}[c]{.26\linewidth}
\centering
\resizebox{\linewidth}{!}{%
\begin{tikzpicture}[x=1mm,y=1mm,color=figink,line join=round,line cap=round,
  every node/.style={font=\footnotesize,inner sep=.5pt},
  read/.style={-{Stealth[length=1.7mm,width=1.4mm]},line width=.85pt}]
  \fill[figpale!33] (0,0) rectangle (28,11);
  \draw[line width=1pt] (0,0)--(0,11)--(28,11)--(28,0);
  \foreach \x/\name in {0/u,28/v}{
    \fill (\x,0) circle[radius=1.6pt];
    \node[below=1.1mm] at (\x,0) {$\name$};
    \draw[fill=white,line width=.65pt] (\x,11) ++(-.75,-.75) rectangle ++(1.5,1.5);
  }
  \draw[read,figblue] (3.4,1)--(3.4,7.6)--(24.6,7.6)--(24.6,1);
  \draw[read,figorange] (31.4,1)--(31.4,14.4)--(-3.4,14.4)--(-3.4,1);
  \foreach \x in {6.2,21.8} \node[text=figblue] at (\x,5) {$T$};
  \foreach \x in {-3.4,31.4} \node[text=figorange] at (\x,17.1) {$F$};
\end{tikzpicture}%
}
\end{minipage}
\end{proof}

\subsection{Constructing the Network}\label[section]{sec:3.2}

\begin{strategy}
To impose the equations of \cref{le:9} by flow conservation we need one node per entry of the face sequence. The embedding fixes the positions of the sectors, but we have yet to choose how many bends each edge will have.
\end{strategy}

Let $G^*$ be obtained from $G$ by subdividing once every edge shared by two internal faces and five times every edge of the outer face. We call the new vertices \emph{virtual}. We seek a bend-free convex orthogonal representation of $G^*$, counting each turn at a virtual vertex as a bend of $G$. By \cref{le:10}, if $G$ admits a convex orthogonal representation, we can place the bends of an optimum in order at the virtual vertices and leave the remaining virtual vertices flat.

In the network a \emph{corner} of $G^*$ is a vertex--face incidence, even when the sector is flat. Since $G^*$ is biconnected, each face boundary is a simple cycle and each corner corresponds to a single sector. Reading the corner rotations of a face of $G^*$ in traversal order gives the face sequence in $G$ with an extra zero for each flat virtual vertex. These zeros change neither the rotation nor the word of the face.

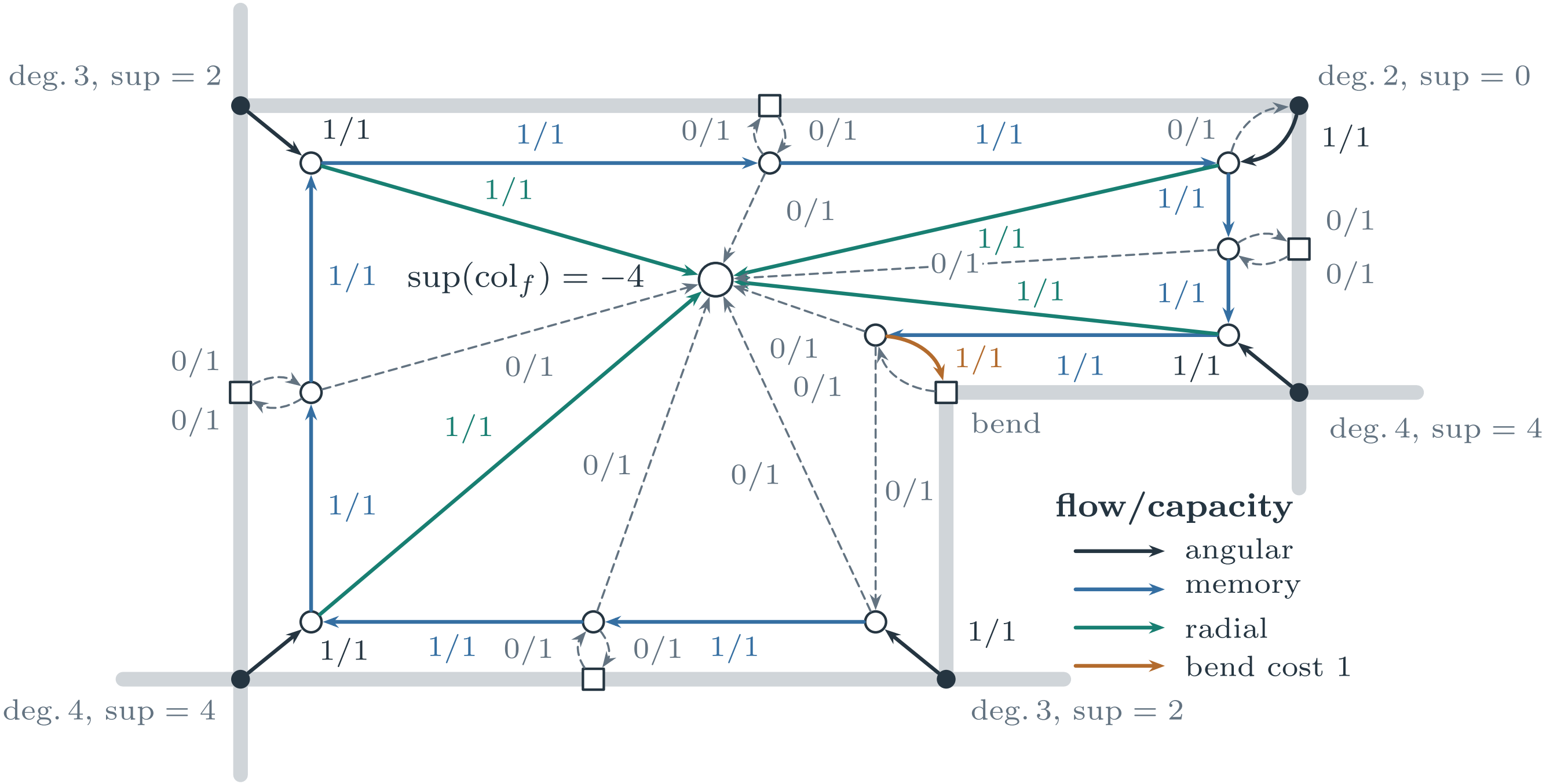
\begin{figure}[tbp]
\centering
\resizebox{\linewidth}{!}{%
\begingroup%
\definecolor{flink}{HTML}{253541}%
\definecolor{flblue}{HTML}{356FA2}%
\definecolor{florange}{HTML}{B36B2D}%
\definecolor{flgreen}{HTML}{187F72}%
\definecolor{flmuted}{HTML}{637381}%
\begin{tikzpicture}[yscale=0.92,x=.99cm,y=.875cm,line cap=round,line join=round,
  >={Stealth[length=1.35mm,width=1mm]},
  edge/.style={flmuted!30,line width=3.5pt},
  vert/.style={circle,fill=flink,inner sep=0pt,minimum size=4.5pt},
  virt/.style={rectangle,draw=flink,fill=white,line width=.6pt,inner sep=0pt,minimum size=5pt},
  cor/.style={circle,draw=flink,fill=white,line width=.6pt,inner sep=0pt,minimum size=5pt},
  used/.style={->,line width=.9pt},
  unused/.style={->,flmuted,line width=.5pt,dash pattern=on 2pt off 1.3pt},
  val/.style={font=\fontsize{7}{8}\selectfont,inner sep=0pt},
  lab/.style={text=flmuted,font=\fontsize{7}{8}\selectfont,inner sep=0pt}]
\draw[edge] (0,6) -- (4.50,6) -- (9,6) -- (9,4.50) -- (9,3) -- (6,3) -- (6,0) -- (3,0) -- (0,0) -- (0,3) -- cycle;
\draw[edge] (0,6) -- (0,7);
\draw[edge] (9,3) -- (10,3);
\draw[edge] (9,3) -- (9,2);
\draw[edge] (6,0) -- (7,0);
\draw[edge] (0,0) -- (-1,0);
\draw[edge] (0,0) -- (0,-1);
\node[vert] (v0) at (0,6) {};
\node[virt] (v1) at (4.50,6) {};
\node[vert] (v2) at (9,6) {};
\node[virt] (v3) at (9,4.50) {};
\node[vert] (v4) at (9,3) {};
\node[virt] (v5) at (6,3) {};
\node[vert] (v6) at (6,0) {};
\node[virt] (v7) at (3,0) {};
\node[vert] (v8) at (0,0) {};
\node[virt] (v9) at (0,3) {};
\node[cor] (c0) at (0.60,5.40) {};
\node[cor] (c1) at (4.50,5.40) {};
\node[cor] (c2) at (8.40,5.40) {};
\node[cor] (c3) at (8.40,4.50) {};
\node[cor] (c4) at (8.40,3.60) {};
\node[cor] (c5) at (5.40,3.60) {};
\node[cor] (c6) at (5.40,0.60) {};
\node[cor] (c7) at (3,0.60) {};
\node[cor] (c8) at (0.60,0.60) {};
\node[cor] (c9) at (0.60,3) {};
\node[cor,minimum size=8pt] (t) at (4.04,4.18) {};

\tikzset{ratio/.style={val,inner sep=.1pt},
  idle ratio/.style={ratio,text=flmuted}}
\foreach \i/\j/\xx/\yy in {0/1/2.55/5.68,1/2/6.45/5.68,2/3/8.0/5.01,
  3/4/8.0/4.02,4/5/7.14/3.26,6/7/4.20/.32,7/8/1.8/.32,8/9/.95/1.8,9/0/.95/4.2}{
  \draw[used,flblue] (c\i) -- (c\j);
  \node[ratio,text=flblue] at (\xx,\yy) {$1/1$};
}
\draw[unused] (c5) -- (c6);
\node[idle ratio] at (5.69,1.95) {$0/1$};
\foreach \i in {0,2,4,8}\draw[used,flgreen] (c\i) -- (t);
\foreach \i in {1,3,5,6,7,9}\draw[unused] (c\i) -- (t);
\node[text=flink,font=\fontsize{8}{9}\selectfont,anchor=east] at (3.56,4.18) {$\nodesupply(\collector_f)=-4$};
\foreach \xx/\yy in {2.28/5.10,6.47/4.59,6.8/4.04,1.94/2.62}
  \node[ratio,text=flgreen] at (\xx,\yy) {$1/1$};
\foreach \xx/\yy in {4.85/4.88,6.08/4.33,4.71/3.44,4.38/2.12,3.12/2.22,2.46/3.25}
  \node[idle ratio,fill=white,inner sep=.4pt] at (\xx,\yy) {$0/1$};
\foreach \i in {0,4,6,8}\draw[used,flink] (v\i) -- (c\i);
\foreach \i in {1,3,5,7,9}\draw[unused] (v\i) to[bend left=35] (c\i);
\foreach \i in {1,2,3,7,9}\draw[unused] (c\i) to[bend left=35] (v\i);
\draw[used,flink] (v2) to[bend left=35] (c2);
\draw[used,florange] (c5) to[bend left=35] (v5);
\foreach \xx/\yy in {.9/5.73,9.4/5.65,8.13/3.26,6.39/.48,.88/.28}
  \node[ratio,text=flink] at (\xx,\yy) {$1/1$};
\foreach \xx/\yy in {3.96/5.72,5.04/5.72,8.09/5.73,9.44/4.78,9.44/4.22,4.91/3.04,2.45/.30,3.55/.30,-.38/3.31,-.38/2.69}
  \node[idle ratio] at (\xx,\yy) {$0/1$};
\node[ratio,text=florange] at (6.28,3.34) {$1/1$};
\node[lab,anchor=south east] at (-.15,6.15) {deg.\,3, $\nodesupply=2$};
\node[lab,anchor=south west] at (9.15,6.15) {deg.\,2, $\nodesupply=0$};
\node[lab,anchor=north west] at (9.25,2.75) {deg.\,4, $\nodesupply=4$};
\node[lab,anchor=north west] at (6.2,2.8) {bend};
\node[lab,anchor=north west] at (6.2,-.20) {deg.\,3, $\nodesupply=2$};
\node[lab,anchor=north east] at (-.20,-.20) {deg.\,4, $\nodesupply=4$};
  \node[fig heading,anchor=west,font=\footnotesize\bfseries] at (6.92,1.79) {flow/capacity};
  \foreach \h/\col/\name in {1.34/flink/angular,.94/flblue/memory,.54/flgreen/radial,.14/florange/{bend cost $1$}}{
    \draw[used,\col] (7.1,\h)--(7.86,\h);
    \node[lab,anchor=west,text=flink] at (8.02,\h) {\name};
  }
\end{tikzpicture}%
\endgroup%
}
\caption{The cycle subnetwork for an internal face $f$ and its incident angular arcs, drawn over $G^*$ (gray). Squares mark virtual vertices. Arc labels give flow/capacity and $\nodesupply$ gives node supplies. Dashed arcs carry zero flow. The orange arc pays for a bend.}
\label{fig:network}
\end{figure}

Consider an internal face (\cref{fig:network}). The node for each corner has balance zero. At corner $i$ the net inflow on the \emph{angular} arcs from its vertex is the rotation $\rho_i$. A \emph{memory} arc carries $p_i$ to the next corner and a \emph{radial} arc carries $z_i$ to a common \emph{collector} for the face. Conservation at the corner is precisely the equation of \cref{le:9}. The lemma lets us choose both $p_i$ and $z_i$ in $\{0,1\}$, so unit capacities suffice.

The collector plays the role of Tamassia's face node~\cite{ref2}. We give it demand four since the total radial flow equals the face rotation (\cref{fig:bits}(b)). On the outer face we reverse the memory and radial arcs and give the collector supply four.

The corner nodes along a face boundary or a boundary path (\cref{de:3}), their collector, and their memory and radial arcs form a subnetwork. We call it a \emph{cycle subnetwork} for a cyclic word and a \emph{path subnetwork} for a linear word. The memory arcs form a cycle in the first case and a path in the second. Here we use only cycle subnetworks.

The rotations at a vertex $v$ must sum to $2\deg(v)-4$ because its sector sizes sum to four. We impose this sum as the supply of a single node $\angnode_v$, the \emph{angular node} of $v$.

\begin{definition}[{convexity-network}]\label[definition]{de:11} Refer to \cref{fig:network}.
For the fixed planar embedding of $G$, the convexity-network $N$ has the following nodes and arcs. Supply is outflow minus inflow, $\deg(v)$ is the degree in $G^*$, and indices are modulo the number $k$ of corners of the face.
\begin{itemize}
\item An angular node $\angnode_v$ with supply $2\deg(v)-4$ for every vertex $v$ of $G^*$; a collector $\collector_{\mathrm{out}}$ with supply $4$ for the outer face; a collector $\collector_f$ with supply $-4$ for every internal face $f$; and a corner node $x$ with supply $0$ for every corner of $G^*$, including the corners of the outer face.
\item Angular arcs: for every corner $x$ of $v$, an arc $\angnode_v\to x$ of capacity $1$ and cost $0$; if $\deg(v)=2$, also a \emph{reverse angular arc} $x\to \angnode_v$ of capacity $1$, with cost $1$ if $v$ is virtual and $0$ otherwise.
\item For every internal face $f$ with corners $x_1,\ldots,x_k$ in the order of the traversal: memory arcs $x_i\to x_{i+1}$ of capacity $1$, and radial arcs $x_i\to \collector_f$ of capacity $1$, all of cost $0$.
\item For the outer face with corners $x_1,\ldots,x_k$ in the order of the traversal: memory arcs $x_{i+1}\to x_i$ of capacity $1$, and radial arcs $\collector_{\mathrm{out}}\to x_i$ of capacity $1$, all of cost $0$.
\end{itemize}
For an integral feasible flow $\varphi$, the rotation of the sector at a corner $x$ of $v$ is $\varphi(\angnode_v,x)-\varphi(x,\angnode_v)$, where an absent arc carries no flow.
\end{definition}

\begin{remark}
At a vertex of degree three an integral feasible flow saturates two of the three angular arcs, giving sectors of sizes $1,1,2$. At degree four all four arcs are saturated. At degree two the supply is zero, so the two rotations are either both zero or $+1$ and $-1$. In the latter case the corner of rotation $-1$ sends one unit back to $\angnode_v$. This unit costs one exactly when $v$ is virtual.
\end{remark}

\begin{example}
In \cref{fig:network}, the virtual vertex on the top side is flat, and both angular arcs at the corner shown carry zero flow. At the reflex corner the unit on the incoming memory arc leaves along the reverse angular arc, paying for one bend. The next memory arc therefore carries zero flow. The radial arcs send four units in all to $\collector_f$.
\end{example}

\subsection{Correctness of the Network}\label[section]{sec:3.3}

\begin{lemma}\label[lemma]{le:12}
\um{If} $\varphi$ is a feasible integral flow in $N$ of cost $c$, \um{then} it yields a convex orthogonal representation of $G$ with at most $c$ bends. Conversely, \um{if} $\mathcal R$ is a convex orthogonal representation of $G$ with the properties of \cref{le:10}, \um{then} it yields a feasible integral flow in $N$ of cost $\cost(\mathcal R)$.
\end{lemma}
\begin{proof}
\emph{Angles at vertices.} Let $\varphi$ be an integral feasible flow. If both angular arcs of a corner carry flow, we decrease both by one unit; this preserves all rotations and the conservation constraints, and does not increase the cost. At a vertex $v$, conservation at $\angnode_v$ states that the rotations of the sectors at $v$ sum to $2\deg(v)-4$, that is, their sizes sum to four. Since the angular arcs have unit capacity, every sector rotation lies in $\{-1,0,1\}$, so every sector size is positive.

Conversely, let $\mathcal R$ be a convex orthogonal representation of $G$ with the properties of \cref{le:10}. Place the bends of each edge in order at its virtual vertices and leave the others flat. At each vertex $v$, send one unit from $\angnode_v$ to each corner of rotation $+1$ and one unit from each corner of rotation $-1$ back to $\angnode_v$. The latter case occurs only at degree two, where the reverse angular arc exists. The sector sizes sum to four at each vertex, so these flows meet the vertex supplies.

\smallskip
\noindent\begin{minipage}[c]{.65\linewidth}
\emph{Internal faces.} Consider an internal face with corners $x_1,\ldots,x_k$ in traversal order. Let $\rho_i$ be the rotation at $x_i$, $p_i$ the memory flow from $x_i$ to $x_{i+1}$, and $z_i$ the radial flow at $x_i$, with indices modulo $k$. For $\varphi$, conservation at the corners and at the collector gives
\[
  \underbrace{\rho_i}_{\text{rotation}}+
  \underbrace{p_{i-1}}_{\text{inflow}}=
  \underbrace{p_i+z_i}_{\text{outflow}}\quad(1\leq i\leq k),\qquad \sum_i z_i=4.
\]
\end{minipage}\hfill
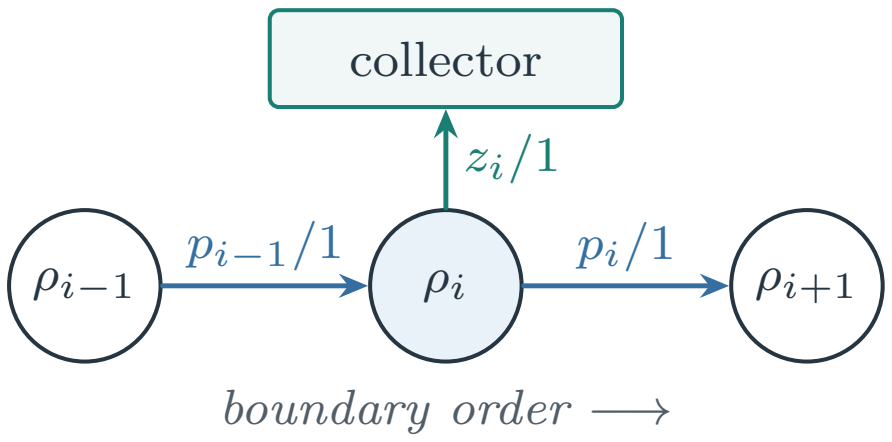
\begin{minipage}[c]{.33\linewidth}
  \centering\cornerflowdiagram{internal}{1}
\end{minipage}\par
\smallskip
\noindent Summing around the cycle cancels every $p_i$, including $p_k$ at corners $k$ and $1$ (\cref{fig:bits}(b)). Hence $\sum_i\rho_i=\sum_i z_i=4$. By \cref{le:9}, the face word is cyclic noFF. Conversely, for each internal face of the subdivided representation, take the values $p_i,z_i$ constructed in the proof of \cref{le:9}. They respect the capacities and give conservation at every corner. Since the face has rotation four, summing the corner equations gives the required collector demand of four.

\smallskip
\noindent\begin{minipage}[c]{.65\linewidth}
\emph{Outer face.} We still index the corners in boundary order. The memory and radial arcs are reversed, so $p_i$ flows from $x_{i+1}$ to $x_i$ and $z_i$ enters $x_i$ from the collector. The angular arcs still contribute $\rho_i$. Since the collector supplies four units, we have
\[
  \underbrace{\rho_i}_{\text{rotation}}+
  \underbrace{p_i+z_i}_{\text{inflow}}=
  \underbrace{p_{i-1}}_{\text{outflow}}\quad(1\leq i\leq k),\qquad \sum_i z_i=4.
\]
\end{minipage}\hfill\outercornerdiagram{1}\par
\smallskip
\noindent Summing gives $\sum_i\rho_i=-\sum_i z_i=-4$. Rewriting the corner equation as $-\rho_i+p_{i-1}=p_i+z_i$ lets us apply \cref{le:9} to the negated rotations. Since negation exchanges $T$ and $F$, this gives both directions for cyclic noTT.

\emph{Bend cost.} By \cref{le:tamassia,le:convex}, the flow $\varphi$ therefore yields a bend-free convex orthogonal representation of $G^*$. Suppressing the virtual vertices preserves the face words and leaves a bend at each non-flat virtual vertex. After we cancel opposing flows on the angular arcs, each such vertex uses one reverse angular arc of cost one and each flat virtual vertex uses none. Hence the number of bends is at most the cost of $\varphi$. Conversely, the flow constructed from $\mathcal R$ is integral and feasible, and its cost equals the number of bends of $\mathcal R$.
\end{proof}

\subsection{Algorithm and Proof of \texorpdfstring{\cref{th:1}}{Theorem 1.1}}\label[section]{sec:3.4}

\paragraph{Algorithm.} We construct the network $N$ of \cref{de:11}. To test feasibility and minimize the number of bends in a single call, we add artificial arcs to $N$ as follows. Let $B$ be the total positive supply and let $\Gamma=\sum_e u_e c_e$, where $u_e$ and $c_e$ are the capacity and cost of each original arc $e$. We fix a spanning tree of the underlying undirected graph of $N$ and add two opposite artificial arcs along each tree edge, each of capacity $B$ and cost $\Gamma+1$.

We compute a minimum-cost flow in the augmented network. If it is fractional, we round it to an integral optimum~\cite{rounding}. For rounding only, we form a circulation by adding a node that sends the prescribed amount to each supply node and receives the prescribed amount from each demand node. These auxiliary flows are integral, so rounding leaves them fixed. If the integral flow uses any artificial arc, we report infeasibility. Otherwise, we construct a representation from the flows on the angular arcs as in \cref{le:12}.

\begin{proof}[Proof of \cref{th:1}]
\emph{Feasibility and optimality.} The artificial arcs alone can route all supplies. Across each tree edge we send the net supply on one side towards the other side, reversing direction if the sum is negative. The amount is at most $B$, so the augmented network is feasible.

Every feasible flow of $N$ costs at most $\Gamma$. An integral flow using any artificial arc costs at least $\Gamma+1$. Thus an integral optimum of the augmented network uses an artificial arc exactly when $N$ is infeasible. Otherwise, its restriction to $N$ is optimal. By \cref{le:10,le:12}, feasibility of $N$ is equivalent to the existence of a convex orthogonal representation of $G$, and the minimum integral cost equals the minimum number of bends.

\emph{Running time.} There are at most $2n$ real edges and five subdivision vertices per edge. Thus $N$ has $O(n)$ nodes and arcs. All its arcs have unit capacity and cost zero or one. Its positive supplies sum to $O(n)$. The network is planar: draw each memory cycle just inside its face, its collector and radial arcs on the face side of that cycle, and its angular arcs between the cycle and the incident graph vertices. The same construction applies in the outer face on the sphere.

The artificial arcs can be drawn alongside the tree, so the network stays planar, and $B,\Gamma=O(n)$. If a solver requires a simple graph, we subdivide each arc by a zero-supply vertex, give both parts the original capacity, and put the cost on one part.

\emph{Solvers.} The exact minimum-cost flow algorithm of van den Brand et al.~\cite{vdbrand} handles directed networks with $m$ arcs and polynomially bounded integral data in deterministic time $m^{1+o(1)}$. On planar networks with such data the algorithm of Dong et al.~\cite{dong} takes randomized expected time $\widetilde O(n)$. The rounding step, when needed, takes $O(n\log n)$ time~\cite{rounding}. Testing the artificial arcs and constructing the representation take $O(n)$ time.
\end{proof}

\begin{remark}
The combinatorial algorithm of Cornelsen and Karrenbauer~\cite[Theorem~3]{ref3}, applied to the original network after a planar feasibility test~\cite{planarmax}, takes deterministic time $O(n^{3/2}\log n)$ because a feasible flow costs at most $\Gamma=O(n)$. The successive shortest path algorithm~\cite{ref14} takes $O(n^2\log n)$ time on the original network. The arc costs are nonnegative and each augmentation routes at least one unit of the $O(n)$ total positive supply in $O(n\log n)$ time.
\end{remark}

Applying \cref{th:1} with each of the $O(n)$ faces designated as outer, and retaining a minimum-cost feasible output, allows us to choose the outer face for a fixed rotation system. In every trial its boundary must enclose an orthogonally convex polygon. The expected bounds add by linearity of expectation.

If $G$ is triconnected, its underlying simple graph has a unique rotation system up to reflection~\cite{ref1}. For parallel edges joining $x$ and $y$, all other vertices lie in one face of the subgraph formed by these edges, since $G-\{x,y\}$ is connected. Thus the copies are consecutive at each endpoint and appear in opposite orders. Reflection and relabelling parallel edges preserve convexity and the number of bends. This gives the following.

\begin{corollary}\label[corollary]{co:14}
\um{If} the rotation system of $G$ is fixed, \um{then} a bend-minimum convex orthogonal representation of $G$ over all choices of the outer face can be computed, or its nonexistence reported, in deterministic time $n^{2+o(1)}$ or randomized expected time $\widetilde O(n^2)$. \um{If} $G$ is triconnected, \um{then} the same bounds hold over all planar embeddings.
\end{corollary}

\section{Series-Parallel Graphs}\label[section]{sec:4}

\begin{figure}[tbp]
\centering
\resizebox{.98\linewidth}{!}{%
\begin{tikzpicture}[cmap,cmap result/.append style={minimum height=11.8mm}]
\node[cmap object] (states) at (0,0)
  {\Cref{de:state}\\Tables $\exactcost_H$};
\node[cmap result] (interfaces) at (4.55,0)
  {\Cref{le:20,le:21,le:22}\\$O(1)$ states; substitution\\and valid restrictions};
\node[cmap result] (joins) at (9.1,0)
  {\Cref{le:23,le:24,le:25,le:26}\\Q-, S-, and P-transitions};
\node[cmap theorem] (algorithm) at (0,-1.52)
  {\Cref{th:28}\\All embeddings: $O(n)$ time};
\node[cmap result] (closure) at (4.55,-1.52)
  {\Cref{le:27,co:closure}\\Closure at every real edge};
\node[cmap object] (messages) at (9.1,-1.52)
  {\Cref{le:all-tables}\\Two passes in $O(n)$ time};
\draw[cmap dep] (states) -- (interfaces);
\draw[cmap dep] (interfaces) -- (joins);
\draw[cmap dep] (joins) -- (messages);
\draw[cmap dep] (messages) -- (closure);
\draw[cmap dep] (closure) -- (algorithm);
\end{tikzpicture}}
\caption{Main dependencies for series-parallel graphs (\cref{sec:4});
notation as in \cref{fig:map-plane}.}
\label{fig:map-sp}
\end{figure}
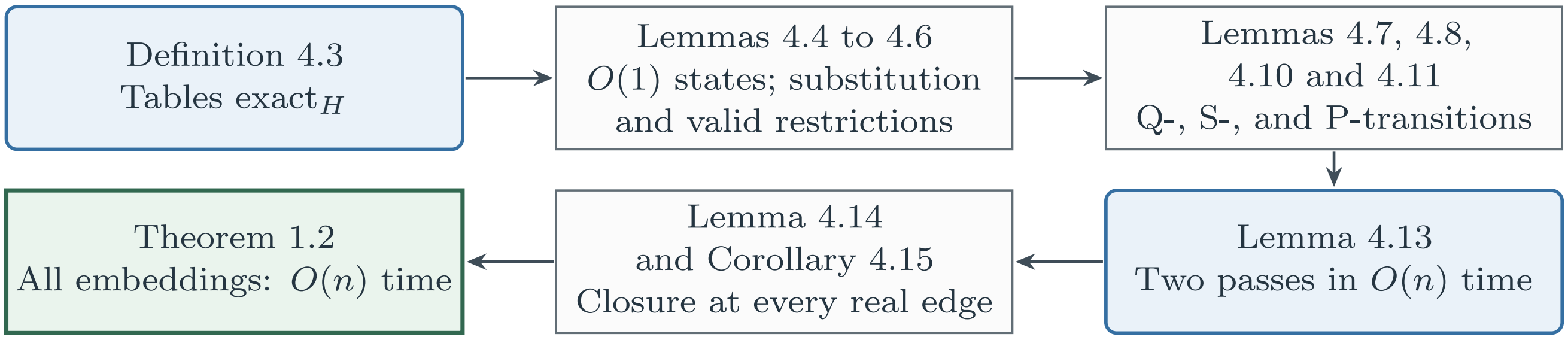

\begin{strategy}
We now choose the embedding of a series-parallel graph. Its SPQR-tree has no R-nodes (\cref{le:spqr}). As in earlier work on bend minimization~\cite{ref7,ref10}, we store a table for each expansion. What must a table entry tell us about the expansion? At the poles we need the order of the darts and the sectors between them. On each boundary path the rotation contributes to a face sum, while the first and last letters determine which turns may precede and follow the path. The forbidden pair depends on whether the path will belong to an internal face or to the outer face. \Cref{sec:4.1} shows that these data suffice. For S- and P-nodes we describe how to join the children, prove that the tests accept exactly the valid joins, and derive the table updates (\cref{sec:4.2,sec:4.3}). In \cref{sec:4.5} we use these updates to try every real edge on the outer face and prove \cref{th:28}. \Cref{fig:map-sp} shows how these steps fit together.
\end{strategy}

\subsection{Typed Interface States}\label[section]{sec:4.1}

\begin{strategy}
An expansion $H$ can have bridges. To see which of its facial boundaries are simple, consider $H+e_0$. In a regular embedding the reference edge $e_0$ leaves the internal faces of $H$ unchanged and separates the two boundary paths $L$ and $R$. These paths lie on distinct faces when we put back the rest of $G$~\cite{ref13}. We can therefore assign each path a type according to the face on which it lies.
\end{strategy}

\begin{observation}\label[observation]{le:boundary-faces}
\um{If} $H$ is an expansion or a proper S-interval with reference edge $e_0$, \um{then} $H+e_0$ has no cut vertex and each of its facial boundaries is a simple cycle or a cycle of two parallel edges. Every regular embedding of $H$ extends to a planar embedding of $G$. \um{If} the rest of $G$ lies in the outer face of $H$, \um{then} $L$ and $R$ lie on distinct faces of $G$.
\end{observation}
\begin{proof}
A cut vertex of $H+e_0$ would also separate $G$, which gives the first two claims. In a regular embedding of $H$, insert $e_0$ in the outer face. Replace it in a small disk by a planar drawing of the complementary side with both poles on the disk boundary (\cref{le:spqr}). This extends the embedding without prescribing any angles or bends. Whenever the complementary side lies in the outer face of $H$, a path through it between the poles separates $L$ and $R$ just as $e_0$ does.
\end{proof}

When we insert the rest of $G$ in the outer face of $H$, we give a boundary path \emph{type} $I$ if its face in $G$ is internal and \emph{type} $O$ if it is the outer face; the type decides which test the path must pass. Before the expansion is attached to the rest of $G$, both paths lie on its outer face, so the types describe their future faces. We write the types of $L$ and $R$ as $II$, $IO$, or $OI$; the combination $OO$ does not occur, since $L$ and $R$ lie on distinct faces of $G$ by \cref{le:boundary-faces}. We call $IO$ and $OI$ the \emph{mixed types}. Recall that a cap is a pair $FF$; when the enclosing polygon is convex, the cyclic word of the outer face has exactly four caps by \cref{le:4}(a). Hence a path of type $O$ has at most four.
\begin{definition}[{regular partial representations}]\label[definition]{de:19}
A \emph{regular partial representation} of an expansion $H$ is an orthogonal representation of $H$ with a regular embedding, whose internal faces are convex, together with a type $II$, $IO$, or $OI$ for its paths $L,R$, such that a path of type $I$ is linear noFF and a path of type $O$ is linear noTT with at most four caps. It is not required to extend to a representation of $G$.
\end{definition}

A linear word is \emph{admissible} for a type if it satisfies the condition of that type in \cref{de:19}. By \cref{le:4}, the summary of a nonempty word admissible for type $O$ determines its number of caps.

\begin{definition}[{states and tables}]\label[definition]{de:state}
	A \emph{state} of $H$ consists of a port record at each pole, a type $II$, $IO$, or $OI$, and a summary for each of $L$ and $R$, such that
	\begin{enumerate}
		\item at each pole, the port record has positive integer sector sizes summing to four, with the darts of $H$ consecutive; the port records determine the outer sectors $\alpha_u,\alpha_v$;
		\item the summary of each of $L$ and $R$ is realizable, that is, some linear word admissible for the type of that path has this rotation and these first and last letters;
		\item the rotations satisfy $\rot(L)+\rot(R)+(2-\alpha_u)+(2-\alpha_v)=-4$.
	\end{enumerate}
	A regular partial representation $\mathcal H$ of $H$ \emph{has} state $q$ if its type and boundary summaries agree with $q$ and the following condition holds at each pole $x$. In the port record of $q$ at $x$, the darts of $H$ have the same order and inside sectors as in $\mathcal H$, and the remaining sectors sum to the size $\alpha_x$ of its outer sector.
	For a state $q$, the \emph{exact table entry} $\exactcost_H(q)\in\mathbb N\cup\{\infty\}$ is the minimum cost of a regular partial representation of $H$ with state $q$, and $\infty$ if there is none.
\end{definition}

An empty summary has rotation zero and no end letters. A nonempty summary of rotation zero still specifies both letters. The second condition tests the two summaries separately. It need not be possible to realize them together in $H$, which is why a state can have infinite cost.

A regular partial representation may have several states if an outer sector admits different subdivisions. It may have none if an outer sector is too small to accommodate the outside darts. Its port records are those of a specified state.

\begin{figure}[tbp]
\centering
\resizebox{.84\linewidth}{!}{%
\begingroup%
\definecolor{flink}{HTML}{253541}%
\definecolor{flblue}{HTML}{356FA2}%
\definecolor{florange}{HTML}{B36B2D}%
\definecolor{flmuted}{HTML}{637381}%
\definecolor{flpale}{HTML}{C4DBEF}%
\begin{tikzpicture}[yscale=0.925,x=.5cm,y=.5cm,line cap=round,line join=round,
  >={Stealth[length=1.35mm,width=1mm]},
  g/.style={flink,line width=.7pt},
  vert/.style={circle,fill=flink,inner sep=0pt,minimum size=3.6pt},
  bnd/.style={rectangle,draw=flink,fill=white,line width=.45pt,inner sep=0pt,minimum size=3.2pt},
  lab/.style={text=flink,font=\fontsize{8}{9}\selectfont,inner sep=0pt},
  let/.style={font=\fontsize{7}{8}\selectfont,inner sep=0pt},
  tn/.style={circle,draw=flink,fill=white,line width=.6pt,inner sep=0pt,minimum size=4.2mm,font=\fontsize{7}{8}\selectfont},
  tq/.style={circle,draw=flink,fill=white,line width=.5pt,inner sep=0pt,minimum size=3.2mm,font=\fontsize{6}{7}\selectfont},
  te/.style={flink,line width=.6pt}]
\fill[flpale] (0,2) -- (0,5) -- (8,5) -- (8,3) -- (5,3) -- (5,2) -- cycle;
\draw[flmuted,line width=.6pt,dash pattern=on 2pt off 1.3pt]
  (0,0) .. controls (-1.1,0.3) and (-1.1,1) .. (-1.1,2) -- (-1.1,5.2)
  .. controls (-1.1,5.8) and (-0.8,6.1) .. (-0.2,6.1) -- (8.2,6.1)
  .. controls (8.8,6.1) and (9.1,5.8) .. (9.1,5.2) -- (9.1,2)
  .. controls (9.1,1) and (9.1,0.3) .. (8,0)
  .. controls (6,1.1) and (2,1.1) .. (0,0);
\draw[g] (0,0) -- (8,0);
\draw[g] (0,0) -- (0,-3) -- (8,-3) -- (8,0);
\draw[g] (0,0) -- (0,2);
\draw[g] (0,2) -- (5,2) -- (5,3) -- (8,3);
\draw[g] (0,2) -- (0,5) -- (8,5) -- (8,3);
\draw[g] (8,3) -- (8,0);
\draw[->,flblue,line width=1.1pt] (0.25,0.3) -- (0.25,1.75) -- (5.25,1.75) -- (5.25,2.75) -- (7.75,2.75) -- (7.75,0.3);
\draw[->,florange,line width=1.1pt] (8.25,0.3) -- (8.25,5.25) -- (-0.25,5.25) -- (-0.25,0.3);
\node[let,text=flblue!92!figink] at (0.65,1.35) {$T$};
\node[let,text=flblue!92!figink] at (5.65,1.35) {$F$};
\node[let,text=flblue!92!figink] at (5.65,2.35) {$T$};
\node[let,text=flblue!92!figink] at (7.35,2.35) {$T$};
\node[let,text=florange!85!figink] at (8.6,5.6) {$F$};
\node[let,text=florange!85!figink] at (-0.6,5.6) {$F$};
\foreach \p in {(0,0),(8,0),(0,2),(8,3),(6.5,3),(4,5),(4,-3)} \node[vert] at \p {};
\foreach \p in {(5,2),(5,3),(0,5),(8,5),(0,-3),(8,-3)} \node[bnd] at \p {};
\node[lab,anchor=east] at (-0.45,0) {$u$};
\node[lab,anchor=west] at (8.45,0) {$v$};
\node[lab,anchor=east] at (-0.45,2) {$w$};
\node[lab,anchor=west] at (8.45,3) {$z$};
\node[lab,anchor=south] at (6.5,3.25) {$p$};
\node[lab,anchor=north] at (4,4.75) {$q$};
\node[lab,anchor=north] at (4,-3.25) {$c$};
\node[lab] at (2.5,3.5) {$H$};
\node[lab] at (6.5,1.6) {$f_R$};
\node[lab,text=flblue!92!figink] at (2.5,1.3) {$R$};
\node[lab,text=florange!85!figink] at (4,5.75) {$L$};
\node[lab,text=flmuted] at (4,7) {outer face};
\begin{scope}[shift={(11.4,9.3)}]
\draw[fig state] (-1.6,-4.0) rectangle (9.6,-10.6);
\node[fig heading] at (4,-4.5) {state of $H$};
\begin{scope}[shift={(1,-6.1)}]
  \draw[flink,line width=1.3pt] (0,0) -- (0,1.1);
  \draw[flmuted,line width=.6pt] (0,0) -- (1.1,0) (0,0) -- (0,-1.1);
  \node[vert] at (0,0) {};
  \node[let,text=flink] at (0.45,0.45) {$1$};
  \node[let,text=flink] at (0.45,-0.45) {$1$};
  \node[let,text=flink] at (-0.55,0) {$2$};
  \node[lab,align=center] at (0,-1.85) {port record\\at $u$};
\end{scope}
\begin{scope}[shift={(7,-6.1)}]
  \draw[flink,line width=1.3pt] (0,0) -- (0,1.1);
  \draw[flmuted,line width=.6pt] (0,0) -- (-1.1,0) (0,0) -- (0,-1.1);
  \node[vert] at (0,0) {};
  \node[let,text=flink] at (-0.45,0.45) {$1$};
  \node[let,text=flink] at (-0.45,-0.45) {$1$};
  \node[let,text=flink] at (0.55,0) {$2$};
  \node[lab,align=center] at (0,-1.85) {port record\\at $v$};
\end{scope}
  \draw[fig rule] (-1.1,-8.77) -- (9.1,-8.77);
\node[lab] at (4,-6.1) {type $OI$};
\node[lab,text=flblue!92!figink] at (4,-10.05) {$R=TFTT$: $\rot(R)$=2, first $T$, last $T$};
\node[lab,text=florange!85!figink] at (4,-9.35) {$L=FF$: $\rot(L)$=$-2$, first $F$, last $F$};
\node[lab,text=flmuted] at (4,-11.2) {four bends in $H$};
\end{scope}

\end{tikzpicture}%
\endgroup%
}
\caption{An expansion $H$ of a series-parallel graph and its state. The dashed curve bounds the disk of $H$. The paths $L$ and $R$ are orange and blue, respectively. Squares mark bends. Thick darts in the port records belong to $H$.}
\label{fig:sp-interface}
\end{figure}
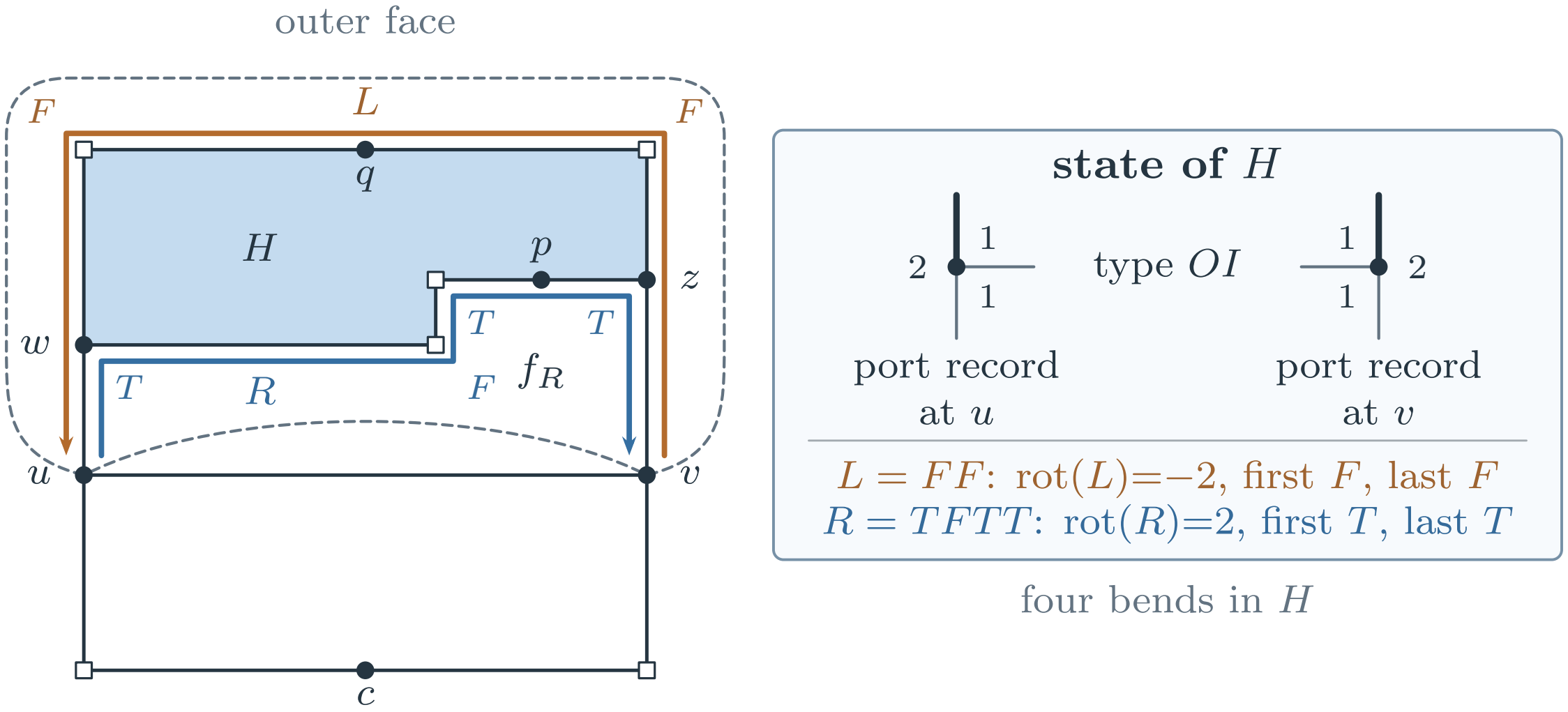

In \cref{fig:sp-interface}, $L$ lies on the outer face and $R$ on the internal face $f_R$, so the type is $OI$. Since $H$ has one dart at each pole, all sectors there lie outside $H$ and $\alpha_u=\alpha_v=1+1+2=4$.

The first and last letters determine whether a join creates a forbidden pair ($FF$ for type $I$, $TT$ for type $O$).

\begin{figure}[tbp]
\centering
\resizebox{.79\linewidth}{!}{%
\begingroup%
\definecolor{flink}{HTML}{253541}%
\definecolor{flblue}{HTML}{356FA2}%
\definecolor{florange}{HTML}{B36B2D}%
\definecolor{flmuted}{HTML}{637381}%
\definecolor{flpale}{HTML}{C4DBEF}%
\begin{tikzpicture}[yscale=0.95,x=.45cm,y=.552cm,line cap=round,line join=round,
  g/.style={flink,line width=.7pt},
  e/.style={flblue,line width=1.5pt},
  forbiddenPair/.style={florange,line width=1.5pt},
  probe/.style={flink!75,line width=.6pt,dash pattern=on 2pt off 1.3pt},
  vert/.style={circle,fill=flink,inner sep=0pt,minimum size=3.6pt},
  bnd/.style={rectangle,draw=flink,fill=white,line width=.45pt,inner sep=0pt,minimum size=3.2pt},
  lab/.style={text=flink,font=\fontsize{8}{9}\selectfont,inner sep=0pt},
  let/.style={font=\fontsize{7}{8}\selectfont,inner sep=0pt}]
\begin{scope}
\fill[flpale] (0,0) -- (0,3) -- (6,3) -- (6,4) -- (9,4) -- (9,0) -- cycle;
\draw[g] (6,3) -- (6,4) -- (9,4) -- (9,0) -- (0,0) -- (0,3);
\draw[e] (0,3) -- (6,3);
\draw[probe] (-0.8,2.415) -- (9.8,2.415);
\foreach \p in {(0,3),(6,3),(6,4),(9,4),(9,0),(0,0)} \node[vert] at \p {};
\node[lab,anchor=south] at (0,3.25) {$u$};
\node[lab,anchor=south] at (5.6,3.2) {$v$};
\node[let,text=flink] at (0.4,2.0) {$T$};
\node[let,text=flink] at (6.47,2.84) {$F$};
\node[let,text=flink] at (6.4,3.6) {$T$};
\node[let,text=flink] at (8.6,3.6) {$T$};
\node[let,text=flink] at (8.6,0.4) {$T$};
\node[let,text=flink] at (0.4,0.4) {$T$};
\node[lab] at (4.4,.85) {$f$};
\node[lab,fig band,minimum width=43mm,minimum height=10mm,align=center] at (4.5,-1.61) {word of $uv$: $\epsilon$\\[1pt] $f$ is convex};
\node[fig heading] at (4.5,5.22) {(a) Straight edge};
\end{scope}
\begin{scope}[xshift=6.3cm]
\fill[flpale] (0,0) -- (0,3) -- (3,3) -- (3,2) -- (6,2) -- (6,4) -- (9,4) -- (9,0) -- cycle;
\draw[g] (6,2) -- (6,4) -- (9,4) -- (9,0) -- (0,0) -- (0,3);
\draw[e] (0,3) -- (3,3) -- (3,2) -- (6,2);
\draw[forbiddenPair] (3,2) -- (6,2);
\draw[probe] (-0.8,2.415) -- (9.8,2.415);
\foreach \p in {(0,3),(6,2),(6,4),(9,4),(9,0),(0,0)} \node[vert] at \p {};
\foreach \p in {(3,3),(3,2)} \node[bnd] at \p {};
\node[lab,anchor=south] at (0,3.25) {$u$};
\node[lab,anchor=east] at (5.71,2.24) {$v$};
\node[let,text=flink] at (0.4,2.0) {$T$};
\node[let,text=flblue] at (2.40,2.715) {$T$};
\node[let,text=florange] at (2.6,1.6) {$F$};
\node[let,text=florange] at (6.4,1.6) {$F$};
\node[let,text=flink] at (6.4,3.6) {$T$};
\node[let,text=flink] at (8.6,3.6) {$T$};
\node[let,text=flink] at (8.6,0.4) {$T$};
\node[let,text=flink] at (0.4,0.4) {$T$};
\node[lab] at (4.4,.85) {$f$};
\node[lab,fig band,minimum width=43mm,minimum height=10mm,align=center] at (4.5,-1.61) {word of $uv$: $TF$\\[1pt] $f$ is not convex};
\node[fig heading] at (4.5,5.22) {(b) Two bends};
\end{scope}
\end{tikzpicture}%
\endgroup%
}
\caption{The boundary of $f$ with $uv$ (blue) straight in (a) and bent twice in (b). Squares mark bends. In (b) the dashed line meets $f$ in two disjoint segments.}
\label{fig:edge-states}
\end{figure}
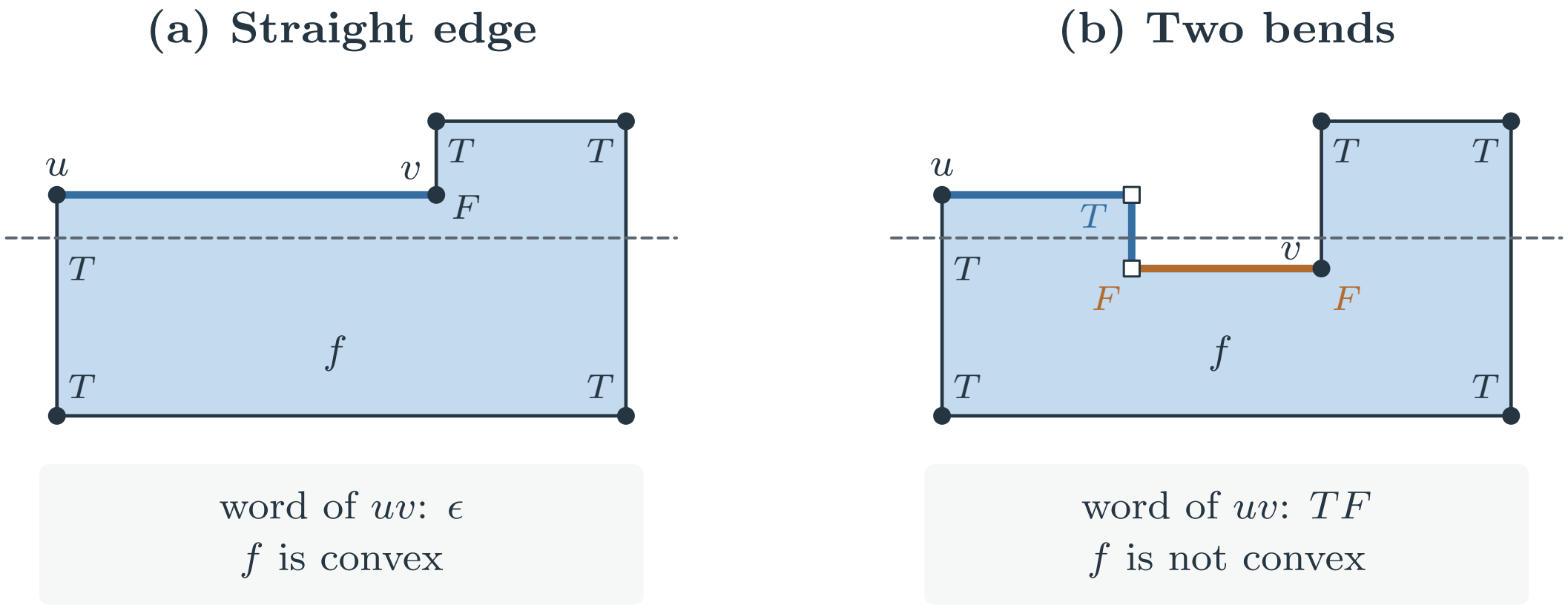

\begin{example}
In both drawings of \cref{fig:edge-states}, the two sides of the edge $uv$ both have rotation zero and the face $f$ has a reflex corner at $v$. In (a) both boundary words of $uv$ are empty and the cyclic word $FTTTTT$ of $f$ is noFF. In (b) both words are $TF$, since $\overline{TF}=TF$. The last $F$ on the side of $f$ and the reflex corner at $v$ form a forbidden pair $FF$.
\end{example}

To bound the number of states, it remains to bound the rotations of $L$ and $R$.

\begin{lemma}\label[lemma]{le:20}
\um{If} $\mathcal H$ is a regular partial representation of an expansion $H$ with poles $u,v$, \um{then}
\[
\underbrace{\rot(L)+\rot(R)}_{\text{boundary paths}}
+\underbrace{(2-\alpha_u)+(2-\alpha_v)}_{\text{pole visits}}=-4.
\]
Both rotations lie in $[-5,5]$, and in $[-1,1]$ for type $II$. These bounds hold for every state of $H$. The expansion $H$ has $O(1)$ states.
\end{lemma}
\begin{proof}
The outer walk of $\mathcal H$ consists of $L$, $R$, and the two pole visits, which contribute $2-\alpha_u$ and $2-\alpha_v$, also at a pole of internal degree one (\cref{le:tamassia}). Its rotation is $-4$, which gives the identity. By \cref{le:4}, a path of type $I$ has rotation at least $-1$, and a path of type $O$ has rotation in $[-5,1]$. Since $\alpha_u,\alpha_v\leq4$, the identity gives $\rot(L)+\rot(R)\leq0$; as each rotation is at least $-5$, each is at most $5$. For type $II$, the lower bound $-1$ gives the upper bound $1$. These bounds use only the identity and \cref{le:4}, so by \cref{de:state} they also hold for every state of $H$. Finally, a pole has at most four darts, so there are $O(1)$ port records at each pole, and the type, the rotations, and the first and last letters range over sets of constant size.
\end{proof}

The \emph{test} of type $I$ on a word, read as a linear or as a cyclic word, checks that it is noFF; the test of type $O$ checks that it is noTT and counts its caps. A \emph{context} of an expansion $H$ is a regular partial representation of an expansion containing $H$, or a convex orthogonal representation of $G$, in which $H$ is represented by a regular partial representation whose port records and types are those given by the context.

The next lemma shows that the rest of $G$ depends on $H$ only through its state; hence, for every state, it suffices to keep a representation of minimum cost.

\begin{lemma}\label[lemma]{le:21}
\leavevmode
\begin{enumerate}
\renewcommand{\theenumi}{(\alph{enumi})}
\renewcommand{\labelenumi}{\theenumi}
\item \um{If} $W$ is a concatenation of possibly empty words admissible for the same type, \um{then} their summaries determine the linear summary of $W$ and the outcomes of both the linear and cyclic tests for that type.
\item \um{If} a context $\mathcal R$ of $H$ uses $\mathcal H_1$ with state $q$, \um{then} any regular partial representation $\mathcal H_2$ of $H$ with state $q$ can replace $\mathcal H_1$. \um{If} $\mathcal R$ is a convex orthogonal representation of $G$, \um{then} so is the resulting representation $\mathcal R'$. Otherwise $\mathcal R'$ is a regular partial representation with the same state as $\mathcal R$. In either case, $\cost(\mathcal R')=\cost(\mathcal R)+\cost(\mathcal H_2)-\cost(\mathcal H_1)$.
\end{enumerate}
\end{lemma}
\begin{proof}
(a) For both types, the rotation of $W$ is the sum of the rotations of its factors, and the first and last letters of $W$ come from its first and last nonempty factors. If all factors are empty, $W=\epsilon$ and there are no joins to test. Two consecutive letters of $W$ either lie in the same factor or meet where two consecutive nonempty factors are joined; in the latter case they are the last letter of the first factor and the first letter of the second, which are given by the summaries. If $W$ is cyclic, its last and first letters are joined in the same way. For type $I$, the test checks that $W$ has no two consecutive letters $F$. No factor contains such a pair, so it suffices to check the joins. For type $O$, the test checks that $W$ has no two consecutive letters $T$ and counts the caps of $W$. As for type $I$, a pair $TT$ can occur only at a join. The caps of $W$ are the caps inside the factors, whose number follows from their summaries by \cref{le:4}(c), and the pairs $FF$ at the joins.

(b) Outside the disk of $H$ nothing changes. It suffices to check the sectors at the poles and the words of $L$ and $R$. The sectors at the poles are given by the port records, which are the same in $\mathcal H_1$ and $\mathcal H_2$; hence the sectors at every vertex still sum to four, and by \cref{le:spqr} the embedding remains planar. Each of $L$ and $R$ contributes a factor either to the cyclic word of a face or to a boundary path of the containing expansion. Its summary is unchanged. By (a), each such face keeps its rotation and passes its cyclic test, and every affected boundary path keeps its summary and remains admissible. The faces inside $H$ are those of $\mathcal H_2$, which are convex. Hence, by \cref{le:tamassia,le:convex}, $\mathcal R'$ is a convex orthogonal representation of $G$ if $\mathcal R$ is one, and a regular partial representation with the same state otherwise. Only the edges of $H$ have changed, so $\cost(\mathcal R')=\cost(\mathcal R)+\cost(\mathcal H_2)-\cost(\mathcal H_1)$.
\end{proof}

\begin{figure}[tbp]
\centering
\resizebox{.88\linewidth}{!}{%
\begingroup%
\definecolor{flink}{HTML}{253541}%
\definecolor{flblue}{HTML}{356FA2}%
\definecolor{florange}{HTML}{B36B2D}%
\definecolor{flmuted}{HTML}{637381}%
\definecolor{flpale}{HTML}{C4DBEF}%
\begin{tikzpicture}[yscale=0.93,x=.5cm,y=.5cm,line cap=round,line join=round,
  >={Stealth[length=1.35mm,width=1mm]},
  g/.style={flink,line width=.7pt},
  gm/.style={flmuted!60,line width=.7pt},
  vert/.style={circle,fill=flink,inner sep=0pt,minimum size=3.6pt},
  vertm/.style={circle,fill=flmuted!60,inner sep=0pt,minimum size=3.6pt},
  bnd/.style={rectangle,draw=flink,fill=white,line width=.45pt,inner sep=0pt,minimum size=3.2pt},
  lab/.style={text=flink,font=\fontsize{8}{9}\selectfont,inner sep=0pt},
  let/.style={font=\fontsize{7}{8}\selectfont,inner sep=0pt}]
\begin{scope}
\fill[flpale] (0,2) -- (0,5) -- (8,5) -- (8,3) -- (5,3) -- (5,2) -- cycle;
\draw[g] (0,0) -- (0,2) (0,2) -- (5,2) -- (5,3) -- (8,3) (0,2) -- (0,5) -- (8,5) -- (8,3) (8,3) -- (8,0);
\draw[gm] (0,0) -- (1.2,0) (0,0) -- (0,-1.0) (8,0) -- (9.2,0);
\draw[->,flblue,line width=1.1pt] (0.25,0.3) -- (0.25,1.75) -- (5.25,1.75) -- (5.25,2.75) -- (7.75,2.75) -- (7.75,0.3);
\draw[->,florange,line width=1.1pt] (8.25,0.3) -- (8.25,5.25) -- (-0.25,5.25) -- (-0.25,0.3);
\node[let,text=flblue!92!figink] at (0.65,1.35) {$T$};
\node[let,text=flblue!92!figink] at (5.65,1.35) {$F$};
\node[let,text=flblue!92!figink] at (5.65,2.35) {$T$};
\node[let,text=flblue!92!figink] at (7.35,2.35) {$T$};
\node[let,text=florange!85!figink] at (8.6,5.6) {$F$};
\node[let,text=florange!85!figink] at (-0.6,5.6) {$F$};
\foreach \p in {(0,0),(8,0),(0,2),(8,3),(6.5,3),(4,5)} \node[vert] at \p {};
\foreach \p in {(5,2),(5,3),(0,5),(8,5)} \node[bnd] at \p {};
\node[lab,anchor=east] at (-0.45,0) {$u$};
\node[lab,anchor=north west] at (8.2,-0.2) {$v$};
\node[lab,anchor=east] at (-0.45,2) {$w$};
\node[lab,anchor=west] at (8.45,3) {$z$};
\node[lab] at (2.5,3.5) {$H$};
\node[lab,text=flblue!92!figink] at (2.5,1.3) {$R$};
\node[lab,text=florange!85!figink] at (4,5.75) {$L$};
\draw[fig state] (-1.6,-1.8) rectangle (9.6,-8.6);
\node[fig heading] at (4,-2.35) {state of $H$};
\begin{scope}[shift={(1,-4.0)}]
  \draw[flink,line width=1.3pt] (0,0) -- (0,1.1);
  \draw[flmuted,line width=.6pt] (0,0) -- (1.1,0);
  \draw[flmuted,line width=.6pt] (0,0) -- (0,-1.1);
  \node[vert] at (0,0) {};
  \node[let,text=flink] at (0.45,0.45) {$1$};
  \node[let,text=flink] at (0.45,-0.45) {$1$};
  \node[let,text=flink] at (-0.55,0) {$2$};
  \node[lab,align=center] at (0,-1.85) {port record\\at $u$};
\end{scope}
\begin{scope}[shift={(7,-4.0)}]
  \draw[flink,line width=1.3pt] (0,0) -- (0,1.1);
  \draw[flmuted,line width=.6pt] (0,0) -- (1.1,0);
  \node[vert] at (0,0) {};
  \node[let,text=flink] at (0.45,0.45) {$1$};
  \node[let,text=flink] at (-0.5,-0.5) {$3$};
  \node[lab,align=center] at (0,-1.85) {port record\\at $v$};
\end{scope}
  \draw[fig rule] (-1.1,-6.59) -- (9.1,-6.59);
\node[lab] at (4,-4.0) {type $OI$};
\node[lab,text=florange!85!figink] at (4,-7.2) {$L=FF$: $\rot(L)$=$-2$, first $F$, last $F$};
\node[lab,text=flblue!92!figink] at (4,-7.95) {$R=TFTT$: $\rot(R)$=2, first $T$, last $T$};
\node[fig heading] at (4,-9.48) {(a) Expansion $H$};
\end{scope}
\begin{scope}[xshift=6.4cm]
\fill[flpale] (0,2) -- (0,5) -- (8,5) -- (8,3) -- (5,3) -- (5,2) -- cycle;
\draw[gm] (0,0) -- (0,2) (8,3) -- (8,0) (0,0) -- (1.2,0) (0,0) -- (0,-1.0) (8,0) -- (9.2,0);
\draw[g] (0,2) -- (5,2) -- (5,3) -- (8,3) (0,2) -- (0,5) -- (8,5) -- (8,3);
\draw[->,flblue,line width=1.1pt] (0.35,1.75) -- (5.25,1.75) -- (5.25,2.75) -- (7.65,2.75);
\draw[->,florange,line width=1.1pt] (8.25,2.85) -- (8.25,5.25) -- (-0.25,5.25) -- (-0.25,2.15);
\node[let,text=flblue!92!figink] at (5.65,1.35) {$F$};
\node[let,text=flblue!92!figink] at (5.65,2.35) {$T$};
\node[let,text=florange!85!figink] at (8.6,5.6) {$F$};
\node[let,text=florange!85!figink] at (-0.6,5.6) {$F$};
\foreach \p in {(0,0),(8,0)} \node[vertm] at \p {};
\foreach \p in {(0,2),(8,3),(6.5,3),(4,5)} \node[vert] at \p {};
\foreach \p in {(5,2),(5,3),(0,5),(8,5)} \node[bnd] at \p {};
\node[lab,text=flmuted] at (-0.75,0) {$u$};
\node[lab,text=flmuted,anchor=north west] at (8.2,-0.2) {$v$};
\node[lab,anchor=east] at (-0.45,2) {$w$};
\node[lab,anchor=west] at (8.45,3) {$z$};
\node[lab] at (2.5,3.5) {$H'$};
\node[lab,text=flblue!92!figink] at (2.5,1.3) {$R'$};
\node[lab,text=florange!85!figink] at (4,5.75) {$L'$};
\draw[fig state] (-1.6,-1.8) rectangle (9.6,-8.6);
\node[fig heading] at (4,-2.35) {state of $H'$};
\begin{scope}[shift={(1,-4.0)}]
  \draw[flink,line width=1.3pt] (0,0) -- (0,1.1);
  \draw[flink,line width=1.3pt] (0,0) -- (1.1,0);
  \draw[flmuted,line width=.6pt] (0,0) -- (0,-1.1);
  \node[vert] at (0,0) {};
  \node[let,text=flink] at (0.45,0.45) {$1$};
  \node[let,text=flink] at (0.45,-0.45) {$1$};
  \node[let,text=flink] at (-0.55,0) {$2$};
  \node[lab,align=center] at (0,-1.85) {port record\\at $w$};
\end{scope}
\begin{scope}[shift={(7,-4.0)}]
  \draw[flink,line width=1.3pt] (0,0) -- (0,1.1);
  \draw[flink,line width=1.3pt] (0,0) -- (-1.1,0);
  \draw[flmuted,line width=.6pt] (0,0) -- (0,-1.1);
  \node[vert] at (0,0) {};
  \node[let,text=flink] at (-0.45,0.45) {$1$};
  \node[let,text=flink] at (-0.45,-0.45) {$1$};
  \node[let,text=flink] at (0.55,0) {$2$};
  \node[lab,align=center] at (0,-1.85) {port record\\at $z$};
\end{scope}
  \draw[fig rule] (-1.1,-6.59) -- (9.1,-6.59);
\node[lab] at (4,-4.0) {type $OI$};
\node[lab,text=florange!85!figink] at (4,-7.2) {$L'=FF$: $\rot(L')$=$-2$, first $F$, last $F$};
\node[lab,text=flblue!92!figink] at (4,-7.95) {$R'=FT$: $\rot(R')$=0, first $F$, last $T$};
\node[fig heading] at (4,-9.48) {(b) Restriction to $H^{\prime}$};
\end{scope}
\end{tikzpicture}%
\endgroup%
}
\caption{(a) A representation of $H$ of type $OI$. (b) Its restriction to the descendant $H^\prime$ with poles $w,z$ and shaded internal face. Gray edges and stubs lie outside the expansion under consideration. Squares mark bends. The state appears below each drawing. Thick darts in the port records belong to the expansion.}
\label{fig:restriction}
\end{figure}
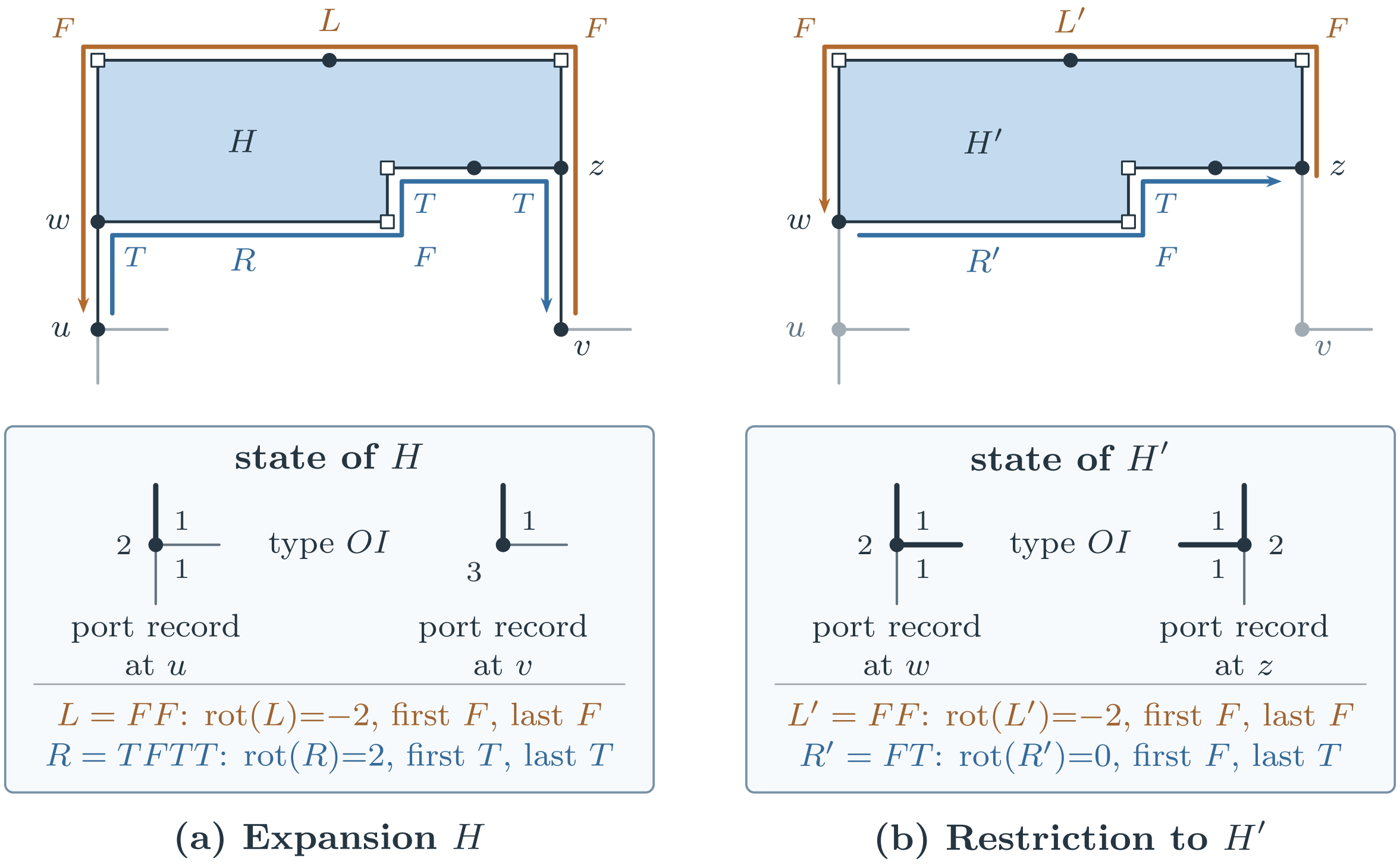

\begin{strategy}
Substitution lets us use a cheaper representation of a child in a given context. We also need to know that splitting an optimum at a pair of poles gives regular partial representations of the children. For this we follow the two boundary paths of each child in the original representation (\cref{fig:restriction}).
\end{strategy}

If $H$ is the expansion of $\mu\nu$, its children are the children of $\mu$ with respect to $\nu$. For a real edge $e$, we denote by $G-e$ the expansion whose reference edge is $e$.

The \emph{restriction} of a representation $\mathcal R$ to an expansion or proper S-interval $H'$ keeps the embedding, bends, and sectors inside $H'$ and merges the outside sectors at each pole into a single sector. This requires no state.

If $\mathcal R$ represents $G$ or comes with a state, we also read the port records before merging the sectors, marking the darts of $H'$. At a pole shared with the containing expansion, the port record of that expansion supplies the outside darts and sectors.

\begin{lemma}\label[lemma]{le:22}
\um{If} $\mathcal R$ is a regular partial representation of an expansion $H$ and $H'$ is either a child of $H$ or a proper S-interval formed by children of $H$, \um{then} the restriction of $\mathcal R$ to $H'$ is a regular partial representation of $H'$. The same holds if $\mathcal R$ is a convex orthogonal representation of $G$ and $H'=G-e$ for a real edge $e$ on its outer face. In both cases the boundary words of $H'$ are subwords of words of $\mathcal R$. A boundary path of $H'$ has type $O$ if it lies on a type-$O$ path of $\mathcal R$ or on the outer face of $G$, and type $I$ otherwise.
\end{lemma}

\begin{proof}
If $\mathcal R$ represents $H$, extend its embedding to $G$ by placing the rest of $G$ in the outer face of $H$ (\cref{le:boundary-faces}). We extend only the embedding. By \cref{le:spqr}, the rest of $G$ lies in one face of $H'$ with both poles on its boundary. This face contains the part outside $H$ and is therefore the outer face of the restriction to $H'$. For $H'=G-e$, the edge $e$ itself lies in that face. Thus the inherited embedding of $H'$ is regular.

Follow the outer walk of $H'$ along one of its boundary paths. Until the other pole is reached, the walk cannot switch faces of the containing representation, since only the poles meet the rest. If it runs along a boundary path of the containing expansion, it inherits the type of that path. Otherwise it runs along an internal face of $\mathcal R$ or the outer face of $G$ and has type $I$ or $O$, respectively. Restriction merges sectors only at the poles of $H'$, whose visits are omitted from the word of the path. Thus its word is precisely the subword read along this part of the boundary.

Finally, we check \cref{de:19}. The conditions on words pass to subwords: a subword of a noFF word is noFF, and a subword of a noTT word is noTT with no more caps. Hence each boundary path of $H'$ is admissible for its type. The internal faces of $H'$ are internal faces of $\mathcal R$, hence convex. If both boundary paths had type $O$, they would lie on the same type-$O$ path of $H$ or on the outer face of $G$. In either case they would lie on the same face of $G$, contrary to \cref{le:boundary-faces}. When $\mathcal R$ represents $G$ or has a specified state, the inherited port records, types and summaries thus give a state of $H'$ by \cref{de:state}.
\end{proof}

\subsection{Chains and Series Composition}\label[section]{sec:4.2}

\begin{strategy}
Neither a chain nor a series composition creates an internal face. For a chain we bound the length of the words we need to try (\cref{le:23}). For a series composition we describe the join at the common pole, prove that the boundary tests suffice (\cref{le:24}), and use them to compute the table (\cref{co:series}).
\end{strategy}

\paragraph{Chains.} A \emph{chain} is an expansion that is a path. Its internal vertices have degree two in $G$ and can turn at no cost. A single real edge is a chain without internal vertices. In the terminology of Didimo et al.~\cite{ref10}, maximal chains are represented by Q$^*$-nodes.

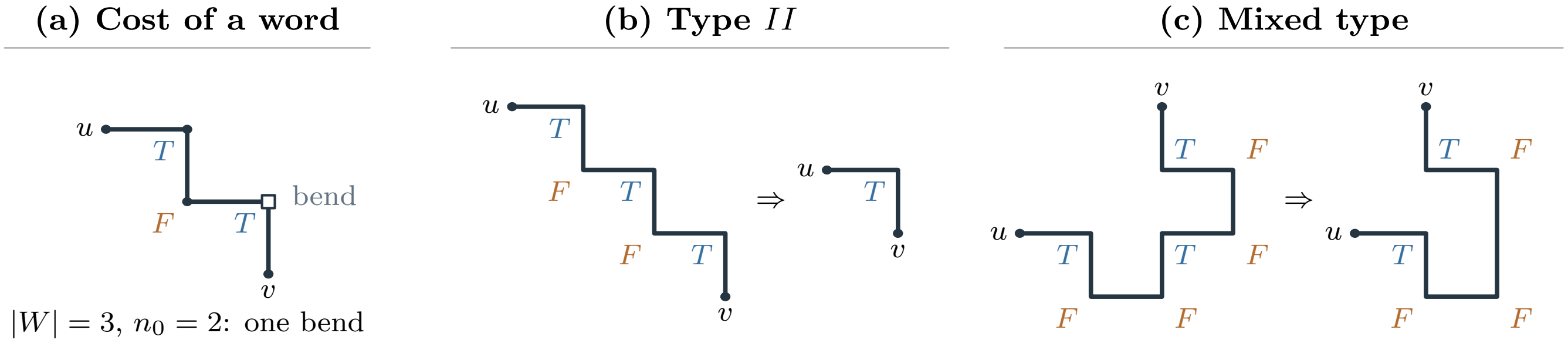
\begin{figure}[tbp]
\centering
\resizebox{\linewidth}{!}{%
\begingroup%
\definecolor{ink}{HTML}{253541}\definecolor{cF}{HTML}{B36B2D}\definecolor{cT}{HTML}{356FA2}\definecolor{muted}{HTML}{637381}%
\begin{tikzpicture}[yscale=0.89,x=1cm,y=1cm,line cap=round,line join=round,
  font=\fontsize{8}{9}\selectfont,
  every node/.style={inner sep=1pt}]
\draw[ink,line width=1.25pt] (0,0.8) -- (0.8,0.8) -- (0.8,0) -- (1.6,0) -- (1.6,-0.8);
\fill[ink] (0,0.8) circle[radius=.05] (1.6,-0.8) circle[radius=.05] (0.8,0.8) circle[radius=.05] (0.8,0) circle[radius=.05];
\node[text=cT,anchor=north east] at (0.72,0.72) {$T$};
\node[text=cF,anchor=north east] at (0.72,-0.08) {$F$};
\node[text=cT,anchor=north east] at (1.52,-0.08) {$T$};
\draw[ink,line width=1.25pt] (4,1.05) -- (4.7,1.05) -- (4.7,0.35) -- (5.4,0.35) -- (5.4,-0.35) -- (6.1,-0.35) -- (6.1,-1.05);
\fill[ink] (4,1.05) circle[radius=.05] (6.1,-1.05) circle[radius=.05];
\node[text=cT,anchor=north east] at (4.62,0.97) {$T$};
\node[text=cF,anchor=north east] at (4.62,0.27) {$F$};
\node[text=cT,anchor=north east] at (5.32,0.27) {$T$};
\node[text=cF,anchor=north east] at (5.32,-0.43) {$F$};
\node[text=cT,anchor=north east] at (6.02,-0.43) {$T$};
\draw[ink,line width=1.25pt] (7.1,0.35) -- (7.8,0.35) -- (7.8,-0.35);
\fill[ink] (7.1,0.35) circle[radius=.05] (7.8,-0.35) circle[radius=.05];
\node[text=cT,anchor=north east] at (7.72,0.27) {$T$};
\draw[ink,line width=1.25pt] (9,-0.35) -- (9.7,-0.35) -- (9.7,-1.05) -- (10.4,-1.05) -- (10.4,-0.35) -- (11.1,-0.35) -- (11.1,0.35) -- (10.4,0.35) -- (10.4,1.05);
\fill[ink] (9,-0.35) circle[radius=.05] (10.4,1.05) circle[radius=.05];
\node[text=cT,anchor=north east] at (9.62,-0.43) {$T$};
\node[text=cF,anchor=north east] at (9.62,-1.13) {$F$};
\node[text=cF,anchor=north west] at (10.48,-1.13) {$F$};
\node[text=cT,anchor=north west] at (10.48,-0.43) {$T$};
\node[text=cF,anchor=north west] at (11.18,-0.43) {$F$};
\node[text=cF,anchor=south west] at (11.18,0.43) {$F$};
\node[text=cT,anchor=south west] at (10.48,0.43) {$T$};
\draw[ink,line width=1.25pt] (12.3,-0.35) -- (13,-0.35) -- (13,-1.05) -- (13.7,-1.05) -- (13.7,0.35) -- (13,0.35) -- (13,1.05);
\fill[ink] (12.3,-0.35) circle[radius=.05] (13,1.05) circle[radius=.05];
\node[text=cT,anchor=north east] at (12.92,-0.43) {$T$};
\node[text=cF,anchor=north east] at (12.92,-1.13) {$F$};
\node[text=cF,anchor=north west] at (13.78,-1.13) {$F$};
\node[text=cF,anchor=south west] at (13.78,0.43) {$F$};
\node[text=cT,anchor=south west] at (13.08,0.43) {$T$};
\node[font=\fontsize{9}{10}\selectfont] at (0.8,1.99) {\textbf{(a) Cost of a word}};
\node[font=\fontsize{9}{10}\selectfont] at (5.85,1.99) {\textbf{(b) Type $II$}};
\node[font=\fontsize{9}{10}\selectfont] at (11.6,1.99) {\textbf{(c) Mixed type}};
\node at (6.55,0) {$\Rightarrow$};
\node at (11.75,0) {$\Rightarrow$};
\node[anchor=east] at (-0.08,0.8) {$u$};
\node[anchor=north] at (1.6,-0.88) {$v$};
\node[text=muted,anchor=west] at (1.79,0.07) {bend};
\node at (0.8,-1.35) {$|W|=3$, $n_0=2$: one bend};
\node[anchor=east] at (3.92,1.05) {$u$};
\node[anchor=north] at (6.1,-1.13) {$v$};
\node[anchor=east] at (7.02,0.35) {$u$};
\node[anchor=north] at (7.8,-0.43) {$v$};
\node[anchor=east] at (8.92,-0.35) {$u$};
\node[anchor=south] at (10.4,1.13) {$v$};
\node[anchor=east] at (12.22,-0.35) {$u$};
\node[anchor=south] at (13,1.13) {$v$};
  \node[rectangle,draw=ink,fill=white,inner sep=0pt,minimum size=3.6pt,line width=.7pt] at (1.6,0) {};
  \draw[fig rule] (-1,1.70)--(2.6,1.70) (3.4,1.70)--(8.3,1.70) (8.85,1.70)--(14.35,1.70);
\end{tikzpicture}%
\endgroup%
}
\caption{Chains in \cref{le:23}, with $R$ read from $u$ to $v$. (a) Two turns at internal vertices and one bend give $R=TFT$ and $L=FTF$. (b) Shortening $TFTFT$ to $T$ for type $II$. (c) Shortening $TFFTFFT$ to $TFFFT$ when $R$ has type $O$.}
\label{fig:chain}
\end{figure}

\begin{lemma}\label[lemma]{le:23}
\um{If} $H$ is a chain with $n_0$ internal vertices and $L=W$, \um{then} $R=\overline W$ and the minimum cost is $\max(0,|W|-n_0)$. Every finite entry $\exactcost_H(q)$ is attained with boundary words of length at most two for type $II$ and at most $\kappa+3$ for mixed type with $\kappa$ caps on the type-$O$ path. Each entry can be computed in $O(1)$ time.
\end{lemma}
\begin{proof}
At most $n_0$ letters of $W$ can occur at vertices, so at least $\max(0,|W|-n_0)$ bends are necessary. Place the first $\min(n_0,|W|)$ turns at successive internal vertices and any remaining turns on the last edge. Leave unused vertices flat. The other side reads $\overline W$ (\cref{fig:chain}(a)). The two sides have opposite rotations and each pole contributes $-2$, so \cref{le:tamassia} gives a representation attaining the bound.

Since the two words are obtained from each other by reversal and exchange of $T$ and $F$, preserving either summary preserves both. Shortening a word cannot increase the cost. For type $II$ both words alternate, so one of $\epsilon,T,F,TF,FT$ has the required summary on the side of $L$ (see \cref{fig:chain}(b)).

For a mixed type, work on the side of type $O$. Unless its word is $\epsilon$ or $T$, it contains an $F$. Since the word is noTT, each $T$ away from its ends lies in a factor $FTF$. Replacing $FTF$ by $F$ keeps the word noTT and preserves its rotation, its first and last letters, and its number of caps. Repeating this step leaves a single run of $F$ and possibly a $T$ at either end. With $\kappa$ caps the resulting word is $T^aF^{\kappa+1}T^b$, where $a,b\in\{0,1\}$ (see \cref{fig:chain}(c)). Its length is at most $\kappa+3\leq7$ by \cref{de:19}.
\end{proof}

\emph{Computing the table.} For each state $q$ we enumerate the words $W$ of length at most seven and keep those for which $L=W$ and $R=\overline W$ realize the state $q$. We take the minimum of $\max(0,|W|-n_0)$ over these words, or $\infty$ if none remains.

\begin{remark}
In this section, \cref{le:23} is applied only to single real edges, that is, with $n_0=0$: since every S-node has three neighbors, a longer chain is obtained from its edges by \cref{co:series}. We state it for chains with internal vertices because \cref{sec:5} needs this form for the children of R-nodes, and the bound on the length of the words is proved in the same way in both cases.
\end{remark}

\paragraph{Series Composition.} \phantomsection\label{guide:series}At an S-node with a fixed reference edge, the \emph{series composition} of its two children is their union. Joining the children creates two sectors at their common pole. On each boundary path we insert the contribution of the corresponding sector between the two child words. When a boundary path passes through a vertex $w$, the sector of $w$ in the face of the path has some size $\theta\in\{1,2,3\}$ and contributes the word $\tau(\theta)$ to the word of the path, where $\tau(1)=T$, $\tau(2)=\epsilon$, and $\tau(3)=F$.

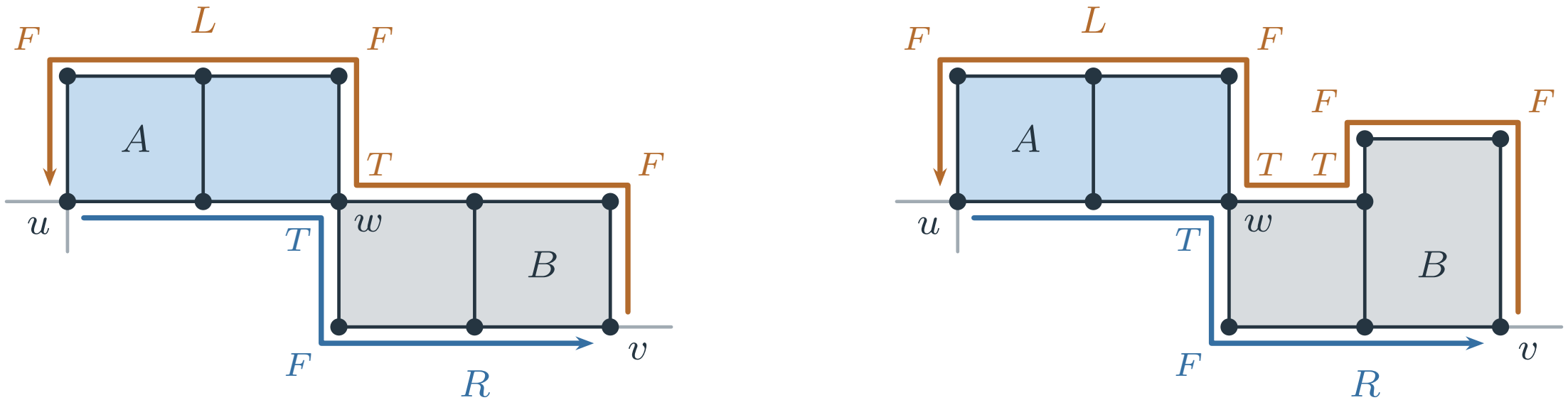
\begin{figure}[tbp]
\centering
\resizebox{\linewidth}{!}{%
\begingroup%
\definecolor{flink}{HTML}{253541}%
\definecolor{flblue}{HTML}{356FA2}%
\definecolor{florange}{HTML}{B36B2D}%
\definecolor{flmuted}{HTML}{637381}%
\definecolor{flpale}{HTML}{C4DBEF}%
\begin{tikzpicture}[yscale=0.925,x=1cm,y=1cm,line cap=round,line join=round,
  >={Stealth[length=1.35mm,width=1mm]},
  g/.style={flink,line width=.7pt},
  gm/.style={flmuted!60,line width=.7pt},
  vert/.style={circle,fill=flink,inner sep=0pt,minimum size=3.6pt},
  lab/.style={text=flink,font=\fontsize{8}{9}\selectfont,inner sep=0pt},
  let/.style={font=\fontsize{7}{8}\selectfont,inner sep=0pt}]
\begin{scope}[xshift=.64cm]
\fill[flpale] (0,0) -- (1,0) -- (1,1) -- (0,1) -- cycle;
\fill[flpale] (1,0) -- (2,0) -- (2,1) -- (1,1) -- cycle;
\fill[flmuted!25] (2,-1) -- (3,-1) -- (3,0) -- (2,0) -- cycle;
\fill[flmuted!25] (3,-1) -- (4,-1) -- (4,0) -- (3,0) -- cycle;
\draw[g] (4,-1) -- (4,0) -- (2,0) -- (2,1) -- (0,1) -- (0,0) (0,0) -- (2,0) -- (2,-1) -- (4,-1) (1,0) -- (1,1) (3,-1) -- (3,0);
\draw[gm] (0,0) -- (-0.45,0) (0,0) -- (0,-0.4) (4,-1) -- (4.45,-1);
\draw[->,flblue,line width=1.1pt] (0.12,-0.13) -- (1.87,-0.13) -- (1.87,-1.13) -- (3.88,-1.13);
\draw[->,florange,line width=1.1pt] (4.13,-0.88) -- (4.13,0.13) -- (2.13,0.13) -- (2.13,1.13) -- (-0.13,1.13) -- (-0.13,0.12);
\node[let,text=florange] at (4.3,0.3) {$F$};
\node[let,text=florange] at (2.3,0.3) {$T$};
\node[let,text=florange] at (2.3,1.3) {$F$};
\node[let,text=florange] at (-0.3,1.3) {$F$};
\node[let,text=flblue] at (1.7,-0.3) {$T$};
\node[let,text=flblue] at (1.7,-1.3) {$F$};
\foreach \p in {(0,0),(0,1),(1,0),(1,1),(2,-1),(2,0),(2,1),(3,-1),(3,0),(4,-1),(4,0)} \node[vert] at \p {};
\node[lab,anchor=north east] at (-0.12,-0.12) {$u$};
\node[lab,anchor=north west] at (4.12,-1.12) {$v$};
\node[lab,anchor=north west] at (2.1,-0.1) {$w$};
\node[lab] at (0.5,0.5) {$A$};
\node[lab] at (3.5,-0.5) {$B$};
\node[lab,text=florange] at (1,1.45) {$L$};
\node[lab,text=flblue] at (3,-1.45) {$R$};
\end{scope}
\begin{scope}[xshift=1.6cm]
\fill[flpale] (5.6,0) -- (6.6,0) -- (6.6,1) -- (5.6,1) -- cycle;
\fill[flpale] (6.6,0) -- (7.6,0) -- (7.6,1) -- (6.6,1) -- cycle;
\fill[flmuted!25] (7.6,-1) -- (8.6,-1) -- (8.6,0) -- (7.6,0) -- cycle;
\fill[flmuted!25] (8.6,-1) -- (9.6,-1) -- (9.6,0.5) -- (8.6,0.5) -- cycle;
\draw[g] (9.6,-1) -- (9.6,0.5) -- (8.6,0.5) -- (8.6,0) -- (7.6,0) -- (7.6,1) -- (5.6,1) -- (5.6,0) (5.6,0) -- (7.6,0) -- (7.6,-1) -- (9.6,-1) (6.6,0) -- (6.6,1) (8.6,-1) -- (8.6,0);
\draw[gm] (5.6,0) -- (5.15,0) (5.6,0) -- (5.6,-0.4) (9.6,-1) -- (10.05,-1);
\draw[->,flblue,line width=1.1pt] (5.72,-0.13) -- (7.47,-0.13) -- (7.47,-1.13) -- (9.48,-1.13);
\draw[->,florange,line width=1.1pt] (9.73,-0.88) -- (9.73,0.63) -- (8.47,0.63) -- (8.47,0.13) -- (7.73,0.13) -- (7.73,1.13) -- (5.47,1.13) -- (5.47,0.12);
\node[let,text=florange] at (9.9,0.8) {$F$};
\node[let,text=florange] at (8.3,0.8) {$F$};
\node[let,text=florange] at (8.3,0.3) {$T$};
\node[let,text=florange] at (7.9,0.3) {$T$};
\node[let,text=florange] at (7.9,1.3) {$F$};
\node[let,text=florange] at (5.3,1.3) {$F$};
\node[let,text=flblue] at (7.3,-0.3) {$T$};
\node[let,text=flblue] at (7.3,-1.3) {$F$};
\foreach \p in {(5.6,0),(5.6,1),(6.6,0),(6.6,1),(7.6,-1),(7.6,0),(7.6,1),(8.6,-1),(8.6,0),(8.6,0.5),(9.6,-1),(9.6,0.5)} \node[vert] at \p {};
\node[lab,anchor=north east] at (5.48,-0.12) {$u$};
\node[lab,anchor=north west] at (9.72,-1.12) {$v$};
\node[lab,anchor=north west] at (7.7,-0.1) {$w$};
\node[lab] at (6.1,0.5) {$A$};
\node[lab] at (9.1,-0.5) {$B$};
\node[lab,text=florange] at (6.6,1.45) {$L$};
\node[lab,text=flblue] at (8.6,-1.45) {$R$};
\end{scope}
\node[lab,text=florange!80!figink] at (2.64,-2.0) {$L=FTFF$: noTT};
\node[lab,text=flblue] at (2.64,-2.45) {$R=TF$: noFF};
\node[fig heading,text=figgreen!55!figink] at (2.64,-3.0) {(a) Accepted};
\node[lab,text=florange!80!figink] at (9.2,-2.0) {$L=FFTTFF$: contains $TT$};
\node[lab,text=flblue] at (9.2,-2.45) {$R=TF$: noFF};
\node[fig heading,text=figred] at (9.2,-3.0) {(b) Rejected};
\node[fig heading] at (5.92,-3.7) {(c) States for the accepted join};
\node[lab,fig state,inner sep=5pt,align=left,anchor=north west] (sA) at (-0.5,-4.1)
  {\textbf{State of $A$}\\[2pt]
   record at $u$: $(\mathsf h,1,\mathsf h,1,\mathsf g,1,\mathsf g,1)$\\
   record at $w$: $(\mathsf h,1,\mathsf h,1,\mathsf g,1,\mathsf g,1)$\\
   type $OI$\\
   $\rot(L_A)=-2$, first $F$, last $F$\\
   $\rot(R_A)=0$, empty};
\node[lab,fig state,inner sep=5pt,align=left,anchor=north west] (sB) at ([xshift=3mm]sA.north east)
  {\textbf{State of $B$}\\[2pt]
   record at $w$: $(\mathsf h,1,\mathsf h,1,\mathsf g,1,\mathsf g,1)$\\
   record at $v$: $(\mathsf h,1,\mathsf h,2,\mathsf g,1)$\\
   type $OI$\\
   $\rot(L_B)=-1$, first $F$, last $F$\\
   $\rot(R_B)=-1$, first $F$, last $F$};
\node[lab,fig state,fill=figpalegreen!27,draw=figgreen!70!figink,inner sep=5pt,align=left,anchor=north west] (sC) at ([xshift=3mm]sB.north east)
  {\textbf{State of $A\cup B$}\\[2pt]
   record at $u$: $(\mathsf h,1,\mathsf h,1,\mathsf g,1,\mathsf g,1)$\\
   record at $v$: $(\mathsf h,1,\mathsf h,2,\mathsf g,1)$\\
   type $OI$\\
   $\rot(L)=-2$, first $F$, last $F$\\
   $\rot(R)=0$, first $T$, last $F$};
\end{tikzpicture}%
\endgroup%
}
\caption{Series joins of type $OI$ at $w$, with $A$ in blue and $B$ in gray. Gray stubs at $u$ and $v$ belong to the rest of $G$. Panel (c) gives the states in (a), with port records as in \cref{fig:port-record}.}
\label{fig:series}
\end{figure}

Let $A$ and $B$ be the two children of an S-node, with poles $u,w$ and $w,v$, respectively. Since the skeleton is a triangle, every dart at $w$ belongs to $A$ or $B$. Let $\mathcal A$ and $\mathcal B$ be regular partial representations of $A$ and $B$ with the same type and compatible port records at $w$. We denote their gluing at $w$ by $\mathcal A\cdot\mathcal B$. The port records give the two sectors $\theta_L$ and $\theta_R$ between the blocks of darts of $A$ and $B$. On $L$ we go from $v$ to $u$ through $B$ and then $A$, and on $R$ from $u$ to $v$ through $A$ and then $B$. Thus
\[
L=\underbrace{L_B\,\tau(\theta_L)\,L_A}_{\text{via B then A}},\qquad R=\underbrace{R_A\,\tau(\theta_R)\,R_B}_{\text{via A then B}}.
\]
The representation $\mathcal A\cdot\mathcal B$ has the type of $\mathcal A$ and $\mathcal B$. For a state $q$ of $A\cup B$, $\mathcal A\cdot\mathcal B$ is \emph{accepted} for $q$ if $L$ and $R$ are admissible for this type and $\mathcal A\cdot\mathcal B$ has state $q$. Both joins in \cref{fig:series} have $\theta_L=\theta_R=1$. In (b), however, the last letter of $L_B$ and the turn at $w$ form a forbidden pair $TT$ on $L$.

\begin{lemma}\label[lemma]{le:24}
\um{If} $A$ and $B$ are the children of an S-node and $q$ is a state of $A\cup B$, \um{then} the regular partial representations of $A\cup B$ with state $q$ are exactly the series compositions $\mathcal A\cdot\mathcal B$ accepted for $q$. Each such composition has cost $\cost(\mathcal A)+\cost(\mathcal B)$.
\end{lemma}

\begin{proof}
Gluing at $w$ is possible since the port records are compatible, and it preserves all internal faces of $A$ and $B$. The sectors at $w$ sum to four, and every internal face still has rotation four.

By \cref{le:tamassia}, the outer walk has rotation $-4$ and the result is an orthogonal representation. Its poles $u,v$ lie on its outer face, and its boundary paths are $L$ and $R$. Hence, if the result is accepted for $q$, it is a regular partial representation of $A\cup B$ with state $q$; see \cref{fig:series}(a), and \cref{fig:series}(b) for a result that is not accepted.

Conversely, by \cref{le:22}, a regular partial representation of $A\cup B$ with state $q$ restricts to regular partial representations of $A$ and $B$ with the type of $q$ and compatible port records at $w$, say $\mathcal A$ and $\mathcal B$; it equals $\mathcal A\cdot\mathcal B$, which is accepted for $q$. Since $A$ and $B$ have disjoint edge sets, the costs add.
\end{proof}

\emph{Computing the table.} By \cref{le:24}, $\exactcost_{A\cup B}(q)$ is the minimum of $\exactcost_A(q_A)+\exactcost_B(q_B)$ over the pairs of states $q_A,q_B$ for which $\mathcal A\cdot\mathcal B$ is accepted for $q$, where $\mathcal A$ and $\mathcal B$ have states $q_A$ and $q_B$. By \cref{le:21}(a), whether a pair is accepted depends only on $q_A$ and $q_B$, and by \cref{le:20} there are $O(1)$ such pairs. We obtain the following.

\begin{corollary}\label[corollary]{co:series}
\um{If} $A$ and $B$ are the two children of an S-node, \um{then} the table of $A\cup B$ can be computed from the tables of $A$ and $B$ in $O(1)$ time.
\end{corollary}

The next subsections apply the same principle to P-nodes and to closure at a real edge.

\subsection{Parallel Composition}\label[section]{sec:4.3}

\begin{strategy}
At a P-node the children lie side by side between $u$ and $v$. By \cref{le:spqr} we may try every order of the two or three children from the side of $L$ to the side of $R$. The order determines which paths meet on a new face and which form the boundary paths of the parent.

Only the two extreme paths remain on the boundary of the parent. Between consecutive children the two facing paths and the sectors at $u$ and $v$ form a new internal face. Its word must have rotation four and be cyclic noFF (\cref{le:tamassia,le:convex}). We describe the join and prove the test correct for two children (\cref{le:25}) and then for three (\cref{le:26}). Both cases give a constant-time table update (\cref{co:parallel}).
\end{strategy}

Let $u,v$ be the poles at a P-node. For each order of the children from the side of $L$ to the side of $R$, we first check the port records at both poles. The darts outside the parent must form a single block at each pole. Reading counterclockwise immediately after that block, we require the child blocks in the chosen order at $v$ and in reverse order at $u$.

\paragraph{Two Children.} Let $A,B$ be the children of a P2-node. Let $\mathcal A$ and $\mathcal B$ be regular partial representations of $A$ and $B$ with compatible port records at both poles. We denote by $\mathcal A\parallel\mathcal B$ the result of gluing them at $u$ and $v$, with $A$ on the side of $L$ and $B$ on the side of $R$. Then the parent has $L=L_A$ and $R=R_B$, and a new internal face lies between $A$ and $B$; let $\theta_x$ be its sector at a pole $x$, as given by the port records. On the new face, $R_A$ runs from $u$ to $v$ and $L_B$ from $v$ to $u$, as on the outer walks of $A$ and $B$; hence the word of the new face is
\[
W_{12}=\underbrace{R_A}_{\text{right boundary of A}}\,\underbrace{\tau(\theta_v)}_{\text{join at v}}\,\underbrace{L_B}_{\text{left boundary of B}}\,\underbrace{\tau(\theta_u)}_{\text{join at u}}.
\]
We still need the size of the outer sector of the parent at each pole. The four quarter-turns at $x$ are shared by the sectors inside $A$ and $B$ at $x$, $\theta_x$, and the outer sector of the parent; hence
\[
\underbrace{\alpha_{\rm parent}(x)}_{\text{parent outer sector}}+\underbrace{\theta_x}_{\text{new face sector}}=\underbrace{\alpha_A(x)}_{\text{A's outer sector}}+\underbrace{\alpha_B(x)}_{\text{B's outer sector}}-4.
\]
The paths $R_A$ and $L_B$ on the new face have type $I$, while $L_A$ and $R_B$ have the types of $L$ and $R$. For a state $q$ of $A\cup B$, $\mathcal A\parallel\mathcal B$ is \emph{accepted} for $q$ if the new face is a convex internal face, that is, $W_{12}$ has rotation four (\cref{le:tamassia}) and is cyclic noFF (\cref{le:convex}), and $\mathcal A\parallel\mathcal B$ has state $q$.

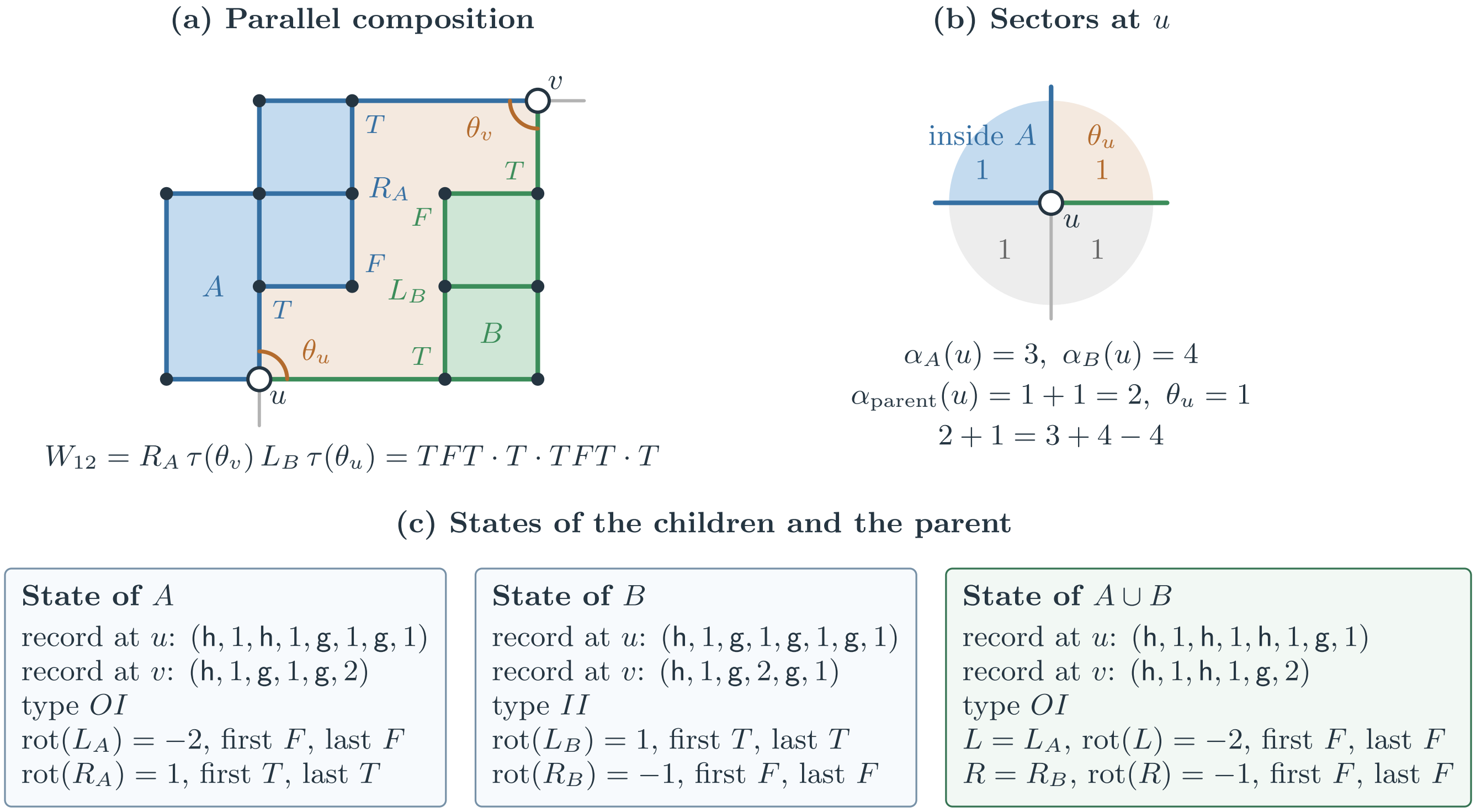
\begin{figure}[tbp]
	\centering
	\resizebox{\linewidth}{!}{%
		\begingroup%
		\definecolor{flink}{HTML}{253541}%
		\definecolor{flblue}{HTML}{356FA2}%
		\definecolor{flpale}{HTML}{C4DBEF}%
		\definecolor{florange}{HTML}{B36B2D}%
		\definecolor{flgreen}{HTML}{3C8D5A}%
		\definecolor{flgpale}{HTML}{CFE6D6}%
		\begin{tikzpicture}[x=1cm,y=1cm,line cap=round,line join=round,
			ga/.style={flblue,line width=1.4pt},
			gb/.style={flgreen,line width=1.4pt},
			stub/.style={black!30,line width=1pt},
			vert/.style={circle,fill=flink,inner sep=0pt,minimum size=4pt},
			pole/.style={circle,draw=flink,fill=white,line width=1pt,inner sep=0pt,minimum size=7pt},
			lab/.style={text=flink,font=\fontsize{9}{10}\selectfont,inner sep=0pt},
			let/.style={font=\bfseries\fontsize{8}{9}\selectfont,inner sep=0pt}]
\begin{scope}[xshift=1.15cm]
			\fill[florange!15] (0,0) -- (0,1) -- (1,1) -- (1,3) -- (3,3) -- (3,2) -- (2,2) -- (2,0) -- cycle;
			\fill[flpale] (-1,0) rectangle (0,2);
			\fill[flpale] (0,1) rectangle (1,3);
			\fill[flgpale] (2,0) rectangle (3,2);
			\draw[ga] (0,0) -- (-1,0) -- (-1,2) -- (0,2) (0,0) -- (0,3) -- (3,3) (0,1) -- (1,1) -- (1,3) (0,2) -- (1,2);
			\draw[gb] (0,0) -- (3,0) -- (3,3) (3,2) -- (2,2) -- (2,0) (2,1) -- (3,1);
			\draw[stub] (0,0) -- (0,-0.5) (3,3) -- (3.5,3);
			\draw[florange,line width=1.2pt] (0.3,0) arc[start angle=0,end angle=90,radius=0.3];
			\draw[florange,line width=1.2pt] (2.7,3) arc[start angle=180,end angle=270,radius=0.3];
			\node[lab,text=florange] at (0.62,0.3) {$\theta_u$};
			\node[lab,text=florange] at (2.38,2.7) {$\theta_v$};
			\node[let,text=flblue] at (0.25,0.75) {$T$};
			\node[let,text=flblue] at (1.25,1.25) {$F$};
			\node[let,text=flblue] at (1.25,2.75) {$T$};
			\node[let,text=flgreen] at (2.75,2.25) {$T$};
			\node[let,text=flgreen] at (1.75,1.75) {$F$};
			\node[let,text=flgreen] at (1.75,0.25) {$T$};
			\node[lab,text=flblue] at (1.4,2.05) {$R_A$};
			\node[lab,text=flgreen] at (1.6,0.95) {$L_B$};
			\node[lab,text=flblue] at (-0.5,1) {$A$};
			\node[lab,text=flgreen] at (2.5,0.5) {$B$};
			\foreach \p in {(-1,0),(-1,2),(0,1),(1,1),(0,2),(1,2),(0,3),(1,3),
				(2,0),(3,0),(2,1),(3,1),(2,2),(3,2)} \node[vert] at \p {};
			\node[pole] at (0,0) {};
			\node[pole] at (3,3) {};
			\node[lab,anchor=north west] at (0.1,-0.12) {$u$};
			\node[lab,anchor=south west] at (3.1,3.12) {$v$};
			\node[lab] at (1,-0.85) {$W_{12}=R_A\,\tau(\theta_v)\,L_B\,\tau(\theta_u)=TFT\cdot T\cdot TFT\cdot T$};
			\node[fig heading] at (1,3.86) {(a) Parallel composition};
\end{scope}
			\begin{scope}[shift={(9.68,1.9)}]
				\fill[flpale] (0,0) -- (0,1.1) arc[start angle=90,end angle=180,radius=1.1] -- cycle;
				\fill[florange!15] (0,0) -- (1.1,0) arc[start angle=0,end angle=90,radius=1.1] -- cycle;
				\fill[black!7] (0,0) -- (-1.1,0) arc[start angle=180,end angle=360,radius=1.1] -- cycle;
				\draw[ga] (-1.25,0) -- (0,0) -- (0,1.25);
				\draw[gb] (0,0) -- (1.25,0);
				\draw[stub] (0,0) -- (0,-1.25);
				\node[pole] at (0,0) {};
				\node[lab,anchor=north west] at (0.12,-0.12) {$u$};
				\node[lab,text=flblue,align=center,anchor=east] at (-0.15,0.55) {inside $A$\\$1$};
				\node[lab,text=florange,align=center] at (0.55,0.55) {$\theta_u$\\$1$};
				\node[lab,text=black!60] at (-0.5,-0.5) {$1$};
				\node[lab,text=black!60] at (0.5,-0.5) {$1$};
				\node[lab,align=center] at (0,-2.06) {$\alpha_A(u)=3,\ \alpha_B(u)=4$\\[2pt]$\alpha_{\rm parent}(u)=1+1=2,\ \theta_u=1$\\[2pt]$2+1=3+4-4$};
				\node[fig heading] at (0,1.96) {(b) Sectors at $u$};
			\end{scope}
			\node[fig heading] at (5.94,-1.57) {(c) States of the children and the parent};
			\node[lab,fig state,inner sep=5pt,align=left,anchor=north west] (sA) at (-1.6,-2.03)
				{\textbf{State of $A$}\\[2pt]
				 record at $u$: $(\mathsf h,1,\mathsf h,1,\mathsf g,1,\mathsf g,1)$\\
				 record at $v$: $(\mathsf h,1,\mathsf g,1,\mathsf g,2)$\\
				 type $OI$\\
				 $\rot(L_A)=-2$, first $F$, last $F$\\
				 $\rot(R_A)=1$, first $T$, last $T$};
			\node[lab,fig state,inner sep=5pt,align=left,anchor=north west] (sB) at ([xshift=3mm]sA.north east)
				{\textbf{State of $B$}\\[2pt]
				 record at $u$: $(\mathsf h,1,\mathsf g,1,\mathsf g,1,\mathsf g,1)$\\
				 record at $v$: $(\mathsf h,1,\mathsf g,2,\mathsf g,1)$\\
				 type $II$\\
				 $\rot(L_B)=1$, first $T$, last $T$\\
				 $\rot(R_B)=-1$, first $F$, last $F$};
			\node[lab,fig state,fill=figpalegreen!27,draw=figgreen!70!figink,inner sep=5pt,align=left,anchor=north west] (sC) at ([xshift=3mm]sB.north east)
				{\textbf{State of $A\cup B$}\\[2pt]
				 record at $u$: $(\mathsf h,1,\mathsf h,1,\mathsf h,1,\mathsf g,1)$\\
				 record at $v$: $(\mathsf h,1,\mathsf h,1,\mathsf g,2)$\\
				 type $OI$\\
				 $L=L_A$, $\rot(L)=-2$, first $F$, last $F$\\
				 $R=R_B$, $\rot(R)=-1$, first $F$, last $F$};
		\end{tikzpicture}%
		\endgroup%
	}
	\caption{(a) A parallel composition of $A$ (blue) and $B$ (green) at a P2-node. Orange marks the sectors of the new face at the poles and gray stubs belong to the rest of $G$. (b) The four quarter-turns at $u$. (c) The states of the children and the parent, with port records as in \cref{fig:port-record}.}
	\label{fig:parallel}
\end{figure}

\begin{example}
In \cref{fig:parallel}(a), $\theta_u=\theta_v=1$ and the word $TFT\cdot T\cdot TFT\cdot T$ of the new face has rotation four and is cyclic noFF. The parent inherits $L_A=FTFF$ and $R_B=F$, which are admissible for type $OI$.
\end{example}

For each order of the children, we try the sector assignments of \cref{fig:p2-sectors} at both poles and keep only those that agree with the full port records of the children. We then apply the acceptance test above.

\begin{lemma}\label[lemma]{le:25}
\um{If} $A$ and $B$ are the children of a P2-node and $q$ is a state of $A\cup B$, \um{then} the regular partial representations of $A\cup B$ with state $q$ are exactly the parallel compositions $\mathcal A\parallel\mathcal B$ and $\mathcal B\parallel\mathcal A$ accepted for $q$. Each such composition has cost $\cost(\mathcal A)+\cost(\mathcal B)$.
\end{lemma}
\begin{proof}
We consider $\mathcal A\parallel\mathcal B$; the case $\mathcal B\parallel\mathcal A$ is symmetric, with $A$ and $B$ exchanged.

We first list the sectors at a pole $x$. Let $d_A$ and $d_B$ be the internal degrees of $A$ and $B$ at $x$, and let $d_{\rm out}$ be the number of darts of $G$ at $x$ outside $A\cup B$. Each of $A$, $B$, and the rest of $G$ has at least one dart at $x$, so the possible triples $(d_A,d_B,d_{\rm out})$ are $(1,1,1)$, $(1,1,2)$, $(1,2,1)$, and $(2,1,1)$. In the first case $x$ has degree three, and in the other cases it has degree four. The possible sectors at $x$ are shown in \cref{fig:p2-sectors}.

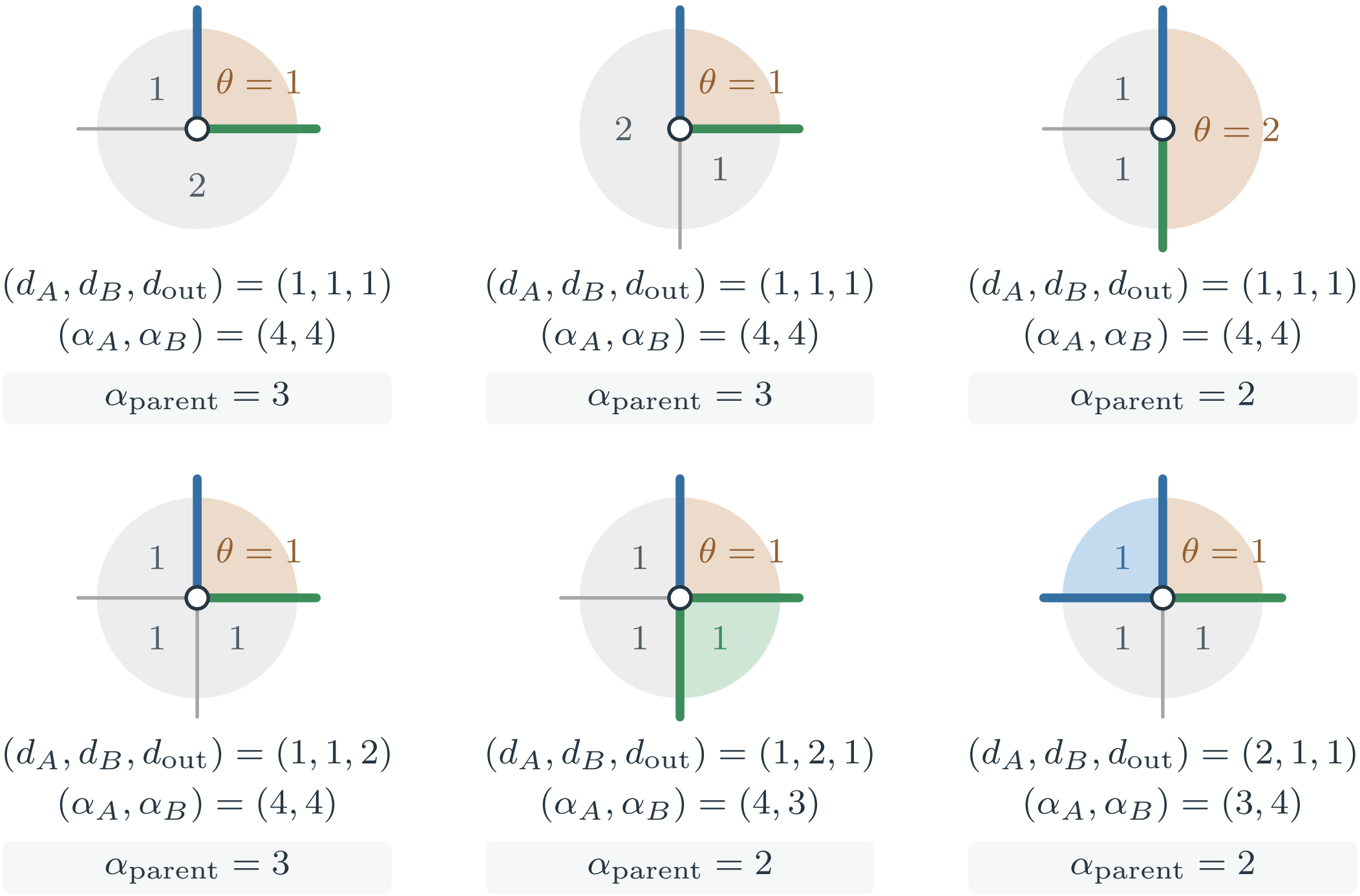
\begin{figure}[tbp]
\centering
\resizebox{.79\linewidth}{!}{%
\begingroup%
\definecolor{flink}{HTML}{253541}%
\definecolor{flblue}{HTML}{356FA2}%
\definecolor{flpale}{HTML}{C4DBEF}%
\definecolor{florange}{HTML}{B36B2D}%
\definecolor{flgreen}{HTML}{3C8D5A}%
\definecolor{flgpale}{HTML}{CFE6D6}%
\begin{tikzpicture}[x=1cm,y=1cm,line cap=round,line join=round,
  da/.style={flblue,line width=2pt},
  db/.style={flgreen,line width=2pt},
  dg/.style={black!35,line width=.8pt},
  pole/.style={circle,draw=flink,fill=white,line width=.8pt,inner sep=0pt,minimum size=5pt},
  lab/.style={text=flink,font=\fontsize{8}{9}\selectfont,inner sep=0pt},
  sec/.style={font=\fontsize{8}{9}\selectfont,inner sep=0pt}]
\begin{scope}[shift={(0,0)}]
\fill[florange!25] (0,0) -- (0:0.8) arc[start angle=0,end angle=90,radius=0.8] -- cycle;
\node[sec,text=florange!78!figink,anchor=west] at (0.14,0.38) {$\theta=1$};
\fill[black!7] (0,0) -- (90:0.8) arc[start angle=90,end angle=180,radius=0.8] -- cycle;
\node[sec,text=figink!80] at (-0.32,0.32) {$1$};
\fill[black!7] (0,0) -- (180:0.8) arc[start angle=180,end angle=360,radius=0.8] -- cycle;
\node[sec,text=figink!80] at (-0.00,-0.45) {$2$};
\draw[da] (0,0) -- (90:0.95);
\draw[db] (0,0) -- (0:0.95);
\draw[dg] (0,0) -- (180:0.95);
\node[pole] at (0,0) {};
\node[lab] at (0,-1.25) {$(d_A,d_B,d_{\rm out})=(1,1,1)$};
\node[lab] at (0,-1.65) {$(\alpha_A,\alpha_B)=(4,4)$};
\node[lab,fig band,minimum width=31mm,minimum height=4.2mm] at (0,-2.15) {$\alpha_{\rm parent}=3$};
\end{scope}
\begin{scope}[shift={(3.85,0)}]
\fill[florange!25] (0,0) -- (0:0.8) arc[start angle=0,end angle=90,radius=0.8] -- cycle;
\node[sec,text=florange!78!figink,anchor=west] at (0.14,0.38) {$\theta=1$};
\fill[black!7] (0,0) -- (90:0.8) arc[start angle=90,end angle=270,radius=0.8] -- cycle;
\node[sec,text=figink!80] at (-0.45,0.00) {$2$};
\fill[black!7] (0,0) -- (270:0.8) arc[start angle=270,end angle=360,radius=0.8] -- cycle;
\node[sec,text=figink!80] at (0.32,-0.32) {$1$};
\draw[da] (0,0) -- (90:0.95);
\draw[db] (0,0) -- (0:0.95);
\draw[dg] (0,0) -- (270:0.95);
\node[pole] at (0,0) {};
\node[lab] at (0,-1.25) {$(d_A,d_B,d_{\rm out})=(1,1,1)$};
\node[lab] at (0,-1.65) {$(\alpha_A,\alpha_B)=(4,4)$};
\node[lab,fig band,minimum width=31mm,minimum height=4.2mm] at (0,-2.15) {$\alpha_{\rm parent}=3$};
\end{scope}
\begin{scope}[shift={(7.7,0)}]
\fill[black!7] (0,0) -- (90:0.8) arc[start angle=90,end angle=180,radius=0.8] -- cycle;
\node[sec,text=figink!80] at (-0.32,0.32) {$1$};
\fill[black!7] (0,0) -- (180:0.8) arc[start angle=180,end angle=270,radius=0.8] -- cycle;
\node[sec,text=figink!80] at (-0.32,-0.32) {$1$};
\fill[florange!25] (0,0) -- (270:0.8) arc[start angle=270,end angle=450,radius=0.8] -- cycle;
\node[sec,text=florange!78!figink] at (0.59,0) {$\theta=2$};
\draw[da] (0,0) -- (90:0.95);
\draw[db] (0,0) -- (270:0.95);
\draw[dg] (0,0) -- (180:0.95);
\node[pole] at (0,0) {};
\node[lab] at (0,-1.25) {$(d_A,d_B,d_{\rm out})=(1,1,1)$};
\node[lab] at (0,-1.65) {$(\alpha_A,\alpha_B)=(4,4)$};
\node[lab,fig band,minimum width=31mm,minimum height=4.2mm] at (0,-2.15) {$\alpha_{\rm parent}=2$};
\end{scope}
\begin{scope}[shift={(0,-3.74)}]
\fill[florange!25] (0,0) -- (0:0.8) arc[start angle=0,end angle=90,radius=0.8] -- cycle;
\node[sec,text=florange!78!figink,anchor=west] at (0.14,0.38) {$\theta=1$};
\fill[black!7] (0,0) -- (90:0.8) arc[start angle=90,end angle=180,radius=0.8] -- cycle;
\node[sec,text=figink!80] at (-0.32,0.32) {$1$};
\fill[black!7] (0,0) -- (180:0.8) arc[start angle=180,end angle=270,radius=0.8] -- cycle;
\node[sec,text=figink!80] at (-0.32,-0.32) {$1$};
\fill[black!7] (0,0) -- (270:0.8) arc[start angle=270,end angle=360,radius=0.8] -- cycle;
\node[sec,text=figink!80] at (0.32,-0.32) {$1$};
\draw[da] (0,0) -- (90:0.95);
\draw[db] (0,0) -- (0:0.95);
\draw[dg] (0,0) -- (180:0.95);
\draw[dg] (0,0) -- (270:0.95);
\node[pole] at (0,0) {};
\node[lab] at (0,-1.25) {$(d_A,d_B,d_{\rm out})=(1,1,2)$};
\node[lab] at (0,-1.65) {$(\alpha_A,\alpha_B)=(4,4)$};
\node[lab,fig band,minimum width=31mm,minimum height=4.2mm] at (0,-2.15) {$\alpha_{\rm parent}=3$};
\end{scope}
\begin{scope}[shift={(3.85,-3.74)}]
\fill[florange!25] (0,0) -- (0:0.8) arc[start angle=0,end angle=90,radius=0.8] -- cycle;
\node[sec,text=florange!78!figink,anchor=west] at (0.14,0.38) {$\theta=1$};
\fill[black!7] (0,0) -- (90:0.8) arc[start angle=90,end angle=180,radius=0.8] -- cycle;
\node[sec,text=figink!80] at (-0.32,0.32) {$1$};
\fill[black!7] (0,0) -- (180:0.8) arc[start angle=180,end angle=270,radius=0.8] -- cycle;
\node[sec,text=figink!80] at (-0.32,-0.32) {$1$};
\fill[flgpale] (0,0) -- (270:0.8) arc[start angle=270,end angle=360,radius=0.8] -- cycle;
\node[sec,text=flgreen] at (0.32,-0.32) {$1$};
\draw[da] (0,0) -- (90:0.95);
\draw[db] (0,0) -- (0:0.95);
\draw[db] (0,0) -- (270:0.95);
\draw[dg] (0,0) -- (180:0.95);
\node[pole] at (0,0) {};
\node[lab] at (0,-1.25) {$(d_A,d_B,d_{\rm out})=(1,2,1)$};
\node[lab] at (0,-1.65) {$(\alpha_A,\alpha_B)=(4,3)$};
\node[lab,fig band,minimum width=31mm,minimum height=4.2mm] at (0,-2.15) {$\alpha_{\rm parent}=2$};
\end{scope}
\begin{scope}[shift={(7.7,-3.74)}]
\fill[florange!25] (0,0) -- (0:0.8) arc[start angle=0,end angle=90,radius=0.8] -- cycle;
\node[sec,text=florange!78!figink,anchor=west] at (0.14,0.38) {$\theta=1$};
\fill[flpale] (0,0) -- (90:0.8) arc[start angle=90,end angle=180,radius=0.8] -- cycle;
\node[sec,text=flblue] at (-0.32,0.32) {$1$};
\fill[black!7] (0,0) -- (180:0.8) arc[start angle=180,end angle=270,radius=0.8] -- cycle;
\node[sec,text=figink!80] at (-0.32,-0.32) {$1$};
\fill[black!7] (0,0) -- (270:0.8) arc[start angle=270,end angle=360,radius=0.8] -- cycle;
\node[sec,text=figink!80] at (0.32,-0.32) {$1$};
\draw[da] (0,0) -- (90:0.95);
\draw[da] (0,0) -- (180:0.95);
\draw[db] (0,0) -- (0:0.95);
\draw[dg] (0,0) -- (270:0.95);
\node[pole] at (0,0) {};
\node[lab] at (0,-1.25) {$(d_A,d_B,d_{\rm out})=(2,1,1)$};
\node[lab] at (0,-1.65) {$(\alpha_A,\alpha_B)=(3,4)$};
\node[lab,fig band,minimum width=31mm,minimum height=4.2mm] at (0,-2.15) {$\alpha_{\rm parent}=2$};
\end{scope}
\end{tikzpicture}%
\endgroup%
}
\caption{Sectors at a pole $x$ of a P2-node. Blue and green mark the darts and inside sectors of $A$ and $B$, respectively. Orange marks the sector $\theta$ of the new face and gray marks darts and sectors outside $A\cup B$.}
\label{fig:p2-sectors}
\end{figure}

For $(1,1,1)$, one of the three sectors is flat and the other two have size one, giving the first three drawings in \cref{fig:p2-sectors}. Each remaining triple uses four darts, so all four sectors have size one. Every case satisfies $\alpha_{\rm parent}+\theta=\alpha_A+\alpha_B-4$.

\emph{Accepted results are representations.} Let $\mathcal A$ and $\mathcal B$ be regular partial representations of $A$ and $B$ with compatible port records at both poles, such that $\mathcal A\parallel\mathcal B$ is accepted for $q$. At each pole, read the child blocks immediately after the outside block. The port records give opposite orders at the two poles. Thus $\mathcal A\parallel\mathcal B$ has a planar embedding with both poles on the outer face. The sectors at every vertex sum to four: inside $A$ and $B$ this holds in $\mathcal A$ and $\mathcal B$, and at the poles the sectors are given by the port records, as in \cref{fig:p2-sectors}. The internal faces of $\mathcal A$ and $\mathcal B$ are unchanged. The new face has rotation four by the acceptance test. Thus every internal face has rotation four. By \cref{le:tamassia}, the outer walk has rotation $-4$ and $\mathcal A\parallel\mathcal B$ is an orthogonal representation of $A\cup B$. Its internal faces are convex: those of $\mathcal A$ and $\mathcal B$ by assumption, and the new face by \cref{le:convex}, since its word is cyclic noFF. Its paths are $L=L_A$ and $R=R_B$. Since $R_A$ and $L_B$ lie on an internal face, they have type $I$, so the parent types $II$, $IO$, $OI$ require the child types $(II,II)$, $(II,IO)$, $(OI,II)$ for $(A,B)$; hence $L$ and $R$ are admissible for the type of the parent. Therefore $\mathcal A\parallel\mathcal B$ is a regular partial representation of $A\cup B$, and its state is $q$ since it is accepted for $q$.

\emph{Representations are accepted results.} Let $\mathcal R$ be a regular partial representation of $A\cup B$ with state $q$. By \cref{le:22}, it restricts to regular partial representations $\mathcal A$ of $A$ and $\mathcal B$ of $B$ with the induced types and compatible port records at both poles. By \cref{le:spqr}, $A$ and $B$ appear in one of the two orders, so $\mathcal R$ equals $\mathcal A\parallel\mathcal B$ or $\mathcal B\parallel\mathcal A$. Its new face is a convex internal face and its state is $q$, so it is accepted for $q$.

Finally, $A$ and $B$ have disjoint edge sets, so the costs add.
\end{proof}

\begin{strategy}
With two children, a single new face appears between them. With three children the situation is more rigid: every pole has four darts, so all angles at the poles are right angles, and two new faces appear, one between each pair of consecutive children. The tables are combined as for two children, now checking both new faces; only the two outer children contribute a path to the boundary of the parent.
\end{strategy}

\paragraph{Three Children.} Let $A,B,C$ be the children of a P3-node. Three children and the rest of $G$ use four darts at each pole, so each of them has one dart there, all sectors at the poles have size one, every child has outer sector four, and the parent has outer sector two. For each of the six orders $X,Y,Z$ of the children, from the side of $L$ to the side of $R$, we glue regular partial representations $\mathcal X,\mathcal Y,\mathcal Z$ of the children with compatible port records at both poles, in this order, and denote the result by $\mathcal X\parallel\mathcal Y\parallel\mathcal Z$. It creates two new internal faces, and the words of the new faces and the paths of the parent are
\[
\begin{aligned}
W_{12}&=\underbrace{R_X\,T\,L_Y\,T}_{\text{first internal face}}, &\qquad W_{23}&=\underbrace{R_Y\,T\,L_Z\,T}_{\text{second internal face}},\\[4pt]
L&=\underbrace{L_X}_{\text{exposed left path}}, & R&=\underbrace{R_Z}_{\text{exposed right path}}.
\end{aligned}
\]
The paths on the new faces have type $I$, while $L_X$ has the type of $L$ and $R_Z$ has the type of $R$. We consider only parent types $IO$ and $OI$, which require the child types $(II,II,IO)$ and $(OI,II,II)$, respectively. For a parent state $q$, we apply the same acceptance test as for two children, checking both new faces and requiring the resulting state to be $q$.

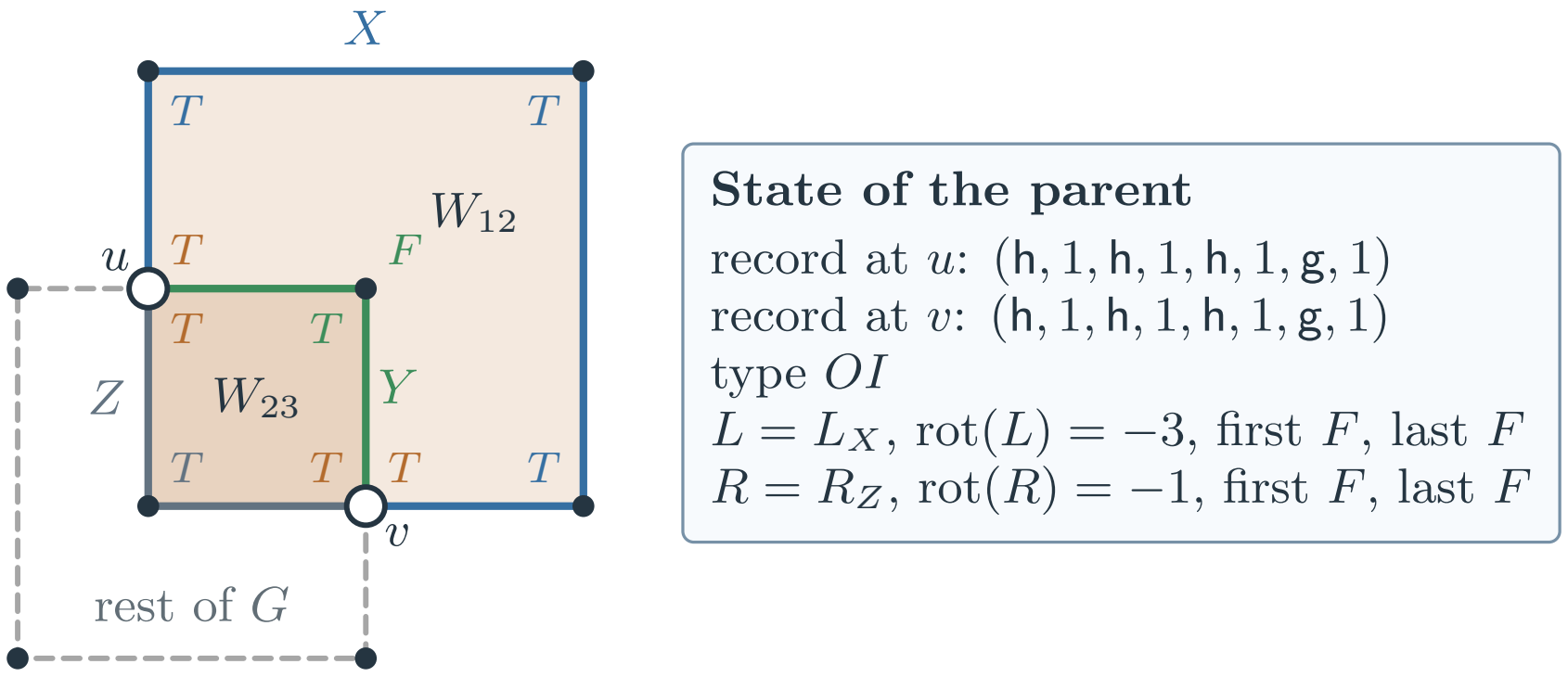
\begin{figure}[tbp]
\centering
\resizebox{.63\linewidth}{!}{%
\begingroup%
\definecolor{flink}{HTML}{253541}%
\definecolor{flblue}{HTML}{356FA2}%
\definecolor{florange}{HTML}{B36B2D}%
\definecolor{flgreen}{HTML}{3C8D5A}%
\definecolor{flmuted}{HTML}{637381}%
\begin{tikzpicture}[x=1.4cm,y=1.4cm,line cap=round,line join=round,
  vert/.style={circle,fill=flink,inner sep=0pt,minimum size=4pt},
  pole/.style={circle,draw=flink,fill=white,line width=1pt,inner sep=0pt,minimum size=7pt},
  lab/.style={text=flink,font=\fontsize{9}{10}\selectfont,inner sep=0pt},
  let/.style={font=\bfseries\fontsize{8}{9}\selectfont,inner sep=0pt}]
\fill[florange!15] (0,0) -- (0,1) -- (2,1) -- (2,-1) -- (1,-1) -- (1,0) -- cycle;
\fill[florange!30] (0,0) rectangle (1,-1);
\draw[black!35,line width=1pt,dash pattern=on 3pt off 2pt] (0,0) -- (-0.6,0) -- (-0.6,-1.7) -- (1,-1.7) -- (1,-1);
\draw[flblue,line width=1.4pt] (0,0) -- (0,1) -- (2,1) -- (2,-1) -- (1,-1);
\draw[flgreen,line width=1.4pt] (0,0) -- (1,0) -- (1,-1);
\draw[flmuted,line width=1.4pt] (0,0) -- (0,-1) -- (1,-1);
\node[let,text=flblue] at (0.18,0.82) {$T$};
\node[let,text=flblue] at (1.82,0.82) {$T$};
\node[let,text=flblue] at (1.82,-0.82) {$T$};
\node[let,text=florange] at (1.18,-0.82) {$T$};
\node[let,text=flgreen] at (1.18,0.18) {$F$};
\node[let,text=florange] at (0.18,0.18) {$T$};
\node[let,text=flgreen] at (0.82,-0.18) {$T$};
\node[let,text=florange] at (0.82,-0.82) {$T$};
\node[let,text=flmuted] at (0.18,-0.82) {$T$};
\node[let,text=florange] at (0.18,-0.18) {$T$};
\node[lab] at (1.5,0.35) {$W_{12}$};
\node[lab] at (0.5,-0.5) {$W_{23}$};
\foreach \p in {(0,1),(2,1),(2,-1),(1,0),(0,-1),(-0.6,0),(-0.6,-1.7),(1,-1.7)} \node[vert] at \p {};
\node[pole] at (0,0) {};
\node[pole] at (1,-1) {};
\node[lab,anchor=south east] at (-0.08,0.08) {$u$};
\node[lab,anchor=north west] at (1.08,-1.08) {$v$};
\node[lab,text=flblue] at (1,1.2) {$X$};
\node[lab,text=flgreen] at (1.15,-0.45) {$Y$};
\node[lab,text=flmuted,anchor=east] at (-0.1,-0.5) {$Z$};
\node[lab,text=figink!72] at (0.2,-1.45) {rest of $G$};
\node[lab,fig state,inner sep=5pt,align=left,anchor=west] at (2.45,-0.25)
  {\textbf{State of the parent}\\[2pt]
   record at $u$: $(\mathsf h,1,\mathsf h,1,\mathsf h,1,\mathsf g,1)$\\
   record at $v$: $(\mathsf h,1,\mathsf h,1,\mathsf h,1,\mathsf g,1)$\\
   type $OI$\\
   $L=L_X$, $\rot(L)=-3$, first $F$, last $F$\\
   $R=R_Z$, $\rot(R)=-1$, first $F$, last $F$};
\end{tikzpicture}%
\endgroup%
}
\caption{A P3-node with children in the order $X,Y,Z$. Orange letters mark turns at the poles and dashed edges belong to the rest of $G$. The box gives the state of the parent, with port records as in \cref{fig:port-record}.}
\label{fig:p3}
\end{figure}

\begin{example}
In \cref{fig:p3}, the words $W_{12}=TTT\cdot T\cdot F\cdot T$ and $W_{23}=TTTT$ both have rotation four and are cyclic noFF. The parent has $L=FFF$ and $R=F$, both admissible for type $OI$.
\end{example}

\begin{lemma}\label[lemma]{le:26}
\um{If} $A,B,C$ are the children of a P3-node and $q$ is a state of the parent, \um{then} the regular partial representations of the parent with state $q$ are exactly the parallel compositions $\mathcal X\parallel\mathcal Y\parallel\mathcal Z$ accepted for $q$ over the six orders $X,Y,Z$ of $A,B,C$. Each such composition has cost $\cost(\mathcal X)+\cost(\mathcal Y)+\cost(\mathcal Z)$.
\end{lemma}
\begin{proof}
Since $\alpha_u=\alpha_v=2$, we have $\rot(L)+\rot(R)=-4$ by \cref{le:20}. This excludes type $II$, since each type-$I$ path has rotation at least $-1$ (\cref{le:4}(b)).

The proof of \cref{le:25} applies with two new internal faces. In an accepted composition, both $W_{12}$ and $W_{23}$ have rotation four and are cyclic noFF, and the child types make $L_X$ and $R_Z$ admissible. Conversely, restricting a regular partial representation of the parent with state $q$ to its children gives compatible port records and the required types in one of the six orders (\cref{le:22,le:spqr}). Both faces pass the test because they are convex. The costs add since the children are edge-disjoint.
\end{proof}

\emph{Computing the table.} By \cref{le:25,le:26}, the table entry of the union of the children of a P-node for a state $q$ is the minimum, over the at most six orders and over the states of the children for which the glued representation is accepted for $q$, of the sum of their table entries. By \cref{le:21}(a), whether a combination is accepted depends only on the order and on the states of the children, and by \cref{le:20} every child has $O(1)$ states. We obtain the following.

\begin{corollary}\label[corollary]{co:parallel}
\um{If} $\mu$ is a P-node, \um{then} the table of the union of the children of $\mu$ can be computed from the tables of the children in $O(1)$ time.
\end{corollary}

\subsection{Algorithm and Proof of \texorpdfstring{\cref{th:28}}{Theorem 1.2}}\label[section]{sec:4.5}

\begin{strategy}
Two passes give the tables on both sides of each real edge. We show how to use these tables to find the minimum cost with that edge on the outer face. We then prove that trying all edges gives an optimum in linear time.
\end{strategy}

\paragraph{Computing the Messages.} By \cref{de:5}, every edge of $\mathcal T$, in each of its two orientations, defines an expansion; we call its table the \emph{message} along the oriented edge. For each finite entry we store a minimizing choice. For a real edge $A=uv$, we store its \emph{bend word} $W=L_A$, read from $v$ to $u$. At an internal node we store the local order and sectors together with pointers to the chosen entries of the children.

\begin{figure}[tbp]
\centering
\resizebox{.62\linewidth}{!}{%
\begingroup%
\definecolor{flink}{HTML}{253541}%
\definecolor{flblue}{HTML}{356FA2}%
\definecolor{flpale}{HTML}{C4DBEF}%
\definecolor{florange}{HTML}{B36B2D}%
\begin{tikzpicture}[yscale=0.9,x=1.1cm,y=1.1cm,line cap=round,line join=round,
  >={Stealth[length=1.95mm,width=1.45mm]},
  tedge/.style={black!40,line width=.8pt},
  msg/.style={->,flblue,line width=.8pt},
  hot/.style={->,florange,line width=1.2pt},
  tn/.style={circle,draw=flink,fill=white,line width=.7pt,inner sep=0pt,minimum size=5.5mm,font=\fontsize{8}{9}\selectfont},
  tmu/.style={tn,fill=flpale},
  lab/.style={text=flink,font=\fontsize{9}{10}\selectfont,inner sep=0pt}]
\begin{scope}[shift={(0,0)}]
\draw[tedge] (1,2) -- (2,3);
\draw[tedge] (2.4,2) -- (2,3);
\draw[tedge] (3.4,2) -- (2,3);
\draw[tedge] (0,1) -- (1,2);
\draw[tedge] (1,1) -- (1,2);
\draw[tedge] (2,1) -- (1,2);
\draw[tedge] (0.6,0) -- (1,1);
\draw[tedge] (1.4,0) -- (1,1);
\draw[hot] (1.17,2.33) -- (1.67,2.83);
\draw[msg] (2.19,2.21) -- (1.99,2.71);
\draw[msg] (2.98,2.15) -- (2.28,2.65);
\draw[hot] (0.17,1.33) -- (0.67,1.83);
\draw[hot] (0.88,1.25) -- (0.88,1.75);
\draw[hot] (1.67,1.17) -- (1.17,1.67);
\draw[msg] (0.59,0.29) -- (0.79,0.79);
\draw[msg] (1.19,0.21) -- (0.99,0.71);
\node[tn] at (2,3) {S};
\node[tmu] at (1,2) {P};
\node[tn] at (2.4,2) {Q};
\node[tn] at (3.4,2) {Q};
\node[tn] at (0,1) {Q};
\node[tn] at (1,1) {S};
\node[tn] at (2,1) {Q};
\node[tn] at (0.6,0) {Q};
\node[tn] at (1.4,0) {Q};
\node[lab,anchor=south east] at (0.78,2.21) {$\mu$};
\node[lab,text=figink!76,anchor=west] at (2.37,3.12) {root};
\node[fig heading] at (1.7,-.64) {(a) Bottom-up pass};
\end{scope}
\begin{scope}[shift={(4.6,0)}]
\draw[tedge] (1,2) -- (2,3);
\draw[tedge] (2.4,2) -- (2,3);
\draw[tedge] (3.4,2) -- (2,3);
\draw[tedge] (0,1) -- (1,2);
\draw[tedge] (1,1) -- (1,2);
\draw[tedge] (2,1) -- (1,2);
\draw[tedge] (0.6,0) -- (1,1);
\draw[tedge] (1.4,0) -- (1,1);
\draw[hot] (1.67,2.83) -- (1.17,2.33);
\draw[msg] (1.99,2.71) -- (2.19,2.21);
\draw[msg] (2.28,2.65) -- (2.98,2.15);
\draw[hot] (0.67,1.83) -- (0.17,1.33);
\draw[hot] (0.88,1.75) -- (0.88,1.25);
\draw[hot] (1.17,1.67) -- (1.67,1.17);
\draw[msg] (0.79,0.79) -- (0.59,0.29);
\draw[msg] (0.99,0.71) -- (1.19,0.21);
\node[tn] at (2,3) {S};
\node[tmu] at (1,2) {P};
\node[tn] at (2.4,2) {Q};
\node[tn] at (3.4,2) {Q};
\node[tn] at (0,1) {Q};
\node[tn] at (1,1) {S};
\node[tn] at (2,1) {Q};
\node[tn] at (0.6,0) {Q};
\node[tn] at (1.4,0) {Q};
\node[lab,anchor=south east] at (0.78,2.21) {$\mu$};
\node[lab,text=figink!76,anchor=west] at (2.37,3.12) {root};
\node[fig heading] at (1.7,-.64) {(b) Top-down pass};
\end{scope}
\end{tikzpicture}%
\endgroup%
}
\caption{Bottom-up (a) and top-down (b) passes on an SPQR-tree rooted at an S-node. Arrows represent messages. Orange highlights the messages at the P-node $\mu$.}
\label{fig:passes}
\end{figure}
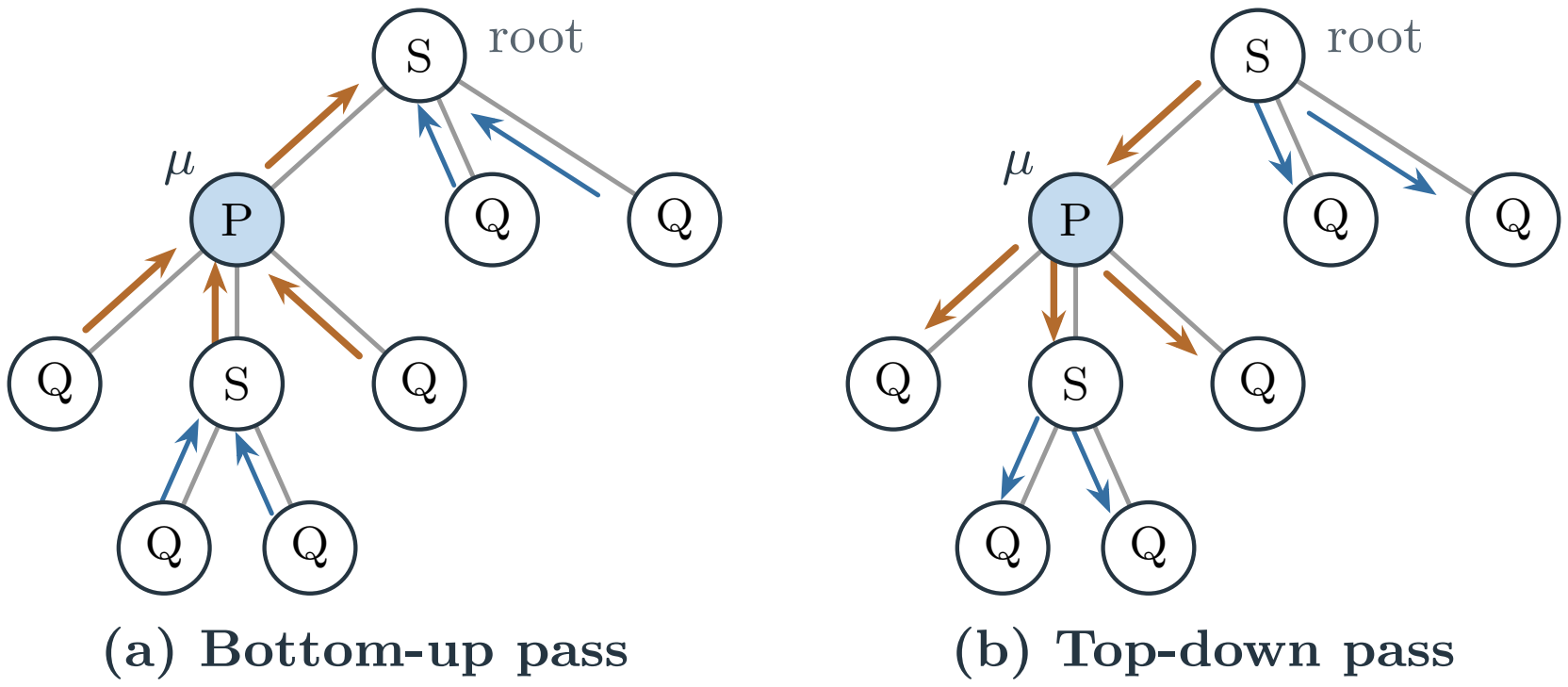

The message from a node $\mu$ to a neighbor $\nu$ is computed from the messages that $\mu$ receives from its other neighbors, one for each child expansion with respect to $\nu$. To respect this order, we root $\mathcal T$ at an arbitrary node and use two passes: a bottom-up pass computes all messages towards the root, and a top-down pass computes the others, each after the incoming message from the parent is known. The traversal root only fixes the computation order. Once both passes are complete, we can try every real edge on the outer face without recomputing a message (\cref{fig:passes}), as in~\cite{ref10,ref11}.

\begin{lemma}\label[lemma]{le:all-tables}
\um{If} $G$ is series-parallel, \um{then} the tables of all its expansions can be computed in $O(n)$ time.
\end{lemma}
\begin{proof}
By \cref{le:spqr}, there are no R-nodes. We induct on the size of the expansion. At a Q-node, \cref{le:23} gives the table directly. At an S- or P-node the two passes ensure that the required incoming tables are available. They are correct by induction, so \cref{co:series,co:parallel} give the required outgoing table.

Constructing the tree takes $O(n)$ time by \cref{le:spqr}. Splitting the S-skeletons into triangles takes time linear in their total size. Each S-node then has three neighbors and each P-node at most four. A depth-first traversal gives a subtree interval for each tree node. We can thus tell in constant time on which side of a tree edge the Q-node of each edge incident to a pole lies. There are at most four such darts, so each message takes constant time. The skeletons have total size $O(n)$, so all messages take $O(n)$ time.
\end{proof}

\paragraph{Closing at a Real Edge.} Fix a real edge $A=uv$ that we want on the outer face. The message from its Q-node gives the table of $A$ and the opposite message gives the table of its \emph{complement} $B=G-A$ (\cref{le:all-tables}). A representation $\mathcal A$ of $A$ is given by its bend word $W$, with $L_A=W$, $R_A=\overline W$, and $\cost(\mathcal A)=|W|$ by \cref{le:23}.

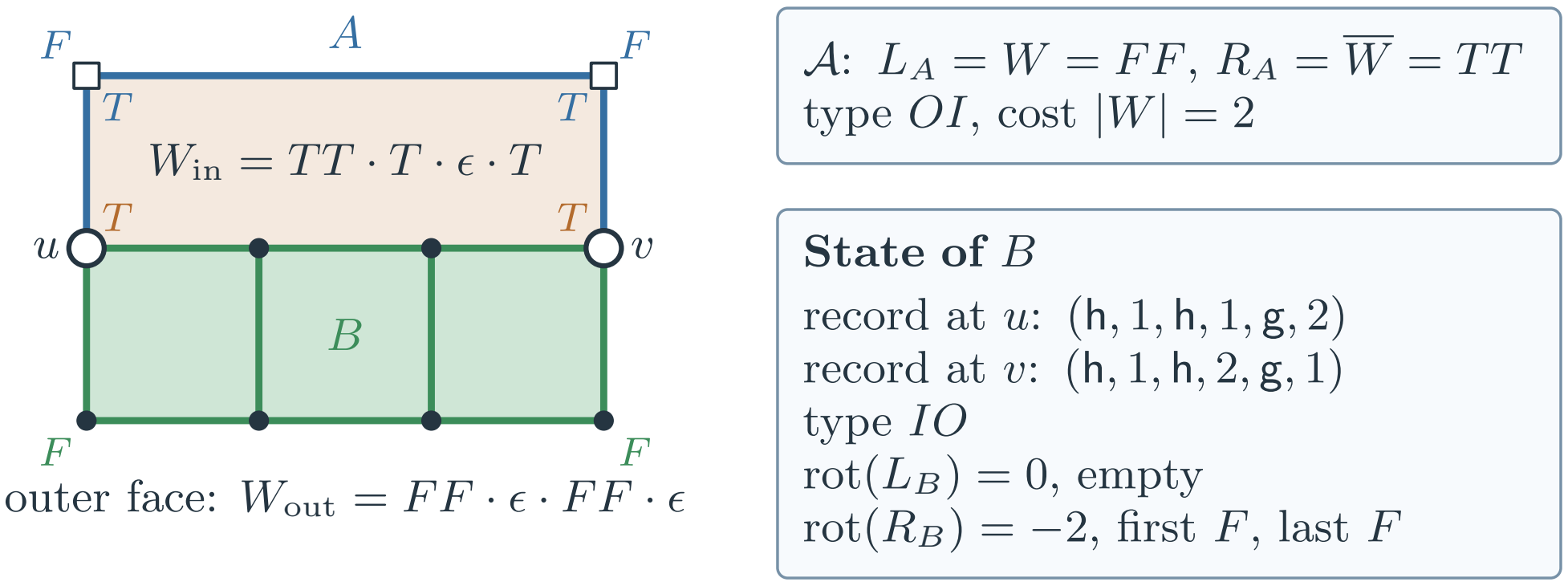
\begin{figure}[tbp]
\centering
\resizebox{.73\linewidth}{!}{%
\begingroup%
\definecolor{flink}{HTML}{253541}%
\definecolor{flblue}{HTML}{356FA2}%
\definecolor{florange}{HTML}{B36B2D}%
\definecolor{flgreen}{HTML}{3C8D5A}%
\definecolor{flgpale}{HTML}{CFE6D6}%
\begin{tikzpicture}[x=1.2cm,y=1.2cm,line cap=round,line join=round,
  vert/.style={circle,fill=flink,inner sep=0pt,minimum size=4pt},
  bnd/.style={rectangle,draw=flink,fill=white,line width=.6pt,inner sep=0pt,minimum size=5pt},
  pole/.style={circle,draw=flink,fill=white,line width=1pt,inner sep=0pt,minimum size=7pt},
  lab/.style={text=flink,font=\fontsize{9}{10}\selectfont,inner sep=0pt},
  let/.style={font=\bfseries\fontsize{8}{9}\selectfont,inner sep=0pt}]
\fill[florange!15] (0,0) rectangle (3,1);
\fill[flgpale] (0,-1) rectangle (3,0);
\draw[flblue,line width=1.4pt] (0,0) -- (0,1) -- (3,1) -- (3,0);
\draw[flgreen,line width=1.4pt] (0,0) -- (3,0) (0,0) -- (0,-1) -- (3,-1) -- (3,0) (1,0) -- (1,-1) (2,0) -- (2,-1);
\node[let,text=flblue] at (0.18,0.82) {$T$};
\node[let,text=flblue] at (2.82,0.82) {$T$};
\node[let,text=florange] at (2.82,0.18) {$T$};
\node[let,text=florange] at (0.18,0.18) {$T$};
\node[let,text=flblue] at (-0.18,1.18) {$F$};
\node[let,text=flblue] at (3.18,1.18) {$F$};
\node[let,text=flgreen] at (-0.18,-1.18) {$F$};
\node[let,text=flgreen] at (3.18,-1.18) {$F$};
\foreach \p in {(1,0),(2,0),(0,-1),(1,-1),(2,-1),(3,-1)} \node[vert] at \p {};
\foreach \p in {(0,1),(3,1)} \node[bnd] at \p {};
\node[pole] at (0,0) {};
\node[pole] at (3,0) {};
\node[lab,anchor=east] at (-0.15,0) {$u$};
\node[lab,anchor=west] at (3.15,0) {$v$};
\node[lab] at (1.5,0.5) {$W_{\rm in}=TT\cdot T\cdot\epsilon\cdot T$};
\node[lab,text=flblue] at (1.5,1.25) {$A$};
\node[lab,text=flgreen] at (1.5,-0.5) {$B$};
\node[lab] at (1.5,-1.45) {outer face: $W_{\rm out}=FF\cdot\epsilon\cdot FF\cdot\epsilon$};
\node[lab,fig state,text width=51mm,inner sep=5pt,align=left,anchor=north west] (sA) at (4,1.4)
  {$\mathcal A$: $L_A=W=FF$, $R_A=\overline W=TT$\\ type $OI$, cost $|W|=2$};
\node[lab,fig state,text width=51mm,inner sep=5pt,align=left,anchor=north west] at ([yshift=-3mm]sA.south west)
  {\textbf{State of $B$}\\[2pt]
   record at $u$: $(\mathsf h,1,\mathsf h,1,\mathsf g,2)$\\
   record at $v$: $(\mathsf h,1,\mathsf h,2,\mathsf g,1)$\\
   type $IO$\\
   $\rot(L_B)=0$, empty\\
   $\rot(R_B)=-2$, first $F$, last $F$};
\end{tikzpicture}%
\endgroup%
}
\caption{Closure at a real edge $A$ (blue) with complement $B$ (green). Squares mark bends. The boxes give the bend word of $A$ and the state of $B$, with port records as in \cref{fig:port-record}.}
\label{fig:closure}
\end{figure}

As at a P2-node, gluing $\mathcal A$ and a regular partial representation $\mathcal B$ of $B$ closes an internal face between them. Here $A$ and $B$ use all darts at both poles, so the two remaining paths also form a face, the outer face of $G$ (see \cref{fig:closure}). We must therefore test both words cyclically.

For regular partial representations $\mathcal A$ of $A$ with type $OI$ and $\mathcal B$ of $B$ with type $IO$, with compatible port records at both poles, the \emph{closure} is $\mathcal A\parallel\mathcal B$. At each pole $x$, the port records give the sizes $\theta_{x,{\rm in}}$ and $\theta_{x,{\rm out}}$ of the sectors joining $A$ and $B$ on the new internal and outer faces, respectively. Its two new faces have words
\[
W_{\rm in}=\underbrace{R_A\,\tau(\theta_{v,{\rm in}})\,L_B\,\tau(\theta_{u,{\rm in}})}_{\text{internal face word}},\qquad W_{\rm out}=\underbrace{R_B\,\tau(\theta_{v,{\rm out}})\,L_A\,\tau(\theta_{u,{\rm out}})}_{\text{outer face word}}.
\]
Since $A$ and $B$ use all darts at each pole $x$, we have $\theta_{x,{\rm in}}+\theta_{x,{\rm out}}=\alpha_A(x)+\alpha_B(x)-4$. The closure $\mathcal B\parallel\mathcal A$, with the types of $A$ and $B$ exchanged, is symmetric. A closure is \emph{accepted} if the new internal face and the enclosing polygon are both convex, that is, $W_{\rm in}$ has rotation four and is cyclic noFF, and $W_{\rm out}$ has rotation $-4$ and is cyclic noTT (\cref{le:tamassia,le:convex}).

\begin{example}
Without the two bends of $A$ in \cref{fig:closure}, the internal face would have rotation two. They contribute $TT$ to the internal face and $FF$ to the outer face, giving $W_{\rm in}=TTTT$ and $W_{\rm out}=FFFF$.
\end{example}

\begin{lemma}\label[lemma]{le:27}
\um{If} $A$ is a real edge and $B$ is its complement, \um{then} the convex orthogonal representations of $G$ with $A$ on the outer face are exactly the accepted closures $\mathcal A\parallel\mathcal B$ and $\mathcal B\parallel\mathcal A$. Each such closure has cost $\cost(\mathcal A)+\cost(\mathcal B)$.
\end{lemma}
\begin{proof}
The gluing argument of \cref{le:25} applies at both poles and to the new internal face. Here the remaining paths bound the outer face of $G$. The additional test requires $W_{\rm out}$ to have rotation $-4$ and be cyclic noTT, so the enclosing polygon is convex (\cref{le:convex}).

Conversely, a convex representation with $A$ on the outer face restricts to a regular partial representation of $B$ by \cref{le:22}. Of the two words $W$ and $\overline W$ of $A$, one is a subword of the internal face word at $A$ and the other of the outer face word. Thus $A$ has type $OI$ or $IO$, and the corresponding closure passes both tests. Its cost is $|W|+\cost(\mathcal B)$.
\end{proof}

By \cref{le:27}, the minimum cost of a convex orthogonal representation of $G$ with $A$ on the outer face is the minimum of $\exactcost_A(q_A)+\exactcost_B(q_B)$ over the pairs of states $q_A,q_B$ whose closure is accepted. By \cref{le:20} and \cref{le:21}(a), it suffices to test $O(1)$ pairs of states.

\begin{corollary}\label[corollary]{co:closure}
\um{If} $A$ is a real edge and $B$ is its complement, \um{then} the minimum cost of a convex orthogonal representation of $G$ with $A$ on the outer face can be computed from the tables of $A$ and $B$ in $O(1)$ time.
\end{corollary}

\paragraph{Algorithm.} We compute all messages in two passes (\cref{le:all-tables}) and apply \cref{co:closure} to each real edge and its complement. If no edge admits an accepted closure of finite cost, we report infeasibility. Otherwise, we select a cheapest accepted closure over all real edges and follow the stored choices to reconstruct a representation.

\begin{proof}[Proof of \cref{th:28}]
\emph{Feasibility and optimality.} Every convex orthogonal representation of $G$ has a real edge on its outer face. For an optimal representation, the restrictions at such an edge yield a pair of states whose closure is accepted (\cref{le:27}), so the corresponding closure costs at most the optimum. Conversely, every accepted closure of finite cost realizes that cost by the same lemma. Thus the algorithm returns an optimum whenever a representation exists and reports infeasibility otherwise.

\emph{Running time.} By \cref{le:all-tables}, all tables are computed in $O(n)$ time. By \cref{co:closure}, the tests take $O(1)$ time per real edge, hence $O(n)$ time in total. Every finite cost in the table of an expansion $H$ is at most $7|E(H)|$. This holds for a real edge by \cref{le:23} and follows by induction for S- and P-nodes since the children partition $E(H)$ and their costs add (\cref{le:24,le:25,le:26}). Thus finite costs are $O(n)$ and can be added and compared in constant time.

Storing a minimizing choice takes constant time per entry. Since the children of each node partition its real edges, reconstruction visits each selected expansion once and takes $O(n)$ time.
\end{proof}

\section{General Biconnected Graphs}\label[section]{sec:5}

\begin{strategy}
We now extend the algorithm of \cref{sec:4} to simple biconnected planar graphs of maximum degree four and prove \cref{th:general-variable-embedding}. We still pass a table in each direction along every tree edge and try every real edge at closure (\cref{sec:4.5}). At an R-node the number of children is unbounded, and one choice for a child affects both incident faces. Enumerating all combinations of child states would lose the constant-time bound of the S- and P-node transitions and could take exponential time in the number of children. We optimize jointly by a flow on the skeleton, as in earlier SPQR flow algorithms~\cite{brw}.

A key difficulty is that the outer face of an expansion need not be convex even when every face of $G$ is convex. Its two boundary paths lie on distinct faces of $G$. In adapting the network $N$ of \cref{sec:3}, we therefore use two path subnetworks, one for each boundary path, in place of a single cycle for the outer face (\cref{sec:oracle-network}).

For some children we fix a requested state and use a shortest admissible word for each of its two summaries. For the others a gadget lets the flow choose both words together.

By reflection we can use a single rotation system for each R-skeleton. For a given table entry, each choice of frozen children and their states that passes the preliminary checks gives a separate flow problem.
\end{strategy}

A child whose cost is known before we solve the flow problem contributes an \emph{offset}. We add this cost once, even though the child contributes to two faces.

\begin{figure}[tbp]
	\centering
	\resizebox{\linewidth}{!}{%
		\begingroup%
		\definecolor{flink}{HTML}{253541}%
		\definecolor{flblue}{HTML}{356FA2}%
		\definecolor{florange}{HTML}{B36B2D}%
		\definecolor{flgreen}{HTML}{3C8D5A}%
		\definecolor{flred}{HTML}{A33333}%
		\begin{tikzpicture}[yscale=0.9,x=1.2cm,y=1.2cm,line cap=round,line join=round,
			vert/.style={circle,fill=flink,inner sep=0pt,minimum size=4.5pt},
			gv/.style={circle,inner sep=0pt,minimum size=3pt},
			pole/.style={circle,draw=flink,fill=white,line width=1pt,inner sep=0pt,minimum size=7pt},
			lab/.style={text=flink,font=\fontsize{9}{10}\selectfont,inner sep=0pt}]
			\draw[black!45,line width=.8pt,dash pattern=on 3pt off 2pt] (0,0) -- (6,0);
			\draw[florange,line width=1.8pt] (0.00,0.00) -- (0.00,2.00);
			\draw[florange,line width=1.8pt] (6.00,2.00) -- (6.00,0.00);
			\draw[florange,line width=1.8pt] (0.00,0.00) -- (2.00,1.00);
			\draw[florange,line width=1.8pt] (4.00,1.00) -- (6.00,0.00);
			\fill[flred!18] (0.30,2.10) -- (0.30,2.49) -- (0.96,2.71) -- (1.20,2.40) -- (0.79,2.12) -- cycle;
			\draw[flred,line width=1.3pt] (0.30,2.10) -- (0.30,2.49) -- (0.96,2.71) -- (1.20,2.40) -- (0.79,2.12) -- cycle (0.63,2.60) -- (0.79,2.12) (0.00,2.00) -- (0.30,2.10) (1.20,2.40) -- (1.50,2.50);
			\draw[flblue,line width=1.1pt] (1.50,2.50) -- (1.95,2.56) (1.95,2.56) -- (2.22,2.82) -- (2.55,2.64) -- (2.28,2.38) -- cycle (2.55,2.64) -- (3.00,2.70);
			\node[gv,fill=flblue] at (1.95,2.56) {};
			\node[gv,fill=flblue] at (2.55,2.64) {};
			\node[gv,fill=flblue] at (2.22,2.82) {};
			\node[gv,fill=flblue] at (2.28,2.38) {};
			\fill[flred!18] (3.30,2.66) -- (3.47,3.01) -- (4.13,2.93) -- (4.20,2.54) -- (3.73,2.47) -- cycle;
			\draw[flred,line width=1.3pt] (3.30,2.66) -- (3.47,3.01) -- (4.13,2.93) -- (4.20,2.54) -- (3.73,2.47) -- cycle (3.80,2.97) -- (3.73,2.47) (3.00,2.70) -- (3.30,2.66) (4.20,2.54) -- (4.50,2.50);
			\fill[flred!18] (4.80,2.40) -- (5.04,2.71) -- (5.70,2.49) -- (5.70,2.10) -- (5.21,2.12) -- cycle;
			\draw[flred,line width=1.3pt] (4.80,2.40) -- (5.04,2.71) -- (5.70,2.49) -- (5.70,2.10) -- (5.21,2.12) -- cycle (5.37,2.60) -- (5.21,2.12) (4.50,2.50) -- (4.80,2.40) (5.70,2.10) -- (6.00,2.00);
			\draw[flblue,line width=1.1pt] (2.00,1.00) -- (2.60,1.00) (2.60,1.00) -- (3.00,1.22) -- (3.40,1.00) -- (3.00,0.78) -- cycle (3.40,1.00) -- (4.00,1.00);
			\node[gv,fill=flblue] at (2.60,1.00) {};
			\node[gv,fill=flblue] at (3.40,1.00) {};
			\node[gv,fill=flblue] at (3.00,1.22) {};
			\node[gv,fill=flblue] at (3.00,0.78) {};
			\foreach \xa/\ya/\xb/\yb in {
				1.50/2.50/1.25/1.58, 1.25/1.58/2.00/1.00, 0.00/2.00/1.25/1.58,
				4.50/2.50/4.75/1.58, 4.75/1.58/4.00/1.00, 6.00/2.00/4.75/1.58}{
				\pgfmathsetmacro{\dx}{\xb-\xa}
				\pgfmathsetmacro{\dy}{\yb-\ya}
				\pgfmathsetmacro{\len}{veclen(\dx,\dy)}
				\begin{scope}[shift={(\xa,\ya)},rotate={atan2(\dy,\dx)}]
					\draw[flblue,line width=1.1pt] (0,0) -- (.27*\len,0)
					  (.27*\len,0) -- (.50*\len,.145) -- (.73*\len,0)
					  -- (.50*\len,-.145) -- cycle (.73*\len,0) -- (\len,0);
					\foreach \p in {(.27*\len,0),(.50*\len,.145),(.73*\len,0),(.50*\len,-.145)}
						\node[gv,fill=flblue] at \p {};
				\end{scope}
			}
			\draw[flblue,line width=1.1pt] (3.00,2.70) -- (2.70,2.19) (2.70,2.19) -- (2.69,1.74) -- (2.30,1.51) -- (2.31,1.96) -- cycle (2.30,1.51) -- (2.00,1.00);
			\node[gv,fill=flblue] at (2.70,2.19) {};
			\node[gv,fill=flblue] at (2.30,1.51) {};
			\node[gv,fill=flblue] at (2.69,1.74) {};
			\node[gv,fill=flblue] at (2.31,1.96) {};
			\draw[flgreen,line width=1.3pt] (3.00,2.70) -- (4.00,1.00);
			\node[gv,fill=flgreen] at (3.14,2.46) {};
			\node[gv,fill=flgreen] at (3.29,2.21) {};
			\node[gv,fill=flgreen] at (3.43,1.97) {};
			\node[gv,fill=flgreen] at (3.57,1.73) {};
			\node[gv,fill=flgreen] at (3.71,1.49) {};
			\node[gv,fill=flgreen] at (3.86,1.24) {};
			\node[vert] at (1.25,1.58) {};
			\node[vert] at (4.75,1.58) {};
			\node[pole] at (0,0) {};
			\node[pole] at (6,0) {};
			\node[vert] at (0,2) {};
			\node[vert] at (1.5,2.5) {};
			\node[vert] at (3,2.7) {};
			\node[vert] at (4.5,2.5) {};
			\node[vert] at (6,2) {};
			\node[vert] at (2,1) {};
			\node[vert] at (4,1) {};
			\node[lab,anchor=east] at (-0.15,0) {$u$};
			\node[lab,anchor=west] at (6.15,0) {$v$};
			\node[lab,text=figink!74] at (3,-0.3) {$e_0$ (towards the recipient)};
			\node[lab,text=figink!74] at (3,3.35) {outer face};
			\draw[fig rule] (6.6,.68)--(6.6,2.77);
\draw[florange,line width=1.8pt] (6.9,2.40) -- (7.4,2.40); \node[lab,anchor=west] at (7.55,2.40) {frozen: incident to a pole};
			\draw[flred,line width=1.8pt] (6.9,1.95) -- (7.4,1.95); \node[lab,anchor=west] at (7.55,1.95) {frozen: additional non-chain child with caps};
			\draw[flblue,line width=1.05pt] (6.9,1.50)--(7.15,1.62)--(7.4,1.50)--(7.15,1.38)--cycle; \node[lab,anchor=west] at (7.55,1.50) {lens};
			\draw[flgreen,line width=1.1pt] (6.9,1.05) -- (7.4,1.05); \foreach \z in {6.9,7.15,7.4} \fill[flgreen] (\z,1.05) circle (1.4pt); \node[lab,anchor=west] at (7.55,1.05) {chain gadget};
		\end{tikzpicture}%
		\endgroup%
	}
	\caption{One choice of children at an R-node with reference edge $e_0=uv$ (dashed). Orange marks children incident to at least one pole and red marks additional non-chain children whose requested type-$O$ summaries specify at least one cap. Blue marks lenses and green marks chain gadgets. Dark dots and the poles are skeleton vertices.}
	\label{fig:r-children}
\end{figure}
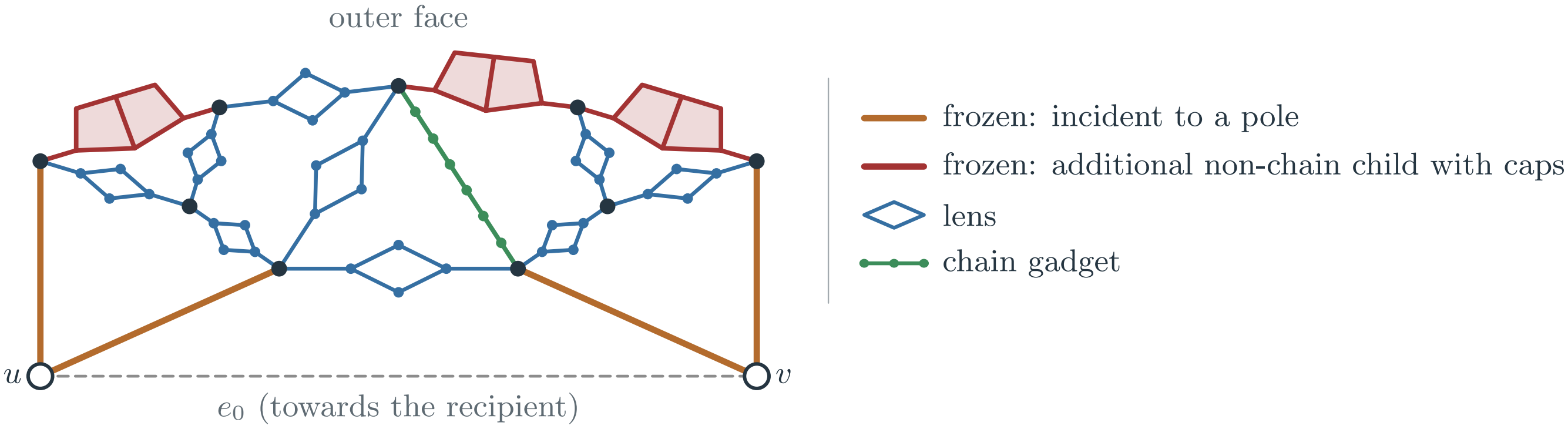

\begin{figure}[tbp]
	\centering
	\resizebox{.98\linewidth}{!}{%
        \begin{tikzpicture}[cmap,cmap result/.append style={text width=34mm,minimum height=11.6mm}]
            \node[cmap result] (compatibility) at (0,0)
                {\Cref{le:three-cap-root,le:compat-substitution}\\Three caps and dominance};
            \node[cmap result] (terminal) at (4.25,0)
                {\Cref{le:terminal-requirements}\\Boundary path tests};
            \node[cmap result] (gadgets) at (8.5,0)
                {\Cref{le:intrinsic-lens,le:lens-gadgets}\\Lenses and chain gadgets};
            \node[cmap result] (transitions) at (0,-1.7)
                {\Cref{le:closed-transitions}\\S- and P-node tables};
            \node[cmap result] (query) at (4.25,-1.7)
                {\Cref{le:compatible-R-oracle}\\R-node table in\\$m^{4+o(1)}$ time};
            \node[cmap result] (count) at (8.5,-1.7)
                {\Cref{sec:5.direct}\\$O(n)$ messages in all};
            \node[cmap theorem,text width=61mm] (algorithm) at (4.25,-3.4)
                {\Cref{th:general-variable-embedding} over all embeddings\\
                Deterministic time $n^{5+o(1)}$};
            \draw[cmap dep] (compatibility) -- (transitions);
            \draw[cmap dep] (compatibility.south east) -- (query.north west);
            \draw[cmap dep] (terminal) -- (query);
            \draw[cmap dep] (gadgets.south west) -- (query.north east);
            \draw[cmap dep] (transitions.south) |- (algorithm.west);
            \draw[cmap dep] (query) -- (algorithm);
            \draw[cmap dep] (count.south) |- (algorithm.east);
        \end{tikzpicture}}
    \caption{Main dependencies in \cref{sec:5}, with the conventions of \cref{fig:map-plane}. Here $m$ is the number of edges of an R-skeleton. The algorithm also uses the tables for chains and closure at a real edge (\cref{le:23,le:27}).}
	\label{fig:map-general}
\end{figure}
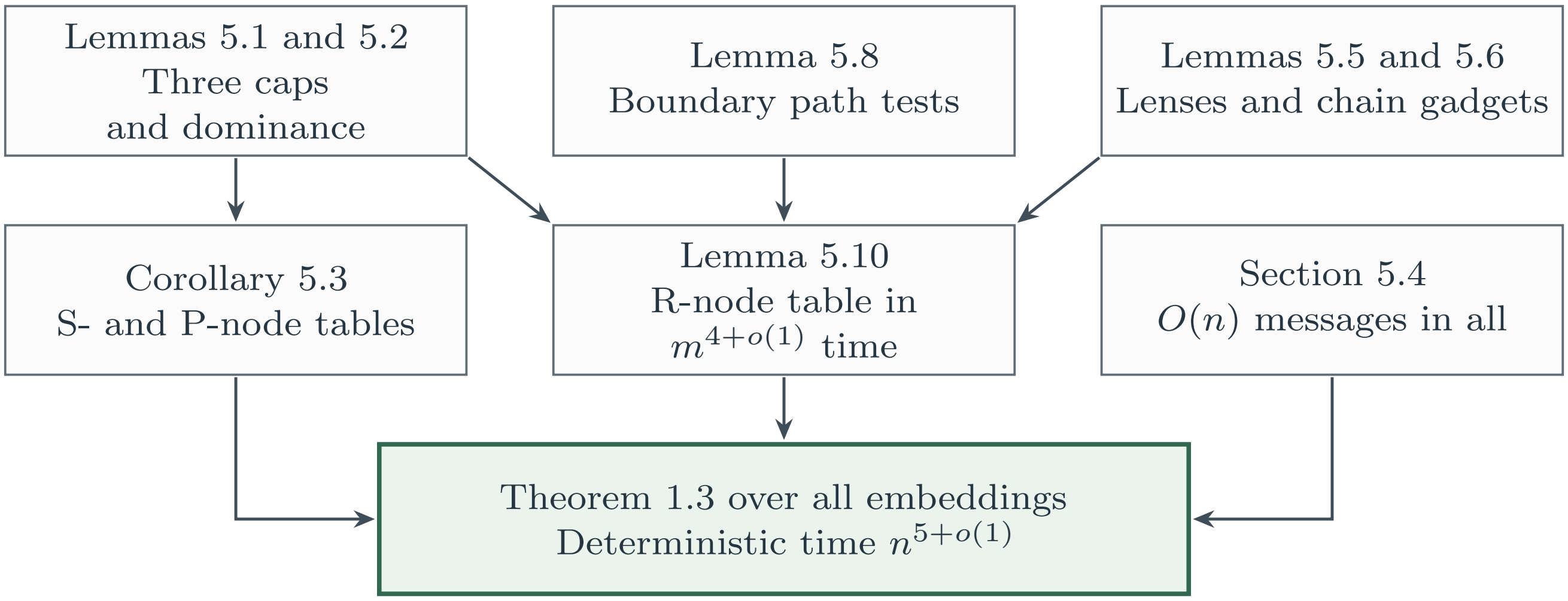

\begin{strategy}
\Cref{fig:r-children} shows how we treat the children for a given reference edge. In the first two cases we fix the boundary words before solving the flow problem.
\begin{itemize}
\item \emph{Frozen at a pole.} The requested state prescribes the cyclic order and sectors at each endpoint of the reference edge. We try all compatible states of the at most six children meeting these endpoints.
\item \emph{Frozen with caps.} Among the remaining non-chain children on the path of type $O$, we choose at most three. We try every such set and every assignment of states with caps to its children. Three suffice after a suitable choice of the root edge (\cref{le:three-cap-root}).
\item \emph{Lens.} For each remaining non-chain child, the flow chooses a pair of alternating words on a lens (\cref{sec:5.lenses}).
\item \emph{Chain gadget.} Each remaining chain is replaced by its chain gadget (\cref{sec:5.lenses}), whose turns the flow chooses.
\end{itemize}
\Cref{fig:map-general} summarizes the main dependencies.
\end{strategy}

\begin{strategy}
\noindent\textbf{\ref{sec:5.compatibility}\enspace\nameref*{sec:5.compatibility}.} We prove the three-cap bound for a suitable choice of the root edge and introduce dominance to describe when one state can replace another.\par
\smallskip
\noindent\textbf{\ref{sec:5.lenses}\enspace\nameref*{sec:5.lenses}.} We build chain gadgets and lenses so that the flow can choose both boundary words of a non-frozen child together.\par
\smallskip
\noindent\textbf{\ref{sec:5.oracle}\enspace\nameref*{sec:5.oracle}.} We compute one outgoing table of an R-node from the incoming tables. Each entry is a minimum over the feasible choices of frozen children and their states.\par
\smallskip
\noindent\textbf{\ref{sec:5.direct}\enspace\nameref*{sec:5.direct}.} We combine the tables in two passes along the SPQR-tree and try each real edge at closure.\par
\end{strategy}

\subsection{Three Caps and Compatibility}\label[section]{sec:5.compatibility}

\begin{strategy}
The number of caps on a path of type $O$ bounds the number of additional non-chain children we may have to freeze along it. By \cref{de:19}, such a path may have up to four caps. We first show that for a suitable root edge, three caps suffice for the complement of the root edge and all its descendants (\cref{le:three-cap-root}). We then introduce dominance, which lets the flow improve the first and last letters of a word.
\end{strategy}

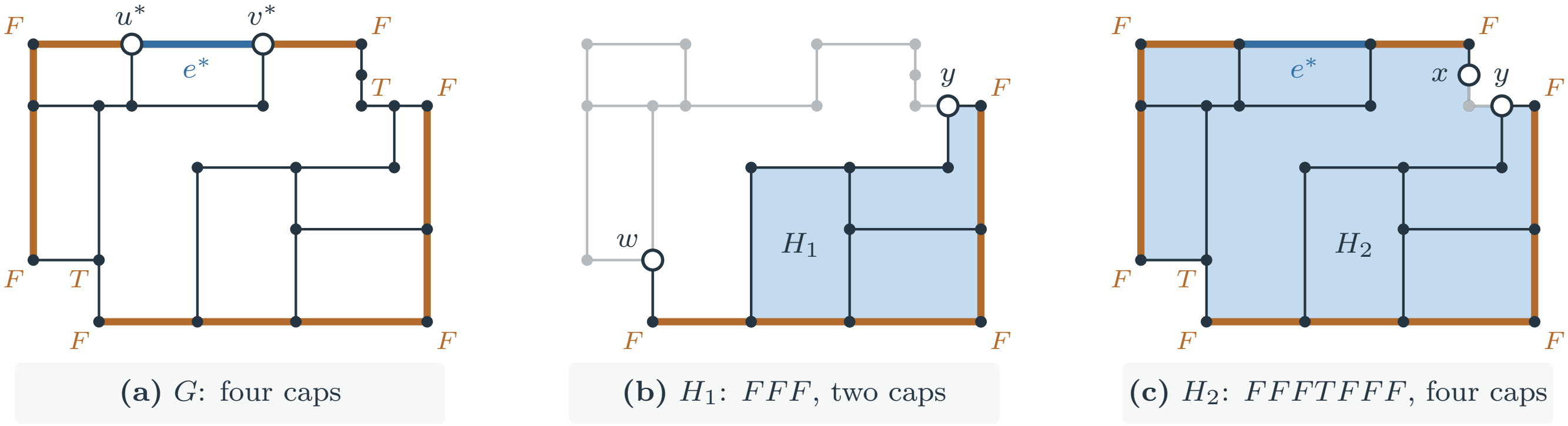
\begin{figure}[tbp]
\centering
\resizebox{\linewidth}{!}{%
\begingroup%
\definecolor{flink}{HTML}{253541}%
\definecolor{flblue}{HTML}{356FA2}%
\definecolor{florange}{HTML}{B36B2D}%
\definecolor{flmuted}{HTML}{637381}%
\definecolor{flpale}{HTML}{C4DBEF}%
\begin{tikzpicture}[yscale=0.94,x=.32cm,y=.32cm,line cap=round,line join=round,
  g/.style={flink,line width=.7pt},
  gm/.style={figink!34,line width=.7pt},
  capside/.style={florange,line width=2pt},
  ee/.style={flblue,line width=2pt},
  vert/.style={circle,fill=flink,inner sep=0pt,minimum size=3.2pt},
  vertm/.style={circle,fill=figink!34,inner sep=0pt,minimum size=3.2pt},
  pole/.style={circle,draw=flink,fill=white,line width=.9pt,inner sep=0pt,minimum size=5.5pt},
  lab/.style={text=flink,font=\fontsize{8}{9}\selectfont,inner sep=0pt},
  let/.style={font=\bfseries\fontsize{7}{8}\selectfont,inner sep=0pt}]
\def\gall#1{%
  \draw[#1] (0,9)--(0,2)--(2,2)--(2,0)--(12,0)--(12,7)--(10,7)--(10,9)--(7,9) (3,9)--(0,9);
  \draw[#1] (0,7)--(7,7) (2,7)--(2,2) (3,7)--(3,9) (7,7)--(7,9);
  \draw[#1] (11,7)--(11,5)--(5,5)--(5,0) (8,0)--(8,5) (8,3)--(12,3);}
\def\vall#1{%
  \foreach \p in {(0,9),(0,7),(0,2),(2,2),(2,0),(5,0),(8,0),(12,0),(12,3),(12,7),(11,7),(10,7),(10,8),(10,9),(7,9),(3,9),(3,7),(2,7),(7,7),(11,5),(8,5),(5,5),(8,3)} \node[#1] at \p {};}
\def\htwo{%
  \draw[g] (5,0)--(12,0)--(12,7)--(11,7)--(11,5)--(5,5)--cycle (8,0)--(8,5) (8,3)--(12,3);
  \foreach \p in {(5,0),(8,0),(12,0),(12,3),(12,7),(11,7),(11,5),(8,5),(5,5),(8,3)} \node[vert] at \p {};}
\def\hreg{\fill[flpale] (5,0)--(12,0)--(12,7)--(11,7)--(11,5)--(5,5)--cycle;}
\begin{scope}
\gall{g}
\draw[capside] (0,9)--(10,9) (0,9)--(0,2) (2,0)--(12,0) (12,0)--(12,7);
\draw[ee] (3,9)--(7,9);
\vall{vert}
\node[pole] at (3,9) {}; \node[pole] at (7,9) {};
\node[lab,anchor=south] at (3,9.6) {$u^*$};
\node[lab,anchor=south] at (7,9.6) {$v^*$};
\node[lab,text=flblue,anchor=north] at (5,8.6) {$e^*$};
\foreach \x/\y/\l in {-.6/9.6/F,-.6/1.4/F,1.4/1.4/T,1.4/-.6/F,12.6/-.6/F,12.6/7.6/F,10.6/7.6/T,10.6/9.6/F}
  \node[let,text=florange] at (\x,\y) {$\l$};
\node[lab,fig band,minimum width=42mm,minimum height=6mm] at (6,-2.32) {\textbf{(a)} $G$: four caps};
\end{scope}
\begin{scope}[xshift=5.4cm]
\gall{gm}
\vall{vertm}
\hreg
\htwo
\draw[g] (2,2)--(2,0)--(5,0);
\node[vert] at (2,0) {};
\draw[capside] (2,0)--(12,0) (12,0)--(12,7);
\foreach \p in {(2,0),(5,0),(8,0),(12,0),(12,3),(12,7)} \node[vert] at \p {};
\node[pole] at (2,2) {}; \node[pole] at (11,7) {};
\node[lab,anchor=south east] at (1.6,2.4) {$w$};
\node[lab,anchor=south] at (11,7.6) {$y$};
\node[lab] at (6.5,2.5) {$H_1$};
\foreach \x/\y/\l in {1.4/-.6/F,12.6/-.6/F,12.6/7.6/F}
  \node[let,text=florange] at (\x,\y) {$\l$};
\node[lab,fig band,minimum width=42mm,minimum height=6mm] at (6,-2.32) {\textbf{(b)} $H_1$: $FFF$, two caps};
\end{scope}
\begin{scope}[xshift=10.8cm]
\fill[flpale] (0,9)--(10,9)--(10,7)--(12,7)--(12,0)--(2,0)--(2,2)--(0,2)--cycle;
\gall{g}
\draw[gm] (10,8)--(10,7)--(11,7);
\draw[capside] (0,9)--(10,9) (0,9)--(0,2) (2,0)--(12,0) (12,0)--(12,7);
\draw[ee] (3,9)--(7,9);
\vall{vert}
\node[vertm] at (10,7) {};
\node[pole] at (10,8) {}; \node[pole] at (11,7) {};
\node[lab,anchor=east] at (9.4,8) {$x$};
\node[lab,anchor=south] at (11,7.6) {$y$};
\node[lab,text=flblue,anchor=north] at (5,8.6) {$e^*$};
\node[lab] at (6.5,2.5) {$H_2$};
\foreach \x/\y/\l in {-.6/9.6/F,-.6/1.4/F,1.4/1.4/T,1.4/-.6/F,12.6/-.6/F,12.6/7.6/F,10.6/9.6/F}
  \node[let,text=florange] at (\x,\y) {$\l$};
\node[lab,fig band,minimum width=42mm,minimum height=6mm] at (6,-2.32) {\textbf{(c)} $H_2$: $FFFTFFF$, four caps};
\end{scope}
\end{tikzpicture}%
\endgroup%
}
\caption{The root edge $e^*$ (blue) in \cref{le:three-cap-root}. Orange sides mark caps of the outer face. Shading indicates $H_1$ in (b) and $H_2$ in (c).}
\label{fig:three-caps}
\end{figure}

\begin{lemma}\label[lemma]{le:three-cap-root}
\um{If} $\mathcal R$ is a convex orthogonal representation of $G$, \um{then} we can root $\mathcal T$ at the Q-node of a real edge $e$ on the outer face so that every type-$O$ boundary path of $G-e$ or any of its descendants has at most three linear caps in the restriction of $\mathcal R$.
\end{lemma}
\begin{proof}
By \cref{le:4}, the cyclic word of the outer face has exactly four caps. Choose any one of these caps (\cref{fig:three-caps}). The boundary between its two letters $F$ has positive length, also if flat vertices lie on it, so it contains a point in the interior of a segment of a real edge $e$. Cutting the cyclic word at this point gives a linear word with exactly three caps. The path of type $O$ of $G-e$, which omits the poles, is a subword of this linear word, also when one or both letters of the chosen cap are bends of $e$. By \cref{le:22}, the word on the path of type $O$ of any descendant, if such a path exists, is a subword of the corresponding word of $G-e$ and thus has at most three caps.
\end{proof}

\begin{example}
In \cref{fig:three-caps}(a), cutting the cyclic word of the outer face at the edge $e^*=u^*v^*$ leaves three caps. The descendant $H_1$ in (b) inherits two of them. The expansion $H_2$ in (c) has four caps on its path of type $O$. It contains $e^*$ and hence is not a descendant of $G-e^*$.
\end{example}

The choice of the edge $e^*=u^*v^*$ in \cref{fig:three-caps} depends on the representation. We therefore try every real edge as the root. We keep the full table of each real edge for closure. The messages sent in either pass use the three-cap bound. We justify the minimum over the root edges in \cref{sec:5.direct}.

\paragraph{Dominance.} In \cref{le:21}(b), we required the replacement to preserve the entire state. Which end letters can we allow to change? Recall from \cref{sec:4.1} that the forbidden pair is $FF$ for type $I$ and $TT$ for type $O$. We call the letter that forms this pair when repeated \emph{critical} and the other letter \emph{non-critical}.

Let $W$ and $W'$ be admissible words of the same type and rotation. Replacing $W$ by $W'$ in a concatenation preserves its rotation. Suppose first that both words are nonempty. A new forbidden pair can arise only at a join where a non-critical end letter of $W$ becomes critical. We say that $W'$ \emph{dominates} $W$ if it preserves every non-critical end letter of $W$. A critical end letter may stay the same or \emph{improve} by becoming non-critical.

When $W'$ is empty, the two neighbors of $W$ may become consecutive. We let $\epsilon$ dominate every admissible word of rotation zero, including itself. Only $\epsilon$ dominates $\epsilon$. \Cref{le:compat-substitution} justifies this convention. Dominance depends only on the summaries, so we use the same relation for summaries. A state $s$ \emph{dominates} a state $q$ if they have the same port records and type and each summary of $s$ dominates the corresponding summary of $q$.

\begin{figure}[tbp]
\centering
\resizebox{.63\linewidth}{!}{
\begin{tikzpicture}[yscale=0.93,color=figink,x=1cm,y=1cm,
  hl/.style={draw=hlc,line width=1.2pt},
  forbiddenPair/.style={draw=forbiddenc,line width=1.2pt,rounded corners=1.4pt},
  capmark/.style={draw=capc,line width=2pt}]
\colorlet{noncriticalc}{figgreen!85!figink}\colorlet{hlc}{figblue}\colorlet{forbiddenc}{figred}\colorlet{capc}{figorange}
\draw (2.60,1.60) rectangle (3.20,2.20); \node[text=noncriticalc] at (2.90,1.90) {$F$};
\draw[fill=figpale!27] (3.55,1.60) rectangle (4.15,2.20); \node[text=figink] at (3.85,1.90) {$T$};
\draw[fill=figpale!27] (4.15,1.60) rectangle (4.75,2.20); \node[text=noncriticalc] at (4.45,1.90) {$F$};
\draw[fill=figpale!27] (4.75,1.60) rectangle (5.35,2.20); \node[text=noncriticalc] at (5.05,1.90) {$F$};
\draw[hl,rounded corners=1pt] (3.49,1.54) rectangle (5.41,2.26);
\node[text=hlc,font=\small] at (4.45,2.48) {$r=-1$};
\draw (5.70,1.60) rectangle (6.30,2.20); \node[text=figink] at (6.00,1.90) {$T$};
\draw (6.30,1.60) rectangle (6.90,2.20); \node[text=noncriticalc] at (6.60,1.90) {$F$};
\draw[capmark] (4.27,1.40) -- (5.23,1.40);
\node[text=capc,font=\small] at (7.70,1.90) {$\operatorname{cap}=1$};
\draw (0.00,-0.30) rectangle (0.60,0.30); \node[text=noncriticalc] at (0.30,0.00) {$F$};
\draw[fill=figpale!27] (0.95,-0.30) rectangle (1.55,0.30); \node[text=noncriticalc] at (1.25,0.00) {$F$};
\draw[hl,rounded corners=1pt] (0.89,-0.36) rectangle (1.61,0.36);
\node[text=hlc,font=\small] at (1.25,-0.80) {$r=-1$};
\draw (1.90,-0.30) rectangle (2.50,0.30); \node[text=figink] at (2.20,0.00) {$T$};
\draw (2.50,-0.30) rectangle (3.10,0.30); \node[text=noncriticalc] at (2.80,0.00) {$F$};
\draw[capmark] (0.12,-0.50) -- (1.43,-0.50);
\node[text=capc,font=\small] at (3.90,0.00) {$\operatorname{cap}=1$};
\draw (5.60,-0.30) rectangle (6.20,0.30); \node[text=noncriticalc] at (5.90,0.00) {$F$};
\draw[fill=figpale!27] (6.55,-0.30) rectangle (7.15,0.30); \node[text=noncriticalc] at (6.85,0.00) {$F$};
\draw[fill=figpale!27] (7.15,-0.30) rectangle (7.75,0.30); \node[text=noncriticalc] at (7.45,0.00) {$F$};
\draw[fill=figpale!27] (7.75,-0.30) rectangle (8.35,0.30); \node[text=figink] at (8.05,0.00) {$T$};
\draw[hl,rounded corners=1pt] (6.49,-0.36) rectangle (8.41,0.36);
\node[text=hlc,font=\small] at (7.45,-0.80) {$r=-1$};
\draw (8.70,-0.30) rectangle (9.30,0.30); \node[text=figink] at (9.00,0.00) {$T$};
\draw (9.30,-0.30) rectangle (9.90,0.30); \node[text=noncriticalc] at (9.60,0.00) {$F$};
\draw[forbiddenPair] (7.68,-0.47) rectangle (9.37,0.47);
\draw[-{Stealth[length=2mm]},line width=.73pt] (3.40,1.35) -- (2.00,0.55) node[midway,left=7pt] {$TFF\to F$ \textcolor{figgreen!75!figink}{\checkmark}};
\draw[-{Stealth[length=2mm]},line width=.73pt] (5.44,1.37) -- (6.96,0.55) node[midway,right=10pt] {$TFF\to FFT$ \textcolor{figred}{$\times$}};
\node at (1.25,-1.35) {$X^{\prime}$};
\node at (7.45,-1.35) {$X^{\prime\prime}$};
\node at (2.10,1.90) {$X$};
\end{tikzpicture}}
\caption{Two replacements of $TFF$ for type $O$ (\cref{le:compat-substitution}). Blue boxes mark the words being compared, green letters are non-critical, orange lines mark caps, and the red box marks a forbidden pair.}
\label{fig:dominance}
\end{figure}
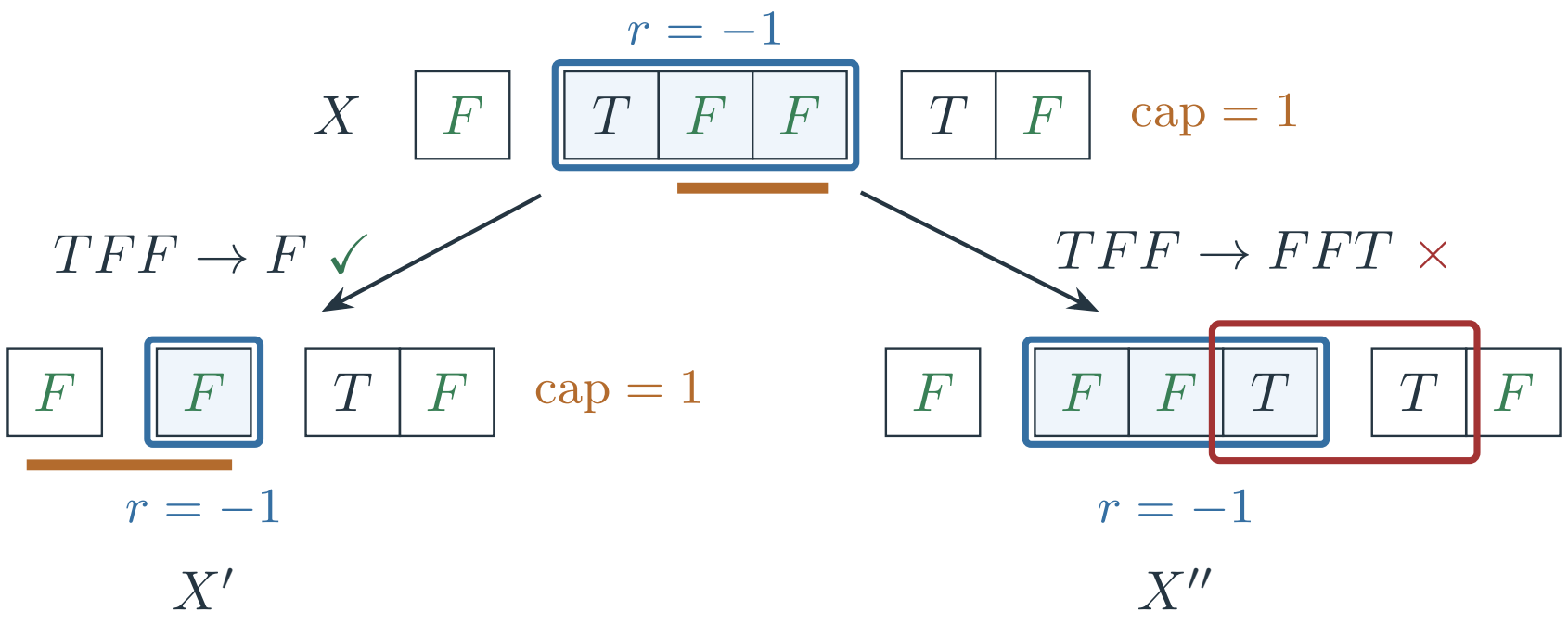

\begin{example}
For type $I$, $T$ dominates $FTT$. Both words have rotation one, the non-critical last letter $T$ is preserved, and the first letter improves from $F$ to $T$. At rotation zero, $\epsilon$ dominates $FT$, but $FT$ does not dominate $\epsilon$. For type $O$, the three words boxed in \cref{fig:dominance} all have rotation $-1$. The word $F$ dominates $TFF$ because it improves the first letter and preserves the last. The single cap moves to the left join. Replacing $TFF$ by $FFT$ instead changes the non-critical last letter $F$ to the critical letter $T$, creating a forbidden pair $TT$ at the right join.
\end{example}

\begin{lemma}\label[lemma]{le:compat-substitution}
\um{If} $X$ is a linear or cyclic concatenation of words of the same type, $X$ has no forbidden pair, and a word $W'$ of that type dominates a factor $W$ of $X$, \um{then} replacing $W$ by $W'$ preserves the rotation of $X$ and creates no forbidden pair. For type $O$, the number of caps does not increase. \um{If} $X$ is linear and admissible, \um{then} the resulting word is admissible and its summary dominates that of $X$.
\end{lemma}
\begin{proof}
Let $X'$ be the result. Since $W$ and $W'$ have the same rotation, $\rot(X')=\rot(X)$. We show that $X'$ has no forbidden pair. If $W$ is empty, then so is $W'$, and $X'=X$. Since $W'$ is admissible, a new forbidden pair can occur only at a join. If $W'$ is nonempty, $W'$ preserves every non-critical end letter of $W$, so no forbidden pair is created. If $W'$ is empty, then $\rot(W)=0$. A new pair can arise only if deletion brings two neighboring letters together. If both neighbors were critical, both ends of $W$ would be non-critical. Since critical letters cannot be consecutive in $W$, it would then have more non-critical than critical letters, contradicting $\rot(W)=0$. Thus no forbidden pair is created, even if the two neighbors are the same letter in a cyclic word.

Suppose that $X$ is linear and $X'$ is nonempty. We show that $X'$ preserves every non-critical end letter of $X$. The only case to check is when $W$ lies at that end and $W'$ is empty. If the end of $W$ that coincides with the end of $X$ was non-critical, its other end was critical by the rotation-zero argument above. Hence the next letter towards the interior of $X$ is non-critical and becomes the new end letter.

For type $O$, a cyclic word still has $-\rot(X)$ caps, and an empty word has none. In the remaining case the rotation is unchanged and the number of ends marked $T$ cannot increase, so the cap bound follows from \cref{le:4}(c). Thus, if $X$ is linear and admissible, so is $X'$. The end conditions give dominance when $X'$ is nonempty. Otherwise $\rot(X)=0$ and $\epsilon$ dominates $X$ by definition.
\end{proof}

\paragraph{Tables with Dominance.} From now on, every regular partial representation that we consider, except that of the root edge, has at most three linear caps on its path of type $O$ (\cref{le:three-cap-root}). Accordingly, we consider only the states of $H$ whose summary of type $O$, if any, is the summary of an admissible word with at most three caps.

\phantomsection\label{guide:dominance-cost}For each state $q$ of $H$, the table of \cref{de:state} gives the minimum cost $\exactcost_H(q)$ of realizing $q$ exactly. In the \emph{dominance table} $\domcost_H$, the entry $\domcost_H(q)$ is the minimum cost of a regular partial representation of $H$ whose state dominates $q$. If there is none, $\domcost_H(q)=\infty$. Thus $\domcost_H(q)$ is the minimum of $\exactcost_H(s)$ over the states $s$ that dominate $q$, and $\domcost_H(q)\leq \exactcost_H(q)$.

\begin{strategy}
Why minimize over dominating states? At a join, a non-critical end letter may be essential to avoid a forbidden pair. Wherever a critical letter is allowed, a non-critical one also works. Thus the parent can ask for $q$ and use a cheaper representation with improved end letters (\cref{le:compat-substitution}). The flow in \cref{sec:oracle-boundary} enforces exactly these requirements.
\end{strategy}

Since dominance preserves type, we compute $\domcost_H(q)$ using only the block for the type of $q$. The following table gives the tests on consecutive letters for each path, in addition to the cap bound above.
\begin{center}
\begin{tabular}{c@{\qquad}c@{\qquad}c}
\hline
Block & Path $L$ & Path $R$\\\hline
$II$ & noFF & noFF\\
$IO$ & noFF & noTT\\
$OI$ & noTT & noFF\\\hline
\end{tabular}
\end{center}

\begin{figure}[tbp]
\centering
\resizebox{\linewidth}{!}{%
\begin{tikzpicture}[yscale=0.897,color=figink,x=1.30cm,y=1.16cm]
\colorlet{noncriticalc}{figgreen!85!figink}\colorlet{hlc}{figblue!82!figink}
\draw[fig state] (-1.95,-1.40) rectangle (1.95,1.40);
\node[font=\small] at (0.00,0.98) {(critical, critical)};
\draw[fill=white] (-0.90,0.30) rectangle (-0.54,0.66); \node[text=figink,font=\small] at (-0.72,0.48) {$F$};
\draw[fill=white] (-0.54,0.30) rectangle (-0.18,0.66); \node[text=noncriticalc,font=\small] at (-0.36,0.48) {$T$};
\draw[fill=white] (-0.18,0.30) rectangle (0.18,0.66); \node[text=noncriticalc,font=\small] at (0.00,0.48) {$T$};
\draw[fill=white] (0.18,0.30) rectangle (0.54,0.66); \node[text=noncriticalc,font=\small] at (0.36,0.48) {$T$};
\draw[fill=white] (0.54,0.30) rectangle (0.90,0.66); \node[text=figink,font=\small] at (0.72,0.48) {$F$};
\node[font=\footnotesize] at (0.00,-0.10) {$\exactcost_H(q)=6$};
\node[font=\footnotesize,text=hlc,fill=figpale!44,rounded corners=1pt,inner sep=1.1pt,minimum width=34mm] at (0.00,-0.52) {$\domcost_H(q)=3$};
\node[font=\footnotesize,text=hlc] at (0.00,-0.94) {witness: (non-critical, critical)};
\draw[fig state] (2.85,0.30) rectangle (6.75,3.10);
\node[font=\small] at (4.80,2.68) {(non-critical, critical)};
\draw[fill=white] (4.26,2.00) rectangle (4.62,2.36); \node[text=noncriticalc,font=\small] at (4.44,2.18) {$T$};
\draw[fill=white] (4.62,2.00) rectangle (4.98,2.36); \node[text=noncriticalc,font=\small] at (4.80,2.18) {$T$};
\draw[fill=white] (4.98,2.00) rectangle (5.34,2.36); \node[text=figink,font=\small] at (5.16,2.18) {$F$};
\node[font=\footnotesize] at (4.80,1.60) {$\exactcost_H(q)=3$};
\node[font=\footnotesize,text=hlc,fill=figpale!44,rounded corners=1pt,inner sep=1.1pt,minimum width=34mm] at (4.80,1.18) {$\domcost_H(q)=3$};
\node[font=\footnotesize,text=hlc] at (4.80,0.76) {witness: (non-critical, critical)};
\draw[fig state] (2.85,-3.10) rectangle (6.75,-0.30);
\node[font=\small] at (4.80,-0.72) {(critical, non-critical)};
\draw[fill=white] (4.26,-1.40) rectangle (4.62,-1.04); \node[text=figink,font=\small] at (4.44,-1.22) {$F$};
\draw[fill=white] (4.62,-1.40) rectangle (4.98,-1.04); \node[text=noncriticalc,font=\small] at (4.80,-1.22) {$T$};
\draw[fill=white] (4.98,-1.40) rectangle (5.34,-1.04); \node[text=noncriticalc,font=\small] at (5.16,-1.22) {$T$};
\node[font=\footnotesize] at (4.80,-1.80) {$\exactcost_H(q)=5$};
\node[font=\footnotesize,text=hlc,fill=figpale!44,rounded corners=1pt,inner sep=1.1pt,minimum width=34mm] at (4.80,-2.22) {$\domcost_H(q)=4$};
\node[font=\footnotesize,text=hlc] at (4.80,-2.64) {witness: (non-critical, non-critical)};
\draw[fig state] (7.65,-1.40) rectangle (11.55,1.40);
\node[font=\small] at (9.60,0.98) {(non-critical, non-critical)};
\draw[fill=white] (9.42,0.30) rectangle (9.78,0.66); \node[text=noncriticalc,font=\small] at (9.60,0.48) {$T$};
\node[font=\footnotesize] at (9.60,-0.10) {$\exactcost_H(q)=4$};
\node[font=\footnotesize,text=hlc,fill=figpale!44,rounded corners=1pt,inner sep=1.1pt,minimum width=34mm] at (9.60,-0.52) {$\domcost_H(q)=4$};
\node[font=\footnotesize,text=hlc] at (9.60,-0.94) {witness: (non-critical, non-critical)};
\draw[-{Stealth[length=2.3mm]},thick,shorten <=1pt,shorten >=1pt] (1.95,0.55) -- (2.85,1.70);
\draw[-{Stealth[length=2.3mm]},thick,shorten <=1pt,shorten >=1pt] (1.95,-0.55) -- (2.85,-1.70);
\draw[-{Stealth[length=2.3mm]},thick,shorten <=1pt,shorten >=1pt] (6.75,1.70) -- (7.65,0.55);
\draw[-{Stealth[length=2.3mm]},thick,shorten <=1pt,shorten >=1pt] (6.75,-1.70) -- (7.65,-0.55);
\end{tikzpicture}}
\caption{Each box gives the exact and dominance costs for a state $q$. The four states differ only at the ends of a path of type $I$. Each arrow changes one end letter from critical to non-critical. Non-critical letters are green. The costs are illustrative.}
\label{fig:dh-lattice}
\end{figure}
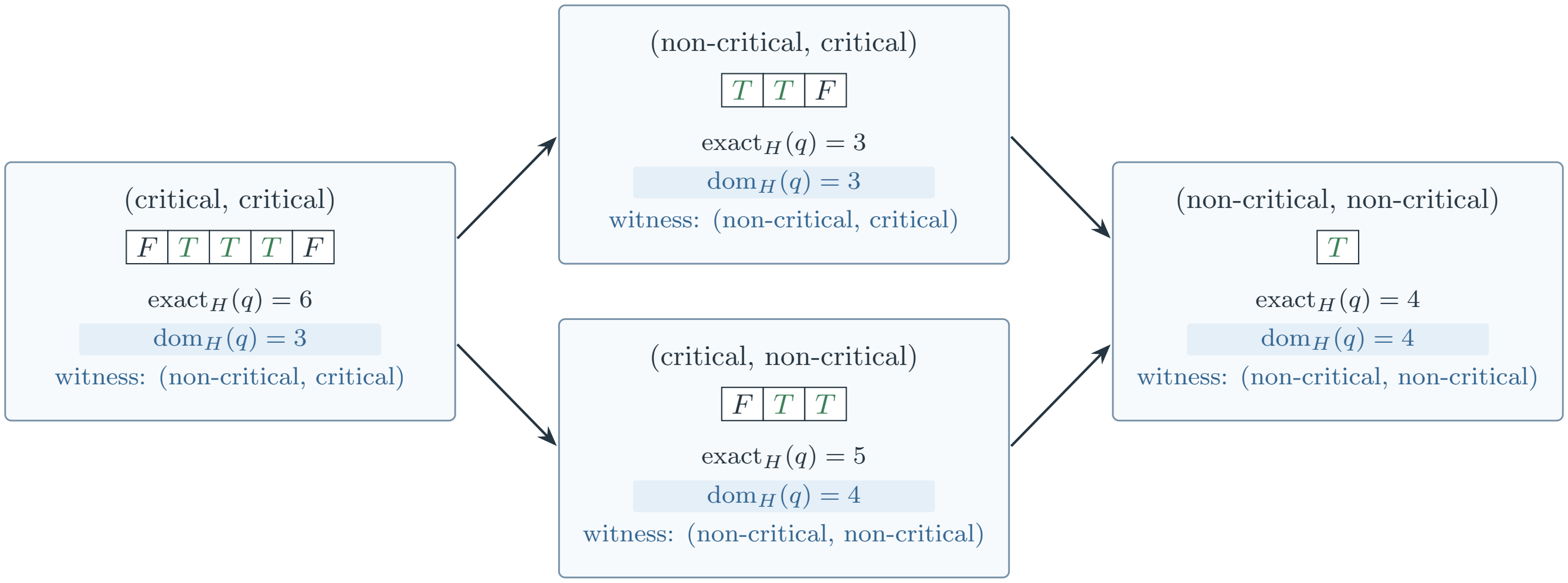

Each real edge $H$ sends its dominance table $\domcost_H$ with at most three caps and keeps its full exact table $\exactcost_H$ for closure (\cref{le:23}). For every other expansion we compute only $\domcost_H$. A \emph{witness} for a finite entry $\domcost_H(q)$ is a representation attaining that cost whose state dominates $q$. We store its actual state with the entry. Its end letters may improve on those requested, and the witness may use $\epsilon$ for a requested nonempty word of rotation zero. By \cref{le:20}, the number of these states is constant. To read $\domcost_H(q)$ in \cref{fig:dh-lattice}, take the minimum of $\exactcost_H$ over $q$ and all states reachable from $q$ along the arrows.

\begin{remark}
One may ask why we keep an entry for a state $q$ when another state $s$ dominates it. The dominating state may cost more. We have $\domcost_H(s)\geq \domcost_H(q)$, and the inequality may be strict. A context that accepts the letters of $q$ then pays only $\domcost_H(q)$. For instance, in \cref{fig:dh-lattice}, the state (non-critical, non-critical) has entry $4$, whereas (critical, critical) has entry $3$, attained by a witness with state (non-critical, critical).
\end{remark}

We call the result of applying the same rule to any table on these states its dominance table.

\begin{remark}
Taking the dominance table twice gives the same table. Indeed, dominance is transitive, and every state dominates itself.
\end{remark}

\paragraph{Combining Dominance Tables.} At S- and P-nodes we test the joins on the requested child states as in \cref{sec:4.2,sec:4.3}. For each parent state $q$, we minimize the sum of the corresponding dominance-table entries over all accepted choices whose parent state dominates $q$. For a finite minimum, we record the actual parent state obtained by gluing the child witnesses.

\begin{corollary}\label[corollary]{le:closed-transitions}
\um{If} $\mu$ is an S- or P-node, \um{then} the dominance table of the union of the children of $\mu$ can be computed from the dominance tables of the children in $O(1)$ time.
\end{corollary}
\begin{proof}
By \cref{le:24,le:25,le:26}, the join tests are necessary and sufficient for the corresponding compositions, and costs add. For a finite candidate, use the stored witness for each child. The port records stay the same. By \cref{le:compat-substitution}, each new face still passes its cyclic test and the resulting boundary summaries dominate those computed for the parent. This yields a representation of the candidate cost whose state dominates the requested one.

Conversely, a representation attaining a finite entry of the parent restricts to child states with at most three caps by \cref{le:22}. Choosing these states costs at most the cost of the representation. Thus the minimum over the accepted choices equals the required entry. An S-node has three neighbors and a P-node at most four, each with $O(1)$ states by \cref{le:20}.
\end{proof}

\subsection{Gadgets}\label[section]{sec:5.lenses}

\begin{strategy}
For a chain the number of turns determines the minimum cost, since internal vertices can turn for free. For a non-chain child we prove a different property. If neither boundary word contains a cap, every feasible pair of summaries has the same minimum cost. The flow can then choose a pair on a small quadrilateral, the lens, while we charge a single offset (\cref{le:lens-gadgets}).
\end{strategy}

\begin{figure}[tbp]
\centering
\resizebox{\linewidth}{!}{
\begin{tikzpicture}[color=figink,x=1cm,y=1cm]
\colorlet{hl}{figblue}\colorlet{badc}{figred}\colorlet{cb}{figpale}\colorlet{co}{figpaleorange}\colorlet{cg}{figpalegreen}\colorlet{cy}{black!10}
\begin{scope}[yshift=-0.6cm]
\filldraw[fill=cb,draw=cb!60!black,rotate around={-122.0:(1.00,1.60)}] (1.00,1.60) ellipse (1.21 and 0.22);
\draw[line width=0.9pt] (2.00,3.20) -- (1.63,2.37);
\draw[line width=0.9pt] (2.00,3.20) -- (1.42,2.51);
\draw[line width=0.9pt] (0.00,0.00) -- (0.36,0.58);
\filldraw[fill=co,draw=co!60!black,rotate around={-58.0:(3.00,1.60)}] (3.00,1.60) ellipse (1.21 and 0.22);
\draw[line width=0.9pt] (2.00,3.20) -- (2.36,2.62);
\draw[line width=0.9pt] (4.00,0.00) -- (3.64,0.58);
\filldraw[fill=cg,draw=cg!60!black,rotate around={-90.0:(2.00,2.15)}] (2.00,2.15) ellipse (0.67 and 0.22);
\draw[line width=0.9pt] (2.00,3.20) -- (2.00,2.82);
\draw[line width=0.9pt] (2.00,1.10) -- (2.00,1.48);
\filldraw[fill=cy,draw=cy!60!black,rotate around={28.8:(1.00,0.55)}] (1.00,0.55) ellipse (0.73 and 0.22);
\draw[line width=0.9pt] (0.00,0.00) -- (0.36,0.20);
\draw[line width=0.9pt] (2.00,1.10) -- (1.64,0.90);
\filldraw[fill=cy,draw=cy!60!black,rotate around={151.2:(3.00,0.55)}] (3.00,0.55) ellipse (0.73 and 0.22);
\draw[line width=0.9pt] (4.00,0.00) -- (3.64,0.20);
\draw[line width=0.9pt] (2.00,1.10) -- (2.36,0.90);
\draw[figink!55,dashed,line width=.9pt] (0.00,0.00) -- (4.00,0.00);
\node[font=\small] at (2.00,-0.30) {$e_0$};
\fill (0.00,0.00) circle (2.2pt); \node[font=\small] at (-0.25,-0.22) {$u$};
\fill (4.00,0.00) circle (2.2pt); \node[font=\small] at (4.25,-0.22) {$v$};
\fill (2.00,3.20) circle (2.2pt); \node[font=\small] at (2.00,3.48) {$x$};
\fill (2.00,1.10) circle (2.2pt); \node[font=\small] at (2.30,1.10) {$y$};
\end{scope}
    \foreach \X in {2,7,11.8}\draw[fig rule] (\X,3.21) ++(-2.27,0) -- ++(4.54,0);
  \begin{scope}[yshift=8mm]
\node[fig heading,font=\footnotesize\bfseries] at (2,2.74) {(a) Edge $uv$ and five children};
\fill[cb] (7.00,0) -- ++(31:1.3) arc[start angle=31,end angle=149,radius=1.3] -- cycle;
\fill[co] (7.00,0) -- ++(211:1.3) arc[start angle=211,end angle=239,radius=1.3] -- cycle;
\fill[cg] (7.00,0) -- ++(301:1.3) arc[start angle=301,end angle=329,radius=1.3] -- cycle;
\draw[line width=1pt] (7.00,0) -- ++(45:1.25);
\draw[line width=1pt] (7.00,0) -- ++(135:1.25);
\draw[line width=1pt] (7.00,0) -- ++(225:1.25);
\draw[line width=1pt] (7.00,0) -- ++(315:1.25);
\draw[hl,line width=1pt] (7.00,0) ++(45:0.32) arc[start angle=45,end angle=135,radius=0.32];
\node[text=hl,font=\footnotesize] at (7.00,0.65) {$90^\circ$};
\draw[gray,line width=1pt] (7.00,0) ++(135:0.32) arc[start angle=135,end angle=225,radius=0.32];
\node[text=figink!80,font=\footnotesize] at (6.35,0.00) {$90^\circ$};
\draw[gray,line width=1pt] (7.00,0) ++(225:0.32) arc[start angle=225,end angle=315,radius=0.32];
\node[text=figink!80,font=\footnotesize] at (7.00,-0.65) {$90^\circ$};
\draw[gray,line width=1pt] (7.00,0) ++(315:0.32) arc[start angle=315,end angle=405,radius=0.32];
\node[text=figink!80,font=\footnotesize] at (7.65,-0.00) {$90^\circ$};
\fill (7.00,0) circle (2.2pt);
  \node[fig heading,font=\footnotesize\bfseries] at (7,2.74) {(b) Two darts of a child at $x$};
\fill[cg] (11.80,0) -- ++(76:1.3) arc[start angle=76,end angle=104,radius=1.3] -- cycle;
\fill[cy] (11.80,0) -- ++(166:1.3) arc[start angle=166,end angle=194,radius=1.3] -- cycle;
\fill[cy] (11.80,0) -- ++(-14:1.3) arc[start angle=-14,end angle=14,radius=1.3] -- cycle;
\draw[line width=1pt] (11.80,0) -- ++(0:1.25);
\draw[line width=1pt] (11.80,0) -- ++(90:1.25);
\draw[line width=1pt] (11.80,0) -- ++(180:1.25);
\draw[badc,line width=1pt] (11.80,0) ++(0:0.32) arc[start angle=0,end angle=90,radius=0.32];
\node[text=badc,font=\small\bfseries] at (12.26,0.46) {?};
\draw[badc,line width=1pt] (11.80,0) ++(90:0.32) arc[start angle=90,end angle=180,radius=0.32];
\node[text=badc,font=\small\bfseries] at (11.34,0.46) {?};
\draw[badc,line width=1pt] (11.80,0) ++(180:0.32) arc[start angle=180,end angle=360,radius=0.32];
\node[text=badc,font=\small\bfseries] at (11.80,-0.65) {?};
\fill (11.80,0) circle (2.2pt);
    \end{scope}
  \node[font=\small] at (7,-.99) {All four sectors are $90^\circ$.};
  \node[font=\small] at (11.8,-.99) {Which sector is flat?};
\node[fig heading,font=\footnotesize\bfseries] at (11.8,3.54) {(c) One dart per child at $y$};
\end{tikzpicture}}
\caption{An R-skeleton with reference edge $uv$ (dashed). Each segment at a vertex represents one dart. The blue child contributes two darts at $x$. At $y$ each child contributes one.}
\label{fig:forced-ports}
\end{figure}
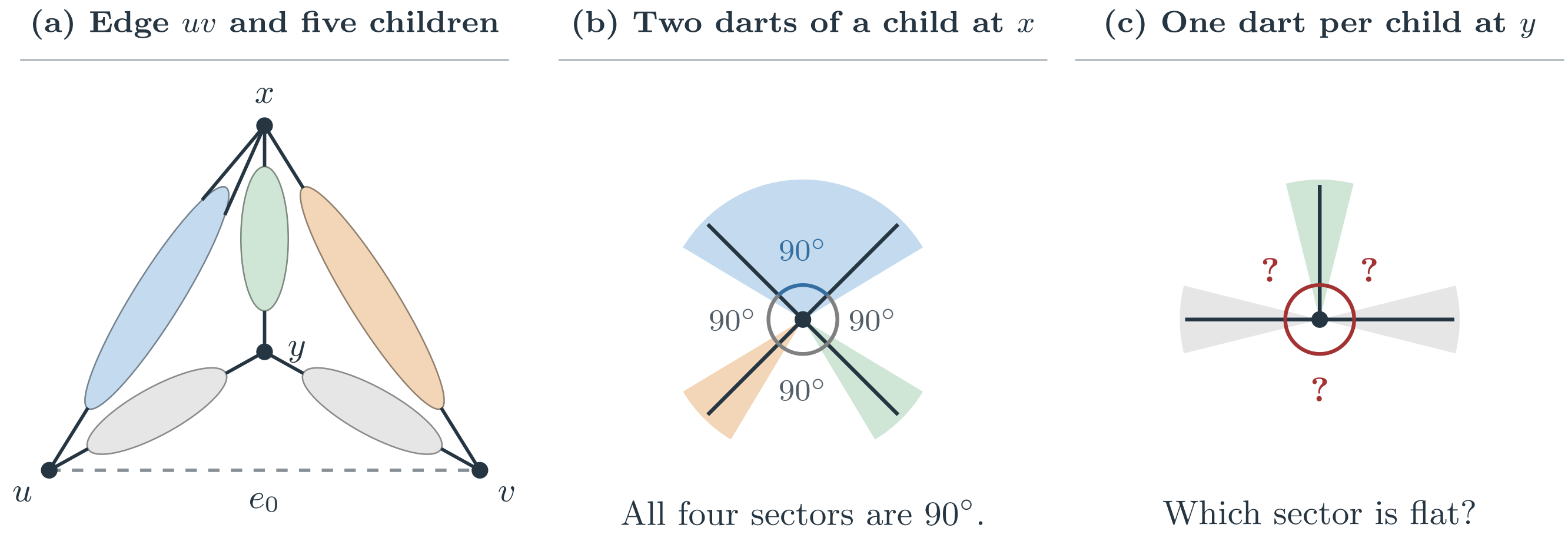

\begin{observation}\label[observation]{obs:forced-sectors}
\um{If} $H$ is a child of an R-node, \um{then} $H$ has one or two darts at each pole. \um{If} $H$ has two darts at a pole, \um{then} the pole has degree four in $G$ and all four sectors in its port record have size one.
\end{observation}
\begin{proof}
The skeleton has minimum degree three, so at least two darts at each pole lie outside the child. Since $G$ has maximum degree four, at most two darts belong to the child. If it has two, the four sector sizes are positive integers summing to four (\cref{fig:forced-ports}).
\end{proof}

At $x$ in \cref{fig:forced-ports}(b), all four sectors are right angles. At $y$ in (c), one sector is flat. The port records chosen for $uy$ and $vy$ determine which one (\cref{sec:oracle-children}).

\paragraph{Chain Gadgets.} The minimum cost of a chain $H$ with $n_0$ internal vertices and word $W$ is $\max(0,\lvert W\rvert-n_0)$ (\cref{le:23}). A letter at an internal vertex is free, and every other letter is a bend (\cref{fig:chain}(a)). By the same lemma, two letters suffice for type $II$ and six for mixed type with at most three caps. We represent $H$ by its \emph{chain gadget}, a path with six internal vertices, all of degree two. The first $\min(n_0,6)$ represent internal vertices of $H$, where a turn costs zero. The remaining vertices are virtual, as in \cref{sec:3.2}. Each turn at a virtual vertex represents one bend and costs one. A flat vertex costs zero.

\paragraph{Lenses.} Let $H$ be a child of an R-node that is not a chain. Let $u,v$ be the poles of $H$, and let $d_u,d_v$ be its internal degrees at them. We first determine which pairs of summaries can occur for type $II$. We then compare their minimum costs.

For a fixed order of the darts at a pole, changing the subdivision of its outer sector leaves the regular partial representation of $H$ and its cost unchanged (\cref{de:state}).

In pairs of summaries, we use $T$, $F$, $TF$, and $FT$ as shorthand. $T$ has rotation $1$ and first and last letters $T$; $F$ has rotation $-1$ and first and last letters $F$; $TF$ and $FT$ have rotation $0$ and the indicated first and last letters. For type $II$, \cref{le:20} gives $\rot(L),\rot(R)\in[-1,1]$. The next lemma lists the possible pairs of summaries for each $(d_u,d_v)$.

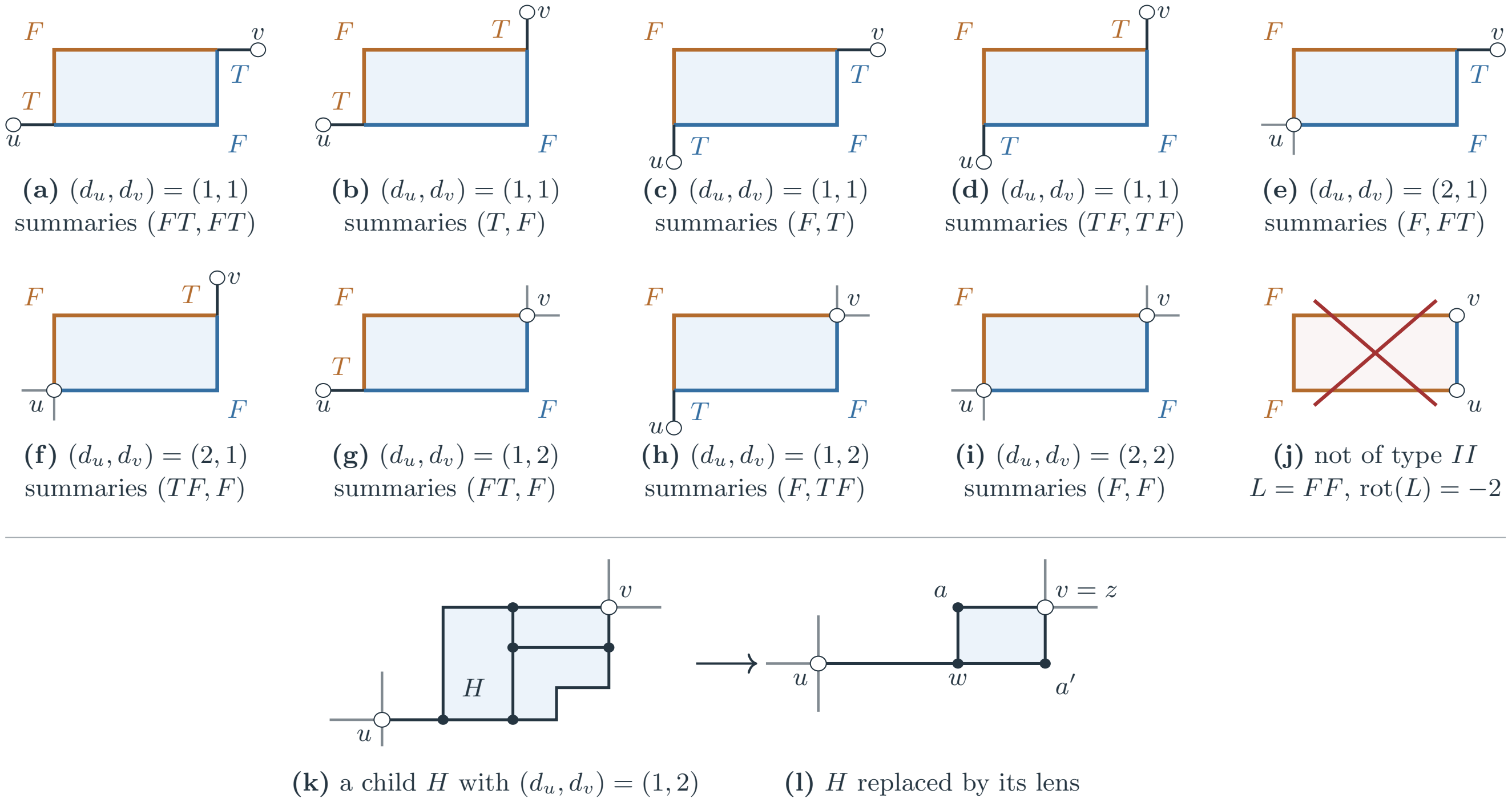
\begin{figure}[tbp]
\centering
\resizebox{\linewidth}{!}{
\begin{tikzpicture}[yscale=0.92,color=figink,x=1cm,y=1cm]
\colorlet{cL}{figorange}\colorlet{cR}{figblue}
\begin{scope}[shift={(0.0,0.0)}]
\fill[figpale!32] (0,0) rectangle (2,1);
\draw[cL,line width=1.3pt] (0,0) -- (0,1) -- (2,1);
\draw[cR,line width=1.3pt] (0,0) -- (2,0) -- (2,1);
\draw[line width=1pt] (-0.5,0.0) -- (0,0);
\draw[line width=1pt] (2,1) -- (2.5,1.0);
\draw[fill=white] (-0.5,0.0) circle (2.6pt) node[below,font=\small] {$u$};
\draw[fill=white] (2.5,1.0) circle (2.6pt) node[above,font=\small] {$v$};
\node[text=cL,font=\small] at (-0.25,1.25) {$F$};
\node[text=cR,font=\small] at (2.25,-0.25) {$F$};
\node[text=cL,font=\small] at (-0.28,0.32) {$T$};
\node[text=cR,font=\small] at (2.28,0.68) {$T$};
\node[font=\small,align=center] at (1,-1.10) {\textbf{(a)} $(d_u,d_v)=(1,1)$\\ summaries $(FT,FT)$};
\end{scope}
\begin{scope}[shift={(3.8,0.0)}]
\fill[figpale!32] (0,0) rectangle (2,1);
\draw[cL,line width=1.3pt] (0,0) -- (0,1) -- (2,1);
\draw[cR,line width=1.3pt] (0,0) -- (2,0) -- (2,1);
\draw[line width=1pt] (-0.5,0.0) -- (0,0);
\draw[line width=1pt] (2,1) -- (2.0,1.5);
\draw[fill=white] (-0.5,0.0) circle (2.6pt) node[below,font=\small] {$u$};
\draw[fill=white] (2.0,1.5) circle (2.6pt) node[right,font=\small] {$v$};
\node[text=cL,font=\small] at (-0.25,1.25) {$F$};
\node[text=cR,font=\small] at (2.25,-0.25) {$F$};
\node[text=cL,font=\small] at (-0.28,0.32) {$T$};
\node[text=cL,font=\small] at (1.68,1.28) {$T$};
\node[font=\small,align=center] at (1,-1.10) {\textbf{(b)} $(d_u,d_v)=(1,1)$\\ summaries $(T,F)$};
\end{scope}
\begin{scope}[shift={(7.6,0.0)}]
\fill[figpale!32] (0,0) rectangle (2,1);
\draw[cL,line width=1.3pt] (0,0) -- (0,1) -- (2,1);
\draw[cR,line width=1.3pt] (0,0) -- (2,0) -- (2,1);
\draw[line width=1pt] (0.0,-0.5) -- (0,0);
\draw[line width=1pt] (2,1) -- (2.5,1.0);
\draw[fill=white] (0.0,-0.5) circle (2.6pt) node[left,font=\small] {$u$};
\draw[fill=white] (2.5,1.0) circle (2.6pt) node[above,font=\small] {$v$};
\node[text=cL,font=\small] at (-0.25,1.25) {$F$};
\node[text=cR,font=\small] at (2.25,-0.25) {$F$};
\node[text=cR,font=\small] at (0.32,-0.28) {$T$};
\node[text=cR,font=\small] at (2.28,0.68) {$T$};
\node[font=\small,align=center] at (1,-1.10) {\textbf{(c)} $(d_u,d_v)=(1,1)$\\ summaries $(F,T)$};
\end{scope}
\begin{scope}[shift={(11.4,0.0)}]
\fill[figpale!32] (0,0) rectangle (2,1);
\draw[cL,line width=1.3pt] (0,0) -- (0,1) -- (2,1);
\draw[cR,line width=1.3pt] (0,0) -- (2,0) -- (2,1);
\draw[line width=1pt] (0.0,-0.5) -- (0,0);
\draw[line width=1pt] (2,1) -- (2.0,1.5);
\draw[fill=white] (0.0,-0.5) circle (2.6pt) node[left,font=\small] {$u$};
\draw[fill=white] (2.0,1.5) circle (2.6pt) node[right,font=\small] {$v$};
\node[text=cL,font=\small] at (-0.25,1.25) {$F$};
\node[text=cR,font=\small] at (2.25,-0.25) {$F$};
\node[text=cR,font=\small] at (0.32,-0.28) {$T$};
\node[text=cL,font=\small] at (1.68,1.28) {$T$};
\node[font=\small,align=center] at (1,-1.10) {\textbf{(d)} $(d_u,d_v)=(1,1)$\\ summaries $(TF,TF)$};
\end{scope}
\begin{scope}[shift={(15.2,0.0)}]
\fill[figpale!32] (0,0) rectangle (2,1);
\draw[figink!58,line width=0.8pt] (0,0) -- (-0.4,0) (0,0) -- (0,-0.4);
\draw[cL,line width=1.3pt] (0,0) -- (0,1) -- (2,1);
\draw[cR,line width=1.3pt] (0,0) -- (2,0) -- (2,1);
\draw[line width=1pt] (2,1) -- (2.5,1.0);
\draw[fill=white] (0.0,0.0) circle (2.6pt) node[below left,font=\small] {$u$};
\draw[fill=white] (2.5,1.0) circle (2.6pt) node[above,font=\small] {$v$};
\node[text=cL,font=\small] at (-0.25,1.25) {$F$};
\node[text=cR,font=\small] at (2.25,-0.25) {$F$};
\node[text=cR,font=\small] at (2.28,0.68) {$T$};
\node[font=\small,align=center] at (1,-1.10) {\textbf{(e)} $(d_u,d_v)=(2,1)$\\ summaries $(F,FT)$};
\end{scope}
\begin{scope}[shift={(0.0,-3.54)}]
\fill[figpale!32] (0,0) rectangle (2,1);
\draw[figink!58,line width=0.8pt] (0,0) -- (-0.4,0) (0,0) -- (0,-0.4);
\draw[cL,line width=1.3pt] (0,0) -- (0,1) -- (2,1);
\draw[cR,line width=1.3pt] (0,0) -- (2,0) -- (2,1);
\draw[line width=1pt] (2,1) -- (2.0,1.5);
\draw[fill=white] (0.0,0.0) circle (2.6pt) node[below left,font=\small] {$u$};
\draw[fill=white] (2.0,1.5) circle (2.6pt) node[right,font=\small] {$v$};
\node[text=cL,font=\small] at (-0.25,1.25) {$F$};
\node[text=cR,font=\small] at (2.25,-0.25) {$F$};
\node[text=cL,font=\small] at (1.68,1.28) {$T$};
\node[font=\small,align=center] at (1,-1.10) {\textbf{(f)} $(d_u,d_v)=(2,1)$\\ summaries $(TF,F)$};
\end{scope}
\begin{scope}[shift={(3.8,-3.54)}]
\fill[figpale!32] (0,0) rectangle (2,1);
\draw[figink!58,line width=0.8pt] (2,1) -- (2.4,1) (2,1) -- (2,1.4);
\draw[cL,line width=1.3pt] (0,0) -- (0,1) -- (2,1);
\draw[cR,line width=1.3pt] (0,0) -- (2,0) -- (2,1);
\draw[line width=1pt] (-0.5,0.0) -- (0,0);
\draw[fill=white] (-0.5,0.0) circle (2.6pt) node[below,font=\small] {$u$};
\draw[fill=white] (2.0,1.0) circle (2.6pt) node[above right,font=\small] {$v$};
\node[text=cL,font=\small] at (-0.25,1.25) {$F$};
\node[text=cR,font=\small] at (2.25,-0.25) {$F$};
\node[text=cL,font=\small] at (-0.28,0.32) {$T$};
\node[font=\small,align=center] at (1,-1.10) {\textbf{(g)} $(d_u,d_v)=(1,2)$\\ summaries $(FT,F)$};
\end{scope}
\begin{scope}[shift={(7.6,-3.54)}]
\fill[figpale!32] (0,0) rectangle (2,1);
\draw[figink!58,line width=0.8pt] (2,1) -- (2.4,1) (2,1) -- (2,1.4);
\draw[cL,line width=1.3pt] (0,0) -- (0,1) -- (2,1);
\draw[cR,line width=1.3pt] (0,0) -- (2,0) -- (2,1);
\draw[line width=1pt] (0.0,-0.5) -- (0,0);
\draw[fill=white] (0.0,-0.5) circle (2.6pt) node[left,font=\small] {$u$};
\draw[fill=white] (2.0,1.0) circle (2.6pt) node[above right,font=\small] {$v$};
\node[text=cL,font=\small] at (-0.25,1.25) {$F$};
\node[text=cR,font=\small] at (2.25,-0.25) {$F$};
\node[text=cR,font=\small] at (0.32,-0.28) {$T$};
\node[font=\small,align=center] at (1,-1.10) {\textbf{(h)} $(d_u,d_v)=(1,2)$\\ summaries $(F,TF)$};
\end{scope}
\begin{scope}[shift={(11.4,-3.54)}]
\fill[figpale!32] (0,0) rectangle (2,1);
\draw[figink!58,line width=0.8pt] (0,0) -- (-0.4,0) (0,0) -- (0,-0.4);
\draw[figink!58,line width=0.8pt] (2,1) -- (2.4,1) (2,1) -- (2,1.4);
\draw[cL,line width=1.3pt] (0,0) -- (0,1) -- (2,1);
\draw[cR,line width=1.3pt] (0,0) -- (2,0) -- (2,1);
\draw[fill=white] (0.0,0.0) circle (2.6pt) node[below left,font=\small] {$u$};
\draw[fill=white] (2.0,1.0) circle (2.6pt) node[above right,font=\small] {$v$};
\node[text=cL,font=\small] at (-0.25,1.25) {$F$};
\node[text=cR,font=\small] at (2.25,-0.25) {$F$};
\node[font=\small,align=center] at (1,-1.10) {\textbf{(i)} $(d_u,d_v)=(2,2)$\\ summaries $(F,F)$};
\end{scope}
\begin{scope}[shift={(15.2,-3.54)}]
\fill[figred!5] (0,0) rectangle (2,1);
\draw[cL,line width=1.3pt] (2,1) -- (0,1) -- (0,0) -- (2,0);
\draw[cR,line width=1.3pt] (2,0) -- (2,1);
\draw[fill=white] (2.0,0.0) circle (2.6pt) node[below right,font=\small] {$u$};
\draw[fill=white] (2.0,1.0) circle (2.6pt) node[above right,font=\small] {$v$};
\node[text=cL,font=\small] at (-0.25,1.25) {$F$};
\node[text=cL,font=\small] at (-0.25,-0.25) {$F$};
\draw[figred,line width=1.25pt] (0.25,-0.2) -- (1.75,1.2);
\draw[figred,line width=1.25pt] (0.25,1.2) -- (1.75,-0.2);
\node[font=\small,align=center] at (1,-1.10) {\textbf{(j)} not of type $II$\\ $L=FF$, $\rot(L)=-2$};
\end{scope}
  \draw[fig rule] (-.6,-5.50) -- (17.8,-5.50);
\begin{scope}[shift={(4.02,-7.18)},scale=1.07]
\begin{scope}
\draw[figink!58,line width=0.9pt] (0,-0.7) -- (-0.6,-0.7) (0,-0.7) -- (0,-0.1) (0,-0.7) -- (0,-1.03);
\draw[figink!58,line width=0.9pt] (2.6,0.7) -- (3.2,0.7) (2.6,0.7) -- (2.6,1.3);
\filldraw[fill=figpale!32,line width=1pt] (0.7,-0.7) -- (2.0,-0.7) -- (2.0,-0.3) -- (2.6,-0.3) -- (2.6,0.7) -- (0.7,0.7) -- cycle;
\draw[line width=1pt] (0,-0.7) -- (0.7,-0.7);
\draw[line width=1pt] (1.5,-0.7) -- (1.5,0.7) (1.5,0.2) -- (2.6,0.2);
\foreach \p in {(0.7,-0.7),(1.5,-0.7),(1.5,0.7),(1.5,0.2),(2.6,0.2)} \fill \p circle (1.8pt);
\node[font=\small] at (1.05,-0.3) {$H$};
\draw[fill=white] (0,-0.7) circle (2.6pt) node[below left,font=\small] {$u$};
\draw[fill=white] (2.6,0.7) circle (2.6pt) node[above right,font=\small] {$v$};
\node[font=\small,align=center] at (1.3,-1.5) {\textbf{(k)} a child $H$ with $(d_u,d_v)=(1,2)$};
\end{scope}
\begin{scope}[shift={(5,0)}]
\draw[figink!58,line width=0.9pt] (0,0) -- (-0.6,0) (0,0) -- (0,0.6) (0,0) -- (0,-0.6);
\draw[figink!58,line width=0.9pt] (2.6,0.7) -- (3.2,0.7) (2.6,0.7) -- (2.6,1.3);
\filldraw[fill=figpale!32,line width=1pt] (1.6,0) rectangle (2.6,0.7);
\draw[line width=1pt] (0,0) -- (1.6,0);
\fill (1.6,0) circle (1.8pt) node[below,font=\small] {$w$};
\fill (2.6,0) circle (1.8pt) node[below right,font=\small] {$a'$};
\fill (1.6,0.7) circle (1.8pt) node[above left,font=\small] {$a$};
\draw[fill=white] (0,0) circle (2.6pt) node[below left,font=\small] {$u$};
\draw[fill=white] (2.6,0.7) circle (2.6pt) node[above right,font=\small] {$v=z$};
\node[font=\small,align=center] at (1.3,-1.5) {\textbf{(l)} $H$ replaced by its lens};
\end{scope}
\draw[->,line width=0.8pt] (3.6,0) -- (4.3,0);
\end{scope}
\end{tikzpicture}}
\caption{(a)--(i) The nine pairs of summaries in \cref{le:intrinsic-lens}. In (j), $L=FF$ rules out type $II$. In (a)--(j), read $L$ (orange) from $v$ to $u$ and $R$ (blue) from $u$ to $v$. (k)--(l) A child and its lens for $(d_u,d_v)=(1,2)$. Gray edges and stubs belong to the rest of $G$.}
\label{fig:lens-pairs}
\end{figure}

\begin{lemma}\label[lemma]{le:intrinsic-lens}
\um{If} $H$ is a non-chain child of an R-node and has internal degrees $d_u,d_v$ at its poles, \um{then} every regular partial representation of $H$ of type $II$ has two nonempty alternating boundary words. Their summaries form one of the pairs listed below for $(d_u,d_v)$ (\cref{fig:lens-pairs}).
\[
\begin{array}{c|l}
(d_u,d_v)&\text{Summaries of } L \text{ and } R\\\hline
(1,1)&(T,F),(F,T),(TF,TF),(FT,FT)\\
(2,1)&(F,FT),(TF,F)\\
(1,2)&(F,TF),(FT,F)\\
(2,2)&(F,F)
\end{array}
\]
\um{If} one pair listed for $(d_u,d_v)$ is realizable, \um{then} all pairs listed for $(d_u,d_v)$ are realizable and have the same minimum cost.
\end{lemma}

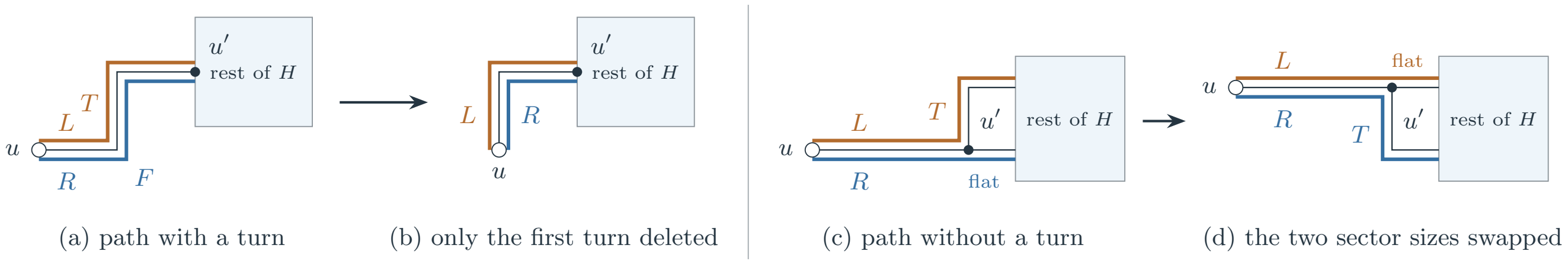
\begin{figure}[tbp]
\centering
\resizebox{\linewidth}{!}{
\begin{tikzpicture}[color=figink,x=1cm,y=1cm]
\colorlet{cL}{figorange}\colorlet{cR}{figblue}
\begin{scope}[xshift=0.0cm]
\filldraw[fill=figpale!29,draw=figink!52] (2.00,0.30) rectangle (3.50,1.70); \node[font=\scriptsize] at (2.75,1.00) {rest of $H$};
\draw[line width=0.5pt] (0.00,0.00) -- (1.00,0.00) -- (1.00,1.00) -- (2.00,1.00);
\draw[cL,line width=1.3pt] (0.00,0.12) -- (0.88,0.12) -- (0.88,1.12) -- (2.00,1.12);
\draw[cR,line width=1.3pt] (0.00,-0.12) -- (1.12,-0.12) -- (1.12,0.88) -- (2.00,0.88);
\draw[fill=white] (0.00,0.00) circle (2.6pt); \node[font=\small,anchor=east] at (-0.12,0.00) {$u$};
\node[text=cL,font=\small] at (0.35,0.35) {$L$};
\node[text=cR,font=\small] at (0.35,-0.40) {$R$};
\node[text=cL,font=\small\bfseries] at (0.65,0.60) {$T$};
\node[text=cR,font=\small\bfseries] at (1.35,-0.35) {$F$};
\fill (2,1) circle (1.8pt); \node[font=\small,anchor=west] at (2.05,1.36) {$u'$};
\node[text=figink,font=\small] at (1.70,-1.14) {(a) path with a turn};
\end{scope}
\begin{scope}[xshift=4.89cm]
\filldraw[fill=figpale!29,draw=figink!52] (2.00,0.30) rectangle (3.50,1.70); \node[font=\scriptsize] at (2.75,1.00) {rest of $H$};
\draw[line width=0.5pt] (1.00,0.00) -- (1.00,1.00) -- (2.00,1.00);
\draw[cL,line width=1.3pt] (0.88,0.00) -- (0.88,1.12) -- (2.00,1.12);
\draw[cR,line width=1.3pt] (1.12,0.00) -- (1.12,0.88) -- (2.00,0.88);
\draw[fill=white] (1.00,0.00) circle (2.6pt); \node[font=\small,anchor=north] at (1.00,-0.10) {$u$};
\node[text=cL,font=\small] at (0.60,0.45) {$L$};
\node[text=cR,font=\small] at (1.40,0.45) {$R$};
\fill (2,1) circle (1.8pt); \node[font=\small,anchor=west] at (2.05,1.36) {$u'$};
\node[text=figink,font=\small] at (1.70,-1.14) {(b) only the first turn deleted};
\end{scope}
\begin{scope}[xshift=9.9cm]
\filldraw[fill=figpale!29,draw=figink!52] (2.60,-0.40) rectangle (4.00,1.20); \node[font=\scriptsize] at (3.30,0.40) {rest of $H$};
\draw[line width=0.5pt] (0.00,0.00) -- (2.60,0.00);
\draw[line width=0.5pt] (2.00,0.00) -- (2.00,0.80) -- (2.60,0.80);
\draw[cL,line width=1.3pt] (0.00,0.12) -- (1.88,0.12) -- (1.88,0.92) -- (2.60,0.92);
\draw[cR,line width=1.3pt] (0.00,-0.12) -- (2.60,-0.12);
\draw[fill=white] (0.00,0.00) circle (2.6pt); \node[font=\small,anchor=east] at (-0.12,0.00) {$u$};
\fill (2,0) circle (1.8pt);
\node[text=cL,font=\small] at (0.60,0.35) {$L$};
\node[text=cR,font=\small] at (0.60,-0.40) {$R$};
\node[text=cL,font=\small\bfseries] at (1.60,0.50) {$T$};
\node[text=cR,font=\scriptsize] at (2.20,-0.40) {flat};
\node[font=\small,anchor=west] at (2.02,0.40) {$u'$};
\node[text=figink,font=\small] at (1.8,-1.14) {(c) path without a turn};
\end{scope}
\begin{scope}[xshift=15.32cm,yshift=0.8cm]
\filldraw[fill=figpale!29,draw=figink!52] (2.60,-1.20) rectangle (4.00,0.40); \node[font=\scriptsize] at (3.30,-0.40) {rest of $H$};
\draw[line width=0.5pt] (0.00,0.00) -- (2.60,0.00);
\draw[line width=0.5pt] (2.00,0.00) -- (2.00,-0.80) -- (2.60,-0.80);
\draw[cL,line width=1.3pt] (0.00,0.12) -- (2.60,0.12);
\draw[cR,line width=1.3pt] (0.00,-0.12) -- (1.88,-0.12) -- (1.88,-0.92) -- (2.60,-0.92);
\draw[fill=white] (0.00,0.00) circle (2.6pt); \node[font=\small,anchor=east] at (-0.12,0.00) {$u$};
\fill (2,0) circle (1.8pt);
\node[text=cL,font=\small] at (0.60,0.35) {$L$};
\node[text=cR,font=\small] at (0.60,-0.40) {$R$};
\node[text=cR,font=\small\bfseries] at (1.60,-0.60) {$T$};
\node[text=cL,font=\scriptsize] at (2.20,0.35) {flat};
\node[font=\small,anchor=west] at (2.02,-0.40) {$u'$};
\node[text=figink,font=\small] at (1.88,-1.94) {(d) the two sector sizes swapped};
\end{scope}
  \draw[fig rule] (9.08,-1.4)--(9.08,1.86);
  \draw[-{Stealth[length=2.4mm]},figink,line width=.9pt] (3.85,.61)--(4.98,.61);
  \draw[-{Stealth[length=2.4mm]},figink,line width=.9pt] (14.13,.37)--(14.68,.37);
\end{tikzpicture}}
\caption{The two moves at a pole $u$ of internal degree one in \cref{le:intrinsic-lens}. (a)--(b) Deleting the first turn from $u$. (c)--(d) Swapping the sector sizes at $u^\prime$. The paths $L$ and $R$ are orange and blue, respectively.}
\label{fig:pole-moves}
\end{figure}

\begin{figure}[tbp]
\centering
\resizebox{.71\linewidth}{!}{
\begin{tikzpicture}[color=figink,x=1.6cm,y=1.6cm]
\colorlet{cL}{figorange}\colorlet{cR}{figblue}
\begin{scope}[shift={(0.0,0)}]
\fill[figpale!38] (0.00,0.00) -- (1.00,0.00) -- (1.00,0.40) -- (2.00,0.40) -- (2.00,1.00) -- (1.50,1.00) -- (1.50,0.75) -- (0.90,0.75) -- (0.90,0.45) -- (0.00,0.45) -- cycle;
\draw[black!45,line width=0.8pt] (0,0) -- (-0.35,0);
\draw[black!45,line width=0.8pt] (0,0) -- (0,-0.35);
\draw[cR,line width=1.3pt] (0.00,0.00) -- (1.00,0.00) -- (1.00,0.40) -- (2.00,0.40) -- (2.00,1.00);
\draw[cL,line width=1.3pt] (2.00,1.00) -- (1.50,1.00) -- (1.50,0.75) -- (0.90,0.75) -- (0.90,0.45) -- (0.00,0.45) -- (0.00,0.00);
\draw[line width=1pt] (2.00,1.00) -- (2.50,1.00);
\draw[fill=white] (0.00,0.00) circle (2.6pt) node[below left,font=\small] {$u$};
\draw[fill=white] (2.50,1.00) circle (2.6pt) node[right,font=\small] {$v$};
\node[text=cR,font=\small] at (1.14,-0.14) {$F$};
\node[text=cR,font=\small] at (1.14,0.26) {$T$};
\node[text=cR,font=\small] at (2.14,0.26) {$F$};
\node[text=cR,font=\small] at (2.20,0.80) {$T$};
\node[text=cL,font=\small] at (1.36,1.14) {$F$};
\node[text=cL,font=\small] at (1.36,0.89) {$T$};
\node[text=cL,font=\small] at (0.76,0.89) {$F$};
\node[text=cL,font=\small] at (0.76,0.59) {$T$};
\node[text=cL,font=\small] at (-0.14,0.59) {$F$};
\node[font=\small,align=center,fig band,minimum width=49mm,minimum height=10mm] at (1.1,-0.815) {(a) $(L,R)=(FTFTF,FTFT)$\\ summaries $(F,FT)$};
\end{scope}
\begin{scope}[shift={(4.47,0)}]
\fill[figpale!38] (0.00,0.00) -- (0.45,0.00) -- (0.45,0.90) -- (0.75,0.90) -- (0.75,1.50) -- (1.00,1.50) -- (1.00,2.00) -- (0.40,2.00) -- (0.40,1.00) -- (0.00,1.00) -- cycle;
\draw[black!45,line width=0.8pt] (0,0) -- (-0.35,0);
\draw[black!45,line width=0.8pt] (0,0) -- (0,-0.35);
\draw[cR,line width=1.3pt] (0.00,0.00) -- (0.45,0.00) -- (0.45,0.90) -- (0.75,0.90) -- (0.75,1.50) -- (1.00,1.50) -- (1.00,2.00);
\draw[cL,line width=1.3pt] (1.00,2.00) -- (0.40,2.00) -- (0.40,1.00) -- (0.00,1.00) -- (0.00,0.00);
\draw[line width=1pt] (1.00,2.00) -- (1.00,2.50);
\draw[fill=white] (0.00,0.00) circle (2.6pt) node[below left,font=\small] {$u$};
\draw[fill=white] (1.00,2.50) circle (2.6pt) node[above,font=\small] {$v$};
\node[text=cR,font=\small] at (1.14,1.36) {$F$};
\node[text=cR,font=\small] at (0.89,1.36) {$T$};
\node[text=cR,font=\small] at (0.89,0.76) {$F$};
\node[text=cR,font=\small] at (0.59,0.76) {$T$};
\node[text=cR,font=\small] at (0.59,-0.14) {$F$};
\node[text=cL,font=\small] at (-0.14,1.14) {$F$};
\node[text=cL,font=\small] at (0.26,1.14) {$T$};
\node[text=cL,font=\small] at (0.26,2.14) {$F$};
\node[text=cL,font=\small] at (0.80,2.20) {$T$};
\node[font=\small,align=center,fig band,minimum width=49mm,minimum height=10mm] at (0.6,-0.815) {(b) $(L,R)=(TFTF,FTFTF)$\\ summaries $(TF,F)$};
\end{scope}
\draw[-{Stealth[length=2.25mm]},line width=.95pt] (2.89,0.55) -- (3.91,0.55) node[midway,above,font=\small] {reflect};
\end{tikzpicture}}
\caption{Reflection at $(d_u,d_v)=(2,1)$ in \cref{le:intrinsic-lens}. The paths $L$ and $R$ are orange and blue, respectively. Gray stubs belong to the rest of $G$.}
\label{fig:reflection}
\end{figure}
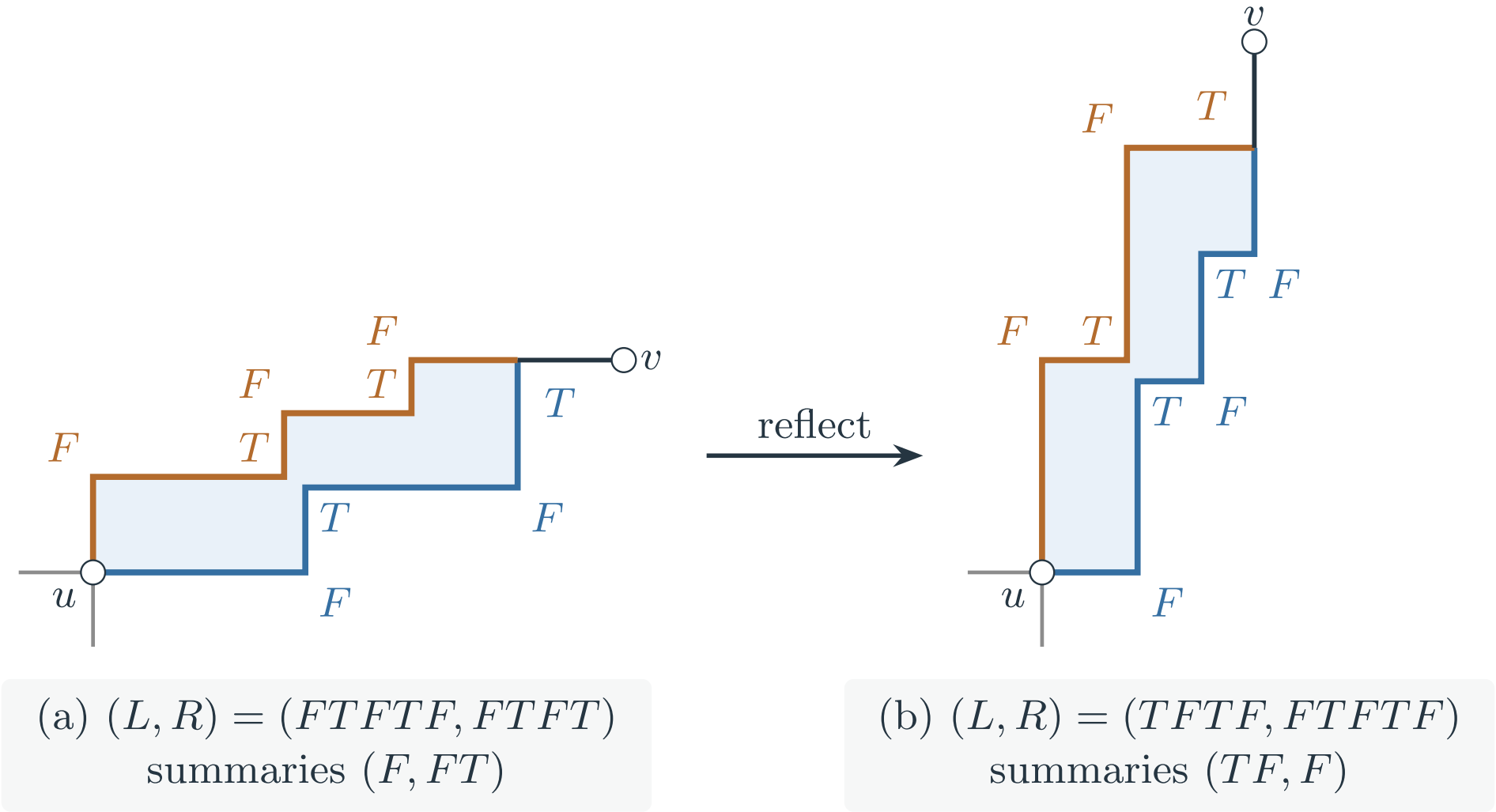

\begin{proof}
At each pole of internal degree one, at least one of the two boundary words has a $T$ at that end. Follow the path from the pole through vertices of degree two. As $H+e_0$ has no cut vertex (\cref{le:boundary-faces}), only a pole can have degree one in $H$. Thus the path reaches a vertex of degree at least three, since otherwise $H$ would be a chain. Its first turn, if any, contributes opposite letters on the two sides. If the path is straight, at least one boundary sector at the first such vertex contributes $T$ (\cref{fig:pole-moves}(a),(c)).

We count how many ends can be labelled $T$. For a nonempty linear noFF word $W$, $\rot(W)+1$ counts these ends plus the pairs $TT$, by \cref{le:4}(c) with $T$ and $F$ exchanged. A single $T$ counts at both ends. An empty word has no ends but contributes $\rot(\epsilon)+1=1$.
At a pole $x\in\{u,v\}$, each of the $d_x-1$ inside sectors has size at least one, so $\alpha_x\le 5-d_x$. By \cref{le:20},
\[
\underbrace{(\rot(L)+1)}_{\text{left path contribution}}+\underbrace{(\rot(R)+1)}_{\text{right path contribution}}=\alpha_u+\alpha_v-6\le \underbrace{4-d_u-d_v}_{\text{degree-one poles}}.
\]
By \cref{obs:forced-sectors}, $4-d_u-d_v$ is exactly the number of poles of internal degree one. Each such pole already contributes at least one end labelled $T$. Hence equality holds and $\alpha_x=5-d_x$ at both poles. Thus neither word is empty and neither contains $TT$. Both are noFF, so both alternate.

At each pole of internal degree one exactly one word has a $T$ at that end. All other ends are labelled $F$. Choosing which word gets the $T$ at each such pole and reading $L$ from $v$ to $u$ and $R$ from $u$ to $v$ gives precisely the pairs in the table (\cref{fig:lens-pairs}(a)--(i)).

\emph{Equal costs.} Fix $(d_u,d_v)$ and suppose that at least one listed pair is realizable. Take a cheapest drawing among those realizing a listed pair. By reflections and changes of angles near a pole, we can realize every other listed pair for the same internal degrees at the poles without increasing the cost (\cref{fig:reflection}). Thus all these pairs have the same minimum cost.

Recall that $\operatorname{rev}$ reverses a word without exchanging $T$ and $F$. A reflection maps $(L,R)$ to $(\operatorname{rev}R,\operatorname{rev}L)$, keeps $d_u$ and $d_v$, and preserves the cost (\cref{fig:reflection}(a),(b)); it exchanges the pairs in (e) and (f), in (g) and (h), in (b) and (c), and in (a) and (d) of \cref{fig:lens-pairs}. This suffices for rows $(2,1)$ and $(1,2)$, and row $(2,2)$ has a single pair.

In row $(1,1)$, reflection gives two groups, $\{(T,F),(F,T)\}$ and $\{(TF,TF),(FT,FT)\}$. The rotations are $1$ and $-1$ in the first group and both zero in the second. Since reflection just swaps the two rotations, it cannot take us from one group to the other.

We link the two groups by changing the drawing near $u$, where $L$ ends and $R$ begins. By reflecting the drawing if necessary, we may assume that $L$ ends with $T$ and $R$ begins with $F$. Let $P$ be the path described above from $u$ to the first vertex $u'$ of degree at least three. If $P$ turns, remove its first bend or make its first turning vertex flat, whichever turn occurs first from $u$ (\cref{fig:pole-moves}(a)--(b)). Otherwise $u'$ has degree three, with a right angle on the side of $L$ and a flat sector on the side of $R$. We swap the sizes of these two sectors (\cref{fig:pole-moves}(c)--(d)).

Every edge of $P$ is a bridge. The first move deletes a final $T$ of $L$ and an initial $F$ of $R$. The second deletes the same final $T$ and prefixes $T$ to $R$. Neither move creates $FF$. Only the turns along the outer walk change, and its rotation and all vertex angle sums are preserved, so \cref{le:tamassia} applies. Whichever move applies, it decreases $\rot(L)$ by one and increases $\rot(R)$ by one. Thus $(T,F)$ becomes $(TF,TF)$ and $(FT,FT)$ becomes $(F,T)$. This connects the two groups in both directions without increasing the cost.
\end{proof}

\phantomsection\label{guide:lens-cost}For each pair of summaries listed in \cref{le:intrinsic-lens} for $(d_u,d_v)$, consider the minimum cost of a regular partial representation of type $II$ realizing that pair. By the lemma, these minima coincide. We denote their common value by $c_H$, with $c_H=\infty$ if no pair is realizable. We use $c_H$ as the offset of the gadget. The \emph{lens} of $H$ is a quadrilateral $w\,a\,z\,a'$ with no bends on its edges; at $u$ we attach an edge $uw$ if $d_u=1$ and identify $w$ with $u$ if $d_u=2$, and at $v$ we do the same with $z$. At vertices introduced by the lens, angular arcs have cost zero. The four corners of its internal face must all be $T$ to give rotation four. At each attachment of degree three, one of the two remaining sectors is flat and the other is a right angle. We can choose the flat sector independently at each such attachment. This gives exactly the pairs in \cref{le:intrinsic-lens} (\cref{fig:lens-pairs}).

\begin{example}
In \cref{fig:lens-pairs}(k)--(l), the lens attaches to $u$ by $uw$ and has $z=v$. The word $L=FT$ is unchanged. On $R$, replacing $FTF$ by $F$ preserves the summary.
\end{example}

\paragraph{Exact Representation.}

A gadget with an offset \emph{represents} a family of regular partial representations of a child \emph{exactly} if the following holds for each pair of summaries admissible for the specified types and cap bound. The minimum cost of producing the pair with the gadget, plus the offset, equals the minimum cost of a representation in the family with that pair, taken over all compatible port records. An unattainable pair has cost $\infty$.

\begin{lemma}\label[lemma]{le:lens-gadgets}
\um{If} a child $H$ of an R-node is not a chain, \um{then} the lens with offset $c_H$ represents $H$ exactly for type $II$ and for mixed type with no caps on the type-$O$ path. \um{If} a child $H$ of an R-node is a chain, \um{then} the chain gadget represents $H$ exactly for type $II$ and for mixed type with at most three caps on the type-$O$ path.
\end{lemma}
\begin{proof}
\emph{Lens.} The lens produces exactly the listed pairs at cost zero (\cref{fig:lens-pairs}). For type $II$, \cref{le:intrinsic-lens} gives minimum cost $c_H$ for each listed pair, including the case $c_H=\infty$ when none is realizable. At each pole the lens occupies the same block of dart positions as the child. With one dart there is no inside sector. With two, all four sectors are right angles (\cref{obs:forced-sectors}). Thus we can keep the outside sectors, and equal summaries preserve the word tests by \cref{le:21}(a). For $IO$ and $OI$ without caps, the type-$O$ word is also noFF. Conversely, both words of a regular partial representation of type $II$ alternate by \cref{le:intrinsic-lens}, so either can be assigned type $O$ without introducing a cap. The same representations therefore give the same cost.

\emph{Chain gadget.} Let $n_0$ be the number of internal vertices of the chain. For a word $W$, at most $n_0$ turns are free, so the gadget costs at least $\max(0,|W|-n_0)$. Choose a shortest such word for the prescribed summaries. With at most three caps it has length at most six by \cref{le:23}. Placing its letters at the first $\lvert W\rvert$ internal vertices attains the bound.
\end{proof}

\subsection{Query-Networks}\label[section]{sec:5.oracle}

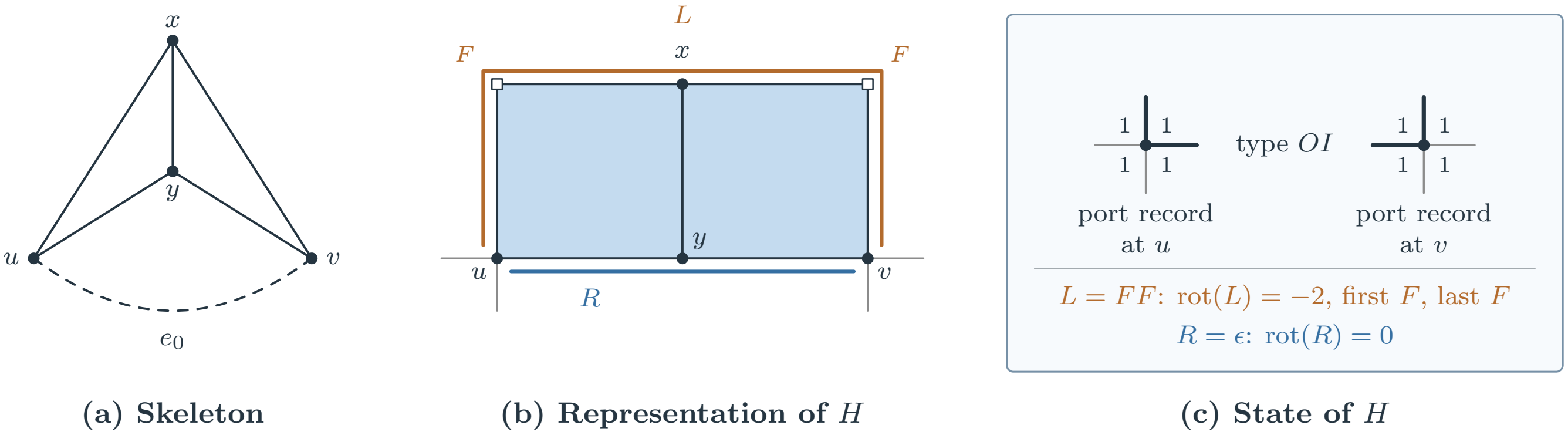
\begin{figure}[tbp]
\centering
\resizebox{\linewidth}{!}{
\begin{tikzpicture}[yscale=0.94,x=.5cm,y=.5cm,line cap=round,line join=round,color=figink,
  g/.style={figink,line width=.7pt},
  vert/.style={circle,fill=figink,inner sep=0pt,minimum size=3.6pt},
  bnd/.style={rectangle,draw=figink,fill=white,line width=.45pt,inner sep=0pt,minimum size=3.2pt},
  lab/.style={text=figink,font=\fontsize{8}{9}\selectfont,inner sep=0pt},
  let/.style={font=\fontsize{7}{8}\selectfont,inner sep=0pt}]
\begin{scope}[shift={(0,0)}]
\draw[g] (0,0) -- (3,5) -- (6,0) (0,0) -- (3,2) -- (6,0) (3,2) -- (3,5);
\draw[g,dashed] (0,0) .. controls (2,-1.6) and (4,-1.6) .. (6,0);
\foreach \p in {(0,0),(6,0),(3,5),(3,2)} \node[vert] at \p {};
\node[lab,anchor=east] at (-0.3,0) {$u$};
\node[lab,anchor=west] at (6.3,0) {$v$};
\node[lab,anchor=south] at (3,5.3) {$x$};
\node[lab,anchor=north] at (3,1.7) {$y$};
\node[lab] at (3,-1.9) {$e_0$};
\node[fig heading] at (3,-3.6) {(a) Skeleton};
\end{scope}
\begin{scope}[shift={(10,0)}]
\fill[figpale] (0,0) rectangle (8,4);
\draw[black!45,line width=.6pt] (0,0) -- (-1.2,0) (0,0) -- (0,-1.2) (8,0) -- (9.2,0) (8,0) -- (8,-1.2);
\draw[g] (0,0) -- (8,0);
\draw[g] (0,0) -- (0,4) -- (8,4) -- (8,0);
\draw[g] (4,0) -- (4,4);
\draw[figorange,line width=1.1pt] (8.3,0.3) -- (8.3,4.3) -- (-0.3,4.3) -- (-0.3,0.3);
\draw[figblue,line width=1.1pt] (0.3,-0.3) -- (7.7,-0.3);
\node[let,text=figorange] at (8.7,4.7) {$F$};
\node[let,text=figorange] at (-0.7,4.7) {$F$};
\foreach \p in {(0,0),(8,0),(4,4),(4,0)} \node[vert] at \p {};
\foreach \p in {(0,4),(8,4)} \node[bnd] at \p {};
\node[lab,anchor=north east] at (-0.2,-0.2) {$u$};
\node[lab,anchor=north west] at (8.2,-0.2) {$v$};
\node[lab,anchor=south] at (4,4.6) {$x$};
\node[lab,anchor=south west] at (4.2,0.2) {$y$};
\node[lab,text=figorange] at (4,5.6) {$L$};
\node[lab,text=figblue] at (2,-0.9) {$R$};
\node[fig heading] at (4,-3.6) {(b) Representation of $H$};
\end{scope}
\begin{scope}[shift={(23,0)}]
\draw[fig state] (-2,-2.6) rectangle (10,5.6);
\begin{scope}[shift={(1,2.6)}]
  \draw[figink,line width=1.3pt] (0,0) -- (1.1,0) (0,0) -- (0,1.1);
  \draw[black!45,line width=.6pt] (0,0) -- (-1.1,0) (0,0) -- (0,-1.1);
  \node[vert] at (0,0) {};
  \foreach \x/\y in {0.45/0.45,-0.45/0.45,-0.45/-0.45,0.45/-0.45} \node[let] at (\x,\y) {$1$};
  \node[lab,align=center] at (0,-1.9) {port record\\at $u$};
\end{scope}
\begin{scope}[shift={(7,2.6)}]
  \draw[figink,line width=1.3pt] (0,0) -- (-1.1,0) (0,0) -- (0,1.1);
  \draw[black!45,line width=.6pt] (0,0) -- (1.1,0) (0,0) -- (0,-1.1);
  \node[vert] at (0,0) {};
  \foreach \x/\y in {0.45/0.45,-0.45/0.45,-0.45/-0.45,0.45/-0.45} \node[let] at (\x,\y) {$1$};
  \node[lab,align=center] at (0,-1.9) {port record\\at $v$};
\end{scope}
\draw[fig rule] (-1.4,-.23)--(9.4,-.23);
  \node[lab] at (4,2.6) {type $OI$};
\node[lab,text=figorange] at (4,-0.9) {$L=FF$: $\rot(L)=-2$, first $F$, last $F$};
\node[lab,text=figblue] at (4,-1.8) {$R=\epsilon$: $\rot(R)=0$};
\node[fig heading] at (4,-3.6) {(c) State of $H$};
\end{scope}
\end{tikzpicture}}
\caption{(a) A $K_4$ skeleton with reference edge $e_0=uv$ (dashed) and five single-edge children. (b) The expansion $H$ with $L$ in orange and $R$ in blue. Squares mark bends and gray stubs belong to the rest of $G$. (c) Its state, in the notation of \cref{fig:sp-interface}.}
\label{fig:r-state}
\end{figure}

\begin{strategy}

An R-node sends one dominance table to each neighbor in the two passes of \cref{sec:4.5}. Each table has $O(1)$ entries by \cref{le:20}. We describe how to compute one entry from the other neighbors' messages. \Cref{fig:r-state} shows an expansion and one of its states.
\end{strategy}

Let \phantomsection\label{guide:R-size}$\mu$ be an R-node with $m$ skeleton edges, $\nu$ a neighbor of $\mu$, and $H$ the expansion of $\mu\nu$ (\cref{de:5}). Its reference edge $e_0=uv$ represents the side of $\nu$, and every other skeleton edge represents a child of $H$. For each child we are given its dominance table, its darts at the poles and, if it is a chain, its length.

A \emph{query} is a state $q$ of $H$ with at most three caps on the path of type $O$, if any (\cref{le:three-cap-root}). To answer $q$, we compute $\domcost_H(q)$, the minimum cost of a representation whose state dominates $q$.

We fix one of the two planar rotation systems of the skeleton (\cref{le:spqr}). We first answer the queries compatible with it at both poles. \Cref{le:compatible-R-oracle} shows how to complete the table by symmetry.

\begin{strategy}
We construct a query-network for each choice that passes the checks in \cref{sec:oracle-children} (\cref{sec:oracle-network}). In \cref{sec:oracle-correctness} we verify the angle and word constraints and prove that minimizing the flow cost plus the offsets over all choices gives $\domcost_H(q)$.
\end{strategy}

\subsubsection{Choosing the Frozen Children}\label[section]{sec:oracle-children}

\begin{strategy}
We fix the states of the children incident to $u$ or $v$ to respect the port records of $q$. For a mixed query we also fix the states of any other non-chain children that carry caps on the path of type $O$, since a lens produces only alternating words.
\end{strategy}

Each side of a child $K$ inherits the type of the boundary path of $H$ containing it, or type $I$ if it lies on an internal face (\cref{le:22}). We choose states of $K$ only from the corresponding block of $\domcost_K$.
\begin{enumerate}
\item Let $\mathcal{P}$ be the set of children incident to $u$ or $v$. At each pole there are at most three such children, since $e_0$ occupies one of at most four incidences. We choose a state for every child in $\mathcal{P}$, including chains, and require their port records to agree with each other and with the port records of $q$ at $u$ and $v$.
\item If $q$ has mixed type, one of the two boundary paths has type $O$. On this path we choose a set $\mathcal{C}$ of at most three non-chain children outside $\mathcal{P}$. For each of them we choose a mixed state whose summary of type $O$ specifies at least one cap (\cref{le:4}(c)). For type $II$, we set $\mathcal{C}=\emptyset$.
\end{enumerate}
We call a child \emph{frozen} when we have fixed its requested state. The frozen children are exactly those in $\mathcal P\cup\mathcal C$. In \cref{fig:r-children}, the orange children belong to $\mathcal P$ and the red ones to $\mathcal C$. Children in $\mathcal P$ may also carry caps. The turns of chains outside $\mathcal P$ are left to the flow.

Why do three additional children suffice? In any representation under consideration, the type-$O$ words of the immediate children are disjoint factors of the type-$O$ word of $H$, if any (\cref{le:22}). Since this word has at most three caps, at most three factors can contain a cap. Caps at joins count towards the bound but require no further choice (\cref{sec:oracle-correctness}).

A \emph{discrete choice} $\chi$ for $q$ consists of $\mathcal C$ and the requested state $s_K$ of each frozen child $K\in\mathcal P\cup\mathcal C$. We discard the choice if any $\domcost_K(s_K)$ is infinite.

Before building the network, we also check the port records at every other skeleton vertex. Each incident child contributes a block of consecutive darts, and the fixed rotation system determines the cyclic order of the blocks. The port records of the frozen children must admit a common cyclic order of darts respecting these blocks and agree on the sizes of the sectors between blocks. We discard the choice if either check fails.

\subsubsection{Constructing the Query-Network}\label[section]{sec:oracle-network}

Fix a reference edge $e_0$ of the skeleton of $\mu$, a query $q$ and a discrete choice $\chi$. We build the \emph{query-network} $\querynet$ for this choice alone. In \cref{sec:3.2}, $N$ uses a cycle subnetwork for each face of $G$. Here we also need two path subnetworks, one for each boundary path of $H$. The construction has four steps.

\begin{figure}[!htbp]
\noindent\resizebox{\linewidth}{!}{%
\begin{tikzpicture}[x=1mm,y=.773mm,color=figink,line join=round,line cap=round,
  every node/.style={font=\small,align=center,inner sep=0pt},
  link/.style={-{Stealth[length=2.3mm,width=1.7mm]},line width=.7pt},
  panel/.style={rounded corners=1.5pt,line width=.6pt}]
\draw[panel,draw=figorange!85,fill=figpaleorange!26] (0,-15) rectangle (50,15);
\node[font=\small\bfseries,text=figorange!70!figink] at (25,10.8) {Discrete choice $\chi$};
\draw[figorange!50] (3,7) -- (47,7);
\node at (25,3) {Additional frozen children $\mathcal C$};
\node at (25,-3.6) {Requested state};
\node at (25,-10.2) {$s_K$ for each $K\in\mathcal P\cup\mathcal C$};
\draw[link] (51.5,0) -- (58.5,0);
\draw[panel,draw=figink!55,fill=figpale!10] (60,-15) rectangle (119,15);
\foreach \Y in {-7.5,0,7.5}
  \draw[figink!25] (60,\Y) -- (119,\Y);
\foreach \i/\target/\heading in {
  1/represent/Representing the Children,
  2/rows/Connecting the Corner Nodes,
  3/angular/Angular Arcs and Vertex Balances,
  4/boundary/Boundary Path Constraints}{
  \node[font=\small\bfseries,text=figblue] at (64,18.75-7.5*\i) {\i};
  \node[anchor=west] at (68,18.75-7.5*\i) {\hyperref[sec:oracle-\target]{\heading}};
}
\draw[link] (120.5,0) -- (127.5,0);
\draw[panel,draw=figgreen!85!figink,fill=figpalegreen!30] (129,-5.7) rectangle (174,15);
\node[font=\small\bfseries,text=figgreen!60!figink] at (151.5,10.5) {Query-network};
\node at (151.5,4.6) {$\querynet$};
\node at (151.5,-1.7) {and its offsets};
\draw[link] (151.5,-6.4) -- (151.5,-9.6);
\node[font=\small\bfseries] at (151.5,-12) {\hyperref[sec:oracle-optimality]{Answering the Query}};
\node[font=\footnotesize] at (151.5,-17.3) {Minimum over feasible choices};
\end{tikzpicture}}

\par\medskip
\noindent\begin{minipage}{\linewidth}
\small
For a fixed reference edge $e_0=uv$, the children incident to $u$ or $v$ form $\mathcal P$. For a mixed query $q$, we choose up to three other non-chain children to carry caps on the type-$O$ path. These form $\mathcal C$. For type $II$, $\mathcal C=\emptyset$. Together with $\mathcal C$, the requested states $s_K$ of the frozen children form $\chi$.\par
\smallskip
\newcommand{\rowstep}[2]{\noindent\hangindent=1.6em\makebox[1.6em][l]{\textcolor{figblue}{\textbf{#1}}}#2\par}
\rowstep{1}{For each frozen child $K$, choose a shortest admissible word for each summary in $s_K$. Replace the other children by gadgets.}
\rowstep{2}{Link consecutive corner nodes in the order given by the fixed rotation system. In each cycle subnetwork, give the collector demand four.}
\rowstep{3}{Set vertex balances using the angles prescribed by the port records in $q$ and each $s_K$. Add angular arcs where the flow chooses the rotation.}
\rowstep{4}{In each path subnetwork, use $q$ to set the rotation and end conditions. An empty summary forces all corners to be flat.}
\smallskip
\noindent For each feasible choice, add the fixed child costs (offsets) to the minimum flow cost. Return the least total.
\end{minipage}\par
\end{figure}

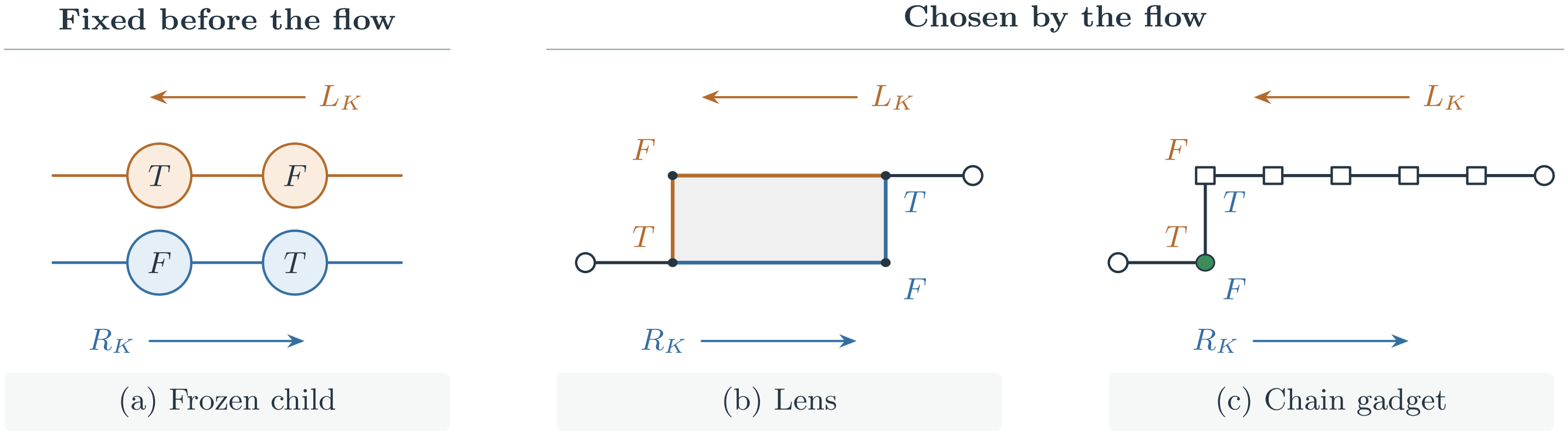
\begin{figure}[!htbp]
\centering
\resizebox{\linewidth}{!}{%
\begin{tikzpicture}[yscale=0.9,x=1mm,y=1mm,color=figink,line join=round,line cap=round,
  every node/.style={font=\small,inner sep=1pt},
  pole/.style={circle,draw=figink,fill=white,inner sep=0pt,minimum size=5.5pt,line width=.7pt},
  fixed letter/.style={circle,inner sep=0pt,minimum size=6.6mm,line width=.7pt},
  read/.style={-{Stealth[length=1.8mm,width=1.4mm]},line width=.65pt}]
\node[font=\small\bfseries] at (0,23) {Fixed before the flow};
\node[font=\small\bfseries] at (85.5,23) {Chosen by the flow};
\draw[fig rule] (-23,19.5) -- (23,19.5) (33,19.5) -- (138,19.5);
\foreach \x in {0,57,114}{
  \begin{scope}[shift={(\x,0)}]
    \draw[read,figorange] (8,14) -- (-8,14);
    \node[text=figorange,right] at (9,14) {$L_K$};
    \draw[read,figblue] (-8,-14) -- (8,-14);
    \node[text=figblue,left] at (-9,-14) {$R_K$};
  \end{scope}
}
\begin{scope}
  \draw[figorange,line width=.8pt] (-18,5) -- (18,5);
  \draw[figblue,line width=.8pt] (-18,-5) -- (18,-5);
  \foreach \x/\upperletter/\lowerletter in {-7/T/F,7/F/T}{
    \node[fixed letter,draw=figorange,fill=figpaleorange!45] at (\x,5) {$\upperletter$};
    \node[fixed letter,draw=figblue,fill=figpale!45] at (\x,-5) {$\lowerletter$};
  }
  \node[fig band,minimum width=46mm,minimum height=6mm] at (0,-21) {(a) Frozen child};
\end{scope}
\begin{scope}[shift={(57,0)}]
  \fill[black!6] (-11,-5) rectangle (11,5);
  \draw[line width=.9pt] (-20,-5) -- (-11,-5) (11,5) -- (20,5);
  \draw[figorange,line width=1.1pt] (-11,-5) -- (-11,5) -- (11,5);
  \draw[figblue,line width=1.1pt] (-11,-5) -- (11,-5) -- (11,5);
  \foreach \x in {-11,11} \foreach \y in {-5,5} \fill (\x,\y) circle (1.45pt);
  \node[pole] at (-20,-5) {};
  \node[pole] at (20,5) {};
  \node[text=figorange] at (-14,8) {$F$};
  \node[text=figorange] at (-14,-2) {$T$};
  \node[text=figblue] at (14,-8) {$F$};
  \node[text=figblue] at (14,2) {$T$};
  \node[fig band,minimum width=46mm,minimum height=6mm] at (0,-21) {(b) Lens};
\end{scope}
\begin{scope}[shift={(114,0)}]
  \draw[line width=.9pt] (-22,-5) -- (-13,-5) -- (-13,5) -- (22,5);
  \node[pole] at (-22,-5) {};
  \node[pole] at (22,5) {};
  \filldraw[fill=figgreen,draw=figink,line width=.5pt] (-13,-5) circle (2.65pt);
  \foreach \x in {-13,-6,1,8,15}
    \draw[fill=white,line width=.7pt] (\x,5) ++(-.95,-.95) rectangle ++(1.9,1.9);
  \node[text=figorange] at (-16,8) {$F$};
  \node[text=figorange] at (-16,-2) {$T$};
  \node[text=figblue] at (-10,-8) {$F$};
  \node[text=figblue] at (-10,2) {$T$};
  \node[fig band,minimum width=46mm,minimum height=6mm] at (0,-21) {(c) Chain gadget};
\end{scope}
\end{tikzpicture}%
}
\caption{The three cases for a child $K$, illustrated with $L_K=R_K=FT$. Arrows give the reading directions. In (c) the green dot marks an internal vertex of the chain and the squares mark virtual vertices.}
\label{fig:child-representations}
\end{figure}

\paragraph{Representing the Children.}\label[section]{sec:oracle-represent}
The table gives the contribution of each child $K$ to the network and to the cost. \Cref{fig:child-representations} illustrates the three cases for the same pair of boundary words.

\begin{center}
\begin{tabular}{p{0.25\linewidth}p{0.34\linewidth}p{0.31\linewidth}}
\hline
Child & Representation in the network & Contribution to the cost\\\hline
\raggedright Frozen, with chosen state $s_K$ & Two fixed words & Offset $\domcost_K(s_K)$\\[2pt]
Non-frozen, not a chain & Lens & Offset $c_K$\\[2pt]
Non-frozen chain & Chain gadget & Turns at virtual vertices\\\hline
\end{tabular}
\end{center}

The state $s_K$ of a frozen child $K$ fixes the two summaries together. Each incident face tests only its own side of $K$, and by \cref{le:21}(a) the summary suffices for this test. For each type and summary we fix a shortest admissible word and use it whenever that pair occurs. The two words need not come from the same drawing of $K$. Each letter occupies a fixed position in the network. During reconstruction, we use both boundary words of a single witness (\cref{sec:oracle-optimality}).

\begin{lemma}\label[lemma]{le:frozen-word-length}
\um{If} a child is frozen, \um{then} on each side a shortest admissible word with the prescribed summary has length at most nine for type $I$ and at most six for type $O$.
\end{lemma}
\begin{proof}
The empty summary is realized by $\epsilon$. For a nonempty summary of type $I$, let $r$ be its rotation. If $r=-1$, the word $F$ suffices by \cref{le:4}(b). Otherwise $0\leq r\leq5$ by \cref{le:4}(b) and \cref{le:20}. According to the prescribed end letters, one of $T^r$, $FT^{r+1}$, $T^{r+1}F$, and $FT^{r+2}F$ realizes the summary in at most $r+4\leq9$ letters.

For type $O$, the shortening in the proof of \cref{le:23} applies to the single word. With at most three caps it leaves at most six letters.
\end{proof}

For a non-frozen child $K$, the flow chooses both boundary words jointly through the gadget. In \cref{fig:child-representations}(c), only the second turn costs a bend. The first is free and the other four vertices are flat.

For a lens, we compute $c_K$ from the block of $\domcost_K$ for the type of $K$. We take any pair of summaries produced by the lens and minimize $\domcost_K$ over all port records for that pair. The witness determines the order within each two-dart block of $K$ (\cref{obs:forced-sectors,de:state}). We discard the choice if this minimum is infinite.

\phantomsection\label{par:lens-cost}By \cref{le:lens-gadgets}, each pair produced by the lens has minimum cost $c_K$. Allowing dominance cannot lower this cost. A dominating witness still has no caps on the type-$O$ path, if any (\cref{le:compat-substitution}), so its pair has the same minimum cost. Thus we obtain $c_K$ from any pair, even if the flow later chooses another.

\paragraph{Connecting the Corner Nodes.}\label[section]{sec:oracle-rows}
The witnesses of the children already account for their internal faces. Each skeleton face not incident to $e_0$ gives an internal face of $H$. The two faces incident to $e_0$ require separate treatment.

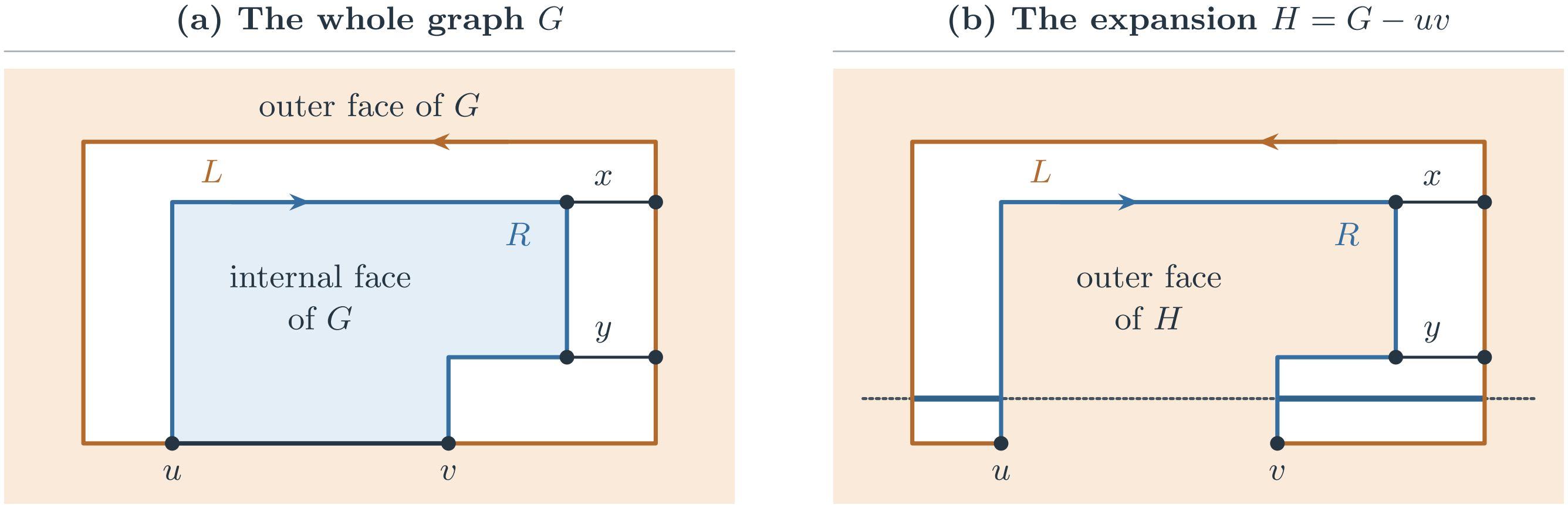
\begin{figure}[!htbp]
\centering
\resizebox{\linewidth}{!}{%
\begin{tikzpicture}[yscale=0.83,x=.95mm,y=1mm,color=figink,line join=round,line cap=round,
  every node/.style={font=\small,inner sep=1pt},
  vertex/.style={circle,fill=figink,minimum size=4pt,inner sep=0pt},
  go/.style={-{Stealth[length=2mm,width=1.6mm]}}]
\foreach \dx/\kind in {0/0,84/1}{
\begin{scope}[shift={(\dx,0)}]
  \ifnum\kind=0
    \node[font=\small\bfseries] at (0,32) {(a) The whole graph $G$};
  \else
    \node[font=\small\bfseries] at (0,32) {(b) The expansion $H=G-uv$};
  \fi
  \draw[fig rule] (-37,28.5)--(37,28.5);
  \fill[figpaleorange!52] (-37,-24) rectangle (37,26.5);
  \fill[white] (-29,-17)--(-29,18)--(29,18)--(29,-17)
    --(8,-17)--(8,-7)--(20,-7)--(20,11)--(-20,11)--(-20,-17)--cycle;
  \ifnum\kind=0
    \fill[figpale!48] (-20,-17)--(-20,11)--(20,11)--(20,-7)--(8,-7)--(8,-17)--cycle;
    \draw[figink,line width=1.2pt] (-20,-17)--(8,-17);
    \node[align=center] at (-5,0) {internal face\\of $G$};
    \node at (0,22.3) {outer face of $G$};
  \else
    \node[align=center] at (-5,0) {outer face\\of $H$};
    \draw[figink!85,densely dotted,line width=.83pt] (-34,-11.8)--(34,-11.8);
    \draw[figblue!77!figink,line width=1.65pt,line cap=butt] (-29,-11.8)--(-20,-11.8) (8,-11.8)--(29,-11.8);

  \fi
  \draw[figink,line width=.8pt] (20,11)--(29,11) (20,-7)--(29,-7);
  \draw[figorange,line width=1.15pt] (8,-17)--(29,-17)--(29,18)--(-29,18)--(-29,-17)--(-20,-17);
  \draw[figblue,line width=1.15pt] (-20,-17)--(-20,11)--(20,11)--(20,-7)--(8,-7)--(8,-17);
  \draw[go,figorange,line width=1.15pt] (14,18)--(6,18);
  \draw[go,figblue,line width=1.15pt] (-14,11)--(-6,11);
  \node[text=figorange] at (-16,14.6) {$L$};
  \node[text=figblue] at (15,7.3) {$R$};
  \foreach \pt in {(-20,-17),(8,-17),(20,11),(20,-7),(29,11),(29,-7)}
    \node[vertex] at \pt {};
  \node at (-20,-20.4) {$u$};
  \node at (8,-20.4) {$v$};
  \node at (23.7,13.8) {$x$};
  \node at (23.7,-4.1) {$y$};
\end{scope}}
\end{tikzpicture}%
}
\caption{(a) The graph $G$ with the internal face incident to $uv$ in blue. (b) The expansion $H=G-uv$ with its outer face shaded. The arrows give the reading directions of $L$ and $R$.}
\label{fig:row-boundaries}
\end{figure}

\begin{strategy}
The outer face of $H$ need not be convex. In \cref{fig:row-boundaries}(a), $G$ has a rectangular outer boundary. After removing $uv$, the dotted line in (b) meets the region enclosed by $H$ in two disjoint segments.

The paths $L$ and $R$ lie on distinct faces of $G$ (\cref{le:boundary-faces}). We give each path its own subnetwork, since its first and last turns need not be consecutive on the full face boundary. The state $q$ fixes the sum of the two path rotations and the pole contributions at $-4$ (\cref{de:state}). Each collector enforces the rotation prescribed for its path.
\end{strategy}

As in \cref{de:11}, we create a corner node for each sector between children and each sector of a gadget, including flat sectors. Sectors inside frozen children are omitted. For each letter in the two fixed words of a frozen child, we create a corner node of rotation $+1$ for $T$ or $-1$ for $F$ (\cref{de:3}). This adds at most nine nodes per side (\cref{le:frozen-word-length}). We connect the corner nodes as in \cref{sec:3.2}.
\begin{itemize}
	\item For each skeleton face not incident to $e_0$ we build a cycle subnetwork of type $I$. Each lens adds a temporary cycle subnetwork of type $I$ for its quadrilateral.
	\item The two skeleton faces incident to $e_0$ give the path subnetworks for $L$ and $R$. We remove $e_0$ from each boundary and omit the corners at $u$ and $v$, since the boundary words exclude the sectors at their endpoints (\cref{de:3}). The query $q$ specifies the type and rotation of each path.
\end{itemize}

We orient the memory and radial arcs as in \cref{de:11}, applying the internal-face rule to type $I$ and the outer-face rule to type $O$. Memory arcs have unit capacity. Radial arcs have capacity one in cycle subnetworks. In path subnetworks we raise it to two to allow for the end balances described below.

In each cycle subnetwork we give the collector demand four, as for an internal face in \cref{de:11}. This fixes the rotation at four, and the memory cycle enforces cyclic noFF (\cref{le:9}).

\begin{example}
In \cref{fig:row-comparison}(b), the frozen children $ux$ and $yv$ give the first $T$ and the last $F$ of $R$. The prescribed angles at $x$ and $y$ give the other two $T$'s. All six vertices of the chain gadget for $xy$ are flat, so $R=TTTF$ has rotation two. In the cycle subnetwork of (a), the turns at $u$ and $v$ bring the rotation to four.
\end{example}

\begin{remark}
One virtual vertex on $xy$ would suffice to compute the minimum in \cref{fig:row-comparison}(b). Both sides of $xy$ have type $I$, so any two consecutive bends turn in opposite directions and can be deleted as in the proof of \cref{le:10}. The resulting summary of $R$ dominates the original one (\cref{le:compat-substitution}). We use six vertices to keep the same gadget for all non-frozen chains.
\end{remark}

\begingroup\setlength{\intextsep}{5pt}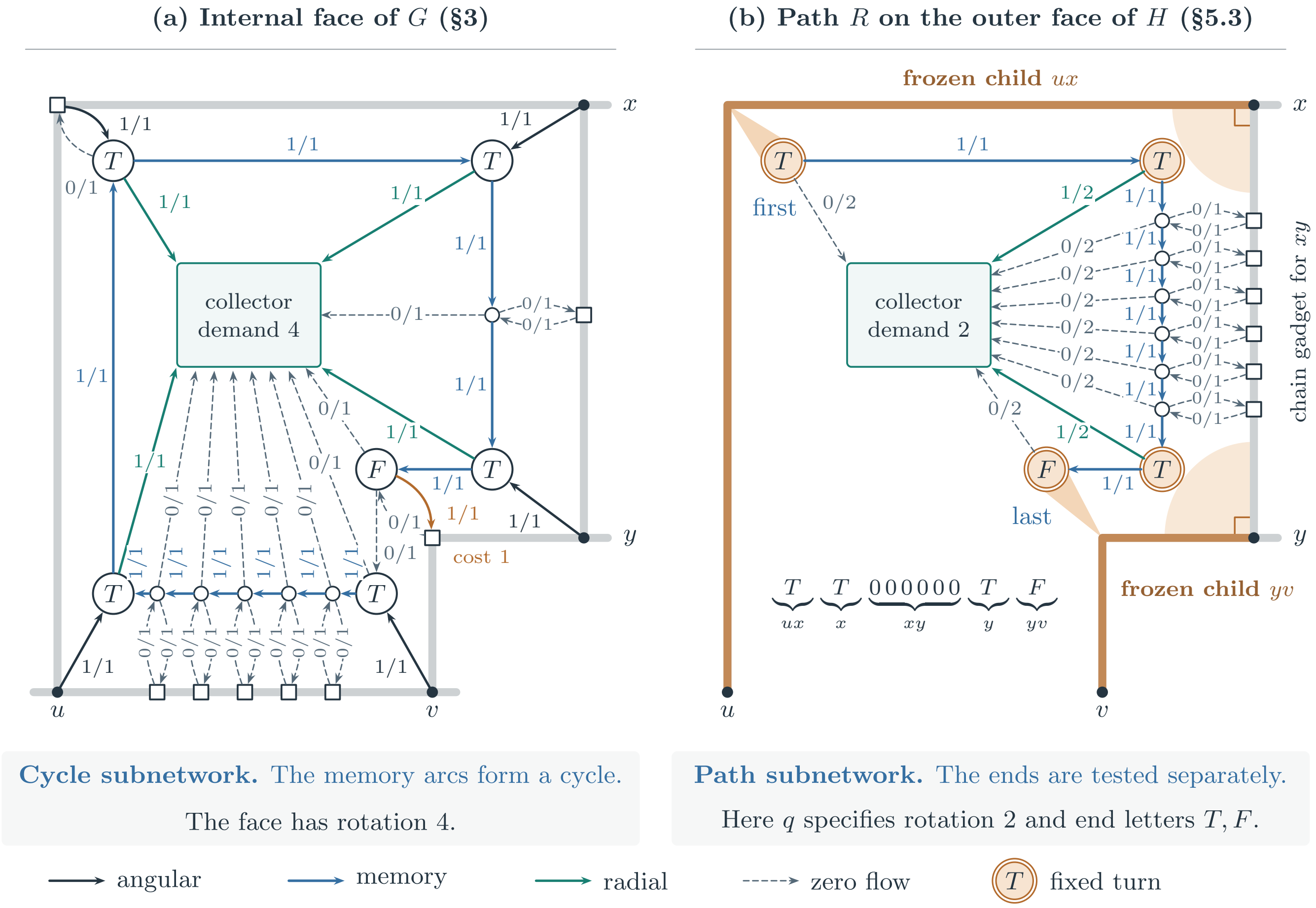
\begin{figure}[!htbp]\setlength{\abovecaptionskip}{6pt}
\centering
\begingroup
\definecolor{rowgreen}{HTML}{187F72}
\definecolor{rowmuted}{HTML}{556978}
\resizebox{\linewidth}{!}{%
\begin{tikzpicture}[x=1mm,y=1.075mm,color=figink,line join=round,line cap=round,
  every node/.style={font=\small,inner sep=1pt},
  boundary/.style={draw=figink!23,line width=2.85pt},
  vertex/.style={circle,fill=figink,minimum size=4pt,inner sep=0pt},
  bend node/.style={rectangle,draw=figink,fill=white,minimum size=5.2pt,inner sep=0pt,line width=.65pt},
  row corner node/.style={circle,draw=figink,fill=white,minimum size=5.1mm,inner sep=0pt,line width=.7pt},
  fixed/.style={row corner node,draw=figorange,fill=figpaleorange!65,double=white,
                double distance=.7pt,line width=.55pt},
  collector/.style={draw=rowgreen,fill=rowgreen!6,rounded corners=1.5pt,
                    minimum width=18mm,minimum height=13mm,line width=.65pt},
  flat/.style={row corner node,minimum size=5pt,line width=.6pt},
  arc tip/.style={-{Stealth[length=1.35mm,width=1mm]}},
  angular/.style={arc tip,draw=figink,line width=.85pt},
  memory/.style={arc tip,draw=figblue,line width=.9pt},
  radial/.style={arc tip,draw=rowgreen,line width=.85pt},
  unused/.style={arc tip,draw=rowmuted,line width=.5pt,dash pattern=on 2pt off 1.3pt},
  val/.style={font=\fontsize{7}{8}\selectfont,inner sep=.45pt,text=figblue},
  rval/.style={val,text=rowgreen,fill=white,inner sep=.3pt},
  zero val/.style={val,text=rowmuted,fill=white,inner sep=.3pt},
  pair val/.style={zero val,midway,font=\fontsize{6}{7}\selectfont,inner sep=.05pt},
  aval/.style={val,text=figink}]
\foreach \dx/\kind in {0/0,84/1}{
\begin{scope}[shift={(\dx,0)}]
  \fill[fig band] (-40,-51.4) rectangle (40,-62.4);
  \ifnum\kind=0
    \node[font=\small\bfseries] at (0,34) {(a) Internal face of $G$ (\S\ref{sec:3})};
  \else
    \node[font=\small\bfseries] at (0,34) {(b) Path $R$ on the outer face of $H$ (\S\ref{sec:5.oracle})};
  \fi
  \draw[fig rule] (-37,30.5)--(37,30.5);
  \draw[boundary] (-33,-44.5)--(-33,24)--(33,24)--(33,-26.5)--(14,-26.5)--(14,-44.5);
  \draw[boundary] (33,-26.5)--(36,-26.5) (33,24)--(36,24);
  \foreach \i/\X/\Y in {1/-33/24,2/33/24,3/33/-26.5,4/14/-26.5,5/14/-44.5,6/-33/-44.5}
    \coordinate (v\i) at (\X,\Y);
  \ifnum\kind=0
    \draw[boundary] (v5)--(v6) (v5)--(17,-44.5) (v6)--(-36,-44.5);
    \node[bend node] (bfirst) at (v1) {};
    \node[bend node] (blast) at (v4) {};
    \tikzset{turn/.style={row corner node}}
    \def\nflat{1}\def\dem{4}\def\radcap{1}
  \else
    \tikzset{turn/.style={fixed},
      child label/.style={font=\footnotesize\bfseries,text=figorange!78!figink},
      frozen edge/.style={draw=figorange!80,line width=2.85pt}}
    \fill[figpaleorange] (v1)--(-24.4,19.1)--(-27.6,15.9)--cycle;
    \fill[figpaleorange] (v4)--(8.6,-16.9)--(5.4,-20.1)--cycle;
    \foreach \h/\dir/\radius in {24/-1/10.25,-26.5/1/11.2}{
      \begin{scope}[shift={(33,\h)},yscale=\dir]
        \fill[figpaleorange!57] (0,0)--(-\radius,0) arc(180:90:\radius)--cycle;
        \draw[figorange,line width=.6pt] (-2.4,0)--(-2.4,2.4)--(0,2.4);
      \end{scope}
    }
    \draw[frozen edge] (v6)--(v1)--(v2) (v3)--(v4)--(v5);
    \draw[boundary] (v2)--(v3);
    \node[child label] at (0,27.2) {frozen child $ux$};
    \node[child label] at (27.2,-32.6) {frozen child $yv$};
    \node[rotate=90,font=\footnotesize] at (38.8,-1.25) {chain gadget for $xy$};
    \def\nflat{6}\def\dem{2}\def\radcap{2}
  \fi
  \foreach \j in {2,3,5,6}\node[vertex] at (v\j) {};
  \node[xshift=5.8mm] at (v2) {$x$};
  \node[xshift=5.8mm] at (v3) {$y$};
  \node[below=1.3mm] at (v6) {$u$};
  \node[below=1.3mm] at (v5) {$v$};
  \node[turn] (x1) at (-26,17.5) {$T$};
  \node[turn] (x2) at (21.5,17.5) {$T$};
  \node[turn] (x3) at (21.5,-18.5) {$T$};
  \node[turn] (x4) at (7,-18.5) {$F$};
  \node[collector,font=\footnotesize,align=center] (t) at (-9,-.5) {collector\\demand $\dem$};
  \draw[memory] (x1)--node[val,above=1pt] {$1/1$} (x2);
  \draw[memory] (x3)--node[val,below=1pt,pos=.31] {$1/1$} (x4);
  \draw[radial] (x2)--node[rval,pos=.44,above=2pt] {$1/\radcap$} (t.north east);
  \draw[radial] (x3)--node[rval,pos=.47,below=2pt] {$1/\radcap$} (t.south east);
  \draw[unused] (x4)--node[zero val,pos=.5] {$0/\radcap$} ([xshift=-2mm]t.south east);
  \coordinate (prev) at (x2.south);
  \foreach \j in {1,...,\nflat}{
    \pgfmathsetmacro{\yy}{17.5-2.6-30.8*\j/(\nflat+1)}
    \node[bend node] (s\j) at (33,\yy) {};
    \node[flat] (m\j) at (21.5,\yy) {};
    \draw[unused] (s\j) to[bend left=20] node[pair val] {$0/1$} (m\j);
    \draw[unused] (m\j) to[bend left=20] node[pair val] {$0/1$} (s\j);
    \draw[unused] (m\j)--node[zero val,pos=.47] {$0/\radcap$} (0,{6-13*\j/(\nflat+1)});
    \draw[memory] (prev)--node[val,left=1pt,fill=white,inner sep=.15pt] {$1/1$} (m\j);
    \coordinate (prev) at (m\j.south);
  }
  \draw[memory] (prev)--node[val,left=1pt,fill=white,inner sep=.15pt] {$1/1$} (x3);
  \ifnum\kind=0
    \foreach \j in {2,3}\draw[angular] (v\j)--(x\j);
    \node[aval] at (24.5,22.22) {$1/1$};
    \node[aval] at (25.6,-24.74) {$1/1$};
    \draw[angular] (bfirst) to[bend left=32] (x1);
    \draw[unused] (x1) to[bend left=32] (bfirst);
    \node[aval] at (-23.2,21.65) {$1/1$};
    \node[zero val] at (-29.93,14.2) {$0/1$};
    \draw[unused] (blast) to[bend left=32] (x4);
    \draw[angular,draw=figorange] (x4) to[bend left=32] (blast);
    \node[val,text=figorange] at (17.85,-23.82) {$1/1$};
    \node[zero val] at (10.58,-24.83) {$0/1$};
    \node[val,text=figorange] at (20.2,-28.7) {cost $1$};
    \draw[radial] (x1)--node[rval,above right=2pt] {$1/\radcap$} (t.north west);
    \node[row corner node] (x5) at (7,-33) {$T$};
    \node[row corner node] (x6) at (-26,-33) {$T$};
    \foreach \j in {5,6}\draw[angular] (v\j)--(x\j);
    \node[aval] at (8.85,-41.65) {$1/1$};
    \node[aval] at (-27.92,-41.65) {$1/1$};
    \draw[unused] (x4)--node[zero val,right=2pt,pos=.78] {$0/1$} (x5);
    \draw[unused] (x5)--node[zero val,pos=.54] {$0/\radcap$} (-4,-7);
    \draw[radial] (x6)--node[rval,pos=.54] {$1/\radcap$} (t.south west);
    \coordinate (prev) at (x5.west);
    \foreach \j in {1,...,5}{
      \pgfmathsetmacro{\xx}{7-33*\j/6}
      \node[bend node] (w\j) at (\xx,-44.5) {};
      \node[flat] (p\j) at (\xx,-33) {};
      \draw[unused] (w\j) to[bend left=20] node[pair val,rotate=90] {$0/1$} (p\j);
      \draw[unused] (p\j) to[bend left=20] node[pair val,rotate=90] {$0/1$} (w\j);
      \draw[unused] (p\j)--node[zero val,pos=.40,rotate=90] {$0/\radcap$} ({-4-14*\j/6},-7);
      \draw[memory] (prev)--(p\j);
      \node[val,rotate=90,fill=white,inner sep=.2pt] at ({\xx+2.55},-29.4) {$1/1$};
      \coordinate (prev) at (p\j.west);
    }
    \draw[memory] (prev)--(x6);
    \node[val,rotate=90,fill=white,inner sep=.2pt] at (-23.0,-29.4) {$1/1$};
    \draw[memory] (x6)--node[val,left=1pt,fill=white,inner sep=.15pt] {$1/1$} (x1);
    \node[text=figblue] at (0,-54.35) {\textbf{Cycle subnetwork.} The memory arcs form a cycle.};
    \node at (0,-59.55) {The face has rotation $4$.};
  \else
    \draw[unused] (x1)--node[zero val,pos=.30,right=4pt] {$0/\radcap$} (t.north west);
    \node[text=figblue,below=1.6mm,xshift=-1.05mm] at (x1.south) {first};
    \node[text=figblue,below=1.6mm,xshift=-1.8mm] at (x4.south) {last};
    \node[font=\footnotesize] at (-9.5,-34.5) {$
      \underbrace{T}_{ux}\,
      \underbrace{T}_{x}\,
      \underbrace{0\,0\,0\,0\,0\,0}_{xy}\,
      \underbrace{T}_{y}\,
      \underbrace{F}_{yv}$};
    \node[text=figblue] at (0,-54.35) {\textbf{Path subnetwork.} The ends are tested separately.};
    \node at (0,-59.55) {Here $q$ specifies rotation $2$ and end letters $T,F$.};
  \fi
\end{scope}}
\foreach \X/\style/\name in {-34/angular/angular,-4/memory/memory,27/radial/radial,53/unused/zero flow}{
  \draw[\style] (\X,-66.5)--++(7,0);
  \node[right] at (\X+8,-66.5) {\name};
}
\node[fixed] at (87,-66.5) {$T$};
\node[right] at (91,-66.5) {fixed turn};
\end{tikzpicture}%
}
\endgroup
\caption{(a) The cycle subnetwork for the blue face in \cref{fig:row-boundaries}(a). (b) The path subnetwork for $R$ in \cref{fig:row-boundaries}(b). Squares mark possible bends. Arc labels give flow/capacity. Dashed arcs carry zero flow. In (b) orange marks frozen children and shading links fixed turns to their corner nodes.}
\label{fig:row-comparison}
\end{figure}\endgroup

In a path subnetwork of type $O$, reversing the memory and radial arcs negates the rotations in the corner equations, so the noFF test enforces noTT (see the proof of \cref{le:12}).

\begin{example}
\Cref{fig:oracle-network} shows the four subnetworks for the representation in \cref{fig:r-state}(b). On $L$ (type $O$), the memory arcs run against the reading order and the radial arcs leave the collector. On $R$ the only corner, at $y$, is flat, so $R=\epsilon$. In each cycle subnetwork, four corner nodes have rotation $+1$ and the six from the chain gadget for $xy$ have rotation zero. The face word is therefore $TTTT$.
\end{example}

\begingroup\setlength{\intextsep}{5pt}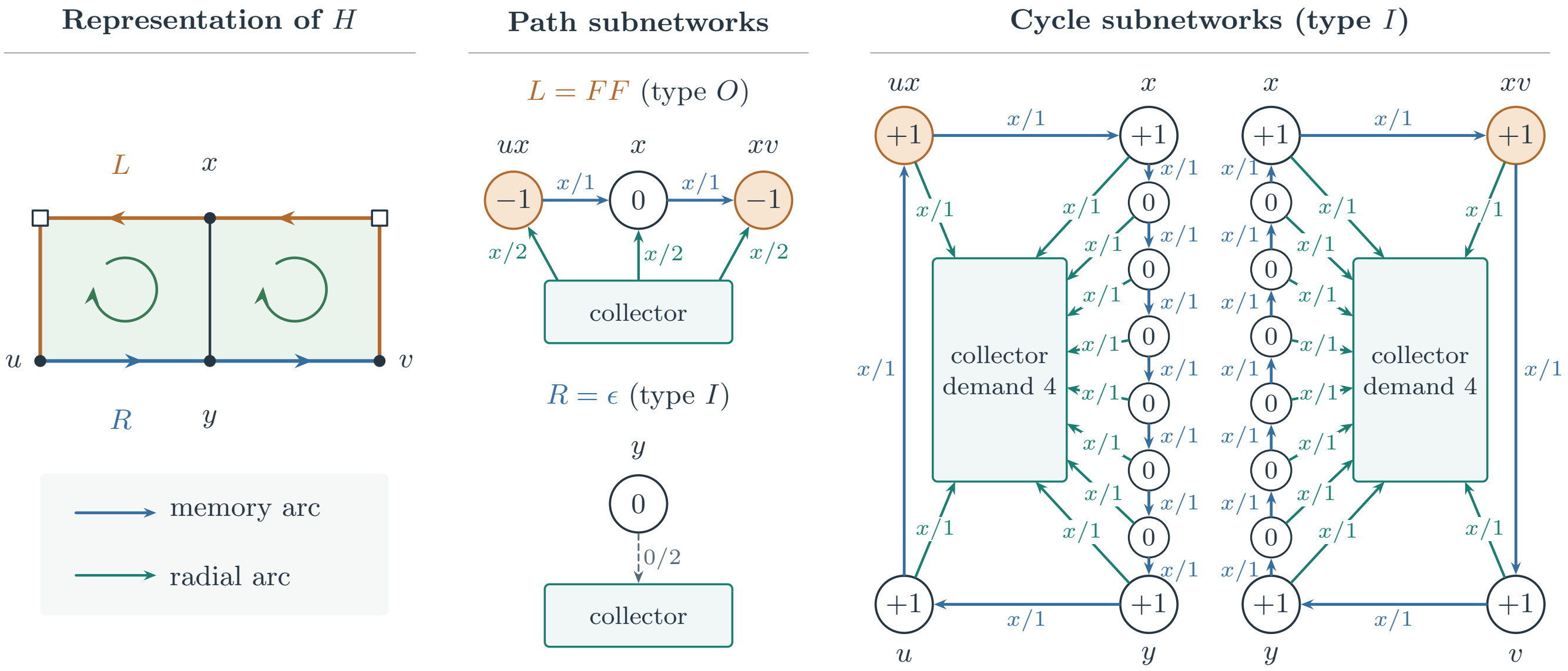
\begin{figure}[!htbp]\setlength{\abovecaptionskip}{6pt}
\centering
\begingroup
\definecolor{rowgreen}{HTML}{187F72}
\definecolor{rowmuted}{HTML}{556978}
\resizebox{\linewidth}{!}{%
\begin{tikzpicture}[x=1mm,y=1mm,color=figink,line join=round,line cap=round,
  every node/.style={font=\small,inner sep=1pt},
  point/.style={circle,fill=figink,inner sep=0pt,minimum size=3.8pt},
  read/.style={-{Stealth[length=2mm,width=1.6mm]},line width=.85pt},
  corner/.style={circle,draw=figink,fill=white,inner sep=0pt,minimum size=6.4mm,line width=.7pt},
  flat/.style={corner,minimum size=4.5mm,line width=.6pt,font=\footnotesize},
  fixed bend/.style={corner,draw=figorange,fill=figpaleorange!65},
  collector/.style={draw=rowgreen,fill=rowgreen!6,rounded corners=1.5pt,
    line width=.65pt,font=\footnotesize,align=center,minimum height=7mm,minimum width=21mm},
  arc tip/.style={-{Stealth[length=1.4mm,width=1.1mm]}},
  memory/.style={arc tip,draw=figblue,line width=.9pt},
  radial/.style={arc tip,draw=rowgreen,line width=.8pt},
  ratio/.style={font=\fontsize{7}{8}\selectfont,inner sep=.3pt},
  mval/.style={ratio,text=figblue},
  rval/.style={ratio,text=rowgreen},
  zero/.style={arc tip,draw=rowmuted,line width=.55pt,dash pattern=on 2pt off 1.3pt}]
\foreach \X/\W/\titletext in {0/23/Representation of $H$,48/19/Path subnetworks,112/38/Cycle subnetworks (type $I$)}{
  \node[font=\small\bfseries] at (\X,39) {\titletext};
  \draw[fig rule] (\X,35.5) ++(-\W,0) -- ++(2*\W,0);
}
\begin{scope}[shift={(0,9)}]
  \fill[figpalegreen!43] (-19,-8) rectangle (19,8);
  \draw[line width=.8pt] (0,-8) -- (0,8);
  \draw[figorange,line width=1.15pt] (19,-8) -- (19,8) -- (-19,8) -- (-19,-8);
  \draw[figblue,line width=1.15pt] (-19,-8) -- (19,-8);
  \foreach \X in {-9.5,9.5}{
    \draw[read,figorange] (\X+2,8) -- (\X-2,8);
    \draw[read,figblue] (\X-2,-8) -- (\X+2,-8);
    \draw[read,figgreen!80!figink] (\X,0) ++(125:3.55)
      arc[start angle=125,end angle=-185,radius=3.55];
  }
  \foreach \p in {(-19,-8),(19,-8),(0,8),(0,-8)} \node[point] at \p {};
  \foreach \X in {-19,19}
    \draw[fill=white,line width=.65pt] (\X,8) ++(-.85,-.85) rectangle ++(1.7,1.7);
  \node at (-22,-8) {$u$};
  \node at (22,-8) {$v$};
  \node at (0,14) {$x$};
  \node at (0,-14.5) {$y$};
  \node[text=figorange] at (-10,14) {$L$};
  \node[text=figblue] at (-10,-14.5) {$R$};
\end{scope}
  \fill[fig band] (-19,-27.5) rectangle (20,-11.6);
\draw[memory] (-15,-16) -- (-6,-16) node[right=1mm] {memory arc};
\draw[radial] (-15,-23) -- (-6,-23) node[right=1mm] {radial arc};
\begin{scope}[shift={(48,0)}]
  \node at (0,31) {\textcolor{figorange}{$L=FF$} (type $O$)};
  \node[fixed bend] (Lu) at (-14,19) {$-1$};
  \node[corner] (Lx) at (0,19) {$0$};
  \node[fixed bend] (Lv) at (14,19) {$-1$};
  \foreach \X/\mark in {-14/ux,0/x,14/xv} \node at (\X,25) {$\mark$};
  \draw[memory] (Lu) -- node[mval,above=1pt] {$x/1$} (Lx);
  \draw[memory] (Lx) -- node[mval,above=1pt] {$x/1$} (Lv);
  \node[collector] (cL) at (0,6.5) {collector};
  \draw[radial] ([xshift=1.5mm]cL.north west) -- node[rval,left=4pt] {$x/2$} (Lu);
  \draw[radial] (cL.north) -- node[rval,right=1pt] {$x/2$} (Lx);
  \draw[radial] ([xshift=-1.5mm]cL.north east) -- node[rval,right=4pt] {$x/2$} (Lv);
  \node at (0,-3) {\textcolor{figblue}{$R=\epsilon$} (type $I$)};
  \node at (0,-9) {$y$};
  \node[corner] (Ry) at (0,-15) {$0$};
  \node[collector] (cR) at (0,-27.5) {collector};
  \draw[zero] (Ry) -- node[ratio,right=1pt,text=rowmuted] {$0/2$} (cR);
\end{scope}
\foreach \X/\pole/\side/\edge in {91.45/u/1/ux,132.55/v/-1/xv}{
  \begin{scope}[shift={(\X,0)}]
    \node[fixed bend] (bend) at (-13.7*\side,26.25) {$+1$};
    \node[corner] (top) at (13.7*\side,26.25) {$+1$};
    \node[corner] (bottom) at (13.7*\side,-26.25) {$+1$};
    \node[corner] (pole) at (-13.7*\side,-26.25) {$+1$};
    \node at (-13.7*\side,32) {$\edge$};
    \node at (13.7*\side,32) {$x$};
    \node at (13.7*\side,-32) {$y$};
    \node at (-13.7*\side,-32) {$\pole$};
    \node[collector,minimum width=15mm,minimum height=25mm] (t) at (-3*\side,0)
      {collector\\demand $4$};
    \foreach \name/\dx/\dy in {bend/-8/12.5,top/1/12.5,bottom/1/-12.5,pole/-8/-12.5}
      \draw[radial] (\name) -- node[rval,fill=white] {$x/1$} (\dx*\side,\dy);
    \foreach \j in {1,...,6}{
      \node[flat] (m\j) at (13.7*\side,{26.25-7.5*\j}) {$0$};
      \draw[radial] (m\j) -- node[rval,fill=white,pos=.445] {$x/1$} (4.5*\side,{14-4*\j});
    }
    \foreach \from/\dest in {pole/bend,bend/top,top/m1,m1/m2,m2/m3,m3/m4,m4/m5,m5/m6,m6/bottom,bottom/pole}{
      \ifnum\side=1
        \draw[memory] (\from) -- (\dest);
      \else
        \draw[memory] (\dest) -- (\from);
      \fi
    }
    \node[mval,above=1pt] at (0,26.25) {$x/1$};
    \node[mval,below=1pt] at (0,-26.25) {$x/1$};
    \node[mval] at (-16.8*\side,0) {$x/1$};
    \foreach \j in {0,...,6}
      \node[mval] at (17.16*\side,{22.5-7.5*\j}) {$x/1$};
  \end{scope}
}
\end{tikzpicture}%
}
\endgroup
\caption{The query-network $\querynet$ for the representation of $H$ on the left has two path subnetworks and two cycle subnetworks. Arrows on $H$ give the reading order. Circles show corner rotations, with bends shaded. Arc labels give flow/capacity. Each $x$ in a label stands for the flow to be chosen on that arc.}
\label{fig:oracle-network}
\end{figure}\endgroup

\paragraph{Angular Arcs and Vertex Balances.}\label[section]{sec:oracle-angular}
We impose the sector sizes prescribed by the port records. A non-frozen child with two darts at a pole has one inside sector of size one (\cref{obs:forced-sectors}). The flow determines the sizes of the remaining sectors between children.

We now set the vertex balances so that the angles around each vertex sum to $360^\circ$. We use the angular node $\angnode_w$ and the angular arcs of \cref{de:11} at each vertex $w$. We call a corner \emph{free} if its rotation is left to the flow. Only free corners have angular arcs. Reverse angular arcs at virtual vertices of chain gadgets cost one. All other angular arcs cost zero. For each new vertex $w$ in a gadget the supply is $2\deg(w)-4$, using its degree in the gadget.

For a skeleton vertex $w$ other than $u,v$, we give $\angnode_w$ an initial supply of $2\deg_G(w)-4$. We use the degree in $G$ because a single child may contribute two darts at $w$.

For each sector inside a frozen child, subtract its rotation from the supply at $\angnode_w$. It has no corner node. For a prescribed rotation at a corner between children, subtract the rotation from the supply at $\angnode_w$ and add it to the supply at the corner node. Each letter of a fixed word contributes its rotation only to the supply of its own corner node.

\begin{example}
In \cref{fig:oracle-angles}, three skeleton edges meet at $w$ and the child $K$ contributes two darts. All four sectors are right angles. Freezing $K$ reduces the supply at $\angnode_w$ from four to three, since we omit its inside sector. The port record of $K$ fixes the remaining three rotations at $+1$ each, so we subtract three units from the supply at $\angnode_w$ and assign one to each of the three corner nodes. This leaves zero at $\angnode_w$.
\end{example}

\begingroup\setlength{\intextsep}{5pt}\begin{figure}[!htbp]
\setlength{\abovecaptionskip}{5pt}
\centering
\resizebox{.97\linewidth}{!}{%
\begin{tikzpicture}[yscale=0.91,x=1mm,y=1mm,color=figink,line join=round,line cap=round,
  every node/.style={font=\small,inner sep=1pt},
  point/.style={circle,fill=figink,inner sep=0pt,minimum size=4pt},
  counted/.style={circle,draw=figgreen!80!figink,fill=figpalegreen!43,
    minimum size=6.9mm,inner sep=0pt,line width=.6pt}]
\foreach \X/\titletext in {0/Skeleton,55/Lens,110/Frozen child}{
  \begin{scope}[shift={(\X,0)}]
    \node[font=\small\bfseries] at (0,22) {\titletext};
    \draw[fig rule] (-23,18.5) -- (23,18.5);
    \draw[line width=.9pt] (-17,0) -- (0,0) -- (0,-14);
    \node[point] at (0,0) {};
    \node[below left] at (-.4,-.4) {$w$};
  \end{scope}
}
\begin{scope}
  \draw[line width=1.1pt] (0,0) -- (14,14);
  \node[point] at (14,14) {};
  \node[above left] at (6,7) {$K$};
  \node[fig band,minimum width=46mm,minimum height=7mm] at (0,-19.5) {Three incident edges};
\end{scope}
\begin{scope}[shift={(55,0)}]
  \fill[figpale!44] (0,0) rectangle (14,14);
  \draw[figblue,line width=1.05pt] (0,0) rectangle (14,14);
  \foreach \p in {(0,0),(0,14),(14,14),(14,0)} \node[point] at \p {};
  \node[counted] at (7,7) {$+1$};
  \node[fig band,minimum width=46mm,minimum height=7mm] at (0,-19.5) {$\nodesupply(\angnode_w)=4$};
\end{scope}
\begin{scope}[shift={(110,0)}]
  \fill[figpaleorange!42] (0,0) rectangle (14,14);
  \draw[figorange,dashed,line width=1pt] (0,14) -- (0,0) -- (14,0);
  \node[point] at (0,0) {};
  \node[text=figorange!80!figink,align=center] at (7,7) {$+1$\\[-1pt]fixed};
  \node[fig band,minimum width=46mm,minimum height=7mm] at (0,-19.5) {$\nodesupply(\angnode_w)\colon\ 4\xrightarrow{\ \text{omit}\ }3\xrightarrow{\ \text{transfer}\ }0$};
\end{scope}
\foreach \X in {55,110}{
  \begin{scope}[shift={(\X,0)}]
    \foreach \p in {(-7,7),(-7,-7),(7,-7)}
      \node[counted] at \p {$+1$};
  \end{scope}
}
\end{tikzpicture}%
}
\caption{The sectors at $w$ when $K$ is represented by a lens and when it is frozen. The omitted sector is shaded in orange.}
\label{fig:oracle-angles}
\end{figure}
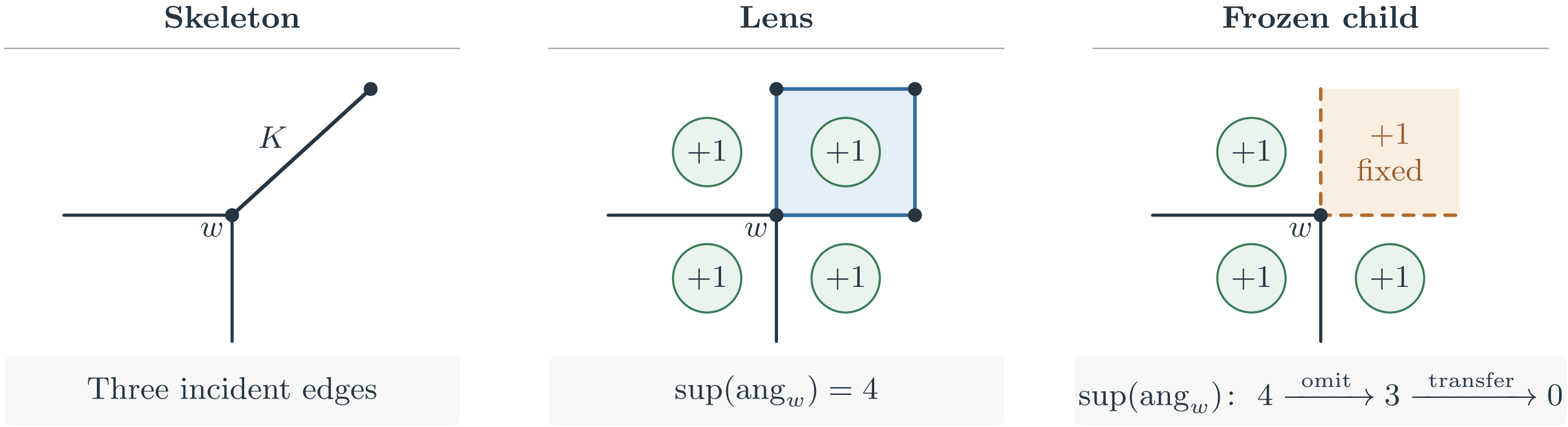\endgroup

At each pole $x\in\{u,v\}$, we omit the outer sector of $H$ and the sectors inside frozen children. The port record of $q$ at $x$ fixes all remaining sectors. We therefore assign their rotations directly as supplies to the corresponding corner nodes and set the supply of $\angnode_x$ to zero.

The balances at the angular nodes are now final. At each corner node the balance is the prescribed rotation, or zero if the rotation is free. Only the balances at the two ends of a path subnetwork are provisional. We adjust them below to enforce the conditions on the first and last letters.

\paragraph{Boundary Path Constraints.}\label[section]{sec:oracle-boundary}
For each of $L$ and $R$, the flow must produce an admissible word whose summary dominates the one prescribed by $q$.

\begin{figure}[!htbp]
\centering
\begingroup
\definecolor{rowgreen}{HTML}{187F72}
\definecolor{rowmuted}{HTML}{556978}
\resizebox{\linewidth}{!}{%
\begin{tikzpicture}[yscale=0.94,x=1mm,y=1mm,color=figink,line join=round,line cap=round,
  every node/.style={font=\small,inner sep=1pt},
  angular node/.style={rectangle,draw=figink,fill=white,inner sep=0pt,minimum size=5.5pt,line width=.65pt},
  corner/.style={circle,draw=figink,fill=white,minimum size=7.2mm,inner sep=0pt,line width=.65pt},
  tip/.style={-{Stealth[length=1.7mm,width=1.3mm]}},
  angular/.style={tip,draw=figink,line width=.7pt},
  unused/.style={tip,draw=rowmuted,line width=.6pt,dash pattern=on 2pt off 1.3pt},
  memory/.style={tip,draw=figblue,line width=.85pt},
  radial/.style={tip,draw=rowgreen,line width=.75pt},
  amount/.style={font=\scriptsize,inner sep=.65pt},
  collector/.style={draw=rowgreen,fill=rowgreen!6,rounded corners=1.5pt,
    minimum width=48mm,minimum height=7mm,line width=.65pt}]
\foreach \dx/\panel in {0/0,57/1,114/2}{
  \begin{scope}[shift={(\dx,0)}]
    \ifcase\panel
      \tikzset{angular/.style={unused},memory/.style={unused},radial/.style={unused},
        amount/.append style={text=rowmuted}}
      \def\heading{(a) Empty summary (mask)}
      \def\first{balance $0$}\def\last{balance $0$}
      \def\balance{balance $0$}
    \or
      \def\heading{(b) Nonempty, type $I$}
      \def\first{supply $p_0$}\def\last{demand $p_3$}
      \def\balance{demand $r+p_0-p_3$}
    \or
      \def\heading{(c) Nonempty, type $O$}
      \def\first{demand $p_0$}\def\last{supply $p_3$}
      \def\balance{supply $-r+p_0-p_3$}
    \fi
    \node[font=\small\bfseries] at (0,25) {\heading};
    \draw[fig rule] (-26,21.5) -- (26,21.5);
    \node at (0,17.8) {angular capacity \ifnum\panel=0 $0$\else $1$\fi};
    \draw[rowmuted!30,line width=3pt] (-22,13.4) -- (22,13.4);
    \node[collector] (t) at (0,-15.5) {collector \balance};
    \foreach \i/\xx in {1/-17.5,2/0,3/17.5}{
      \node[angular node] (u\i) at (\xx,13.4) {};
      \node[corner] (c\i) at (\xx,0) {\ifnum\panel=0 $0$\else $\rho_{\i}$\fi};
      \draw[angular] (u\i) to[bend left=27] (c\i);
      \draw[angular] (c\i) to[bend left=27] (u\i);
      \node[amount] at (\xx-4.92,8.1) {\ifnum\panel=0 $0/0$\else $x/1$\fi};
      \node[amount] at (\xx+4.92,8.1) {\ifnum\panel=0 $0/0$\else $x/1$\fi};
      \ifnum\panel=2
        \draw[radial] (\xx,0 |- t.north) -- (c\i);
      \else
        \draw[radial] (c\i) -- (\xx,0 |- t.north);
      \fi
      \node[right=1pt,text=rowgreen,amount] at (\xx,-7.8)
        {\ifnum\panel=0 $0/2$\else $x/2$\fi};
    }
    \foreach \i/\j in {1/2,2/3}{
      \ifnum\panel=2
        \draw[memory] (c\j) -- (c\i);
      \else
        \draw[memory] (c\i) -- (c\j);
      \fi
      \node[above=1pt,text=figblue,amount] at ({17.5*\i-26.25},0)
        {\ifnum\panel=0 $0/1$\else $x/1$\fi};
    }
    \draw[figink!35,line width=.4pt] (-24,-23.2) -- (-13,-23.2) (13,-23.2) -- (24,-23.2);
      \fill[fig band] (-25.5,-25.4) rectangle (25.5,-31.2);
\node[font=\footnotesize\itshape] at (0,-23.2) {Corner balances};
    \node[font=\footnotesize] at (-17.5,-28.3) {\first};
    \node[font=\footnotesize] at (0,-28.3) {balance $0$};
    \node[font=\footnotesize] at (17.5,-28.3) {\last};
  \end{scope}
}
\end{tikzpicture}%
}
\endgroup
\caption{Path subnetworks with three free corners at degree-two vertices (squares), read from left to right. Circles give rotations. The slash separates flow from capacity, and $x$ marks an unknown flow. In (a) only the angular arcs have capacity zero, but all flows are zero. From (b) to (c) only the memory arcs (blue) and radial arcs (green) reverse direction. The left and right memory arcs carry $p_1$ and $p_2$, respectively.}
\label{fig:oracle-implementation}
\end{figure}
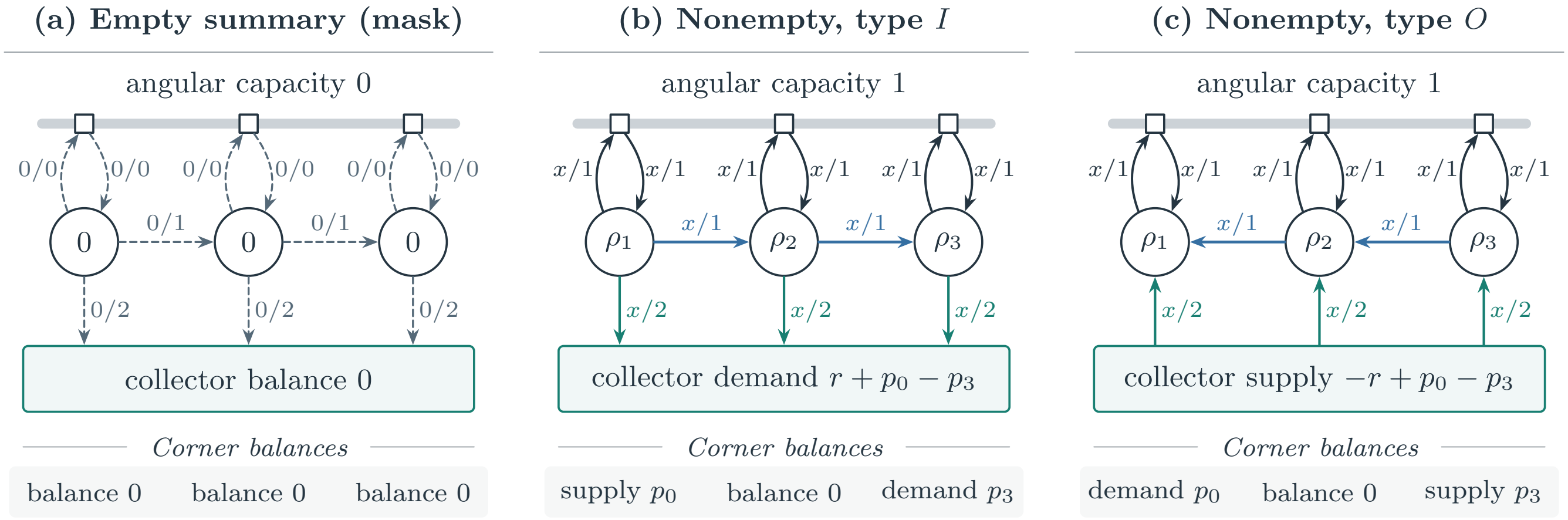

If the prescribed summary is empty, every corner must be flat, as on $R$ in \cref{fig:oracle-network}. Prescribing rotation zero for the path would still allow $TF$. We discard the choice if any fixed corner on this path has nonzero rotation. At a free corner, zero balance still allows flow on the angular arcs, so we set their capacities to zero. We call this particular choice of capacities a \emph{mask} (\cref{fig:oracle-implementation}(a)). There are no end letters to test, so we keep the two end balances assigned above, both zero in this case. We set the collector balance to zero as well. All memory and radial flows can then be zero.

Now suppose that the prescribed summary is nonempty and let $r$ be its rotation. Each path subnetwork has at least one corner node, since deleting $e_0$ from a face of the simple R-skeleton leaves a path with an internal vertex.

Recall that the critical letter is $F$ for type $I$ and $T$ for type $O$. If the resulting word is nonempty, it must preserve each non-critical end letter of the prescribed summary. At a critical end, either letter is allowed. The empty word is allowed exactly when $r=0$ by the definition of dominance (\cref{sec:5.compatibility}).

\begin{example}
	Suppose that $q$ prescribes $(-2,F,T)$ for a path of type $O$.
	\begin{center}
		\begin{tabular}{cccc}
			\hline
			Word & Summary & Caps & Accepted\\\hline
			$FFTFFTFT$ & $(-2,F,T)$ & 2 & Yes\\
			$FFTFTFTF$ & $(-2,F,F)$ & 1 & Yes\\
			$TFFTFFTF$ & $(-2,T,F)$ & 2 & No\\\hline
		\end{tabular}
	\end{center}
	All three words have rotation $-2$ and are noTT. The first realizes the prescribed summary. The second improves the last letter and has one fewer cap. The third improves the last letter but changes the prescribed initial $F$ to $T$. The rotation test alone cannot rule it out.
\end{example}

Number the $h$ corner nodes in boundary order. For $1\leq i<h$, the bit $p_i$ is the flow on the memory arc between nodes $i$ and $i+1$ (\cref{sec:3.1,sec:3.2}).

\begin{strategy}
In a cycle subnetwork of type $I$, each corner receives a bit from its predecessor and passes one to its successor. Now consider a path subnetwork of type $I$. Who supplies the first corner, and who checks what is left at the last?

An $F$ consumes one unit of flow from the preceding memory arc (\cref{le:9}). The first corner has no such arc. To allow the word to start with $F$, we give the first corner node one extra unit of supply.

To require the word to end in $T$, we add one unit of demand at the last corner node. A final $F$ would consume the only available unit, leaving none to meet this demand. Both tests work even across flat corners, which can pass a unit along but cannot create one.
\end{strategy}

Let $p_0,p_h\in\{0,1\}$ be the amounts we add to the first and last corner nodes, respectively. We fix them from the prescribed end letters before solving the flow problem. For type $O$, reversing the memory and radial arcs interchanges supply and demand. If $h=1$, both adjustments apply to the same node.

\begin{center}
\begin{tabular}{lcccc}
\hline
Prescribed end letter & Allowed if nonempty & Amount & Add for type $I$ & Add for type $O$\\\hline
First letter non-critical & Non-critical & $p_0=0$ & --- & ---\\
First letter critical & Either & $p_0=1$ & Supply $1$ & Demand $1$\\
Last letter non-critical & Non-critical & $p_h=1$ & Demand $1$ & Supply $1$\\
Last letter critical & Either & $p_h=0$ & --- & ---\\\hline
\end{tabular}
\end{center}

In the type-$O$ example above, $p_0=p_h=0$. Since the first letter must be $F$, we reject the third word.

Summing the corner equations cancels all memory flows. The collector receives the net supply of the corners for type $I$ and meets their net demand for type $O$ (\cref{fig:oracle-implementation}(b)--(c)). Including the two end adjustments gives
\[
\begin{aligned}
\text{Collector demand for } I
&= r+\underbrace{p_0}_{\text{extra supply}}-\underbrace{p_h}_{\text{extra demand}},\\[4pt]
\text{Collector supply for } O
&= -r+\underbrace{p_0}_{\text{extra demand}}-\underbrace{p_h}_{\text{extra supply}}.
\end{aligned}
\]

\smallskip
\noindent\begin{minipage}[c]{.635\linewidth}
\begin{example}
The extra supply can make radial capacity two necessary. Consider a type-$I$ path subnetwork with one corner and prescribed summary $(1,F,F)$. Then $p_0=1$ and $p_1=0$. The word $T$ improves both ends. Its right angle contributes one unit and the extra supply $p_0$ adds another. Both units must reach the collector through the single radial arc.
\end{example}
\end{minipage}\hfill
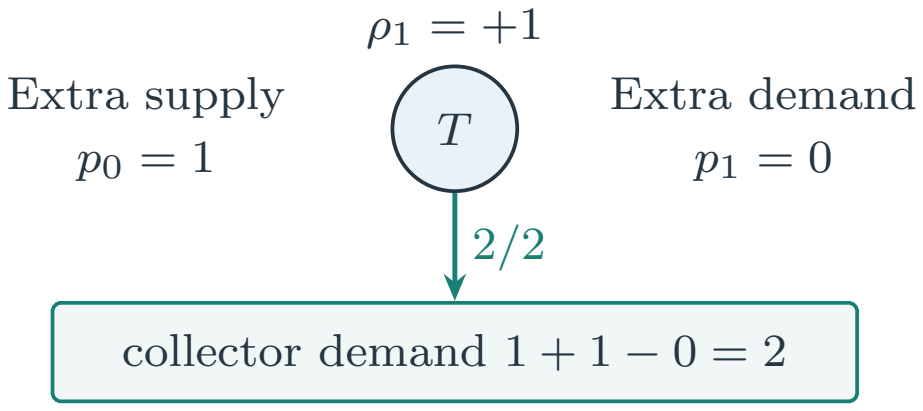
\begin{minipage}[c]{.345\linewidth}
\centering
\begingroup
\definecolor{radialgreen}{HTML}{187F72}
\resizebox{\linewidth}{!}{%
\begin{tikzpicture}[x=1mm,y=1mm,color=figink,
  every node/.style={font=\footnotesize,inner sep=.6pt}]
  \node[circle,draw=figink,fill=figpale!35,minimum size=7.6mm,line width=.65pt] (c) at (0,0) {$T$};
  \node at (0,6.1) {$\rho_1=+1$};
  \node[align=center] at (-18.8,0) {Extra supply\\[1pt]$p_0=1$};
  \node[align=center] at (18.8,0) {Extra demand\\[1pt]$p_1=0$};
  \node[draw=radialgreen,fill=radialgreen!6,rounded corners=1.5pt,line width=.65pt,
    minimum height=6mm,minimum width=49mm] (f) at (0,-13.6) {collector demand $1+1-0=2$};
  \draw[radialgreen,line width=.85pt,-{Stealth[length=1.65mm,width=1.35mm]}]
    (c) -- node[midway,right=2pt] {$2/2$} (f);
\end{tikzpicture}%
}
\endgroup
\end{minipage}\par
\smallskip

A free corner has initial balance zero. A fixed turn has no angular arcs, so its initial balance equals its rotation.

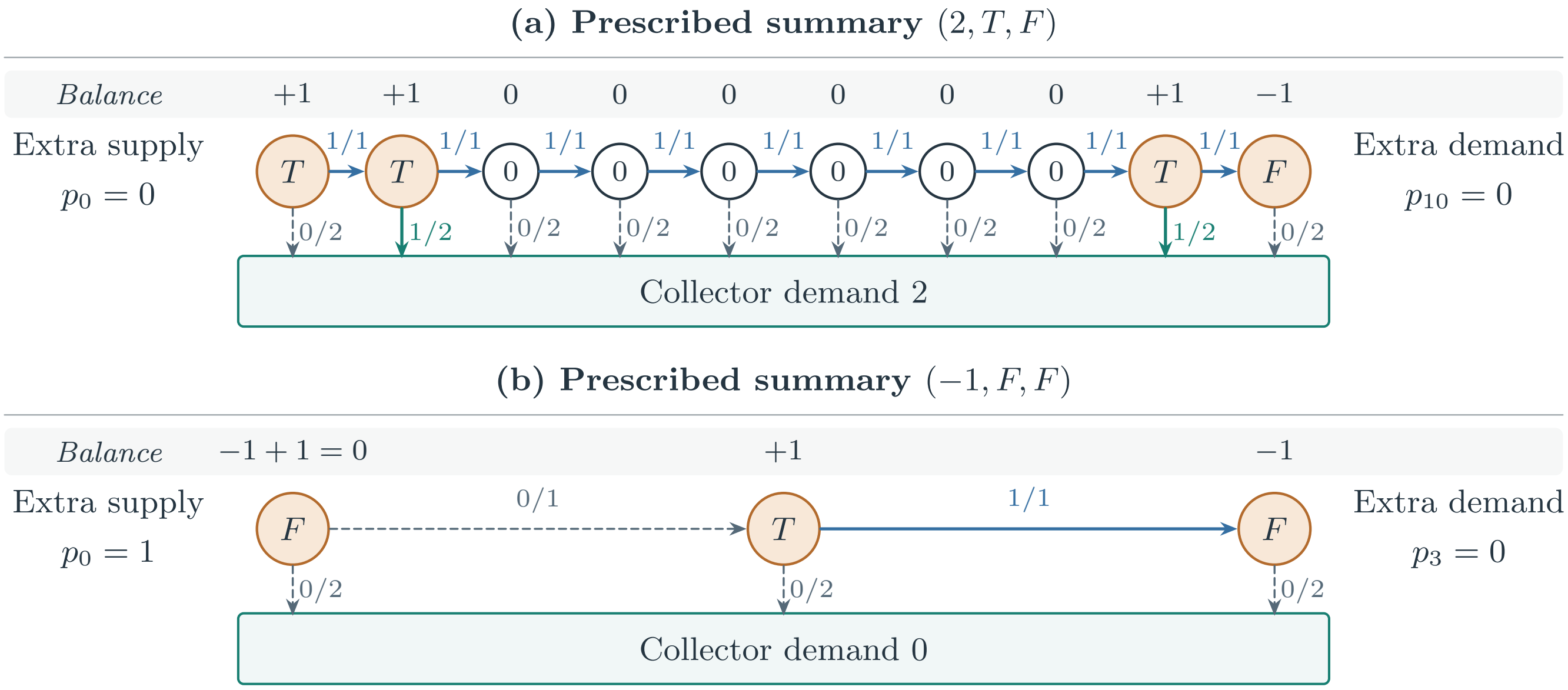
\begin{figure}[!htbp]
\centering
\begingroup
\definecolor{rowgreen}{HTML}{187F72}
\definecolor{rowmuted}{HTML}{556978}
\resizebox{\linewidth}{!}{%
\begin{tikzpicture}[yscale=0.93,x=1mm,y=1mm,color=figink,line join=round,line cap=round,
  every node/.style={font=\small,inner sep=1pt},
  turn/.style={circle,draw=figink,fill=white,minimum size=6.9mm,inner sep=0pt,line width=.7pt},
  flat/.style={turn,minimum size=5.3mm,font=\footnotesize},
  fixed/.style={turn,draw=figorange,fill=figpaleorange!55},
  tip/.style={-{Stealth[length=1.65mm,width=1.3mm]}},
  mem/.style={tip,draw=figblue,line width=.85pt},
  radial/.style={tip,draw=rowgreen,line width=.85pt},
  unused/.style={tip,draw=rowmuted,line width=.55pt,dash pattern=on 2pt off 1.3pt},
  bit/.style={midway,above=3.75pt,text=figblue,font=\scriptsize,inner sep=.3pt},
  radial amount/.style={midway,right=1pt,text=rowmuted,font=\scriptsize,inner sep=.4pt},
  balance/.style={font=\footnotesize,inner sep=0pt},
  collector/.style={draw=rowgreen,fill=rowgreen!6,rounded corners=1.5pt,
    minimum height=6.8mm,minimum width=105mm,line width=.65pt}]
\foreach \Y/\panel/\summary/\supply/\demand/\total in
    {0/a/{2,T,F}/{p_0=0}/{p_{10}=0}/2,-37/b/{-1,F,F}/{p_0=1}/{p_3=0}/0}{
  \begin{scope}[shift={(0,\Y)}]
    \node[font=\small\bfseries] at (0,15.2) {(\panel) Prescribed summary $(\summary)$};
    \draw[fig rule] (-75,11.8) -- (75,11.8);
      \fill[fig band] (-75,5.55) rectangle (75,10.45);
\node[font=\footnotesize\itshape] at (-65,8.0) {Balance};
    \node[align=center] at (-65,0) {Extra supply\\[2pt]$\supply$};
    \node[align=center] at (65,0) {Extra demand\\[2pt]$\demand$};
    \node[collector] at (0,-12.4) {Collector demand $\total$};
  \end{scope}
}
\foreach \i/\letter/\cornerstyle/\bal in {1/T/fixed/+1,2/T/fixed/+1,3/0/flat/0,4/0/flat/0,5/0/flat/0,6/0/flat/0,7/0/flat/0,8/0/flat/0,9/T/fixed/+1,10/F/fixed/-1}{
  \node[\cornerstyle] (r\i) at ({10.5*(\i-5.5)},0) {$\letter$};
  \node[balance] at ({10.5*(\i-5.5)},8.0) {$\bal$};
}
\foreach \i [evaluate=\i as \j using int(\i+1)] in {1,...,9}
  \draw[mem] (r\i) -- node[bit] {$1/1$} (r\j);
\foreach \i in {1,3,4,5,6,7,8,10}
  \draw[unused] (r\i.south) -- node[radial amount] {$0/2$} ({10.5*(\i-5.5)},-9);
\foreach \i in {2,9}
  \draw[radial] (r\i.south) -- node[radial amount,text=rowgreen] {$1/2$} ({10.5*(\i-5.5)},-9);
\foreach \i/\letter/\bal in {1/F/{-1+1=0},2/T/+1,3/F/-1}{
  \node[fixed] (s\i) at ({47.25*(\i-2)},-37) {$\letter$};
  \node[balance] at ({47.25*(\i-2)},-29.0) {$\bal$};
  \draw[unused] (s\i.south) -- node[radial amount] {$0/2$} ({47.25*(\i-2)},-46);
}
\draw[unused] (s1) -- node[bit,text=rowmuted] {$0/1$} (s2);
\draw[mem] (s2) -- node[bit] {$1/1$} (s3);
\end{tikzpicture}%
}
\endgroup
\caption{Two path subnetworks of type $I$. Orange marks fixed turns. Arc labels give flow/capacity. Dashed arcs carry zero flow. Panel (a) shows $R$ from \cref{fig:row-comparison}(b) without the angular arcs.}
\label{fig:open-row-ends}
\end{figure}

\begin{example}
In \cref{fig:open-row-ends}(a) both adjustments are zero. Each $T$ supplies one unit and the $F$ demands one. In (b) the extra supply $p_0=1$ cancels the demand of the first $F$. The middle $T$ supplies the unit consumed by the last $F$.
\end{example}

\begin{figure}[!htbp]
\centering
\begingroup
\definecolor{rowgreen}{HTML}{187F72}
\definecolor{rowmuted}{HTML}{556978}
\resizebox{\linewidth}{!}{%
\begin{tikzpicture}[yscale=0.92,x=1mm,y=1mm,color=figink,line join=round,line cap=round,
  every node/.style={font=\small,inner sep=1pt},
  angular node/.style={rectangle,draw=figink,fill=white,inner sep=0pt,minimum size=5.5pt,line width=.65pt},
  corner/.style={circle,draw=figink,fill=white,minimum size=7.5mm,inner sep=0pt,line width=.7pt},
  first/.style={corner,fill=figpaleorange!55,draw=figorange},
  tip/.style={-{Stealth[length=1.7mm,width=1.3mm]}},
  angular/.style={tip,draw=figink,line width=.8pt},
  unused/.style={tip,draw=rowmuted,line width=.6pt,dash pattern=on 2pt off 1.3pt},
  val/.style={font=\footnotesize,inner sep=.65pt},
  mem/.style={tip,draw=figblue,line width=.85pt},
  rad/.style={tip,draw=rowgreen,line width=.75pt}]
\foreach \X/\caseid/\middlememory/\lastflow/\middleflow in {0/1/0/1/0,86/2/1/0/1}{
  \begin{scope}[shift={(\X,0)}]
    \draw[fig rule] (-38,18) -- (38,18);
    \node[align=center] at (-32.8,0) {\footnotesize supply\\[1pt]$p_0=1$};
    \node[align=center] at (32.8,0) {\footnotesize demand\\[1pt]$p_3=1$};
    \draw[rowmuted!30,line width=3pt] (-24,13.4) -- (24,13.4);
    \ifnum\caseid=1
      \node[font=\small\bfseries] at (0,21.5) {(a) $FTT$ has the prescribed summary};
      \node[first] (c1) at (-19,0) {$F$};
      \node[corner] (c2) at (0,0) {$T$};
      \node[corner] (c3) at (19,0) {$T$};
      \def\turns{1/-19/0/1,2/0/1/0,3/19/1/0}
    \else
      \node[font=\small\bfseries] at (0,21.5) {(b) $T$ improves the first letter};
      \node[corner] (c1) at (-19,0) {$0$};
      \node[first] (c2) at (0,0) {$T$};
      \node[corner] (c3) at (19,0) {$0$};
      \def\turns{1/-19/0/0,2/0/1/0,3/19/0/0}
    \fi
    \foreach \i/\xx/\downflow/\upflow in \turns{
      \node[angular node] (u\i) at (\xx,13.4) {};
      \ifnum\downflow=0 \draw[unused] (u\i) to[bend left=27] (c\i);
      \else \draw[angular] (u\i) to[bend left=27] (c\i);\fi
      \ifnum\upflow=0 \draw[unused] (c\i) to[bend left=27] (u\i);
      \else \draw[angular] (c\i) to[bend left=27] (u\i);\fi
      \node[val] at (\xx-5.24,8.1) {\ifnum\upflow=0\color{rowmuted}\fi$\upflow/1$};
      \node[val] at (\xx+5.24,8.1) {\ifnum\downflow=0\color{rowmuted}\fi$\downflow/1$};
    }
    \ifnum\middlememory=0
      \draw[unused] (c1) -- (c2) node[midway,above=2pt,text=rowmuted,font=\footnotesize] {$0/1$};
    \else
      \draw[mem] (c1) -- (c2) node[midway,above=2pt,text=figblue,font=\footnotesize] {$1/1$};
    \fi
    \draw[mem] (c2) -- (c3) node[midway,above=2pt,text=figblue,font=\footnotesize] {$1/1$};
    \node[draw=rowgreen,fill=rowgreen!6,line width=.65pt,rounded corners=1.5pt,
      minimum width=54mm,minimum height=7mm] (t) at (0,-15.5) {collector demand $1$};
    \foreach \i/\xx/\amount in {1/-19/0,2/0/\middleflow,3/19/\lastflow}{
      \ifnum\amount=0
        \draw[unused] (c\i) -- (\xx,0 |- t.north)
          node[midway,right=1pt,font=\footnotesize,text=rowmuted] {$0/2$};
      \else
        \draw[rad] (c\i) -- (\xx,0 |- t.north)
          node[midway,right=1pt,font=\footnotesize,text=rowgreen] {$\amount/2$};
      \fi
    }
  \end{scope}
}
\end{tikzpicture}%
}
\endgroup
\caption{Two flows on the type-$I$ path subnetwork of \cref{fig:oracle-implementation}(b) with $p_0=p_3=1$. The middle corner has balance zero in both cases. Arc labels give flow/capacity. Shading marks the first letter. The rest of the network determines which of these flows extend to a feasible flow.}
\label{fig:open-row-memory}
\end{figure}
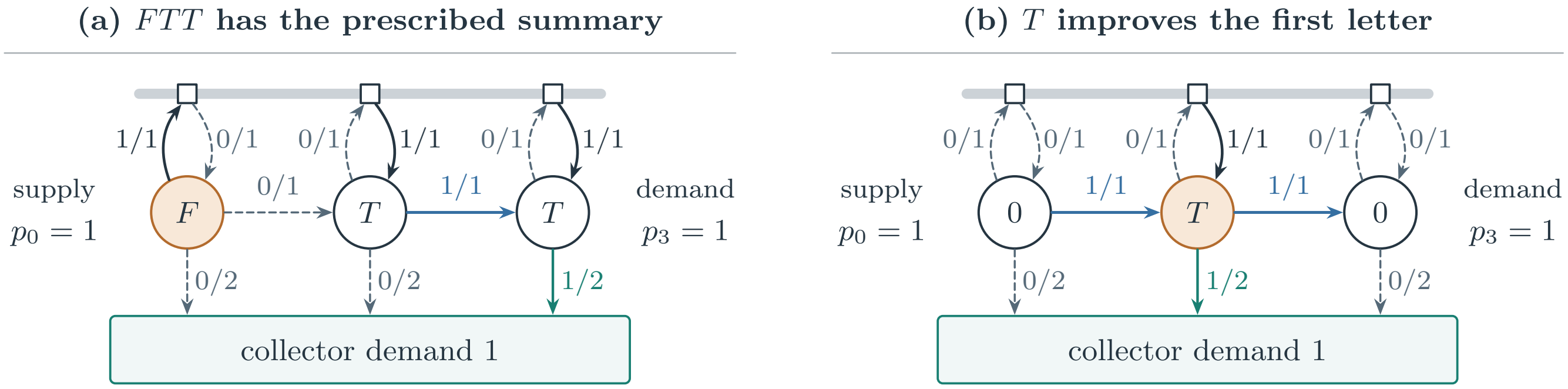

\begin{example}
The two flows in \cref{fig:open-row-memory} use the same balances. One realizes the prescribed summary $(1,F,T)$ exactly and the other improves the first letter. In (a) the word is $FTT$. In (b) the first and last corners are flat, leaving only $T$. Both words have rotation one and end in $T$.
\end{example}

\subsubsection{Correctness and Optimality}\label[section]{sec:oracle-correctness}

\begin{strategy}
We first verify the query-network for a fixed discrete choice. For vertex angles and internal faces we adapt the proof of \cref{le:12}. For $L$ and $R$ we must extend the memory test of \cref{le:9} from cycles to paths. We then prove that minimizing over all choices for $q$ gives $\domcost_H(q)$.
\end{strategy}

Fix $\chi$ as in \cref{sec:oracle-children} and consider $\querynet$. Each frozen child contributes its two fixed words and the angles prescribed by its port records.

\paragraph{Angles at Vertices.}
The angles around each vertex must sum to $360^\circ$ and respect all prescribed sector sizes. At each skeleton or gadget vertex other than $u$ and $v$, subtracting the prescribed rotations from the angular supply leaves exactly the sum required of the free rotations. Thus the vertex equation of \cref{le:12} still applies. At $u$ and $v$ the port records of $q$ already fix all sectors. Conversely, given angles satisfying these conditions, we assign the angular flows at the free corners as in the proof of \cref{le:12}. Since the prescribed rotations have already been subtracted, these flows satisfy the angular node balances.

\paragraph{Internal Faces.}
Each skeleton face not incident to $e_0$ and each temporary quadrilateral of a lens must be convex. As in \cref{le:12}, the collector demand fixes the rotation at four. For this rotation, \cref{le:9} gives feasible memory and radial flows if and only if the boundary word is cyclic noFF, precisely the convexity condition of \cref{le:convex}.

\paragraph{Boundary Paths.}
The proof of \cref{le:9} already handles consecutive turns along $L$ and $R$. On a cycle it also tests the last turn against the first. On a path we must instead show that the end adjustments enforce exactly the conditions for dominance (\cref{sec:5.compatibility}).

If $q$ prescribes the empty summary, the mask forces every corner to be flat and zero memory and radial flows suffice. Now suppose that $q$ prescribes a nonempty summary of rotation $r$. 

Let $W$ be the word read along the path in boundary order. Recall that $\rho_i$ is the rotation at corner $i$, $p_i$ is the memory flow between corners $i$ and $i+1$ for $1\leq i<h$, and $z_i$ is the radial flow between corner $i$ and the collector. The end adjustments $p_0$ and $p_h$ are fixed by $q$ (\cref{sec:oracle-boundary}).

\begin{lemma}\label[lemma]{le:terminal-requirements}
\um{If} $q$ prescribes a nonempty summary for the path, \um{then} its subnetwork admits integral memory and radial flows balancing the corners and the collector if and only if $W$ is admissible and its summary dominates the prescribed one.
\end{lemma}
\begin{proof}
We treat type $O$ first and deduce type $I$ by symmetry. In both directions we need to know when flows that balance the corners also balance the collector.

\smallskip
\noindent\begin{minipage}[c]{.65\linewidth}
As on the outer face in \cref{le:12}, $p_i$ and $z_i$ enter each interior corner $i$ and $p_{i-1}$ leaves it. At the ends, $p_0$ is an extra demand and $p_h$ an extra supply. With the collector balance from \cref{sec:oracle-boundary}, we obtain
\[
  \rho_i+p_i+z_i=p_{i-1}\quad(1\leq i\leq h),\quad
  \sum_{i=1}^{h}z_i=-r+p_0-p_h.
\]
\end{minipage}\hfill\outercornerdiagram{2}\par
\smallskip
\noindent\emph{Rotation (the collector enforces $\rot(W)=r$).} On a cycle all memory terms cancel (\cref{fig:bits}(b)). On a path only $p_1,\ldots,p_{h-1}$ cancel (\cref{fig:path-cancellation}). Summing the corner equations gives $\sum_i z_i=-\rot(W)+p_0-p_h$. Comparing this with the collector equation gives exactly $\rot(W)=r$.

\begin{figure}[!htbp]
\centering
\begingroup
\definecolor{sumgreen}{HTML}{187F72}
\definecolor{summuted}{HTML}{637381}
\resizebox{\linewidth}{!}{%
\begin{tikzpicture}[yscale=0.92,x=1mm,y=1mm,color=figink,line join=round,line cap=round,
  every node/.style={font=\small,inner sep=.6pt},
  head/.style={font=\small\bfseries},
  one/.style={draw=figblue,line width=1.25pt},
  zero/.style={draw=summuted,line width=.7pt,dash pattern=on 2pt off 1.3pt},
  bit/.style={font=\footnotesize,text=figblue},
  adjust/.style={fill=figpaleorange!54,text=figorange!68!black,
    rounded corners=1.5pt,inner sep=2pt,font=\footnotesize},
  idx/.style={font=\footnotesize\bfseries}]
\node[head] at (37,4) {(a) Type $O$, read from $u$ to $v$};
\draw[fig rule] (0,0)--(74,0);
\fill[figpale!28] (16,-6)--(16,-38)--(37,-38)--(37,-22)--(58,-22)--(58,-6)--cycle;
\draw[figink!45,line width=.75pt] (16,-6)--(16,-17) (58,-12)--(58,-6);
\draw[zero] (16,-17)--(16,-38) (37,-22)--(58,-22);
\draw[one] (16,-38)--(37,-38)--(37,-22) (58,-22)--(58,-12);
\foreach \x/\name/\side in {16/u/left,58/v/right}{
  \fill (\x,-6) circle[radius=1.65pt];
  \node[\side=1.4mm] at (\x,-6) {$\name$};
}
\foreach \i/\x/\y/\dx/\dy in
    {1/16/-17/2.6/0,2/16/-38/2.6/2.6,3/37/-38/-2.6/2.6,
     4/37/-22/-2.6/2.6,5/58/-22/-2.6/2.6,6/58/-12/-2.6/0}{
  \fill (\x,\y) circle[radius=1.65pt];
  \node[idx] at (\x+\dx,\y+\dy) {\i};
}
\node[adjust] at (7.4,-17) {$p_0=0$};
\node[adjust] at (66.6,-12) {$p_6=1$};
\node[bit,text=summuted] at (9.1,-27.5) {$p_1=0$};
\node[bit] at (26.5,-41.3) {$p_2=1$};
\node[bit] at (43.8,-30.5) {$p_3=1$};
\node[bit,text=summuted] at (47.5,-25.1) {$p_4=0$};
\node[bit] at (64.9,-17.5) {$p_5=1$};
\begin{scope}[shift={(80,0)}]
  \node[head] at (46,4) {(b) Adding the corner equations};
  \draw[fig rule] (0,0)--(92,0);
  \node at (3,-4) {$i$};
  \node at (11,-4) {Turn};
  \node at (20,-4) {$\rho_i$};
  \node at (25,-4) {$+$};
  \node[text=sumgreen] at (30,-4) {$z_i$};
  \node at (35,-4) {$=$};
  \node at (65,-4) {$p_{i-1}-p_i$};
  \draw[figink!30,line width=.4pt] (0,-7)--(92,-7);
  \foreach \i in {1,...,5}{
    \fill[figpale!48,rounded corners=1.2pt]
      ({40+8*\i-3.55},{-8.1-5.2*(\i-1)}) rectangle ++(7.1,-9.6);
  }
  \foreach \i/\turn/\turnvalue/\rad in
      {1/{\text{flat}}/0/0,2/F/-1/0,3/F/-1/1,4/T/+1/0,5/F/-1/0,6/{\text{flat}}/0/0}{
    \begin{scope}[shift={(0,{-10.3-5.2*(\i-1)})}]
      \node[idx] at (3,0) {\i};
      \node[font=\footnotesize] at (11,0) {$\turn$};
      \node at (20,0) {$\turnvalue$};
      \node at (25,0) {$+$};
      \node[text=sumgreen] at (30,0) {$\rad$};
      \node at (35,0) {$=$};
      \ifnum\i=1
        \node[adjust] at (40,0) {$p_0$};
      \else
        \pgfmathtruncatemacro{\prevbit}{\i-1}
        \node[bit] at ({40+8*\prevbit},0) {$+p_{\prevbit}$};
      \fi
      \ifnum\i=6
        \node[adjust] at (88,0) {$-p_6$};
      \else
        \node[bit] at ({40+8*\i},0) {$-p_{\i}$};
      \fi
    \end{scope}
  }
  \draw[fig rule] (0,-39.5)--(92,-39.5);
  \node[font=\footnotesize\bfseries] at (7,-43.1) {Sum};
  \node at (20,-43.1) {$-2$};
  \node at (25,-43.1) {$+$};
  \node[text=sumgreen] at (30,-43.1) {$1$};
  \node at (35,-43.1) {$=$};
  \node[text=figorange!68!black] at (53.5,-43.1) {$p_0-p_6=0-1$};
  \fill[fig band] (0,-46.8) rectangle (92,-54.4);
  \node[font=\footnotesize\bfseries] at (8,-50.6) {Rotation};
  \node[anchor=west] at (16,-50.6)
    {$\sum_i\rho_i={\color{figorange!68!black}p_0-p_6}-{\color{sumgreen}\sum_i z_i}
      ={\color{figorange!68!black}0-1}-{\color{sumgreen}1}=\mathbf{-2}=r$};
\end{scope}
\end{tikzpicture}%
}
\endgroup
\caption{The end adjustments (orange) for $(-2,F,F)$ give $0=p_0\geq p_1$ and $p_5\geq p_6=1$ at the flat corners, so both end letters must be $F$. Thick segments mark $p_i=1$ as in \cref{fig:bits}(a). Each blue pair in (b) cancels.}
\label{fig:path-cancellation}
\end{figure}

\smallskip
\noindent\emph{From a flow to a word (noTT, dominance, and at most three caps).} Suppose the flows exist and $W\ne\epsilon$. To prove noTT, we must rule out a $T$ immediately after another $T$ in $W$. To prove dominance, we must also rule out a $T$ at either end where $q$ prescribes $F$ (\cref{fig:forced-turns}).

All three tests use the same corner equation. In boundary order, a $T$ requires $1$ before it ($p_{i-1}=1$) and $0$ after it ($p_i=0$). The bit cannot increase across flat corners, since $p_i\leq p_{i-1}$ at each of them.

In (a) and (b) the bit before the turn is already $0$. In (a) the preceding $T$ leaves $0$, and in (b) the prescribed initial $F$ sets $p_0=0$ (\cref{sec:oracle-boundary}). In (c) the bit after the turn must be $1$, since the prescribed final $F$ sets $p_h=1$. Thus a $T$ is impossible in all three cases.

\begin{figure}[!htbp]
\centering
\begingroup
\definecolor{rowmuted}{HTML}{556978}
\resizebox{\linewidth}{!}{%
\begin{tikzpicture}[x=1mm,y=1mm,color=figink,line join=round,line cap=round,
  every node/.style={font=\small,inner sep=.65pt},
  turn/.style={circle,draw=figink,fill=white,minimum size=6.9mm,inner sep=0pt,line width=.7pt},
  forced/.style={turn,draw=figgreen!85!figink,fill=figpalegreen!75,text=figgreen!55!black,line width=.95pt},
  flat/.style={turn,draw=rowmuted},
  adjust/.style={fill=figpaleorange!54,text=figorange!68!black,rounded corners=1.5pt,inner sep=2pt},
  memory/.style={-{Stealth[length=1.55mm,width=1.22mm]},line width=.8pt},
  unused/.style={memory,draw=rowmuted,line width=.6pt,dash pattern=on 2pt off 1.25pt},
  used/.style={memory,draw=figblue},
  boundary/.style={line width=1.05pt,draw=figink},
  read/.style={-{Stealth[length=2.1mm,width=1.65mm]}},
  ok/.style={line width=1.25pt,draw=figgreen!95!black},
  bad/.style={line width=.95pt,draw=figred},
  amount/.style={font=\footnotesize,midway,above=1pt}]
\foreach \sepX in {28.5,85.5} \draw[figink!25,line width=.35pt] (\sepX,22.5)--(\sepX,-8.5);
\foreach \dx/\panel/\heading in {0/1/{(a) Exclude $TT$},57/2/{(b) Preserve an initial $F$},114/3/{(c) Preserve a final $F$}}{
  \begin{scope}[shift={(\dx,0)}]
    \node[fig heading] at (0,26.8) {\heading};
    \draw[fig rule] (-26.5,23.5)--(26.5,23.5);
    \begin{scope}[shift={(0,15)}]
      \ifnum\panel=3
        \draw[boundary] (-22.5,0)--(20,0);
        \fill (20,0) circle[radius=1.85pt] node[above=3.4pt] {$v$};
        \draw[ok,read] (-22.5,6.7)--(-22.5,.65);
        \draw[bad,read] (-22.5,-6.7)--(-22.5,-.65);
        \def\crossY{-4.8}
        \def\turnX{-22.5}\def\labelX{-18.2}
      \else
        \ifnum\panel=1
          \draw[boundary] (-22.5,-6.7)--(-22.5,0)--(22.5,0);
          \draw[boundary,read] (-22.5,-6.7)--(-22.5,-1.7);
          \fill (-22.5,0) circle[radius=1.65pt];
          \node at (-18.2,-4.7) {$T$};
        \else
          \draw[boundary] (-20,0)--(22.5,0);
          \fill (-20,0) circle[radius=1.85pt] node[above=3.4pt] {$u$};
        \fi
        \draw[ok,read] (22.5,0)--(22.5,6.7);
        \draw[bad,read] (22.5,0)--(22.5,-6.7);
        \def\crossY{-2.45}
        \def\turnX{22.5}\def\labelX{18.2}
      \fi
      \draw[boundary,read] (-3,0)--(2,0);
      \foreach \x in {-7.5,7.5} \fill (\x,0) circle[radius=1.6pt];
      \fill (\turnX,0) circle[radius=1.85pt];
      \node[text=figgreen!63!black] at (\labelX,4.7) {$F$};
      \node[text=figred] at (\labelX,-4.7) {$T$};
      \draw[figred,line width=.9pt] (\turnX,\crossY) ++(-.94,-.94)--++(1.88,1.88)
                                      (\turnX,\crossY) ++(-.94,.94)--++(1.88,-1.88);
    \end{scope}
    \ifnum\panel=3
      \node[font=\footnotesize] at (0,-7.2) {Bit after the turn $=1$ \quad ($T$ needs $0$)};
    \else
      \node[font=\footnotesize] at (0,-7.2) {Bit before the turn $=0$ \quad ($T$ needs $1$)};
    \fi
    \node[flat] (b) at (-7.5,0) {$0$};
    \node[flat] (c) at (7.5,0) {$0$};
    \ifnum\panel=3
      \node[forced] (a) at (-22.5,0) {$F$};
      \node[adjust] at (20,0) {$p_h=1$};
      \foreach \i/\j in {c/b,b/a}
        \draw[used] (\i)--(\j) node[amount,text=figblue] {$1/1$};
    \else
      \node[forced] (d) at (22.5,0) {$F$};
      \ifnum\panel=1
        \node[turn] (a) at (-22.5,0) {$T$};
        \draw[unused] (b)--(a) node[amount,text=rowmuted] {$0/1$};
      \else
        \node[adjust] at (-20,0) {$p_0=0$};
      \fi
      \foreach \i/\j in {d/c,c/b}
        \draw[unused] (\i)--(\j) node[amount,text=rowmuted] {$0/1$};
    \fi
  \end{scope}
}
\end{tikzpicture}%
}
\endgroup
\caption{The green $F$ and the crossed-out $T$ are alternative turns at the same corner. Read the type-$O$ path from left to right, against the memory arcs below (flow/capacity). Zeros mark flat corners.}
\label{fig:forced-turns}
\end{figure}
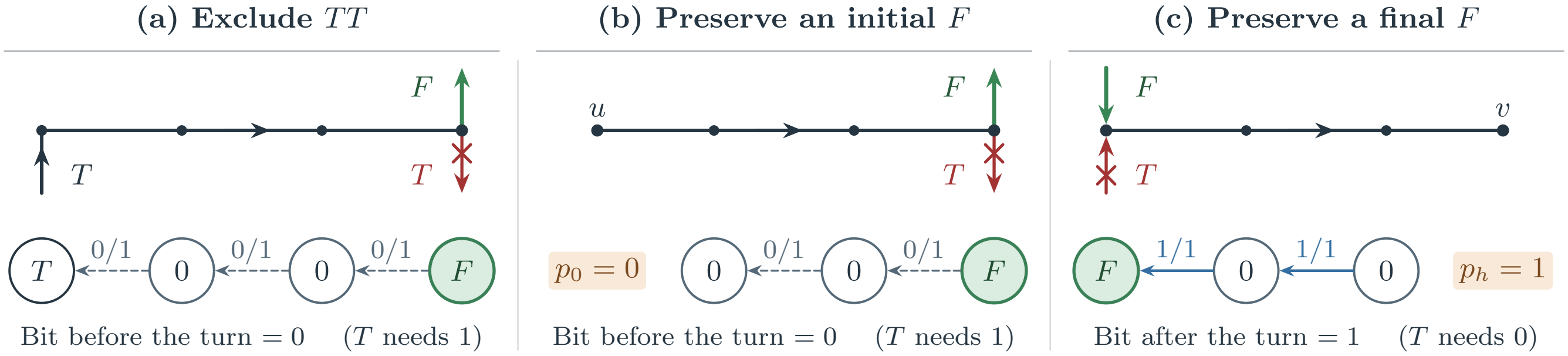

It remains to bound the number of caps. By \cref{le:4}(c), we subtract $1+r$ from the number of ends labelled $T$. Since a prescribed $T$ may become $F$ but not conversely, $W$ has at most as many caps as prescribed, hence at most three.

\smallskip
\noindent\emph{From a word to a flow (constructing the memory and radial flows).} Suppose $W$ is nonempty and admissible and its summary dominates the prescribed one. Since $\rot(W)=r$, we need only balance the corners.

It suffices to put $1$ before each $T$ and $0$ after it, and to keep the bit constant across flat corners. Indeed, we can then set $z_i=0$ at every $T$ and every flat corner. At an $F$ any pair of bits works, since $z_i=1+p_{i-1}-p_i\in\{0,1,2\}$.

Between successive turns, use $1$ if the earlier turn is an $F$ and $0$ if it is a $T$. Since $W$ is noTT, each $T$ except a possible initial one follows an $F$ and thus has $1$ before it. At the ends, copy $p_0$ up to the first turn and $p_h$ from the last turn onward. If $W$ starts with $T$, dominance requires $q$ to prescribe an initial $T$, so $p_0=1$. Similarly, if $W$ ends with $T$, then $p_h=0$. Both checks apply when $T$ is the only turn.

\smallskip
\noindent\emph{Empty word (feasibility if and only if $r=0$).} By definition, $\epsilon$ dominates the prescribed summary exactly when $r=0$. The collector already requires $r=0$ when all corners are flat. We must show that the end adjustments are then compatible.

Across flat corners the bit cannot increase, so we need $p_0\geq p_h$. The only obstruction would be $(p_0,p_h)=(0,1)$, prescribing $F$ at both ends. A noTT word with these ends has more $F$'s than $T$'s, contradicting $r=0$. We can therefore set $p_i=p_h$ for $1\leq i<h$, $z_1=p_0-p_h$, and all other $z_i=0$.

\smallskip
\noindent\emph{Type $I$ (from noTT to noFF by symmetry).} We must now exclude $FF$ and preserve each prescribed $T$. Reversing the memory and radial arcs gives the type-$O$ equations with $\rho_i$ and $r$ negated. This exchanges $T$ and $F$ in both the word and the prescribed summary. The critical letter also switches, so $p_0$ and $p_h$ stay the same. Both directions, including the empty case, carry over without the cap count.
\end{proof}

\begin{corollary}\label[corollary]{co:query-network}
\um{If} we fix a query $q$ and a discrete choice $\chi$, \um{then} the feasible integral flows in $\querynet$ realize exactly the assignments of corner rotations satisfying the constraints above on vertex angles, internal faces, and boundary paths. After we cancel opposing angular flows, the flow cost equals the number of bends represented by the chain gadgets.
\end{corollary}
\begin{proof}
For fixed rotations, the angular flows at the vertices and the memory and radial flows on each face or path can be chosen independently. The equivalence follows from the checks above and \cref{le:terminal-requirements}. As in \cref{le:12}, after cancellation each virtual vertex contributes one unit of cost if it turns and zero otherwise.
\end{proof}

\paragraph{Answering the Query.}\label[section]{sec:oracle-optimality}

\begin{strategy}
We now minimize over all choices for $q$ and compute the full table for the fixed reference edge.
\end{strategy}

For each choice $\chi$, we solve $\querynet$ separately on the connected components of its underlying undirected graph. No flow passes between components, so we discard $\chi$ if the balances in any component do not sum to zero. Otherwise we apply \cref{sec:3.4} to each component. This either detects infeasibility or gives a minimum-cost integral flow in $\querynet$.

For a feasible choice, the \emph{candidate cost} is the minimum flow cost plus the child offsets, each counted once. We return the least candidate cost and keep a minimizing choice and its flow, or return $\infty$ if no choice is feasible.

To reconstruct a representation attaining this cost, we record how to restore each child. For each frozen child $K$ we store a reference to the witness of $\domcost_K(s_K)$. For a child $K$ represented by a lens, the flow chooses a pair of summaries. We minimize $\domcost_K$ over the port records for that pair and store a reference to a minimizing witness. For a chain gadget we read the turns directly from the flow. Turns at virtual vertices become bends. The other turns occur at internal vertices of the chain.

\begin{example}
In \cref{fig:r-state}(b), $ux$ and $xv$ each contribute an offset of one, while $uy$ and $yv$ are straight. The gadget for $xy$ stays flat (\cref{fig:oracle-network}), so the flow costs zero and the candidate cost is two. Two bends are necessary since $\rot(L)=-2$ and $x$, the only internal vertex of $L$, has degree three and cannot contribute a negative rotation.
\end{example}

\begin{lemma}\label[lemma]{le:compatible-R-oracle}
\um{If} $\mu$ is an R-node with $m$ skeleton edges and fixed reference edge $e_0$, \um{then} the dominance table of $H$ can be computed from the dominance tables of its children in deterministic time $m^{4+o(1)}$.
\end{lemma}
\begin{proof}
\emph{Which queries to solve.} Dominance preserves the port records of $q$, so we first check the cyclic orders at the poles. At each pole the darts of each incident child must form a block. Replacing these blocks by their skeleton edges and the outside block by $e_0$ must give orders at $u$ and $v$ consistent with the same planar rotation system (\cref{le:spqr}). If either condition fails, $\domcost_H(q)=\infty$.

Of the remaining queries, we solve only those for the fixed rotation system. The other system is its mirror image, and reflection preserves dominance and cost (\cref{fig:reflection}). For a query requiring the other system, we copy the value of its reflected query. For a finite entry obtained this way, we reflect the actual state and mark the witness reference for reflection.

Fix a query $q$ for the chosen system. We prove that the minimum candidate cost equals $\domcost_H(q)$.

\smallskip
\noindent\emph{Every candidate cost is attainable.} By \cref{co:query-network}, the minimum flow cost counts exactly the bends in the chain gadgets. Each frozen child costs its offset. For each lens, the selected witness has \hyperref[par:lens-cost]{cost $c_K$} (\cref{sec:oracle-represent}). Its boundary summaries dominate the corresponding summaries chosen by the flow.

The port records agree at $u$ and $v$ (\cref{sec:oracle-children}). Where a lens contributes two darts, we order them in the other children's port records as in the selected witness. Both darts are external to them and all four sectors are equal (\cref{obs:forced-sectors,de:state}). For each frozen child $K$, a single witness whose state dominates $s_K$ supplies both boundary words. Inserting each child in the disk of its skeleton edge preserves planarity (\cref{le:spqr}). The face rotations and word tests are preserved by \cref{le:compat-substitution}. Since the sector sizes still sum to four at each vertex, \cref{le:tamassia} gives a representation whose state dominates $q$. Thus each candidate costs at least $\domcost_H(q)$.

\smallskip
\noindent\emph{The discrete choices are exhaustive.} Suppose $\domcost_H(q)<\infty$ and take a representation attaining it. It has the prescribed port records. We take as $\mathcal C$ the non-chain children outside $\mathcal P$ that carry caps on the type-$O$ path, if any. There are at most three (\cref{sec:oracle-children}). Reading the states of the frozen children gives one of the choices $\chi$ we try. The fixed words preserve the summaries (\cref{le:21}(a)), and the frozen offsets do not exceed the original costs. The gadgets realize the remaining pairs of summaries without increasing the cost (\cref{le:lens-gadgets}). By \cref{co:query-network}, these rotations yield a feasible flow. Thus this candidate costs at most $\domcost_H(q)$.

\smallskip
\noindent\emph{Running time.} The table has $O(1)$ entries (\cref{le:20}). The pole orders involve at most four darts each, so we can check compatibility and find the reflected query in constant time. For each query, $\mathcal P$ is fixed and there are $O(m^3)$ ways to choose the at most three children in $\mathcal C$. At most nine children are frozen, each with $O(1)$ states (\cref{sec:oracle-children}).

For each choice, the preliminary checks and network construction take $O(m)$ time. Each child contributes a constant-size gadget or two bounded-length words (\cref{le:frozen-word-length}). The network has $O(m)$ nodes and arcs. Its capacities, costs and balances are bounded integers, so the artificial arcs of \cref{sec:3.4} have capacities and costs in $O(m)$. The deterministic algorithm of van den Brand et al.~\cite{vdbrand} therefore takes $m^{1+o(1)}$ time per choice, including rounding. For each finite entry we compute the actual state in $O(m)$ time by scanning both boundary paths with the child summaries. The $O(m^3)$ choices thus take $m^{4+o(1)}$ time in total.
\end{proof}

\subsection{Proof of \texorpdfstring{\cref{th:general-variable-embedding}}{Theorem 1.3}}\label[section]{sec:5.direct}

\paragraph{Algorithm.} We use the two passes of \cref{sec:4.5} with dominance tables (\cref{fig:passes}).

\smallskip
\noindent\textit{Step 1. Preprocessing.} We root the refined SPQR-tree arbitrarily. The subtree intervals of \cref{le:all-tables} identify the darts of each expansion at its poles and hence its internal degrees. To identify chains and their lengths, we count P-, R-, and Q-nodes in each subtree and subtract from the totals for the opposite side. This takes $O(n)$ time (\cref{le:spqr}).

\smallskip
\noindent\textit{Step 2. Computing the tables.} Each Q-node sends the dominance table obtained from the table of \cref{le:23} by allowing at most three caps. At S- and P-nodes we use \cref{le:closed-transitions}, and at R-nodes we use \cref{le:compatible-R-oracle}.

\smallskip
\noindent\textit{Step 3. Closure and reconstruction.} For each real edge $e$ we test both closure orders using the full exact table of $e$ and the dominance table of $G-e$ (\cref{le:27}). We reconstruct a cheapest finite closure as in \cref{sec:4.5}, or report infeasibility if none exists.

\paragraph{Correctness.} We first show that the two passes compute the required tables. We then justify taking the minimum over all root edges.

\smallskip
\noindent\textit{Step 1.} By \cref{de:5}, each incident edge counts towards the internal degree exactly when its Q-node lies on the chosen side. A side with only S- and Q-nodes is a chain by series composition, with one edge per Q-node. A P- or R-node introduces a cycle, so no other side is a chain.

\smallskip
\noindent\textit{Step 2.} We induct on the number of real edges in the expansion. \Cref{le:23} gives the Q-node tables. At every other node the required child tables are available by the order of the passes (\cref{le:all-tables}) and correct by induction. Hence \cref{le:closed-transitions,le:compatible-R-oracle} give the correct outgoing table.

\smallskip
\noindent\textit{Step 3.} The witness for $G-e$ preserves both cyclic tests and the port records, so every accepted closure of finite cost realizes that cost (\cref{le:compat-substitution,le:27}). Conversely, choose an outer edge $e$ of an optimum as in \cref{le:three-cap-root}. Let $q$ be the induced state of $G-e$. The three-cap bound holds for $G-e$ and its descendants. Since we keep the full table of $e$ and $\domcost_{G-e}(q)\leq\exactcost_{G-e}(q)$, this closure costs at most the optimum. This proves optimality and the infeasibility test.

Reflecting an expansion also reflects all its descendants. To keep reconstruction linear, we propagate a single bit down the tree and visit each expansion only once. The bit starts at zero and toggles whenever we follow a reference marked for reflection (\cref{le:compatible-R-oracle}). Since two reflections cancel, we reflect the local representation exactly when the bit is one.

\paragraph{Running Time.} The two passes compute $O(n)$ tables (\cref{le:spqr}). Each R-node table takes at most $n^{4+o(1)}$ time by \cref{le:compatible-R-oracle}, since each skeleton has $O(n)$ edges. All other tables and the closure tests take $O(n)$ time in total (\cref{le:23,le:closed-transitions,co:closure}).

Each real edge needs at most seven bends for its state (\cref{le:23,le:21}), so all finite costs are $O(n)$. Reconstruction takes $O(n)$ time since it visits each selected expansion once and the chains expanded from gadgets are edge-disjoint. The total running time is therefore $n^{5+o(1)}$.\qed

\begin{remark}
Using the successive shortest path algorithm~\cite{ref14} in \cref{le:compatible-R-oracle} takes $O(m^2\log m)$ time per choice, as in \cref{sec:3.4}. This gives $O(m^5\log m)$ time per R-node table and $O(n^6\log n)$ overall.
\end{remark}

\section{Conclusion}\label[section]{sec:conclusion}

For a fixed embedding, internal convexity requires only one change to \cref{sec:3}. We drop the cyclic noTT test on the outer face and keep its rotation $-4$.

\begin{theorem}\label[theorem]{th:internal-faces-fixed}
\um{If} $G$ is an $n$-vertex biconnected plane graph with maximum degree at most four, \um{then} a bend-minimum internally convex orthogonal representation of $G$ can be computed, or its nonexistence reported, in deterministic time $n^{1+o(1)}$ or randomized expected time $\widetilde O(n)$.
\end{theorem}
\begin{proof}
The bend bounds of \cref{le:10} still hold. Deleting opposite bends requires no check on the outer face, and the five-bend bound uses only the incident internal face.

In $N$ (\cref{de:11}), contract the radial arcs of the outer face and delete its memory arcs, now loops. The angular arcs remain, and the merged node has supply four, enforcing rotation $-4$. Both directions of \cref{le:12} apply with this single balance on the outer face. The network remains planar and of linear size, with unchanged numerical bounds, so the running times of \cref{th:1} still apply.
\end{proof}

\noindent\textit{Open problems.}
\begin{enumerate}
\item Can we minimize bends under internal convexity alone in polynomial time over all embeddings of biconnected planar graphs of maximum degree at most four (the biconnected case of Chang's Question~8.2~\cite{ref15})?
\item For connected graphs, can we minimize bends in polynomial time for fixed and variable embeddings if each internal face and the union of the drawing and its bounded faces must be orthogonally convex?
\item For fixed and variable embeddings, how many extra bends can convexity force on $n$ vertices? By what factors can it increase the minimum grid area and total edge length?
\item Treating crossings as degree-four vertices, how much can convexity increase the minimum number of crossings? How many bends or how much area can one additional crossing save in a convex drawing?
\end{enumerate}

\section*{Use of AI Tools}
The author used ChatGPT (OpenAI) and Claude (Anthropic) to explore possible approaches, search for proofs, check mathematical arguments, and draft and revise the text and figures. Codex (OpenAI) also helped edit the \LaTeX{} source and run checks on the accompanying Lean~4 formalization. The author verified the results and proofs, reviewed the final manuscript, and takes full responsibility for its contents.

\setlength{\bibsep}{.65pt plus .5pt minus .3pt}

\end{document}